\documentclass[prx,twocolumn,10pt,superscriptaddress,citeautoscript,longbibliography,nofootinbib,aps]{revtex4-2}

\usepackage[titles]{tocloft}

\usepackage[
    colorlinks=true,
    linkcolor=red,
    citecolor=red,
    linktocpage=true
]{hyperref}

\usepackage{graphicx}
\usepackage{multirow}
\usepackage{xcolor}
\usepackage{bm}
\usepackage{times}
\usepackage{amsmath,amssymb,amsfonts,amsthm,mathtools}
\usepackage{dcolumn}
\usepackage{latexsym}
\usepackage{bbm,verbatim,tikz,tikz-cd,physics}

\usepackage{braket}
\usepackage{bbold}
\usepackage{tabularx, diagbox}

\usepackage{longtable}

\usepackage{array}
\usepackage{booktabs}
\usetikzlibrary{decorations.pathmorphing,arrows.meta}
\newcolumntype{C}[1]{>{\centering\arraybackslash}p{#1}}

\def\ket#1{|#1\rangle }
\def\bra#1{\langle #1 |}
\def\n{\nonumber \\ }

\def\bb{\mathbb}

\def\frak{\mathfrak}

\def\Re{\mathrm{Re}\,}
\def\eq#1{Eq.~\eqref{#1}}
\def\bk{\mathbf{k}}

\def\cl#1{\mathfrak{X}_{\mathrm{#1}}}
\def\ow{\text{otherwise}}
\def\coker#1{\operatorname{coker}#1}

\DeclareMathAlphabet{\mybb}{U}{BOONDOX-ds}{m}{n}

\newcommand{\img}{\operatorname{im}}
\newcommand{\ditto}{\quad\texttt{"}}

\cftsetindents{section}{0em}{2.05em}
\cftsetindents{subsection}{0.75em}{1.65em}
\cftsetindents{subsubsection}{1.5em}{1.25em}

\begin{document}
\raggedbottom
\title{Classification of delicate and multigap topological bands \texorpdfstring{\\}{} protected by momentum-preserving symmetries}

\author{Hyeongmuk \surname{Lim}}
\affiliation{Department of Physics and Astronomy, Seoul National University, Seoul 08826, Korea}
\affiliation{Center for Correlated Electron Systems, Institute for Basic Science (IBS), Seoul 08826, Korea}
\affiliation{Center for Theoretical Physics (CTP), Seoul National University, Seoul 08826, Korea}

\author{Tom\'a\v{s} \surname{Bzdu\v{s}ek}}
\email{tomas.bzdusek@uzh.ch}
\affiliation{Department of Physics, University of Zürich,
	Winterthurerstrasse 190, 8057 Zürich, Switzerland}

\author{Bohm-Jung \surname{Yang}}
\email{bjyang@snu.ac.kr}
\affiliation{Department of Physics and Astronomy, Seoul National University, Seoul 08826, Korea}
\affiliation{Center for Correlated Electron Systems, Institute for Basic Science (IBS), Seoul 08826, Korea}
\affiliation{Center for Theoretical Physics (CTP), Seoul National University, Seoul 08826, Korea}

\date{\today}

\begin{abstract}
Topological band theory has largely been organized around stable and fragile topology, as captured by K-theory and topological quantum chemistry.
Recently proposed delicate and multigap topological phases lie beyond these frameworks: they depend on the number of bands and need not obstruct symmetric localized Wannier functions.
These phases underlie striking phenomena, including quantized optical shift responses, non-abelian braiding of band nodes, and multifold band degeneracies, yet a general classification across symmetry classes has been lacking.
Here, we compute the homotopy classification of single-gap and multigap band structures with a fixed number of bands in spatial dimensions zero to four.
The symmetries considered are time reversal and particle-hole symmetry, each combined with space inversion, and chiral symmetry.
Because these symmetries act locally in momentum space, the problem can be solved with long exact sequences of homotopy groups.
We find that the topological charges comprise kernel-type charges, carried by individual groups of bands, and quotient-type charges, carried by the system as a whole.
These form a direct product in two to four dimensions but can combine inseparably in one dimension.
In one dimension, they give the charges of band degeneracies, whose composition governs their braiding, and are non-abelian in exactly two symmetry classes.
We determine how both types of charge change when additional gaps are opened and identify the phases that obstruct further gap opening.
Notably, in three-dimensional class CI, opening a gap can change the classification from $\bb{Z}_2$ to $\bb{Z}_4$, the only finite cyclic charge other than $\bb{Z}_2$ that we find.
Our results extend the classification of band topology in these symmetry classes beyond the stable and fragile single-gap phases.
\end{abstract}

\maketitle

\setcounter{tocdepth}{2}

\renewcommand{\baselinestretch}{1.0}
\makeatletter
{\footnotesize
\tableofcontents
}
\makeatother
\renewcommand{\baselinestretch}{1.0}

\vfill
\newpage

\section{Introduction}

\begin{figure*}[!t]
	\includegraphics[width=\textwidth]{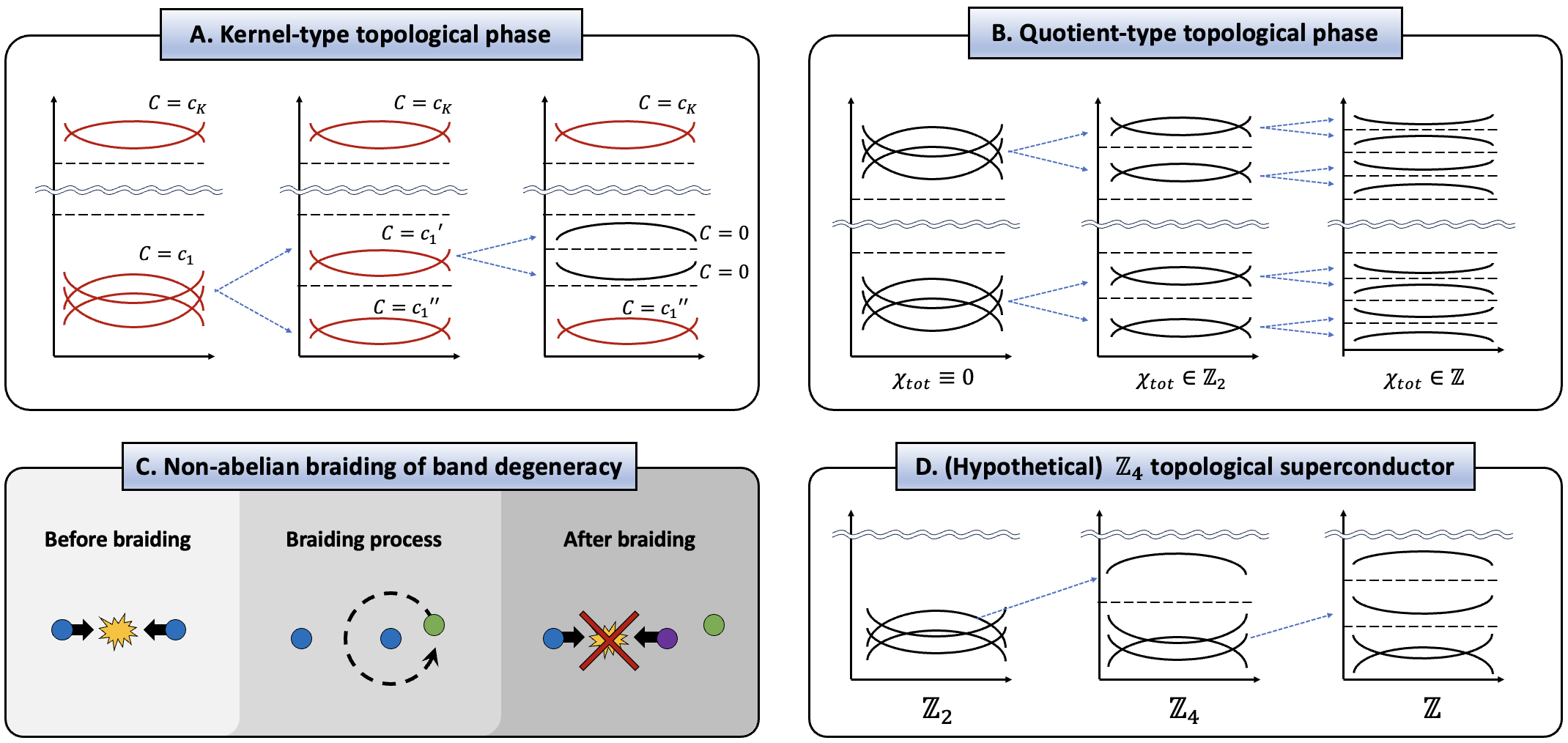}

\caption{
	Phenomenology of multigap topological bands.
    (A) Multigap band system contains several band groups, whose bands are allowed to touch within the given band group, but the band groups themselves are energetically detached by a gap.
    Each band group develops a topological invariant $C$, which is called the kernel-type topological invariant (also called `charge'); the label $C=c_j$ gives its value for the $j$-th band group, and primes distinguish the band groups obtained by subdividing a band group.
    Some kernel-type charges may be bound to zeros unless certain conditions on the band numbers are met; the charge depicted here becomes zero whenever the corresponding band group contains only one band.
	(B) Independent from the kernel-type invariants, the system as a whole defines another topological invariant which is called quotient-type.
    The quotient-type index may shift by a gauge transformation that mixes Bloch eigenstates inside the band groups, which results in various groups such as $0, \bb{Z}, \bb{Z}_{2}$ in which it takes its value.
	(C) Topological classification of multigap bands in one spatial dimension leads to the classification of non-abelian braiding charge of band degeneracy.
    Pair annihilation of band nodes, such as the Weyl points, can be obstructed after a non-abelian braiding process.
	(D) Finally, multigap topology suggests the existence of a class CI topological superconductor in three dimensions which has $\bb{Z}_{4}$ index.
    It arises when the largest band group contains exactly three bands. For four bands below zero energy, for instance, opening gaps as $(4)\rightsquigarrow(3,1)\rightsquigarrow(2,1,1)$, where the entries are the numbers of bands in the band groups, changes the classification from $\bb{Z}_{2}$ to $\bb{Z}_{4}$ to $\bb{Z}$; conversely, ignoring the added gaps reduces an integer charge modulo 4 and then modulo 2.
}
\label{fig:main}
\end{figure*}

In the past few decades, the study of topological band insulators has largely revolved around systems defined by a single energy gap in which the Fermi level lies, keeping the conduction and valence bands from contact. This culminated in the `tenfold way'~\cite{Altland1996, SRFLprb, schnyder2009classification,ryu2010topological} and crystalline symmetry-based~\cite{slager2013space,po2017symmetry,po2020symmetry} classification of single-gap \textit{stable} topological bands, whose properties are robust under the addition of trivial bands into either the valence or the conduction levels. Subsequently followed the discovery of single-gap \textit{fragile} bands, whose properties are robust under the addition of trivial bands only to the conduction band but that lose topological character by valence band modification~\cite{kooi2019classification,song2020fragile,bradlyn2019disconnected,bouhon2019wilson,hwang2019fragile,po2018fragile}.
This line of study uncovered a rich body of physics from non-interacting fermions: To name a few, this includes the band-theoretic realization of anomalous quantum Hall effect in a Chern insulator with stable topology~\cite{weng2015quantum}, discovery of quantum spin Hall effect by incorporating time reversal symmetry into Chern insulator~\cite{kane2005quantum,bernevig2006quantum,konig2008quantum}, and the explanation for band crossings of twisted bilayer graphene using the fragile Euler band topology~\cite{PhysRevX.9.021013}. Thus, previous studies are largely focused on the physical consequences of two constraints on the band structure, namely, a single energy gap and the stability conditions on the bands.

More recently, however, the need has arisen to replace the previously mentioned constraints on the band structure in order to realize novel physical effects.
On one hand, the stability conditions can be discarded while maintaining the singly gapped band structure, which results in the so-called delicate topological bands~\cite{multicellular}. On the other hand, the gap condition may be strengthened by keeping multiple energy gaps between the bands from closing, leading to the notion of multigap topology~\cite{nonabelian_sc}. These modifications of the conventional topological bands are already finding applications such as topological effect on photoconductivity~\cite{jankowski2024quantized, jankowski2023optical, alexandradinata2024quantization}. Furthermore, multigap topology has gained interest also in the context of non-abelian braiding and linking of band nodes in momentum space~\cite{nonabelian_sc, nonabelian_np, tiwari2020non, ahn2018band}, triply degenerate nodal points~\cite{park2021topological, lenggenhager2021triple,liu2025correspondence}, and more general multifold band degeneracies~\cite{iliasov2026multifold}.
Predictions for multigap systems in electronic~\cite{nonabelian_np, chen2022non}, magnetic~\cite{bouhon2021topological}, and phononic~\cite{peng2022phonons, peng2022multigap} systems appeared. Metamaterial platforms~\cite{guo2021experimental, jiang2021experimental, jiang2024observation, qiu2023minimal, yang2024non} for multigap phenomenology are emerging~as~well.

Considering its emerging significance, it would be highly advantageous to systematically detect and classify the delicate and multigap topological bands across various dimensions and symmetry constraints. We note that the study of single-gap stable bands resulted in the tenfold classification of stable topological insulators (TIs) and superconductors (TSCs)~\cite{Altland1996, ryu2010topological, chiu2016classification, kitaev2009periodic} and its crystalline extensions~\cite{po2017symmetry, bradlyn2017topological, cano2018building, elcoro2021magnetic, kruthoff2017topological, morimoto2013topological}, and considerable advances have taken place for systematic understanding of fragile bands as well. Nevertheless, a classification of delicate and multigap bands comparable to the tenfold way is still lacking due to the breakdown of conventional approaches such as K-theory and topological quantum chemistry. Interestingly, however, geometrically motivated ideas such as Pl\"ucker embedding~\cite{bouhon2020geometric} stand as a promising approach for the classification and efficient model building of delicate or multigap topological bands.
For single-gap band structures with fixed numbers of occupied and unoccupied bands, a systematic homotopic classification was formulated in Ref.~\cite{PhysRevB.108.155137} and worked out for spinless systems in two and three dimensions, including examples with lattice symmetries.
The present work extends the homotopic approach to an arbitrary number of gaps, to all ten symmetry classes obtained by combining the Altland-Zirnbauer symmetries with space inversion (AZ+$\mathcal{I}$ classes, defined below), and to dimensions up to four.

 Specifically, we establish a classification table of a large class of delicate and multigap topological bands that mimics the tenfold classification of stable bands. While the latter adopts the Altland-Zirnbauer (AZ) symmetry classification as a guiding principle, we take a slightly different route by incorporating the space inversion symmetry into the AZ classification. The standard AZ symmetry classes are distinguished by the presence or absence of three discrete symmetries that are local in position space: time reversal $(\mathcal{T})$, charge conjugation or particle-hole $(\mathcal{P})$, and sublattice or chiral $(\mathcal{C})$~\cite{ryu2010topological}. However, for homotopy-theoretic classification of topological materials, it is more practical to modify the standard AZ symmetry classes by combining the anti-unitary $\mathcal{T, P}$ symmetries with space inversion $\mathcal{I}$~\cite{doubly}. The resulting scheme, called AZ+$\mathcal{I}$, divides non-interacting electron systems into ten classes with respect to the discrete symmetries $\mathfrak{T} \equiv \mathcal{TI},\, \mathfrak{P} \equiv \mathcal{PI}$, and $\mathcal{C}$. A huge advantage gained this way is that all three symmetries $\mathfrak{T,P}, \mathcal{C}$ are local in momentum space: the symmetry operators map crystal momentum $\bk$ to itself. This is an optimal setting to employ homotopy theory over the Brillouin zone (BZ), since at each point $\bk\in \operatorname{BZ}$ the local Hamiltonian $H_{\bk}$ inherits the symmetries $\mathfrak{T}, \mathfrak{P}, \mathcal{C}$ of the total Hamiltonian. This point is elaborated in Sec.~\ref{sec.classifying}.

As far as the aforementioned modification of AZ classes is concerned, our framework naturally includes single-gap delicate topological insulators~\cite{delicate_rotation, multicellular} and multigap topological insulators alike.
For example, recently studied Hopf insulator~\cite{moore2008hopf, hopf_surface, hopf_circuit} and $N$-band Hopf insulator~\cite{N-band_hopf} are primary examples of delicate and multigap TIs, respectively.

\subsection{Summary of results}

We classify the symmetry-protected topological classes of multigap band Hamiltonians, whose energy bands are possibly separated into more than one band group by nonzero gaps between them. If the system enjoys the fundamental (time reversal, particle-hole, and chiral) symmetries combined with space inversion (which defines AZ+$\mathcal{I}$ symmetry class), the homotopy group of the corresponding classifying space assigns a well-defined set of invariants to the system in such a way that those invariants remain unchanged unless one of the gaps closes. For Hamiltonians whose restrictions to lower-dimensional subtori of the Brillouin zone are trivial (Sec.~\ref{sec.space_multi}), we obtain these invariants by first identifying the classifying spaces for multigap systems~[see Table~\ref{table:space}], and computing the relevant homotopy groups.

Introducing the notion of subdivision series, we investigate how the topological invariants of a single-gap band system evolve into more general multigap systems when additional gaps are opened between the preexisting bands, while the total number of bands is held fixed.
Table~\ref{table.summary} displays representative subdivision series for each AZ+$\mathcal{I}$ symmetry class and spatial dimension, together with the type of each topological charge (kernel, quotient, or an inseparable combination of both)~[see Fig.~\ref{fig:main}(A) and (B)].
In dimensions two to four, we prove that the kernel-type and quotient-type invariants combine into a direct product.

Every multigap phase determines a phase of the single-gap system from which it is obtained by subdivision. Comparing the two classifications tells us which single-gap phases can be subdivided by opening the extra gaps, and which multigap phases become indistinguishable once the extra gaps are ignored. For example, in class A in four dimensions, a band group with a nonzero second Chern number cannot be split into single bands, because a single band carries no second Chern number.

Finally, we discuss the application of the classification result to the problem of non-abelian braiding of band degeneracy~[see Fig.~\ref{fig:main}(C)]. It turns out that precisely two AZ+$\mathcal{I}$ classes, AI and BDI, feature the non-abelian braiding rule, while in class CI the first homotopy group is abelian but is not the direct product of its kernel-type and quotient-type parts.

\begin{table*}[t]\centering
  \begin{tabular}{c| *{10}{c} } \hline \hline
    Class
    & A & AI & AII & AIII & BDI & CII & D & C & DIII & CI
    \\
    $(\mathfrak{T,P}, \mathcal{C})$ &
    $(0,0,0)$ &
    $(+,0,0)$ &
    $(-,0,0)$ &
    $(0,0,+)$ &
    $(+,+,+)$ &
    $(-,-,+)$ &
    $(0,+,0)$ &
    $(0,-,0)$ &
    $(-,+,+)$ &
    $(+,-,+)$
    \\
    \hline
    \multirow{2}{*}{Single gap}
    & \multirow{2}{*}{$\frac{\mathrm{U}(N)}{\mathrm{U}(n_1)\times \mathrm{U}(n_2)}$}
    & \multirow{2}{*}{$\frac{\mathrm{O}(N)}{\mathrm{O}(n_1)\times \mathrm{O}(n_2)}$}
    & \multirow{2}{*}{$\frac{\mathrm{Sp}(N)}{\mathrm{Sp}(n_1)\times \mathrm{Sp}(n_2)}$}
    & \multirow{2}{*}{$\mathrm{U}(N)$}
    & \multirow{2}{*}{$\mathrm{O}(N)$ }
    & \multirow{2}{*}{$\mathrm{Sp}(N)$}
    & \multirow{2}{*}{$\frac{\mathrm{O}(2N)}{\mathrm{U}(N)}$ }
    & \multirow{2}{*}{$\frac{\mathrm{Sp}(N)}{\mathrm{U}(N)}$ }
    & \multirow{2}{*}{$\frac{\mathrm{U}(2N)}{\mathrm{Sp}(N)}$ }
    & \multirow{2}{*}{$\frac{\mathrm{U}(N)}{\mathrm{O}(N)}$}
    \\
    &&&&&&&&&&
    \\
    \multirow{2}{*}{Multigap}
    & \multirow{2}{*}{$\frac{\mathrm{U}(N)}{\prod \mathrm{U}(n_j)}$ }
    & \multirow{2}{*}{$\frac{\mathrm{O}(N)}{\prod \mathrm{O}(n_j)}$}
    & \multirow{2}{*}{$\frac{\mathrm{Sp}(N)}{\prod \mathrm{Sp}(n_j)}$ }
    & \multirow{2}{*}{$\frac{\mathrm{U}(N)\times \mathrm{U}(N)}{\prod \mathrm{U}(n_j)}$ }
    & \multirow{2}{*}{$\frac{\mathrm{O}(N)\times \mathrm{O}(N)}{\prod \mathrm{O}(n_j)}$}
    & \multirow{2}{*}{$\frac{\mathrm{Sp}(N)\times \mathrm{Sp}(N)}{\prod \mathrm{Sp}(n_j)}$}
    & \multirow{2}{*}{$\frac{\mathrm{O}(2N)}{\prod \mathrm{U}(n_j)}$}
    & \multirow{2}{*}{$\frac{\mathrm{Sp}(N)}{\prod \mathrm{U}(n_j)}$ }
    & \multirow{2}{*}{$\frac{\mathrm{U}(2N)}{\prod \mathrm{Sp}(n_j)}$}
    & \multirow{2}{*}{$\frac{\mathrm{U}(N)}{\prod \mathrm{O}(n_j)}$}
    \\
    &&&&&&&&&&
    \\ \hline \hline
  \end{tabular}
  \caption{Classifying spaces of single-gap flattened Hamiltonians and multigap generalizations thereof. The symmetry type of a class is represented as a triplet of symbols $0, +, -$. 0 means that the symmetry is absent, while $+\,(-)$ indicates that the corresponding symmetry operator squares to $+1\, (-1)$. The bounds of the product symbol are $\prod_{j=1}^{K}$ (where $K$ encodes the number of band groups), and the numbers $n_j$ are constrained by $\sum_{j=1}^{K} n_j = N$. Here, $N$ is the total number of bands in classes A and AI and the number of bands below zero energy in the seven classes with chiral or particle-hole symmetry (energy-paired classes, Sec.~\ref{sec.AZI}); when the factors of $H$ are symplectic groups, $n_j$ and $N$ count Kramers pairs instead of bands, see Sec.~\ref{sec:band-statistics}.
}
\label{table:space}
\end{table*}

\begin{table*}[!tp]
\centering
\providecommand{\mgxbw}[1]{{\setlength{\fboxsep}{1.2pt}\setlength{\fboxrule}{0.4pt}\fbox{#1}}}%
{%
\begin{tikzpicture}[x=1cm,y=1cm,
  bandfill/.style={fill=black!22},
  ranklab/.style={font=\scriptsize,inner sep=0pt},
  plab/.style={font=\footnotesize,inner sep=1pt},
  sub/.style={-{Stealth[length=4pt]},line width=0.5pt,draw=black!75,
    decorate,decoration={snake,amplitude=0.4mm,segment length=2.2mm,post length=1.6mm,pre length=0.6mm}}]
\begin{scope}[shift={(0.000,0.000)}]
\fill[bandfill] (-0.475,-0.480) rectangle (0.475,0.480);
\node[ranklab] at (-0.615,0.000) {6};
\node[plab] at (0,-0.730) {$(6)$};
\coordinate (L0) at (-0.875,0);
\coordinate (R0) at (0.615,0);
\end{scope}
\begin{scope}[shift={(3.200,0.930)}]
\fill[bandfill] (-0.475,-0.525) rectangle (0.475,0.115);
\node[ranklab] at (-0.615,-0.205) {4};
\fill[bandfill] (-0.475,0.205) rectangle (0.475,0.525);
\node[ranklab] at (-0.615,0.365) {2};
\node[plab] at (0,-0.775) {$(4,2)$};
\coordinate (L1) at (-0.875,0);
\coordinate (R1) at (0.615,0);
\end{scope}
\begin{scope}[shift={(3.200,-0.930)}]
\fill[bandfill] (-0.475,-0.525) rectangle (0.475,-0.045);
\node[ranklab] at (-0.615,-0.285) {3};
\fill[bandfill] (-0.475,0.045) rectangle (0.475,0.525);
\node[ranklab] at (-0.615,0.285) {3};
\node[plab] at (0,-0.775) {$(3,3)$};
\coordinate (L2) at (-0.875,0);
\coordinate (R2) at (0.615,0);
\end{scope}
\begin{scope}[shift={(6.400,0.930)}]
\fill[bandfill] (-0.475,-0.570) rectangle (0.475,-0.250);
\node[ranklab] at (-0.615,-0.410) {2};
\fill[bandfill] (-0.475,-0.160) rectangle (0.475,0.160);
\node[ranklab] at (-0.615,0.000) {2};
\fill[bandfill] (-0.475,0.250) rectangle (0.475,0.570);
\node[ranklab] at (-0.615,0.410) {2};
\node[plab] at (0,-0.820) {$(2,2,2)$};
\coordinate (L3) at (-0.875,0);
\coordinate (R3) at (0.615,0);
\end{scope}
\begin{scope}[shift={(6.400,-0.930)}]
\fill[bandfill] (-0.475,-0.570) rectangle (0.475,-0.090);
\node[ranklab] at (-0.615,-0.330) {3};
\fill[bandfill] (-0.475,0.000) rectangle (0.475,0.160);
\node[ranklab] at (-0.615,0.080) {1};
\fill[bandfill] (-0.475,0.250) rectangle (0.475,0.570);
\node[ranklab] at (-0.615,0.410) {2};
\node[plab] at (0,-0.820) {$(3,1,2)$};
\coordinate (L4) at (-0.875,0);
\coordinate (R4) at (0.615,0);
\end{scope}
\begin{scope}[shift={(9.600,0.000)}]
\fill[bandfill] (-0.475,-0.615) rectangle (0.475,-0.295);
\node[ranklab] at (-0.615,-0.455) {2};
\fill[bandfill] (-0.475,-0.205) rectangle (0.475,-0.045);
\node[ranklab] at (-0.615,-0.125) {1};
\fill[bandfill] (-0.475,0.045) rectangle (0.475,0.205);
\node[ranklab] at (-0.615,0.125) {1};
\fill[bandfill] (-0.475,0.295) rectangle (0.475,0.615);
\node[ranklab] at (-0.615,0.455) {2};
\node[plab] at (0,-0.865) {$(2,1,1,2)$};
\coordinate (L5) at (-0.875,0);
\coordinate (R5) at (0.615,0);
\end{scope}
\begin{scope}[shift={(12.800,0.000)}]
\fill[bandfill] (-0.475,-0.705) rectangle (0.475,-0.545);
\node[ranklab] at (-0.615,-0.625) {1};
\fill[bandfill] (-0.475,-0.455) rectangle (0.475,-0.295);
\node[ranklab] at (-0.615,-0.375) {1};
\fill[bandfill] (-0.475,-0.205) rectangle (0.475,-0.045);
\node[ranklab] at (-0.615,-0.125) {1};
\fill[bandfill] (-0.475,0.045) rectangle (0.475,0.205);
\node[ranklab] at (-0.615,0.125) {1};
\fill[bandfill] (-0.475,0.295) rectangle (0.475,0.455);
\node[ranklab] at (-0.615,0.375) {1};
\fill[bandfill] (-0.475,0.545) rectangle (0.475,0.705);
\node[ranklab] at (-0.615,0.625) {1};
\node[plab] at (0,-0.955) {$(1,1,1,1,1,1)$};
\coordinate (L6) at (-0.875,0);
\coordinate (R6) at (0.615,0);
\end{scope}
\draw[sub] (R0) -- (L1);
\draw[sub] (R0) -- (L2);
\draw[sub] (R1) -- (L3);
\draw[sub] (R1) -- (L4);
\draw[sub] (R2) -- (L4);
\draw[sub] (R3) -- (L5);
\draw[sub] (R4) -- (L5);
\draw[sub] (R5) -- (L6);
\draw[-{Stealth[length=3.5pt]},line width=0.4pt] (-1.2,-0.62) -- (-1.2,0.62) node[above,font=\scriptsize,inner sep=1.5pt] {$E$};
\node[anchor=west,font=\scriptsize,inner sep=0pt] at (10.2,1.36) {\tikz[baseline=-0.6ex]{\draw[sub] (0,0)--(0.8,0);}\ \ subdivision: additional};
\node[anchor=west,font=\scriptsize,inner sep=0pt] at (11.22,1.05) {gaps at fixed $N=6$};
\node[anchor=west,font=\small,inner sep=0pt] at (-1.75,1.40) {(a)};
\end{tikzpicture}

\vspace{3pt}
{\footnotesize\makebox[0pt][r]{\small(b)\hspace{14pt}}plain: kernel type (charges of the individual band groups)\qquad \underline{underlined}: quotient type (charge of the total band)\qquad \mgxbw{framed}: both, inseparable}

\vspace{3pt}
{\footnotesize
\renewcommand{\arraystretch}{1.05}
\setlength{\tabcolsep}{8.5pt}
\begin{tabular}{@{}l@{\hspace{12pt}}*{7}{c}@{}}
\hline\hline
$P$ & $(6)$ & $(4,2)$ & $(3,3)$ & $(2,2,2)$ & $(3,1,2)$ & $(2,1,1,2)$ & $(1,1,1,1,1,1)$\\
$K$ & 1 & 2 & 2 & 3 & 3 & 4 & 6\\
\hline
\multicolumn{8}{@{}l}{$d=1$: mixed type, possibly non-abelian}\\[1pt]
\quad AI$^{\ddagger}$ & -- & $\bb{Z}_{2}$ & $\bb{Z}_{2}$ & $\bb{Z}_{2}^{2}$ & $\bb{Z}_{2}^{2}$ & $\bb{Z}_{2}^{3}$ & $\mgxbw{$\mathrm{Q}_{6}$}$\\
\quad AIII & $\underline{\bb{Z}}$ & $\underline{\bb{Z}}$ & $\underline{\bb{Z}}$ & $\underline{\bb{Z}}$ & $\underline{\bb{Z}}$ & $\underline{\bb{Z}}$ & $\underline{\bb{Z}}$\\
\quad BDI$^{\ddagger}$ & $\underline{\bb{Z}_{2}}$ & $\underline{\bb{Z}_{2}}\times \bb{Z}_{2}$ & $\underline{\bb{Z}_{2}}\times \bb{Z}_{2}$ & $\underline{\bb{Z}_{2}}\times \bb{Z}_{2}^{2}$ & $\underline{\bb{Z}_{2}}\times \bb{Z}_{2}^{2}$ & $\underline{\bb{Z}_{2}}\times \bb{Z}_{2}^{3}$ & $\underline{\bb{Z}_{2}}\times \mgxbw{$\mathrm{Q}_{6}$}$\\
\quad DIII & $\underline{\bb{Z}}$ & $\underline{\bb{Z}}$ & $\underline{\bb{Z}}$ & $\underline{\bb{Z}}$ & $\underline{\bb{Z}}$ & $\underline{\bb{Z}}$ & $\underline{\bb{Z}}$\\
\quad CI$^{\dagger}$ & $\mgxbw{$\bb{Z}$}$ & $\mgxbw{$\bb{Z}$}\times \bb{Z}_{2}$ & $\mgxbw{$\bb{Z}$}\times \bb{Z}_{2}$ & $\mgxbw{$\bb{Z}$}\times \bb{Z}_{2}^{2}$ & $\mgxbw{$\bb{Z}$}\times \bb{Z}_{2}^{2}$ & $\mgxbw{$\bb{Z}$}\times \bb{Z}_{2}^{3}$ & $\mgxbw{$\bb{Z}$}\times \bb{Z}_{2}^{5}$\\
\hline
\multicolumn{8}{@{}l}{$d=2$: kernel type}\\[1pt]
\quad A & -- & $\bb{Z}$ & $\bb{Z}$ & $\bb{Z}^{2}$ & $\bb{Z}^{2}$ & $\bb{Z}^{3}$ & $\bb{Z}^{5}$\\
\quad AI & -- & $\bb{Z}$ & $\bb{Z}_{2}$ & $\bb{Z}^{3}$ & $\bb{Z}$ & $\bb{Z}^{2}$ & $0$\\
\quad AIII & $0$ & $\bb{Z}$ & $\bb{Z}$ & $\bb{Z}^{2}$ & $\bb{Z}^{2}$ & $\bb{Z}^{3}$ & $\bb{Z}^{5}$\\
\quad BDI & $0$ & $\bb{Z}$ & $\bb{Z}_{2}$ & $\bb{Z}^{3}$ & $\bb{Z}$ & $\bb{Z}^{2}$ & $0$\\
\quad D & $\bb{Z}$ & $\bb{Z}^{2}$ & $\bb{Z}^{2}$ & $\bb{Z}^{3}$ & $\bb{Z}^{3}$ & $\bb{Z}^{4}$ & $\bb{Z}^{6}$\\
\quad C & $\bb{Z}$ & $\bb{Z}^{2}$ & $\bb{Z}^{2}$ & $\bb{Z}^{3}$ & $\bb{Z}^{3}$ & $\bb{Z}^{4}$ & $\bb{Z}^{6}$\\
\quad CI & $\bb{Z}_{2}$ & $\bb{Z}\oplus \bb{Z}_{2}$ & $\bb{Z}_{2}^{2}$ & $\bb{Z}^{3}$ & $\bb{Z}\oplus \bb{Z}_{2}$ & $\bb{Z}^{2}$ & $0$\\
\hline
\multicolumn{8}{@{}l}{$d=3$: quotient type}\\[1pt]
\quad A & -- & $0$ & $0$ & $0$ & $0$ & $0$ & $\underline{\bb{Z}}$\\
\quad AI & -- & $0$ & $\underline{\bb{Z}_{2}}$ & $\underline{\bb{Z}}$ & $\underline{\bb{Z}_{2}}$ & $\underline{\bb{Z}}$ & $\underline{\bb{Z}}$\\
\quad AIII & $\underline{\bb{Z}}$ & $\underline{\bb{Z}}$ & $\underline{\bb{Z}}$ & $\underline{\bb{Z}}$ & $\underline{\bb{Z}}$ & $\underline{\bb{Z}}$ & $\underline{\bb{Z}^{2}}$\\
\quad BDI & $\underline{\bb{Z}}$ & $\underline{\bb{Z}}$ & $\underline{\bb{Z}\oplus \bb{Z}_{2}}$ & $\underline{\bb{Z}^{2}}$ & $\underline{\bb{Z}\oplus \bb{Z}_{2}}$ & $\underline{\bb{Z}^{2}}$ & $\underline{\bb{Z}^{2}}$\\
\quad CII & $\underline{\bb{Z}}$ & $\underline{\bb{Z}}$ & $\underline{\bb{Z}}$ & $\underline{\bb{Z}}$ & $\underline{\bb{Z}}$ & $\underline{\bb{Z}}$ & $\underline{\bb{Z}}$\\
\quad D & $0$ & $0$ & $0$ & $0$ & $0$ & $0$ & $\underline{\bb{Z}}$\\
\quad C & $\underline{\bb{Z}_{2}}$ & $\underline{\bb{Z}_{2}}$ & $\underline{\bb{Z}_{2}}$ & $\underline{\bb{Z}_{2}}$ & $\underline{\bb{Z}_{2}}$ & $\underline{\bb{Z}_{2}}$ & $\underline{\bb{Z}}$\\
\quad CI & $\underline{\bb{Z}_{2}}$ & $\underline{\bb{Z}_{2}}$ & $\underline{\bb{Z}_{4}}$ & $\underline{\bb{Z}}$ & $\underline{\bb{Z}_{4}}$ & $\underline{\bb{Z}}$ & $\underline{\bb{Z}}$\\
\hline
\multicolumn{8}{@{}l}{$d=4$: mixed type, abelian}\\[1pt]
\quad A & -- & $\bb{Z}$ & $\bb{Z}$ & $\bb{Z}^{2}$ & $\bb{Z}$ & $\bb{Z}$ & $0$\\
\quad AI & -- & $\bb{Z}$ & $\bb{Z}$ & $0$ & $0$ & $0$ & $0$\\
\quad AII & -- & $\bb{Z}$ & $\bb{Z}$ & $\bb{Z}^{2}$ & $\bb{Z}^{2}$ & $\bb{Z}^{3}$ & $\bb{Z}^{5}$\\
\quad AIII & $0$ & $\bb{Z}$ & $\bb{Z}$ & $\bb{Z}^{2}$ & $\bb{Z}$ & $\bb{Z}$ & $0$\\
\quad BDI & $0$ & $\bb{Z}$ & $\bb{Z}$ & $0$ & $0$ & $0$ & $0$\\
\quad CII & $\underline{\bb{Z}_{2}}$ & $\bb{Z}\oplus \underline{\bb{Z}_{2}}$ & $\bb{Z}\oplus \underline{\bb{Z}_{2}}$ & $\bb{Z}^{2}\oplus \underline{\bb{Z}_{2}}$ & $\bb{Z}^{2}\oplus \underline{\bb{Z}_{2}}$ & $\bb{Z}^{3}\oplus \underline{\bb{Z}_{2}}$ & $\bb{Z}^{5}\oplus \underline{\bb{Z}_{2}}$\\
\quad D & $0$ & $\bb{Z}$ & $\bb{Z}$ & $\bb{Z}^{2}$ & $\bb{Z}$ & $\bb{Z}$ & $0$\\
\quad C & $\underline{\bb{Z}_{2}}$ & $\bb{Z}\oplus \underline{\bb{Z}_{2}}$ & $\bb{Z}\oplus \underline{\bb{Z}_{2}}$ & $\bb{Z}^{2}\oplus \underline{\bb{Z}_{2}}$ & $\bb{Z}\oplus \underline{\bb{Z}_{2}}$ & $\bb{Z}\oplus \underline{\bb{Z}_{2}}$ & $\underline{\bb{Z}_{2}}$\\
\quad DIII & $0$ & $\bb{Z}$ & $\bb{Z}$ & $\bb{Z}^{2}$ & $\bb{Z}^{2}$ & $\bb{Z}^{3}$ & $\bb{Z}^{5}$\\
\quad CI & $0$ & $\bb{Z}$ & $\bb{Z}$ & $0$ & $0$ & $0$ & $0$\\
\hline\hline
\end{tabular}
}
}%
\caption{Representative ``subdivision series'' of homotopy groups of the multigap classifying spaces in Table~\ref{table:space}, for $N=6$. Here, a subdivision series [Sec.~\ref{mgt:sec:subdivision}] is a sequence of partitions that starts from a single-gap partition and in which each step opens additional gaps within band groups at fixed $N$.
(a)~The seven partitions $P=(n_1,\dots,n_K)$ used in the table, drawn as band groups labeled by their numbers of bands $n_j$ (counted as in Table~\ref{table:space}). A wavy arrow $P\rightsquigarrow P'$ means that $P'$ is obtained from $P$ by opening additional gaps. Every directed path that starts at a single-gap partition is a subdivision series. For classes A, AI, and AII, the drawn band groups make up the entire spectrum, a single-gap system consists of two band groups, and the series therefore start from $(4,2)$ or $(3,3)$. For the other seven classes they make up the negative-energy half of the spectrum, and the positive-energy half is its mirror image.
(b)~Homotopy groups $\pi_d[\mathfrak{X}_P]$ at each partition. Kernel-type and quotient-type charges [Sec.~\ref{sec.trichotomy} and Table~\ref{tab:ker_quot}] are marked as indicated above the table; a framed entry contains both types inseparably. The type named in each $d$ header is the generic form in that dimension (Table~\ref{tab:subdiv_general}); an individual entry may contain only one type. A class is omitted for a given $d$ when $\pi_d$ is trivial at all seven partitions. In addition, $\pi_0=\bb{Z}_2$ for BDI and D and $\pi_0=0$ for the other classes, independently of $P$. $^{\dagger}$Nonsplit abelian extension of $\ker i_0=\bb{Z}_2^{K}$ by $\coker i_1=\bb{Z}$; $\coker i_1$ embeds as the index-two subgroup of the framed $\bb{Z}$ (Sec.~\ref{sec:lifting-CI}). $^{\ddagger}$$\mathrm{Q}_6$ is the non-abelian group of order $2^6$ called the generalized quaternion group in Sec.~\ref{sec:lifting-AI}, an extension of $\ker i_0=\bb{Z}_2^{5}$ by $\coker i_1=\bb{Z}_2$. We choose $N=6$, the smallest value of $N$ at which the homotopy groups of the numerator group $G$ in Table~\ref{table:space} take their large-$N$ values for all $d\le4$; arbitrary partitions and the exceptions at small $N$ are treated in Sec.~\ref{sec.results} and Table~\ref{mgt:tab:summary}.
}
\label{table.summary}
\end{table*}

\subsection{Paper organization}
The paper is organized as follows.
In Sec.~\ref{sec.symmetries}, we review the conventional definition of Altland-Zirnbauer (AZ) symmetry classes and its modification to AZ+$\mathcal{I}$ classes by incorporating space inversion symmetry.
In Sec.~\ref{sec.classifying}, we explain the classifying spaces of flattened band Hamiltonians with a single gap and extend them to multigap systems.
To compute the homotopy groups of the multigap classifying spaces, we introduce in Sec.~\ref{sec.trichotomy} the long exact sequences of homotopy groups and deduce relevant properties. Two (`kernel' and `quotient') contributing factors to the topological phases of a general band system are identified.
In Sec.~\ref{sec.convention}, we fix the notational convention to characterize a band system and introduce the notion of subdivision series. This enables us to systematically enumerate multigap band systems and compare their topology to the single-gap systems in subsequent sections.
With all the preparations, some easy consequences of the theory are observed in Sec.~\ref{sec.pre}, including the classification of zero-dimensional phases and the overall effect of transition from single-gap to multigap systems, together with a criterion for whether a given phase can be subdivided.
In Sec.~\ref{sec.results}, more technical and full classification of multigap phases is carried out, including all AZ+$\mathcal{I}$ symmetry classes and spatial dimensions one to four. Single-gap and multigap classification are compared using the notion of subdivision series.
In the subsequent Sec.~\ref{sec.nonabelian}, we determine the non-abelian group structure of the first homotopy groups in classes AI and BDI (and the abelian group structure in class CI) and discuss the implication for braiding of band degeneracy.
Finally, in Sec.~\ref{sec.discussion}, some of the results in Sec.~\ref{sec.results} will be discussed in more detail, emphasizing the difference between single-gap and multigap systems.
Limitations of our method will also be illuminated.
We conclude in Sec.~\ref{sec.conclusion}. In the appendices, mathematical facts about the homotopy groups of basic Lie groups and group homomorphisms between them are explained, and the splitness of the mixed-type exact sequence is proved.
\section{
AZ+\texorpdfstring{$\mathcal{I}$}{I} symmetry classes
	\label{sec.symmetries}}
In this section, we discuss the properties of discrete symmetry operations coming both from the standard Altland-Zirnbauer (AZ) symmetry classes and from their combination with space inversion (AZ+$\mathcal{I}$).

\subsection{Review of conventional AZ symmetry classes}

The AZ classification scheme organizes the symmetry classes of condensed matter systems by using the properties of $\mathcal{T,\,P,\,C}$ symmetries~\cite{Altland1996, SRFLprb}. One of their elementary properties is (anti-)linearity:
\begin{subequations}
\begin{alignat}{2}
    \mathcal{T} i \mathcal{T}^{-1} &= -i &\quad&(\text{anti-linear}),
    \\
    \mathcal{P} i \mathcal{P}^{-1} &= -i &\quad&(\text{anti-linear}),
    \\
    \mathcal{C} i \mathcal{C}^{-1} &= i &\quad&(\text{linear}).
\end{alignat}
\end{subequations}
Furthermore, the single particle Hamiltonian transforms under the symmetry operators as
\begin{subequations}
\begin{alignat}{2}
    \mathcal{T} H(\bk) \mathcal{T}^{-1} &= H(-\bk), \quad & \mathcal{T}^{2} &= \pm \mybb{1} \\
    \mathcal{P} H(\bk) \mathcal{P}^{-1} &= -H(-\bk), \quad & \mathcal{P}^{2} &= \pm \mybb{1} \\
    \mathcal{C} H(\bk) \mathcal{C}^{-1} &= -H(\bk), \quad & \mathcal{C}^{2} &= \mybb{1}.
\end{alignat}
\end{subequations}
Note that when both $\mathcal{T,\,P}$ are present, the sign of $\mathcal{C}^2$ is fixed at the expense of imposing (anti-)commutation relation on $\mathcal{T,\, P}$.
For instance, let $\mathcal{T}^2 = \epsilon_{\mathcal{T}} \mybb{1}$ and $\mathcal{P}^2 = \epsilon_{\mathcal{P}} \mybb{1} \;(\epsilon_{\mathcal{T}}, \epsilon_{\mathcal{P}} = \pm 1)$. Then
\begin{subequations}
    \begin{align}
    \mathcal{TPTP} &= \mathcal{C}^2 = \mybb{1},
\label{eq.tptp}
    \\
    \mathcal{TTPP} &=(\epsilon_{\mathcal{T}} \epsilon_{\mathcal{P}}) \mybb{1},
\label{eq.ttpp}
    \\
    \text{hence} \quad
    \mathcal{PT} &= (\epsilon_{\mathcal{T}} \epsilon_{\mathcal{P}}) \mathcal{TP}.
\label{eq.tp-pt}
\end{align}
\end{subequations}
Equation~\eqref{eq.tp-pt} in turn determines the (anti-)commutation relation between $\mathcal{C}$ and $\mathcal{T,\,P}$, respectively. This means that, once the symbols $\epsilon_{\mathcal{T}}, \epsilon_{\mathcal{P}} = \pm 1$ are fixed, the operator algebra spanned by $\{\times i, \mathcal{T,\,P,\,C}\}$ is completely determined (where $\times i$ is multiplication by $i$). For general symmetry classes, where some of the symmetries $\mathcal{T,\,P,\,C}$ may be absent, the relevant symmetry algebra is a subalgebra of the full symmetry algebra spanned by $\{\times i, \mathcal{T,\,P,\,C}\}$. In any case, such algebra is known to be one of the Clifford algebras, which have essentially unique matrix representation using the Pauli matrices.
We will deduce the form of the classifying spaces using these representations in Sec.~\ref{sec.classifying}.

Our discussion so far reveals that, as long as the discrete symmetries $\mathcal{T,\,P,\,C}$ are concerned, the universal properties of non-interacting electron systems should be characterized not only in terms of the absence or presence of these symmetries, but together with the pair $(\epsilon_{\mathcal{T}}, \epsilon_{\mathcal{P}})$. The resulting ``tenfold way" classification according to this principle is displayed in the first row of Table~\ref{table:space}.

\subsection{Incorporating space inversion to get local symmetries}
\label{sec.AZI}

The space inversion $\mathcal{I}$ is a unitary operator that satisfies
\begin{gather}
    \mathcal{I} H(\bk) \mathcal{I}^{-1} = H(-\bk), \quad \mathcal{I}^{2} = \mybb{1},
\end{gather}
such that the combined symmetries $\mathfrak{T}\equiv \mathcal{TI},\, \mathfrak{P}\equiv \mathcal{PI}$ are local operators in the momentum space, in the sense that
\begin{subequations}
\begin{alignat}{2}
    \mathfrak{T} H(\bk) \mathfrak{T}^{-1} &= H(\bk), \quad & \mathfrak{T}^{2} &= \pm\mybb{1} \\
    \mathfrak{P} H(\bk) \mathfrak{P}^{-1} &= -H(\bk), \quad & \mathfrak{P}^{2} &= \pm\mybb{1}.
\end{alignat}
\end{subequations}
We assume that the inversion operator $\mathcal{I}$ commutes with $\mathcal{T}$, as in the standard representations, but not necessarily with $\mathcal{P}$,~i.e.,
\begin{subequations}
\begin{align}
    \mathcal{TI} &= \mathcal{IT},
    \\
    \mathcal{PI} &= \eta \mathcal{IP} \quad (\eta = \pm 1).
\end{align}
\end{subequations}
This implies
\begin{subequations}
\begin{alignat}{3}
    \mathfrak{T}^{2} &= \mathcal{TITI} &= \mathcal{T}^2,&
    \\
    \mathfrak{P}^{2} &= \mathcal{PIPI} &= \eta \mathcal{P}^2,&
    \\
    \mathfrak{C} \equiv \mathfrak{TP} &= \mathcal{TIPI} &= \eta\mathcal{TP} &= \eta \mathcal{C}.
\label{eq.frakC_to_calC}
\end{alignat}
\end{subequations}
In particular, $\mathfrak{C}^2 = \mybb{1}$ under the convention $\mathcal{C}^{2} = \mybb{1}$.
Again, imposing that $\mathfrak{C}^2 = \mybb{1}$, one can classify the condensed matter systems using the signs of $\mathfrak{T}^2$ and $\mathfrak{P}^2$.
Furthermore, since $\mathfrak{C}^2 = \mathcal{C}^2$ by \eq{eq.frakC_to_calC}, one can keep using $\mathcal{C}$ without introducing a new operator $\mathfrak{C}$.
Hence, we recycle the logic behind the AZ classification, substituting the $\bk$-local symmetries $(\mathfrak{T}, \mathfrak{P})$ for $\mathbf{r}$-local and $\bk$-nonlocal symmetries $(\mathcal{T}, \mathcal{P})$.

Conventionally, three of the tenfold classes (A, AI, AII) are called the Wigner-Dyson classes.
Furthermore, three classes (AIII, BDI, CII) are often referred to as chiral classes, while the rest (D, C, DIII, CI) are commonly called BdG classes.
However, in this manuscript, we do not distinguish between the chiral and BdG classes and collectively refer to all seven as ``energy-paired classes'', because their chiral or particle-hole symmetry pairs the bands at negative energies with those at positive energies.
This choice is motivated by certain properties of the bands and of their enumeration that differ fundamentally between the Wigner-Dyson classes and the rest.
Meanwhile, in the context of our analysis, the BdG classes need not be discriminated from the chiral classes.

\section{Classifying spaces
\label{sec.classifying}
}
In this section, we establish the theoretical ground to compute, in later sections, the topological classes of multigap band systems. To this end, we recall that the well-known classification of single-gap topology may be deduced from the notion of classifying spaces and homotopy theory, and we find their analogs in the multigap context.

\subsection{Classifying spaces of single-gap systems
	\label{sec.space_single}}

Let us review the classifying space of single-gap topological insulators/superconductors and extend it to the case of delicate and multigap TIs.
Topologically, a Hamiltonian whose spectrum consists of two groups of eigenstates, divided energetically by a gap (or Fermi energy $E_F$), is fully characterized by the projector onto the occupied bands,
\begin{gather}
    P = \sum_{n:\text{ occupied}} \ket{\psi_n} \bra{\psi_n},
\label{eq. projector}
\end{gather}
where $n$ runs over the ``occupied states", i.e., those states whose energy levels are below the Fermi level $E_F$. Depending on the symmetry conditions of the Hamiltonian, there exists a mathematical space $\mathfrak{X}_{\text{cl}}$, called the classifying space of the system, whose points are in one-to-one correspondence with all possible choices of the projector in \eq{eq. projector}.
Once the classifying space is determined, one can easily construct a band system out of such a symmetry condition: To each crystal momentum $\bk$ one assigns a point of the classifying space. The rationale behind this is that the Bloch theorem decomposes the periodic Hamiltonian as
\begin{gather}
    H = \bigoplus_{\mathbf{k} \in \mathrm{BZ}} H_{\mathbf{k}},
\label{eq.band_ham}
\end{gather}
where $\mathbf{k}$ runs over the crystal momenta and $\mathrm{BZ}$ stands for the Brillouin zone.

When the symmetry condition is prescribed via the Altland-Zirnbauer classification scheme enhanced by inversion-like symmetries (AZ+$\mathcal{I}$), each component $H_{\mathbf{k}}$ inherits certain symmetry conditions that determine a classifying space.
When the band system has only a single gap, such classifying spaces are precisely the Cartan symmetric spaces, which we elaborate on in the following paragraphs.
As a result, the band Hamiltonian in \eq{eq.band_ham} can be equivalently described as a map
\begin{align}
    P: \mathrm{BZ} &\to \mathfrak{X}_{\text{cl}}
\n
    \mathbf{k} &\mapsto P_{\mathbf{k}}
\label{fn.class_map}
\end{align}
that sends each momentum $\mathbf{k}$ to the occupied-space projector at $\mathbf{k}$. To classify the band systems topologically is thus equivalent to classifying the maps in \eq{fn.class_map} up to continuous deformation (homotopy) of those maps.

\subsubsection{Single gap: class \texorpdfstring{$\mathrm{A}$}{A}}
In this and the subsequent sections, we adopt the Cartan labels to study the AZ+$\mathcal{I}$ classes, specified by the presence vs.~absence of symmetries $\mathfrak{T}$, $\mathfrak{P}$, and $\mathcal{C}$. We begin with deriving the classifying space for class A where all of these symmetries are absent.

Suppose we have a Hamiltonian $H$ whose eigenvectors are divided into two sets (occupied and unoccupied, respectively), namely
$S_{\text{occ}} = \{\psi_1,\psi_2,\dots,\psi_{n_1}\}$ and $S_{\text{unocc}} = \{\phi_1,\phi_2,\dots,\phi_{n_2}\}$, whose elements have eigenvalues lower (higher) than the Fermi level.
An important observation is that, up to homotopy equivalence, the system does not change when we alter the sets $S_{\text{occ}} = \{\psi_1,\psi_2,\dots,\psi_{n_1}\},\; S_{\text{unocc}} = \{\phi_1,\phi_2,\dots,\phi_{n_2}\}$ to
\begin{alignat}{2}
    S_{\text{occ}}^{U} &= \{\psi_{i}U_{ij}: 1\leq j \leq n_1\}, \quad & U &\in \mathrm{U}(n_1), \n
    S_{\text{unocc}}^{V} &= \{\phi_{i}V_{ij}: 1\leq j \leq n_2\}, \quad & V &\in \mathrm{U}(n_2),
\label{eq.mix}
\end{alignat}
where the summation over $i$ is assumed.
One way to see this is that $S_{\text{occ}}$ and $S_{\text{occ}}^{U}$ define one and the same projector $P$.

Since there are no other constraints on the projector coming from symmetries, the topological class of the Hamiltonian $H$ may be considered as a point in the classifying space
\begin{gather}
    \mathfrak{X}_{\mathrm{A}} = \frac{\mathrm{U}(n_1+n_2)}{\mathrm{U}(n_1)\times \mathrm{U}(n_2)}.
\label{eq.cl_A}
\end{gather}

\subsubsection{Single gap: class \texorpdfstring{$\mathrm{AI}$}{AI}}
Class AI Hamiltonians have a spinless time reversal symmetry composed with an inversion-like symmetry $(\mathfrak{T}=\mathcal{TI})$. Being anti-unitary, such symmetry admits a representation as the complex conjugation $\mathcal{K}$, which means that the eigenvectors of the Hamiltonian may be chosen to be real vectors. This leads to the change of all unitary groups in \eq{eq.cl_A} into orthogonal groups of the corresponding sizes:
\begin{gather}
    \mathfrak{X}_{\mathrm{AI}} = \frac{\mathrm{O}(n_1+n_2)}{\mathrm{O}(n_1)\times \mathrm{O}(n_2)}.
\label{eq.cl_AI}
\end{gather}

\subsubsection{Single gap: class \texorpdfstring{$\mathrm{AII}$}{AII}}
Class AII is the spinful analog of class AI, which means that the Kramers degeneracy is now involved.
Each eigenstate $\psi$ of the Hamiltonian $H$ is associated with its time-reversal partner, $\mathfrak{T}\psi$, which is orthogonal to $\psi$, as one can show by using $\mathfrak{T}^2 = -1$.
Furthermore, $\psi$ is an occupied (unoccupied) state if and only if $\mathfrak{T}\psi$ is.

A spinful $\mathfrak{T}$ can be represented as the composition $U\mathcal{K}$, where $U$ is unitary and $\mathcal{K}$ is the complex conjugation.
The matrix $U$ satisfies
\begin{subequations}
    \begin{align}
    UU^{*} &= U\mathcal{K} U\mathcal{K} = \mathfrak{T}^2 = -\mybb{1},
\\
    UU^{\dagger} &= \mybb{1}
\label{eq.unitary_U},
\end{align}
\end{subequations}
which implies $U^{*} = - U^{\dagger}$ and hence
\begin{gather}
    U = - U^{\top} \quad (U \text{ is anti-symmetric}).
\end{gather}
By a basis change $U \to U' = VUV^{\top}$, where $V$ is a unitary matrix, a complex anti-symmetric matrix $U$ can be brought into the ``normal form"~\cite{Youla_1961}
\begin{subequations}
    \begin{align}
    U' =& VUV^{\top} =
    \begin{pmatrix}
        0 & -D \\ D & 0
    \end{pmatrix}
    = -i\sigma_y \otimes D,
\\
    {D} = & \operatorname{diag}(\lambda_1, \lambda_2, \dots, \lambda_n)
    = \begin{pmatrix}
        \lambda_1&&0\\
        &\ddots&\\
        0&&\lambda_n
    \end{pmatrix},
\label{eq.diagmat}
\\
    & \lambda_1\geq \lambda_2 \geq \cdots \geq \lambda_n \geq 0.
\end{align}
\end{subequations}
In particular, the new matrix $U'$ is real, while $U$ is complex in general.
Furthermore, \eq{eq.unitary_U} enforces that $D$ is the identity matrix $(\forall i: \lambda_i = 1)$. Thus,
\begin{gather}
    U' = -i\sigma_y \otimes \mybb{1}_{n}
\end{gather}
where $\mybb{1}_{n}$ stands for the identity matrix of size $n$.
Equivalently, $\mathfrak{T}$ can be represented as
\begin{gather}
    \mathfrak{T} = (-i\sigma_y\otimes \mybb{1}_{n}) \mathcal{K}.
\label{eq.rep_spinfulT}
\end{gather}
Taking $n=1$ in \eq{eq.rep_spinfulT} recovers the familiar representation
$\mathfrak{T} = -i\sigma_{y}\mathcal{K}$ for two-band systems.

Choosing the representation of $\mathfrak{T}$ in \eq{eq.rep_spinfulT} is equivalent to fixing the basis
\begin{gather}
    \psi_1, \dots, \psi_n, \mathfrak{T}\psi_1, \dots, \mathfrak{T}\psi_n
\label{eq.basis_AII}
\end{gather}
in which the Bloch eigenstates are to be expanded.
In such basis, we consider an eigenstate represented by the vector $(a_1,\ldots,a_n, b_1,\ldots,b_n)^{\top}$, i.e.
\begin{gather}
    \psi = \sum_{i} (a_i \psi_i + b_i \mathfrak{T}\psi_i).
\end{gather}
Such eigenstate is mapped by $\mathfrak{T}$ to
\begin{gather}
    \mathfrak{T}\psi = \sum_{i} (-b_i^{*} \psi_i + a_i^{*} \mathfrak{T}\psi_i),
\end{gather}
which is represented as $(-b_1^{*},\ldots,-b_n^{*}, a_1^{*},\ldots,a_n^{*})^{\top}$.
We argue that this makes the array of eigenstates a compact symplectic matrix.

The compact symplectic group of rank $N$ is defined by
\begin{gather}
    \mathrm{Sp}(N) := \mathrm{U}(2N) \cap \mathrm{Sp}(2N,\bb{C}).
\end{gather}
The (non-compact) symplectic group $\mathrm{Sp}(2N,\bb{C})$ is defined by the property
\begin{gather}
    X^{\top}JX = J, \quad
    J = (- i \sigma_y)\otimes\mybb{1}_{N} =\begin{pmatrix}
        0 & -\mybb{1}_{N} \\ \mybb{1}_{N} & 0
    \end{pmatrix},
\end{gather}
whose combination with unitarity $(X\in\mathrm{U}(2N))$ implies
\begin{gather}
    X = \begin{pmatrix}
        A & -B^{*} \\
        B & A^{*}
    \end{pmatrix}
    \text{ for some } A, B.
\label{eq.Sp_elt}
\end{gather}
In fact, we have the equivalence
\begin{gather}
    X\in\mathrm{U}(2N)\cap \mathrm{Sp}(2N,\bb{C}) \n
    \Leftrightarrow \n
     X\in\mathrm{U}(2N) \text{ and takes the form } X = \begin{pmatrix}
        A & -B^{*} \\
        B & A^{*}
    \end{pmatrix}.
\end{gather}
Thus, the compact symplectic group is precisely
\begin{gather}
    \!\mathrm{Sp}(N) \!=\! \left\{\! X \!\! \in \! \mathrm{U}(2N) \middle| X \!=\!
    \begin{pmatrix}
        \!A\! & \!\!-B^{*}\! \\
        \!B\! & \!A^{*}\!
    \end{pmatrix}
    \!\!\text{ for some } \!A, \!B\!
    \right\}\!,
\label{eq.sp_in_u}
\end{gather}
specifically, the unitarity of $X$ is equivalent to $A^\dagger A + B^\dagger B = \mybb{1}_{N}$ and $A^\top B = B^\top A$.

By the previous considerations, the array of eigenstates of a class AII Hamiltonian is an element of $\mathrm{Sp}(N)$. It is a unitary matrix of even size $2N$, which reflects the Kramers degeneracy.
Since eigenstates fall into the occupied (unoccupied) band in Kramers pairs, the coefficient matrices in \eq{eq.mix} should also take the form of \eq{eq.Sp_elt}.
The upshot is that
\begin{gather}
    \mathfrak{X}_{\mathrm{AII}} = \frac{\mathrm{Sp}(n_1+n_2)}{\mathrm{Sp}(n_1)\times \mathrm{Sp}(n_2)}.
\label{eq.cl_AII}
\end{gather}

\subsubsection{Single gap: classes \texorpdfstring{$\mathrm{AIII, BDI, CII}$}{AIII, BDI, CII}}
Each of the classes AIII, BDI, CII is the same as A, AI, AII, respectively, except that there is an additional chiral (or sublattice) symmetry $\mathcal{C}$ that commutes with time reversal $\mathfrak{T}$ (if present).
These considerations suggest representing the operators $\mathfrak{T}, \mathcal{C}$ as
\begin{subequations}
\begin{alignat}{2}
	&\mathcal{C} = \sigma_z \otimes \mybb{1}_{n} =
	\begin{pmatrix}
		\mybb{1}_{n} & 0 \\
		0 & -\mybb{1}_{n}
	\end{pmatrix}
	&\qquad &(\mathrm{class\;AIII}),
	\\
	&\mathcal{C} = \sigma_z\otimes\mybb{1}_{n},
	\quad \mathfrak{T}= \mathcal{K}
	&\qquad & (\mathrm{class\;BDI}),
\label{eq.rep_CII}
\end{alignat}
\end{subequations}
and
\begin{equation}
\begin{alignedat}{2}
    &\mathcal{C} = \sigma_z\otimes\tau_0\otimes \mybb{1}_{n},
\\
	&\mathfrak{T}= (\sigma_0\otimes i\tau_y\otimes\mybb{1}_{n})\mathcal{K}
	&\qquad & (\mathrm{class\;CII}).
\end{alignedat}
  \label{ops_CII}
\end{equation}
Observe that for class CII, the total number of states is always a multiple of 4, which we represent by $4n$. This is in contrast with the classes AIII and BDI, whose number of states is fixed to be $2n$. Alternatively, by using quaternions to represent an eigenstate of class CII system, one can use $2n$ quaternion vectors in total. This will change the operators in \eq{ops_CII} to
\begin{gather}
    \mathcal{C} = \sigma_z\otimes\mybb{1}_{n}, \quad
    \mathfrak{T}=\sigma_0\otimes j\mybb{1}_{n} \qquad
    (\mathrm{class\;CII}),
\end{gather}
where $j$ is an imaginary quaternion unit anti-commuting with $i$ and $j^2=-1$.

Accordingly, the eigenbasis of a Hamiltonian can be written as the numerical vectors
\begin{gather}
    \psi_i = (a^{1}_{i},\dots, a^{n}_{i}, b^{1}_{i},\dots, b^{n}_{i}) / \sqrt{2}, \n
    \phi_i = (a^{1}_{i},\dots, a^{n}_{i}, -b^{1}_{i},\dots, -b^{n}_{i}) / \sqrt{2} \n
    (i = 1,2, \dots, n).
\label{eq.chiral_states}
\end{gather}
where $\psi_i \; (\phi_i)$ is an occupied (unoccupied) state. Their orthonormality
\begin{gather}
    \braket{\psi_i|\psi_j} = \braket{\phi_i|\phi_j} = \delta_{ij}, \quad
    \braket{\psi_i|\phi_j} = 0
\label{eq.on}
\end{gather}
implies that the $n$-by-$n$ matrices
\begin{gather}
\label{eqn:AIII-class-state-decomp}
    A \equiv \begin{pmatrix}
        a^{1}_{1} & \cdots & a^{1}_{n} \\
        \vdots & & \vdots \\
        a^{n}_{1} & \cdots & a^{n}_{n}
    \end{pmatrix}
    ,\quad
    B \equiv \begin{pmatrix}
        b^{1}_{1} & \cdots & b^{1}_{n} \\
        \vdots & & \vdots \\
        b^{n}_{1} & \cdots & b^{n}_{n}
    \end{pmatrix}
\end{gather}
are unitary/orthogonal/symplectic depending on the presence of the (spinless or spinful) time reversal symmetry. Note that for the symplectic case, the entries $a^i_j$ and $b^i_j$ are understood to be quaternion numbers. If one sticks to using complex numbers to write down the eigenvectors, the size of the matrices $A, B$ should be $2n$. This is because of the realization of $\mathrm{Sp}(n)$ as a subgroup of $\mathrm{U}(2n)$; see \eq{eq.sp_in_u}.

These two matrices together fully represent the spectrum of the Hamiltonian.
Furthermore, when passing to another basis $\psi'_j = \psi_i U_{ij}$ while keeping the form of \eq{eq.chiral_states}, one will find that $A$ and $B$ are multiplied by one and the same $U$:
\begin{gather}
    A' = AU,\quad B' = BU.
\end{gather}
Hence, the classifying space of class AIII Hamiltonians is
\begin{gather}
    \mathfrak{X}_{\mathrm{AIII}} = \frac{\mathrm{U}(n) \times \mathrm{U}(n)}{\mathrm{U}(n)} \simeq \mathrm{U}(n),
\end{gather}
where $\mathrm{U}(n)$ in the denominator is meant to act from the right on $\mathrm{U}(n)\times \mathrm{U}(n)$ diagonally.
Time reversal symmetry only changes the unitary group to another Lie group; namely,
\begin{subequations}
\begin{align}
    \mathfrak{X}_{\mathrm{BDI}} &= \frac{\mathrm{O}(n) \times \mathrm{O}(n)}{\mathrm{O}(n)} \simeq \mathrm{O}(n),
\\
    \mathfrak{X}_{\mathrm{CII}} &= \frac{\mathrm{Sp}(n) \times \mathrm{Sp}(n)}{\mathrm{Sp}(n)} \simeq \mathrm{Sp}(n).
\end{align}
\end{subequations}
Note that $n$ is half the dimension of the Hilbert space for classes AIII and BDI. For class CII, the symplectic group $\mathrm{Sp}(n)$ must be realized as a subgroup of $\mathrm{U}(2n)$ because the Hilbert space is treated as a complex vector space in quantum mechanics. As a result, $n$ is a \textit{quarter} of the dimension of the Hilbert space. This is another instance of Kramers degeneracy, which is analogous to class AII.

\subsubsection{Single gap: classes \texorpdfstring{$\mathrm{D, C}$}{D, C}}
The remaining four classes possess particle-hole symmetry $\mathfrak{P}$.
In particular, classes D and C are characterized by having only this type of symmetry which squares to $+1$ and $-1$, respectively.
Since $\mathfrak{P}$ has precisely the property of time reversal $\mathfrak{T}$ in classes AI and AII, respectively, the operator representation of $\mathfrak{P}$ may be chosen similarly:
\begin{subequations}
\begin{alignat}{2}
	&\mathfrak{P} = \mathcal{K} & \quad &
	(\mathrm{class\; D}),
	\\
	&\mathfrak{P} = (-i\sigma_{y} \otimes\mybb{1}_{n}) \mathcal{K} &&
	(\mathrm{class\; C}).
\end{alignat}
\end{subequations}
Again, assume there are $n$ occupied (unoccupied) states.
For class D, every occupied state $\psi_i$ comes in a pair with an unoccupied state $\phi_i = \mathcal{K}\psi_i$:
\begin{gather}
    \psi_i = (c_{i}^{1}, \dots, c_{i}^{2n})/ \sqrt{2}, \n
    \phi_i = (c_{i}^{1*}, \dots, c_{i}^{2n*})/ \sqrt{2} \n
    (i = 1,2,\dots, n).
\end{gather}
In this case, the orthonormality \eq{eq.on} implies that the $2n$-by-$2n$ matrix
\begin{gather}
    X \equiv
    \begin{pmatrix}
        r^1_1 & \cdots & r^1_{n} & s^1_1 & \cdots & s^1_{n}\\
        && & && \\
        \vdots && \vdots & \vdots && \vdots\\
        && & && \\
        r^{2n}_1 & \cdots & r^{2n}_{n} & s^{2n}_1 & \cdots & s^{2n}_{n}
    \end{pmatrix},
\end{gather}
where $c^{j}_{k} = r^{j}_{k} + i s^{j}_{k}$, belongs to the orthogonal group $\mathrm{O}(2n)$.
This matrix fully captures the spectral information of the Hamiltonian.

On the other hand, the array of eigenstates of a class C Hamiltonian belongs to the symplectic group $\mathrm{Sp}(n)$, following the previous reasoning for class AII:
\begin{gather}
    Y =
    \begin{pmatrix}
        U & -V^{*} \\
        V & U^{*}
    \end{pmatrix}.
\label{eq.sp}
\end{gather}
Furthermore, in both classes D and C, the basis change of the occupied subspace, $\psi_j' = \psi_i U_{ij}$, can be performed using an arbitrary unitary matrix $U$.
Then, the particle-hole symmetry fixes the basis of the unoccupied subspace.
Tracking how the transition matrix $U$ affects the matrices $X, Y$, it turns out that
\begin{gather}
    X' = X
    \begin{pmatrix}
        R & S \\
        -S & R
    \end{pmatrix}, \quad
    Y' = Y
    \begin{pmatrix}
        U & 0 \\ 0 & U^{*}
    \end{pmatrix},
\label{eq.u_action}
\end{gather}
where $U = R + iS$. Therefore, the classifying spaces are
\begin{subequations}
\begin{align}
    \mathfrak{X}_\textrm{D} &= \mathrm{O}(2n)/\mathrm{U}(n),
\\
    \mathfrak{X}_\textrm{C} &= \mathrm{Sp}(n)/\mathrm{U}(n),
\end{align}
\end{subequations}
where the denominator acts on the numerator via \eq{eq.u_action}.

\subsubsection{Single gap: classes \texorpdfstring{$\mathrm{DIII, CI}$}{DIII, CI}}
Class DIII (CI) has both time reversal symmetry that squares to $-1\;(+1)$ and particle-hole symmetry that squares to $+1\;(-1)$.

We begin with class DIII. In this case, $\mathfrak{T}$ and $\mathfrak{P}$ anticommute and can be represented as
\begin{subequations}
\begin{alignat}{2}
    \mathfrak{T} &=& \; (-i\sigma_y &\otimes \mybb{1}_{2n}) \mathcal{K},
\\
    \mathfrak{P} &=& (\sigma_x &\otimes \mybb{1}_{2n})\mathcal{K},
\\
    \mathcal{C} &=& \pm (\sigma_z &\otimes \mybb{1}_{2n}).
\end{alignat}
\end{subequations}
The eigenbasis of the Hamiltonian may be chosen as %
\begin{gather}
    \psi_{i,1} = (\bm{a}_i, \bm{b}_i)/ \sqrt{2}, \quad
    \psi_{i,2} = (-\bm{b}_i^{*}, \bm{a}_i^{*})/ \sqrt{2},
\n
    \phi_{i,1} = (\bm{a}_i, -\bm{b}_i)/ \sqrt{2}, \quad
    \phi_{i,2} = (\bm{b}_i^{*}, \bm{a}_i^{*})/ \sqrt{2},
\n
    \bm{a}_i,\, \bm{b}_i \in \mathbb{C}^{2n} \quad (i=1,2,\dots, n),
\label{eq.DIII_states}
\end{gather}
where the vectors $\bm{a}_i$ and $\bm{b}_i$ have $2n$ complex components.
In \eq{eq.DIII_states}, the first (last) two lines are the occupied (unoccupied) states that are paired by $\mathfrak{T}$. Their orthonormality is equivalent to
\begin{gather}
    \bm{a}_{i} \cdot \bm{a}_{j} = \bm{b}_{i}^{*} \cdot \bm{b}_{j}^{*} = \delta_{ij}, \quad
    \bm{a}_{i}\cdot \bm{b}_{j}^{*} = 0,
\end{gather}
i.e., the array of all $\bm{a}_i, \bm{b}_i^{*}$ together becomes an element of $\mathrm{U}(2n)$.
In fact, it is more convenient to define
\begin{gather}
    \bm{c}_{i} \equiv -\bm{b}_{i}^{*} \quad (i=1,2,\dots,n),
\end{gather}
which again forms a unitary matrix together with $\bm{a}_i$'s.

Redefining (for example) the occupied states by
\begin{gather}
    \psi_{j,1}' = \psi_{i,1}U_{ij} + \psi_{i,2}V_{ij}
\end{gather}
enforces
\begin{gather}
    \psi_{j,2}' = -\psi_{i,1}V_{ij}^{*} + \psi_{i,2}U_{ij}^{*},
\end{gather}
and similar constraints on $\phi_{i,1}, \phi_{i,2}$ so that there is no freedom of basis change left in the unoccupied band.
This transformation affects the vectors $\bm{a}_{i},\bm{c}_{i}$ by
\begin{gather}
    \bm{a}_j' = \bm{a}_i U_{ij} + \bm{c}_i V_{ij}, \n
    \bm{c}_j' = -\bm{a}_i V_{ij}^{*} + \bm{c}_i U_{ij}^{*}.
\end{gather}
Identifying the spectral data with the array of vectors $\bm{a}_{i}$ and $\bm{c}_{i}$, we have
\begin{gather}
    \mathfrak{X}_{\mathrm{DIII}} = \mathrm{U}(2n)/\mathrm{Sp}(n),
\end{gather}
where $\mathrm{Sp}(n)$ is a subgroup of $\mathrm{U}(2n)$ by definition [see \eq{eq.sp_in_u}], so it acts naturally on the latter.

Finally, for class CI, we represent the operators as
\begin{subequations}
\begin{alignat}{2}
    \mathfrak{T} &=& &\mathcal{K},
    \\
    \mathfrak{P} &=& \; &(\sigma_y \otimes \mybb{1}_{n}) \mathcal{K},
    \\
    \mathcal{C} &=& \; & (\sigma_y \otimes \mybb{1}_{n}).
\end{alignat}
\end{subequations}
Then the eigenbasis, consisting of real vectors due to $\mathfrak{T}=\mathcal{K}$, may be expressed in the form
\begin{gather}
    \psi_i = (\bm{a}_i, \bm{b}_i), \quad
    \phi_i = (-\bm{b}_i, \bm{a}_i), \n
    \bm{a}_i, \bm{b}_i \in \bb{R}^{n} \quad (i=1,2,\dots,n).
\end{gather}
Aligning $\psi_i, \phi_i$ in columns produces a matrix of the form
\begin{gather}
    Z = \begin{pmatrix}
        A & -B\\ B & A
    \end{pmatrix} \in j_{n,\mathrm{UO}}(\mathrm{U}(n)) \subset \mathrm{O}(2n),
\end{gather}
where $j_{n,\mathrm{UO}}(\mathrm{U}(n))$ is the image of the inclusion map
\begin{gather}
    j_{n,\mathrm{UO}}:\mathrm{U}(n) \to \mathrm{O}(2n)
\n
    A+iB \mapsto \begin{pmatrix}
        A & -B \\ B & A
    \end{pmatrix}.
\end{gather}
The basis change $\psi_j' = \psi_i T_{ij}$ for some orthogonal matrix $T\in \mathrm{O}(n)$ acts diagonally on $Z$:
\begin{gather}
    Z' = Z
    \begin{pmatrix}
        T & 0 \\ 0 & T
    \end{pmatrix}
\end{gather}
As a result,
\begin{gather}
    \mathfrak{X}_{\mathrm{CI}} = \mathrm{U}(n)/\mathrm{O}(n).
\end{gather}

\subsection{Classifying spaces of multigap systems
\label{sec.space_multi}
}
With the techniques established in the previous subsection, the classifying spaces of multigap Hamiltonians are easily derived.
The only difference from the single-gap situation is that the groups in the denominators, i.e., those representing the transition matrices of a basis change, should be restricted to a diagonal subgroup.
For instance, if a class A Hamiltonian of size $N=n_1+n_2+\dots+n_{K}$ has $K-1$ gaps that divide the states into subsets of size $n_1, n_2, \dots, n_{K}$, the classifying space is modified into
\begin{gather}
    \mathfrak{X}_{\mathrm{A}}' = \frac{\mathrm{U}(N)}{\prod_{j=1}^{K} \mathrm{U}(n_j)}.
\end{gather}
Applying the same rule to all AZ+$\mathcal{I}$ symmetry classes, the multigap classifying spaces can be listed as in Table~\ref{table:space}.
For the Wigner-Dyson classes A, AI, and AII, these spaces are (partial) flag manifolds, as used for multigap real bands in Ref.~\cite{bouhon2020geometric}.

Before proceeding, we specify the scope of the classification. Throughout this work, the topological phases in $d$ dimensions are classified by the homotopy group $\pi_d[\mathfrak{X}]$, i.e., by maps from the $d$-dimensional sphere into the classifying space. The Brillouin zone is a torus rather than a sphere. For Hamiltonians whose restrictions to all lower-dimensional subtori of the Brillouin zone are topologically trivial, the classifying map factors, up to homotopy, through the sphere obtained by collapsing these subtori, which we denote by $\bb{S}^d_{\text{BZ}}$, and the topological invariant takes values in $\pi_d[\mathfrak{X}]$, up to the action of $\pi_1[\mathfrak{X}]$. Both this action and the modification of the invariants by nontrivial lower-dimensional topology are discussed in Sec.~\ref{sec.discussion}. For the classes BDI and D, whose classifying spaces consist of two connected components (Sec.~\ref{sec.pre}), $\pi_d[\mathfrak{X}]$ with $d\geq1$ may be computed in either component, since the two are homeomorphic.

\section{Trichotomy for homotopy types
	\label{sec.trichotomy}}

\subsection{Long exact sequence of homotopy groups
\label{sec.les}
}
To compute the homotopy groups of the classifying spaces determined in the previous section, we invoke the classical method of associating a long exact sequence (LES) to a given fibration of manifolds.
In this manuscript, we use the term `long exact sequence' to refer to an infinite array of groups and group homomorphisms, ordered as in
\begin{gather}
    \cdots \xrightarrow[]{} M_{i+1} \xrightarrow[]{d_{i+1}} M_{i} \xrightarrow[]{d_{i}} M_{i-1} \xrightarrow[]{} \cdots \to M_{0},
\end{gather}
where $\operatorname{im} d_{i+1} = \ker d_{i}$ for every $i>0$.

A classical theorem of algebraic topology~\cite{hatcherAG} asserts that, given a fibration of topological spaces
\begin{gather}
    F \hookrightarrow E \twoheadrightarrow B,
\label{diag.fibration}
\end{gather}
the homotopy groups of $F, E, B$ fit into the long exact sequence
\begin{gather}
    \cdots \to \pi_{n}[F] \xrightarrow[]{i_n} \pi_{n}[E] \xrightarrow[]{p_n} \pi_{n}[B] \xrightarrow[]{\delta_n} \pi_{n-1}[F] \to \cdots \n
    \cdots \to \pi_0[F] \xrightarrow[]{i_0} \pi_0[E] \xrightarrow[]{p_0} \pi_0[B] \to 0.
\label{dg.htpy_LES}
\end{gather}
Putting the fibration $H\hookrightarrow G \twoheadrightarrow G/H$ in place of \eq{diag.fibration}, where $H < G$ are Lie groups, we arrive at the long exact sequence
\begin{gather}
\mbox{\begin{tikzcd}[ampersand replacement=\&]
    \pi_d[H] \rar \&
    \pi_d[G] \rar \dar[ phantom, ""{coordinate, name=Z1}] \&
    \pi_d[G/H] \ar[dll, rounded corners, to path={ -- ([xshift=2ex] \tikztostart.east)
    |- (Z1) [near end]\tikztonodes
    -| ([xshift=-2ex]\tikztotarget.west)
    -- (\tikztotarget)}] \\
    \pi_{d-1}[H] \rar \&
    \pi_{d-1}[G] \rar
    \dar[ phantom, ""{coordinate, name=Z2}] \&
    \pi_{d-1}[G/H] \ar[dll, rounded corners, to path={ -- ([xshift=1ex]\tikztostart.east)
    |- (Z2) [near end]\tikztonodes
    -| ([xshift=-4.5ex]\tikztotarget.west)
    -- (\tikztotarget)}] \\
    \cdots \rar \& \cdots \rar \dar[ phantom, ""{coordinate, name=Z3}] \& \cdots \ar[dll, rounded corners, to path={ -- ([xshift=5.2ex]\tikztostart.east)
    |- (Z3) [near end]\tikztonodes
    -| ([xshift=-3.3ex]\tikztotarget.west)
    -- (\tikztotarget)}] \\
    \pi_0[H] \rar \&
    \pi_0[G] \rar \& \pi_0[G/H] \to 0
\end{tikzcd}}
\label{cd.LES_master2}
\end{gather}
whose left end can be prolonged indefinitely by looking at the homotopy groups in higher dimensions.
This means that one can, in principle, determine the classification of delicate and multigap topologies in arbitrary dimension as long as one has enough information about the sequence in \eq{cd.LES_master2}.
However, in this manuscript, we shall focus on the dimensions $d\leq 4$ on the physical ground.
Thus, the following diagram is our main tool for computation:
\begin{gather}
\label{cd.LES_master3}
\mbox{\begin{tikzcd}[ampersand replacement=\&]
    \pi_{4}[H] \rar["i_4"] \&
    \pi_{4}[G] \rar["p_4"]
    \dar[ phantom, ""{coordinate, name=Z4}] \&
    \pi_{4}[G/H] \ar[dll,"\delta_4" near start, rounded corners, to path={ -- ([xshift=3ex]\tikztostart.east)
    |- (Z4) [near end]\tikztonodes
    -| ([xshift=-3ex]\tikztotarget.west)
    -- (\tikztotarget)}] \\
    \pi_{3}[H] \rar["i_3"] \&
    \pi_{3}[G] \rar["p_3"] \dar[ phantom, ""{coordinate, name=Z3}] \& \pi_{3}[G/H] \ar[dll,"\delta_3" near start, rounded corners, to path={ -- ([xshift=3ex]\tikztostart.east)
    |- (Z3) [near end]\tikztonodes
    -| ([xshift=-3ex]\tikztotarget.west)
    -- (\tikztotarget)}] \\
    \pi_2[H] \rar["i_2"] \&
    \pi_2[G] \rar["p_2"] \dar[ phantom, ""{coordinate, name=Z2}]
    \& \pi_2[G/H] \ar[dll,"\delta_2" near start, rounded corners, to path={ -- ([xshift=3ex]\tikztostart.east)
    |- (Z2) [near end]\tikztonodes
    -| ([xshift=-3ex]\tikztotarget.west)
    -- (\tikztotarget)}] \\
    \pi_1[H] \rar["i_1"] \&
    \pi_1[G] \rar["p_1"] \dar[ phantom, ""{coordinate, name=Z1}]
    \& \pi_1[G/H] \ar[dll,"\delta_1" near start, rounded corners, to path={ -- ([xshift=3ex]\tikztostart.east)
    |- (Z1) [near end]\tikztonodes
    -| ([xshift=-3ex]\tikztotarget.west)
    -- (\tikztotarget)}] \\
    \pi_0[H] \rar["i_0"] \&
    \pi_0[G] \rar["p_0"] \& \pi_0[G/H] \to 0.
\end{tikzcd}}
\end{gather}

The convenience
of the exact sequence in \eq{cd.LES_master3} is that it provides a method to compute $\pi_n[G/H]$ from $\pi_n[H]$ and $\pi_n[G]$. Given a pair of Lie groups $G$ and $H< G$, the homotopy groups of the quotient $\pi_n[G/H]$ are not readily tabulated.
In contrast, the homotopy groups of the Lie groups themselves, i.e., $\pi_n[G]$ and $ \pi_n[H]$, are cataloged for a large range of $n$.
The long exact sequence allows one to determine $\pi_n[G/H]$ solely from the data $\pi_n[G], \pi_n[H],$ and the homomorphisms $i_n$ induced from the inclusion $i: H\hookrightarrow G$.
The induced map $i_n$ on the homotopy groups will also be called inclusion throughout this manuscript, though it is not an injective map in general.
For the precise characterization of which inclusion map of Lie groups $i$ is, we refer to the appendix~\ref{sec.appendix_inc}.
In the following subsections, we clarify that there are three different patterns in which $\pi_n[G/H]$ is inferred from $i_n: \pi_n[H]\to \pi_n[G]$, which result in the kernel-type phases, quotient-type phases, and mixed-type phases.

\subsection{Kernel-type phases}
\label{sec.ker}

Suppose we have a segment of the long exact sequence that looks like
\begin{gather}
\mbox{\begin{tikzcd}[ampersand replacement=\&]
    \cdots \rar \&
    0 \rar["p_d"] \dar[ phantom, ""{coordinate, name=Z2}]
    \& \pi_d[G/H] \ar[dll,"\delta_d" near start, rounded corners, to path={ -- ([xshift=3ex]\tikztostart.east)
    |- (Z2) [near end]\tikztonodes
    -| ([xshift=-3ex]\tikztotarget.west)
    -- (\tikztotarget)}] \\
    \pi_{d-1}[H] \rar["i_{d-1}"] \&
    \pi_{d-1}[G] \rar \& \cdots.
\end{tikzcd}}\label{cd.ker_type}
\end{gather}
Then from the exactness of the sequence, we have
\begin{gather}
    0 = \img p_{d} \simeq \ker\delta_{d},
\end{gather}
which means that $\delta_{d}$ is injective. Hence, utilizing the first isomorphism theorem
\begin{gather}
    \frac{\pi_d[G/H]}{\ker \delta_d} \simeq \img \delta_d
\end{gather}
we obtain
\begin{gather}
    \pi_{d}[G/H] \simeq \img\delta_{d} \simeq \ker i_{d-1}.
\label{eq.res_ker}
\end{gather}
That is, the set of distinct topological classes of $d$-dimensional band systems would arise as the kernel of an abelian group homomorphism, namely $i_{d-1}$.
When the gauge group $H$ is a product of $K$ factors, which for the three Wigner-Dyson classes translates to $K$ band groups separated by $K-1$ band gaps (the correspondence works differently for the seven energy-paired classes, as will be clarified in Sec.~\ref{sec:band-statistics}),
the domain of the map $i_{d-1}$ is composed of $K$ independent factors:
\begin{subequations}
\begin{align}
	H &= H_1\times \cdots \times H_{K},
	\\
	\pi_{d-1}[H] &= \pi_{d-1}[H_1]\times \cdots \times \pi_{d-1}[H_{K}].
\end{align}
	\label{eq.HKfactors}
\end{subequations}

Positive-degree homotopy groups of a Lie group are abelian, and so are the groups of components $\pi_0$ of the Lie groups in Table~\ref{table:space}, which motivates us to denote the group composition by the sign $``+"$.
Then the inclusion map $i_{d-1}$ is additive, in the sense that
\begin{align}
    i_{d-1}(c_1,c_2,\dots,c_{K}) &= i_{d-1}(c_1,0,\dots,0)
\n
    &\quad + i_{d-1}(0,c_2,\dots,0)
\n
    &\quad + \cdots
\n
    &\quad + i_{d-1}(0,0,\dots,c_{K}).
\label{eq.additivity}
\end{align}
That the element $(c_1,c_2,\dots,c_{K})$ belongs to $\ker i_{d-1}$ demands that the sum in \eq{eq.additivity} vanishes.
Physically, this means that a topological invariant $c_j\in\pi_{d-1}[H_j]$ is assigned to each one of the band groups, labeled by $j=1,2,\dots, K$ (see Table~\ref{tab:ker_quot}).
Since the total Bloch band is trivial, the invariants are constrained by
\begin{gather}
    i^{(1)}_{d-1}(c_1) + i^{(2)}_{d-1}(c_2) + \cdots + i^{(K)}_{d-1}(c_{K}) = 0, \;\; (\text{kernel type})
    \label{eq.ker_const}
\end{gather}
where $i^{(j)}_{d-1}(c_j)\equiv i_{d-1}(0,\dots,c_j,\dots,0)$ is the image of $c_j$ in $\pi_{d-1}[G]$.
When every inclusion map is injective, as for the first Chern numbers in class A, each $c_j$ can be identified with its image, the constraint reads $c_1+c_2+\cdots+c_K=0$, and the phase is characterized by $K$ invariants, which are independent except for the constraint in \eq{eq.ker_const}.
In general, however, an inclusion map can forget part of $c_j$; in class AI, for instance, an Euler number is mapped to its parity (Sec.~\ref{sec.res_compute_AI}).
The number of independent invariants is then fixed by the actual inclusion maps, which we tabulate in Sec.~\ref{sec.results}.

  Returning to the case of injective inclusion maps, single-gap systems of a Wigner-Dyson symmetry class having kernel-type topology are precisely those whose occupied and unoccupied bands carry the same magnitude of topological index with opposite sign: the map $i_{d-1}$ maps the pair of indices $(c_{\text{occ}}, c_{\text{unocc}})$ to the sum $c_{\text{occ}} + c_{\text{unocc}}$, so $\ker i_{d-1}$ precisely describes the opposite index condition. This is the case, for example, for the well-known Chern insulator:
\begin{gather}
    G = \mathrm{U}(n_1+n_2), \quad H = \mathrm{U}(n_1)\times \mathrm{U}(n_2), \quad d=2.
\label{eq.ker_type}
\end{gather}
A Chern insulator is fully characterized by a single integer invariant $c = c_{\text{occ}}\in\bb{Z}$.
In contrast, the constraint \eqref{eq.ker_const} does not imply such pairing of invariants of opposite signs for a system of an energy-paired symmetry class.
We return to this point in Sec.~\ref{sec.res_general}.

\begin{table}[!tbp]
\centering\setlength{\tabcolsep}{1.4pt}
\begin{tabular}{@{}c|c|c@{}}
	\hline\hline
	Type
	& Role of individual bands
	& Role of total band
\\ \hline\hline
	\raisebox{-1.5cm}{\raisebox{-0.5\height}{\rotatebox{90}{Kernel}}}
	&
	\hspace*{0.3cm}\raisebox{-\totalheight}{\includegraphics[height=3.05cm]{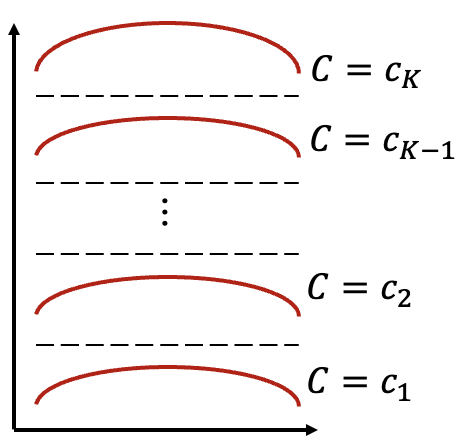}}
	&
	\hspace*{0.3cm}\raisebox{-\totalheight}{\includegraphics[height=3.00cm]{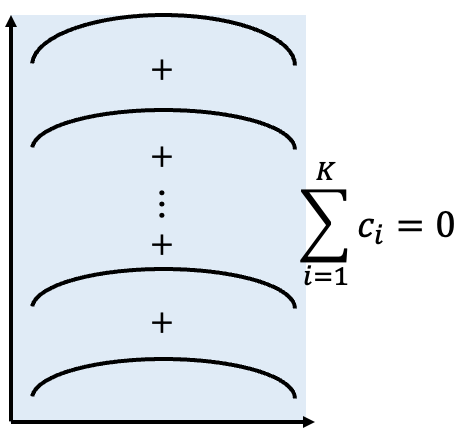}}
\\
	& Topological charges
	& Zero-sum constraint
\\
	\hline\hline
	\raisebox{-1.5cm}{\raisebox{-0.5\height}{\rotatebox{90}{Quotient}}}
	&
	\hspace*{0.3cm}\raisebox{-\totalheight}{\includegraphics[height=2.98cm]{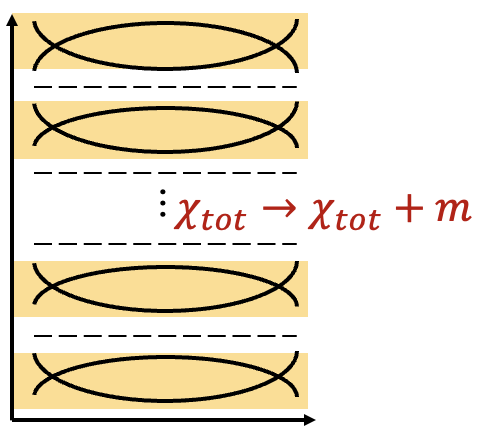}}
	&
	\hspace*{0.3cm}\raisebox{-\totalheight}{\includegraphics[height=2.97cm]{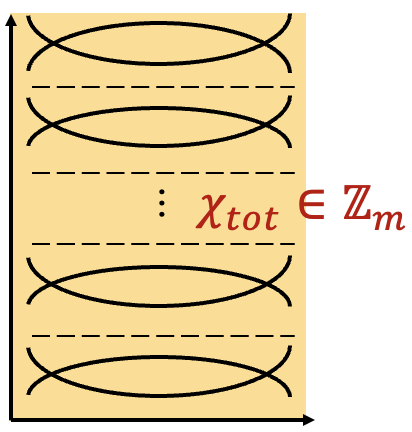}}
\\
	& Gauge redundancy
	& Topological charge
\\ \hline\hline
\end{tabular}
\caption{
Comparison of the role of individual bands versus total band, for kernel-type and quotient-type phases.
Individual bands in a kernel-type system carry topological charges, and the triviality of the total band constrains them so that the charges sum up to zero.
The picture is drawn for the case in which the charges of the band groups simply add up, as for the Chern numbers of class A; in general, the constraint also involves the inclusion maps, as displayed in \eq{eq.ker_const}.
In a quotient-type system, by contrast, the charge is carried only by the total band, as the winding of the full matrix of Bloch eigenstates; mixing the bands within a band group can shift this winding, so that the charge is defined only up to such shifts (gauge redundancy).
}
\label{tab:ker_quot}
\end{table}

\subsection{Quotient-type phases
\label{sec.quotient}
}
Suppose we have a segment of the long exact sequence that looks like
\begin{gather}
\label{cd.quot_type}
\mbox{\begin{tikzcd}[ampersand replacement=\&]
    \pi_{d}[H] \rar["i_d"] \&
    \pi_{d}[G] \rar["p_d"] \dar[ phantom, ""{coordinate, name=Z2}]
    \& \pi_d[G/H] \ar[dll,"\delta_d" near start, rounded corners, to path={ -- ([xshift=3ex]\tikztostart.east)
    |- (Z2) [near end]\tikztonodes
    -| ([xshift=-3ex]\tikztotarget.west)
    -- (\tikztotarget)}] \\
    0 \rar \&
    \cdots.
\end{tikzcd}}
\end{gather}
In this case, vanishing $\delta_{d}$ together with the exactness of the sequence implies that $p_d$ is surjective; $\img p_d = \pi_{d}[G/H]$.
Invoking the first isomorphism theorem, we find
\begin{gather}
    \pi_{d}[G/H] = \img p_d = \pi_{d}[G]/\img i_d =: \coker i_{d}.
\label{eq.quot_type}
\end{gather}
If in addition $\ker i_d=0$, we have $\pi_{d}[G/H] = \pi_d[G]/\pi_d[H]$.

Whenever quotient-type topology is present, the corresponding topological invariant is a collective property of the whole system, and independent band groups impose a gauge ambiguity on the invariant (see Table~\ref{tab:ker_quot}), in the following sense. For simplicity, assume that $\pi_d[G]=\bb{Z}, \pi_d[H]=\bb{Z}\times\bb{Z}$, and $i_d$ is given by
\begin{equation}
    i_d: \begin{array}{rcl}
    \bb{Z} \times \bb{Z} & \to & \bb{Z} \\
    (a,b) & \mapsto & 2a+2b
    \end{array}.
    \label{eq.example_gauge}
\end{equation}
In such a case, we would like to define the topological charge as an element of $\pi_d[G]$.
However, \eq{eq.example_gauge} implies that the value of this element can be shifted after a suitable redefinition (mixing) of the Bloch eigenstates within each band group.
The set of all possible shifts is $\img i_{d}$, which equals the even integers $2\bb{Z}$ for the example in \eq{eq.example_gauge}.
As a result, the topological charge is well-defined only modulo~$2$.
The correct classification is therefore $\pi_d[G/H]=\bb{Z}/2\bb{Z}=\bb{Z}_{2}$.

It may be the case that $\img i_d = \pi_d[G]$, i.e., every element of $\pi_d[G]$ can be obtained
by applying a gauge transformation.
In such a case, the topological charge is trivial: $\pi_d[G/H]=0$.

\subsection{Mixed-type phases
\label{sec.mixed}}
The most general possibility is that $\pi_d[G/H]$ is between non-vanishing terms in both directions:

\begin{gather}
\label{cd.mixed_type}
\mbox{\begin{tikzcd}[ampersand replacement=\&]
    \pi_{d}[H] \rar["i_d"] \&
    \pi_{d}[G] \rar["p_d"] \dar[ phantom, ""{coordinate, name=Z2}]
    \& \pi_d[G/H] \ar[dll,"\delta_d" near start, rounded corners, to path={ -- ([xshift=3ex]\tikztostart.east)
    |- (Z2) [near end]\tikztonodes
    -| ([xshift=-3ex]\tikztotarget.west)
    -- (\tikztotarget)}] \\
    \pi_{d-1}[H] \rar["i_{d-1}"] \&
    \pi_{d-1}[G] \rar \& \cdots.
\end{tikzcd}}
\end{gather}
In this case, since $\img i_d = \ker p_d$ and $\img\delta_{d} = \ker i_{d-1}$, we obtain a simpler exact sequence (``short exact sequence") that carries the same information as \eq{cd.mixed_type}, namely
\begin{gather}
    0 \to \coker i_d \to \pi_d[G/H] \to \ker i_{d-1} \to 0.
\label{eq.mixed_SES}
\end{gather}
For the case $d=0$ (where we take $\ker i_{d-1}=0$) and for dimensions $2\leq d\leq 4$, all terms in \eq{eq.mixed_SES} are finitely generated abelian groups, and the sequence is \textit{split exact} (see Ref.~\cite{hatcherAG} for the definition).
Split exactness is not automatic for abelian groups; nonetheless, the sequences in \eq{eq.mixed_SES} that arise in the present classification of the ten symmetry classes are split exact in these dimensions, as we prove in Appendix~\ref{sec.appendix_split}.
Split exactness implies that the homotopy group is the direct product,
\begin{gather}
    \pi_d[G/H] \simeq \coker i_d \times \ker i_{d-1},
\label{eq.split}
\end{gather}
i.e., we have both kernel-type and quotient-type topological indices.
However, care should be given when $d=1$.
In this case, $\pi_1[G/H]$ may fail to be abelian, due to the breakdown of split exactness of \eq{eq.mixed_SES}~\cite{nonabelian_sc, nonabelian_np}.
We check in Sec.~\ref{sec.nonabelian} that non-abelian groups occur for $d=1$ only in the classes AI and BDI.
Split exactness can fail even when $\pi_1[G/H]$ is abelian: class CI gives $\bb{Z}\times\bb{Z}_{2}^{K-1}$ instead of the direct product $\coker i_1\times\ker i_0=\bb{Z}\times\bb{Z}_{2}^{K}$ (Sec.~\ref{sec:CI-1D}).
Nonetheless, the exactness still ensures that
\begin{gather}
    \left| \pi_1[G/H] \right| = \left| \coker i_{1} \times \ker i_{0} \right|
\label{eq.bij}
\end{gather}
always holds, where $|\Gamma|$ denotes the order of a group $\Gamma$.

Observe also that if one of $\coker i_d$ and $\ker i_{d-1}$ happens to be isomorphic to $0$,
\eq{eq.mixed_SES} reduces to one of
\begin{gather}
    0 \to 0 \to \pi_d[G/H] \to \ker i_{d-1} \to 0, \n
    0 \to \coker i_d \to \pi_d[G/H] \to 0 \to 0
\label{eq.SSES}
\end{gather}
which trivially split.
In this case, \eq{eq.SSES} induces the group isomorphisms
\begin{gather}
    \pi_d[G/H] \simeq \ker i_{d-1}, \quad
    \pi_d[G/H] \simeq \coker i_d,
\label{eq.SSES_iso}
\end{gather}
which reproduce the results for kernel-type and quotient-type topologies.

For concreteness, we illustrate an example of a non-abelian $\pi_1[\cl{}]$ which leads to non-split exact sequence.
Take a Hamiltonian in class AI with three bands separated by two gaps.
Equation~(\ref{eq.mixed_SES}) translates to
\begin{gather}
    0 \to \bb{Z}_{2} \to \pi_1 \left[\cl{AI}=\frac{\mathrm{O}(3)}{\mathrm{O}(1)^3}\right] \to \bb{Z}_{2}^{2} \to 0,
\end{gather}
which would imply, under the assumption of split exactness, that $\pi_1[\cl{AI}] \simeq \bb{Z}_{2}^{3}$.
It turns out, however, that $\pi_1[\cl{AI}] \simeq \mathrm{Q}_{3}$ is the quaternion group~\cite{nonabelian_sc, nonabelian_np}
\begin{gather}
    \mathrm{Q}_{3} = \{\pm1, \pm i, \pm j, \pm k\} \not\simeq \bb{Z}_{2}^{3}.
\end{gather}
Note that a more common notation for the quaternion group is $\mathrm{Q}_{8}$, as its order is 8. In this work, however, we characterize the quaternion group as a special case of `generalized quaternion group' $\mathrm{Q}_N$ with $N=3$ generators.
\footnote{Following Ref.~\cite{nonabelian_sc}, we call $\mathrm{Q}_N$ the generalized quaternion group; it is also called the Salingaros group~\cite{nonabelian_sc,nonabelian_np,tiwari2020non}. For $N\geq4$ it is not isomorphic to the dicyclic group of the same order that carries this name in group theory. It is defined in Eq.~\eqref{mgt:eq:frame-group}.}
 We elaborate on this in Sec.~\ref{sec:lifting-AI}.

\section{Conventions for describing multigap topology
	\label{sec.convention}}

\subsection{Band statistics}
\label{sec:band-statistics}

\begin{table}[!tbp]
\centering\setlength{\tabcolsep}{2pt}
\begin{tabular}{@{}c|c@{}}
	\hline\hline
	(a) Wigner-Dyson
	& (b) Energy-paired
\\
	\hline\hline
	\raisebox{-\totalheight}{\includegraphics[width=0.215\textwidth]{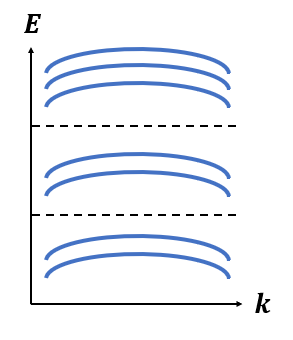}}
	&
	\raisebox{-\totalheight}{\includegraphics[width=0.24\textwidth]{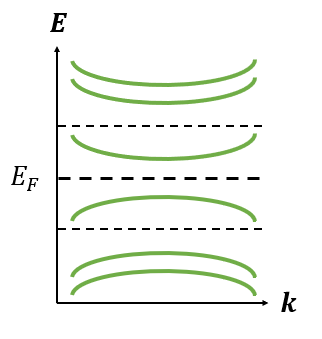}}
\\
	$N=7; n_1 = 2, n_2 = 2, n_3 = 3$
	& $N=3; n_1 = 2, n_2 = 1$
\\
	$K=3; r_1 = 0, r_2 = 2, r_3 = 1$
	& $K=2; r_1 = 1, r_2 = 1$
\\
	\hline\hline
\end{tabular}
\caption{
	Statistics of typical band systems.
    (a) The illustrated Wigner-Dyson band system contains three band groups of dimensions 2, 2, 3. Accordingly, $r_a=0$ except for $r_2, r_3$. For the Wigner-Dyson case, where no fundamental symmetries pair up the band groups across the Fermi level, all the bands are enumerated from low to high energy.
    (b) For an energy-paired band system, where the bands above and below the Fermi level ($E_F$) are paired by a fundamental symmetry, only the bands below $E_F$ are enumerated.
    }

\label{tab:nrk}
\end{table}

In this section, we introduce a notational convention to systematically count the number of bands and gaps in a system.
As suggested above \eq{eq.HKfactors}, $K$ will be the number of factors in the group $H$. This has different implications for the band structure of the three Wigner-Dyson classes (A, AI, AII) and the seven energy-paired classes:
\begin{itemize}
\item For the Wigner-Dyson classes, the full band structure is energetically divided into $K$ distinct band groups separated by $K-1$ gaps.
At least one gap must be present to define a nontrivial band system, hence $K\geq 2$.
\item For the energy-paired classes, the particle-hole or chiral symmetry renders the energy levels symmetric with respect to the Fermi gap. As a result, the full band structure is divided into $2K$ distinct band groups separated by $2K-1$ gaps, of which $K-1$ lie below the Fermi level. Since the minimum number of gaps is one, we have $K\geq 1$ for the energy-paired classes.
\end{itemize}
The minimum number of band groups, $K=2$ for Wigner-Dyson and $K=1$ for energy-paired classes, corresponds to a single-gap system.

In increasing order of energy, each of the $K$ band groups contains $n_1, n_2, \dots, n_K$ bands, respectively.
Since a nontrivial band system contains at least two bands, we have
\begin{gather}
    N\equiv n_1+n_2 + \cdots + n_K
    \begin{cases}
        \geq 2 & (\text{Wigner-Dyson}) \\
        \geq 1 & (\text{energy-paired})
    \end{cases}.
\end{gather}
We refer to the ordered list $P=(n_1,n_2,\dots,n_K)$ as the partition of the band system, and write $H_P$ and $\mathfrak{X}_P=G/H_P$ for the corresponding gauge group and classifying space of Table~\ref{table:space}.
For the symplectic factors $\mathrm{Sp}(n)$, the number $n$ counts Kramers pairs, and the defining complex representation has dimension $2n$. Since $N$ counts Kramers pairs in the symplectic cases and only the negative-energy bands in the energy-paired classes, the size of the Hamiltonian matrix is $N$ for classes A and AI, $2N$ for AII, AIII, BDI, D, C, and CI, and $4N$ for CII and DIII.

Additionally, we introduce $r_a$ to express
the number of band groups that contain exactly $a$ bands.
Again, for energy-paired classes, we enumerate only the bands below the Fermi level; in this case, $r_{a}$ may take nonzero value even for $a = N$.
For all symmetry classes, it holds that $r_1 + r_2 + \cdots + r_{N} = K$.
In summary, the introduced band statistics are constrained by the equations
\begin{subequations}
\begin{alignat}{2}
	0\leq r_a &\leq K &\quad &(1\leq a \leq N),
\\
	\textstyle\sum_{a=1}^{N} a\,r_a & {}= N &\quad & (\text{all classes}),
\\
	r_N = 0,\; \sum_{a=1}^{N-1} r_a &= K &\quad &(\text{Wigner-Dyson}),
\\
	\sum_{a=1}^{N} r_a &= K &\quad &(\text{energy-paired}).
\label{eq.constraint_r}
\end{alignat}
\end{subequations}
Some examples are illustrated in Table~\ref{tab:nrk}.

Reordering the band groups yields an equivalent (more precisely, diffeomorphic) classifying space, so the homotopy groups $\pi_d[\mathfrak{X}_P]$ depend on $P$ only through the statistics $\{r_a\}$; the order of the band groups matters only for the gap-forgetting maps, which merge neighboring band groups.

\subsection{Subdivision series}
\label{mgt:sec:subdivision}

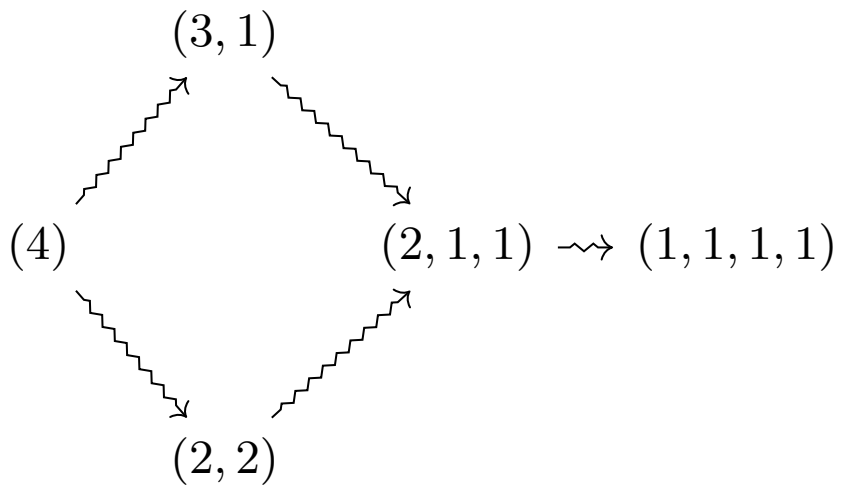
\begin{figure}[!tbp]
{%
\centering
\mbox{\begin{tikzcd}[ampersand replacement=\&,column sep=small,row sep=large]
 \& (3,1)\arrow[dr,rightsquigarrow]\&\\
 (4)\arrow[ur,rightsquigarrow]\arrow[dr,rightsquigarrow]
 \&\&(2,1,1)\arrow[r,rightsquigarrow]\&(1,1,1,1)\\
 \&(2,2)\arrow[ur,rightsquigarrow]\&
\end{tikzcd}}
\caption{Two subdivision series in an energy-paired system with $N=4$, labeled by the numbers of bands in the band groups at negative energies. Wavy arrows denote subdivision. The corresponding gap-forgetting maps between the homotopy groups point in the opposite direction [Sec.~\ref{mgt:sec:forgetting}, \eq{mgt:eq:two-directions}].}
\label{fig:subdivision}
}%
\end{figure}

Unlike the classification of single-gap stable topological bands, which enjoy the elegant Bott periodicity, the classification of delicate and multigap systems is far more irregular.
To systematically compare the classification with the single-gap phases, we propose the notion of ``subdivision series''; representative examples are collected in Table~\ref{table.summary}.

By definition, a \textit{subdivision series} is a sequence of multigap band systems $(X_1\mathrel{\rightsquigarrow} X_2 \mathrel{\rightsquigarrow} \cdots\mathrel{\rightsquigarrow} X_l)$ in a given symmetry class and spatial dimension. The initial term $X_1$ is always assumed to be a single-gap system ($K=2$ for Wigner-Dyson classes, and $K=1$ for energy-paired classes).
The system in one step, say $X_i$, determines subsequent ones $X_k\,(k>i)$ by energetically separating one or more of the band groups into two or more band groups, inserting a nonzero gap between them [see Fig.~\ref{fig:subdivision}].
Explicitly constructing a subdivision series and determining the topological invariants of its component systems will reveal how the topological classification varies as the multigap condition is introduced.

In terms of the partitions of Sec.~\ref{sec:band-statistics}, each step of a subdivision series replaces a partition $P$ by a finer partition $P'$, which we write as $P\prec P'$: each band group of $P$ is either kept or split into consecutive band groups of $P'$ containing the same total number of bands, so that $N$ is unchanged. In an energy-paired class, the symmetry-related band groups at positive energies are split simultaneously. A full subdivision series ends at the finest partition $(1,1,\dots,1)$. It is important to continue to the end even when two consecutive homotopy groups coincide. In class A in $d=3$ with $N=4$, for example, the systems in the series $(2,2)\rightsquigarrow(2,1,1)\rightsquigarrow(1,1,1,1)$ have the homotopy groups $0$, $0$, and $\bb{Z}$, respectively (Sec.~\ref{sec.res_compute_A}); stopping after the first subdivision would miss the Hopf invariant of the fully separated bands~\cite{N-band_hopf}.

We remark that the subdivision of bands is an abstract operation which serves to compare single-gap vs. multigap systems.
It is not implied that a specified band splitting is always possible as a physical process.
Indeed, a non-trivial value of certain topological invariants (for example of the second Chern number in class A in $d=4$, or of the second Stiefel-Whitney class in class AI in $d=2$) may act as an obstruction for subdivision.
A criterion that decides whether a given phase can be subdivided is derived in Sec.~\ref{mgt:sec:refinement-exact}.

\subsection{Gap-forgetting maps}
\label{mgt:sec:forgetting}

A Hamiltonian that keeps the gaps of the finer partition $P'$ open is, in particular, a Hamiltonian that keeps the gaps of $P$ open: we may simply ignore the additional gaps. This defines a map $f_d$ from the topological classes at $P'$ to those at $P$. Its direction is opposite to that of subdivision, since subdivision adds gaps whereas $f_d$ forgets them. A class $c$ of the system with partition $P$ can be subdivided into $P'$ if and only if $c=f_d(c')$ for some class $c'$ of the subdivided system. Conversely, distinct classes of the subdivided system with the same image are distinguished only because the additional gaps are kept~open.

Explicitly, for $P\prec P'$ the gauge groups obey $H_{P'}\subset H_P\subset G$ (for AIII, BDI, and CII the gauge group is embedded diagonally in the two factors of $G$), so that there is a projection of classifying spaces
\begin{equation}
 p_{P'P}:\mathfrak{X}_{P'}\longrightarrow\mathfrak{X}_P,
 \qquad gH_{P'}\longmapsto gH_P.
 \label{mgt:eq:projection}
\end{equation}
It is a fiber bundle with fiber $H_P/H_{P'}$. For $d\geq1$, the gap-forgetting map is the induced homomorphism of homotopy groups,
\begin{equation}
 f_d^{P'P}=(p_{P'P})_*:\pi_d[\mathfrak{X}_{P'}]\longrightarrow\pi_d[\mathfrak{X}_P].
 \label{mgt:eq:classification-map}
\end{equation}
The projections compose, so
\begin{equation}
 f_d^{P''P}=f_d^{P'P}\circ f_d^{P''P'}
 \quad\text{if }P\prec P'\prec P''.
 \label{mgt:eq:composition}
\end{equation}
Denoting subdivision by wavy arrows, a subdivision series and its homotopy groups are therefore related as
\begin{equation}
\begin{array}{ccccc}
 P_0&\rightsquigarrow&P_1&\rightsquigarrow&P_2\\[2pt]
 \pi_d[\mathfrak{X}_{P_0}]&\xleftarrow{\ f_d^{10}\ }&
 \pi_d[\mathfrak{X}_{P_1}]&\xleftarrow{\ f_d^{21}\ }&\pi_d[\mathfrak{X}_{P_2}].
\end{array}
\label{mgt:eq:two-directions}
\end{equation}
In short, the classifications along a subdivision series are connected by homomorphisms that point against the direction of subdivision. The image of $f_d$ consists of the phases that can be subdivided, and its kernel measures the distinctions that exist only while the additional gaps are kept open. In Sec.~\ref{mgt:sec:refinement-exact} we express both in terms of the kernel-type and quotient-type charges, and in Sec.~\ref{sec.results} we evaluate the gap-forgetting maps explicitly for representative subdivision series [see, e.g., \eq{mgt:eq:A4-map} and \eq{mgt:eq:CI3-series}].

\section{Preliminary observations
	\label{sec.pre}}

\subsection{Zero dimensions}
Since determining the zeroth homotopy group of classifying spaces is particularly simple, we compute them once and for all, before delving into the higher-dimensional multigap phases. The part of the long exact sequence in Eq.~(\ref{cd.LES_master3}) which is of relevance for the computation of $\pi_0[\mathfrak{X}=G/H]$ is its bottom line,
\begin{gather}
	\cdots \to \pi_0[H] \xrightarrow[]{i_0} \pi_0[G] \xrightarrow[]{p_0} \pi_0[G/H] \to 0.
	\label{cd.final}
\end{gather}
Using the exactness of \eq{cd.final}, we obtain quotient-type topology
\begin{gather}
	\pi_0[G/H] \simeq \frac{\pi_0[G]}{\img i_0} \equiv \coker i_0
	\label{eq.pi0}
\end{gather}
as a special case of \eq{eq.quot_type}.
Note that \eq{eq.pi0} automatically gives $0$ (i.e., the trivial one-element group) if $\pi_0[G]=0$. This is the case for all symmetry classes except AI, BDI, and D.
For these three remaining
classes, we have either $G=\mathrm{O}(n)$ or $G=\mathrm{O}(n)\times \mathrm{O}(n)$, which has zeroth homotopy group $\pi_0[\mathrm{O}(n)] = \mathbb{Z}_{2} $ or $\pi_0[\mathrm{O}(n)\times \mathrm{O}(n)] = \mathbb{Z}_{2}\times \mathbb{Z}_{2}$, respectively. Hence, it should be checked if some of these $\mathbb{Z}_{2}$ factors are canceled by the denominator $\img i_0$ in \eq{eq.pi0}.

Consulting the second block of Fig.~\ref{fig:D1} (for classes AI and BDI) and the left column of Fig.~\ref{fig:D2} (for class D), the map $i_0$ is given~by
\begin{subequations}
	\begin{alignat}{2}
		&(\mathrm{AI})
		&&\quad i_0: \mathbb{Z}_{2}^{K} \xrightarrow[]{\;\Sigma\;} \mathbb{Z}_{2},
		\label{eq.i0_AI}
		\\
		&(\mathrm{BDI})
		&&\quad i_0: \mathbb{Z}_{2}^{K} \xrightarrow[]{(\Sigma,\Sigma)} \mathbb{Z}_{2}\times \mathbb{Z}_{2},
		\label{eq.i0_BDI}
		\\
		&(\mathrm{D})
		&&\quad i_0: 0 \longrightarrow \mathbb{Z}_{2},
		\label{eq.i0_D}
	\end{alignat}
\end{subequations}
where $\Sigma$ stands for the summation mod 2.
Observe that \eq{eq.i0_AI} is surjective, so that $\coker i_0 = 0$.
Next, the diagonality of the map in \eq{eq.i0_BDI} implies that $\coker i_0 = \bb{Z}_2$.
Finally, \eq{eq.i0_D} trivially has $\coker i_0 = \bb{Z}_2$. Altogether this implies $\pi_0[\mathfrak{X}_{\mathrm{AI}}] \simeq 0$ and $\pi_0[\mathfrak{X}_{\mathrm{BDI}}] \simeq \pi_0[\mathfrak{X}_{\mathrm{D}}] \simeq \bb{Z}_{2}$. To sum up, we have
\begin{gather}
	\pi_0[\mathfrak{X}_{\operatorname{cl}}] =
	\begin{cases}
		\bb{Z}_{2} & (\operatorname{cl} = \mathrm{BDI, \,D}) \\
		0 & (\text{otherwise})
	\end{cases}
	\label{mgt:eq:pi0}
\end{gather}
irrespective of the particular choice of band partitioning.
The non-trivial result for classes D and BDI implies that regions of the Brillouin zone whose Hamiltonians lie in different components of $\mathfrak{X}$ are separated by band nodes of codimension $1$ at zero energy, i.e., nodal lines (surfaces) in two (three) dimensions~\cite{doubly}.

\subsection{One to four dimensions: General discussion
\label{sec.res_general}}

\begin{table*}[!tp]
\centering
\begin{tabular}{c|c|c|c}
	\hline\hline
	$d=1$ & $d=2$ & $d=3$ & $d=4$
\\
	Mixed, possibly non-abelian & Kernel type & Quotient type & Mixed, abelian
\\
	\hline\hline
	\raisebox{-\totalheight}{\includegraphics[height=2.5cm]{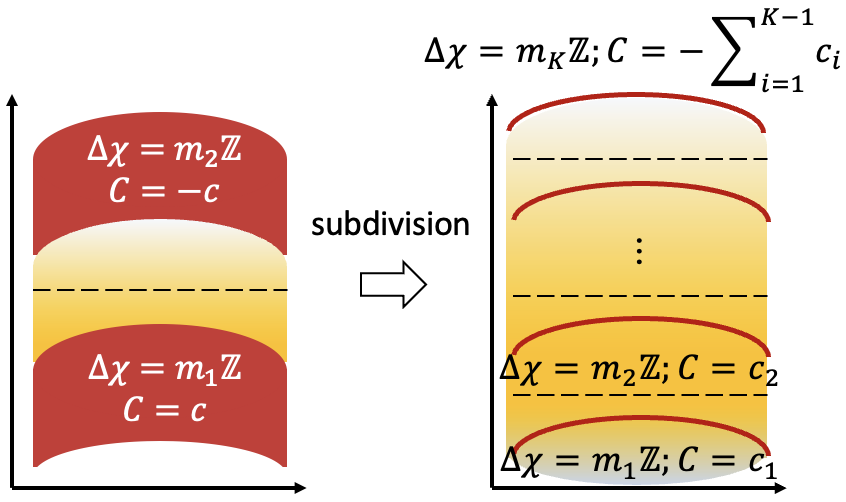}}
	&
	\raisebox{-\totalheight}{\includegraphics[height=2.5cm]{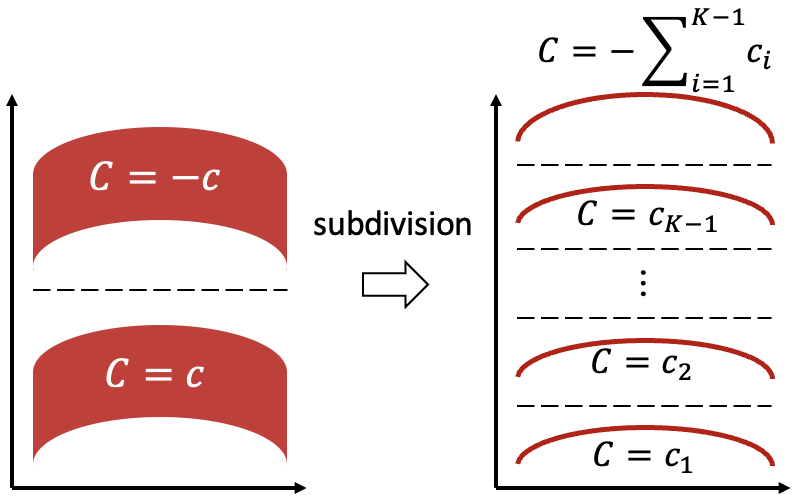}}
	&
	\raisebox{-\totalheight}{\includegraphics[height=2.5cm]{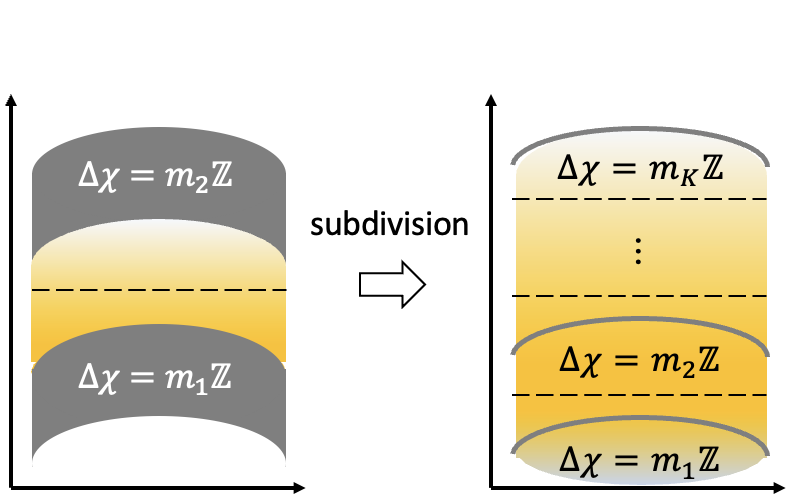}}
	&
	\raisebox{-\totalheight}{\includegraphics[height=2.5cm]{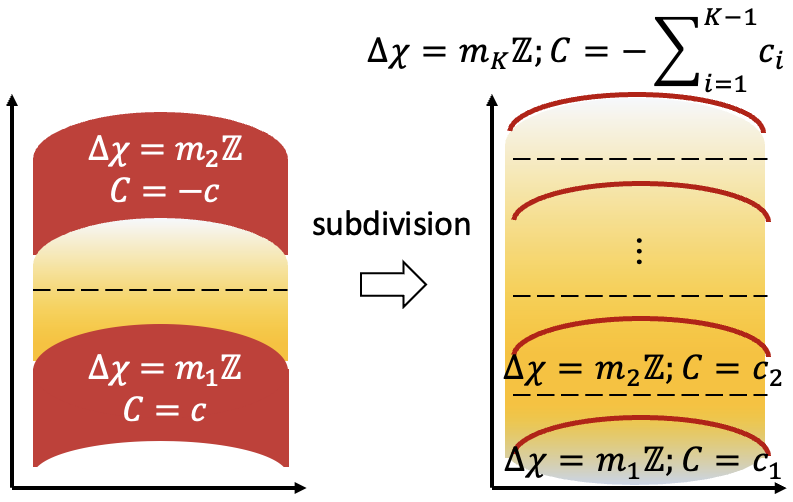}}
\\
\\
	\hline\hline
	\multirow{2}{*}{$(\{c_i\}_{i=1}^{K-1};[\chi])$ $\in |\bb{Z}_{p}^{K-1}\times \bb{Z}_{l}|$}
	& \multirow{2}{*}{$(c_1,\dots,c_{K-1})$ $\in\bb{Z}_{p}^{K-1}$}
	& \multirow{2}{*}{$[\chi]\in \bb{Z}_{l=\operatorname{gcd}(m_1,\dots,m_K)}$}
	& \multirow{2}{*}{$(\{c_i\}_{i=1}^{K-1};[\chi])$ $\in \bb{Z}_{p}^{K-1}\times \bb{Z}_{l}$}
\\
	&&&
\\
	\hline\hline
\end{tabular}
\caption{
	Subdivision of band groups and its effect on the topological charge in dimensions one to four. The type of charge shown for each dimension is the generic form for all ten classes; a given class may have only one of the two types, or none (Sec.~\ref{sec.results}). In 2D, individual band group hosts its own topological index (red), which is of kernel type. Subdivision creates new copies of kernel-type invariants. In 3D, a topological invariant $\chi$ may be assigned not to the individual band groups but to the total system (yellow shade). By mixing the bands without closing the gaps, two different values $\chi$ and $\chi+\operatorname{gcd}(m_1,m_2,\dots,m_K)$ of topological index can be associated with a single band system, where `$\operatorname{gcd}$' stands for the greatest common divisor.
    Therefore, the index $\chi$ should be regarded as taking its value in $\bb{Z}_l$, where $l=\operatorname{gcd}(m_1,m_2,\dots,m_K)$. Subdivision alters the unit of ambiguity $l$. In 1D and 4D, both types of invariant may arise. In addition, for 1D systems, kernel- and quotient-type charges are not guaranteed to form a direct product group at the end of the subdivision process; it is a direct product only as a set. Physically, this induces a non-abelian braiding charge of nodal points in classes AI and BDI, whereas in class CI the group remains abelian without being a direct product.
    In the pictures and in the bottom row, $C=c_i$ denotes the kernel-type charge of the $i$-th band group, which takes values in a cyclic group $\bb{Z}_p$, with $\bb{Z}_p\equiv\bb{Z}$ for an integer charge, and $\Delta\chi=m_i\bb{Z}$ is the set of shifts of $\chi$ caused by mixing the bands within the $i$-th band group. The pictures are drawn for the case in which the charges of the band groups simply add up to zero, as for the Chern numbers of class A; the general count of independent charges is given in Sec.~\ref{sec.results}.
	}
\label{tab:subdiv_general}
\end{table*}

A central question of this work is how topological characterization of multigap systems differs from the single-gap case, and how it evolves under the subdivision of the bands. We find generic patterns as discussed in the following paragraphs. Note that we first tackle the dimensions $d = 2,3,4$, returning to the more subtle (potentially non-abelian) case of $d=1$ afterwards.
The results are summarized in Table~\ref{tab:subdiv_general}.

\subsubsection*{General aspects of \texorpdfstring{$d=2$}{d=2} dimensions}

In two dimensions (2D), every topological band system is of kernel type, since $\pi_{2}[G]=0$ for every Lie group $G$~\cite{bestiary}.
This holds whether the system has a single gap or multiple gaps. It follows from \eq{eq.res_ker} that
\begin{gather}
	\pi_2[\mathfrak{X}] \simeq \ker i_1.
\end{gather}
However, the number of gaps affects the number of independent topological indices: Given that the domain of the map $i_1$ contains $K$ distinct components, $\pi_1[H] = \pi_1[H_1]\times\cdots\times \pi_1[H_K]$, each band group contributes a charge. When the inclusion maps simply add these charges, as for the Chern numbers in classes A and AIII, the topological charge $\pi_2[\mathfrak{X}] \simeq \ker i_1$ has $K-1$ independent components. This is because an element
\begin{gather}
    (c_1, c_2, \dots, c_K) \in \pi_1[H]
\end{gather}
belongs to the kernel of $i_1$ if and only if
\begin{gather}
    c_1 + c_2 + \cdots + c_K = 0.
\end{gather}
This renders $c_K$ uniquely determined from the other components.
In other classes the count differs because the inclusion map is not a plain sum. In class D with $N\geq2$ the Chern numbers are only required to have an even total, which leaves $K$ independent integer charges. In class C there is no constraint at all, since the inclusion map $\pi_1[\prod_j \mathrm{U}(n_j)]=\bb{Z}^K\to\pi_1[\mathrm{Sp}(N)]=0$ is zero. In class AI the Euler numbers of the band groups with two bands enter the constraint only through their parities. These cases are worked out in Sec.~\ref{sec.results}.

As an example, consider a single-gap system $\mathcal{S}$ whose charges simply add. For Wigner-Dyson classes, this translates to the presence of two band groups $(K=2)$. Each band group produces a topological invariant, $c_1(\mathcal{S})$ and $c_2(\mathcal{S})$. However, they are constrained by the kernel condition
\begin{gather}
    c_1(\mathcal{S}) + c_2(\mathcal{S}) = 0,
\end{gather}
so that the whole system is topologically characterized by a single invariant $c_1(\mathcal{S})$. In contrast, a single-gap system belonging to any of the energy-paired classes contains a single band group $(K=1)$ at negative energies (recall Table~\ref{tab:nrk}), producing only a single charge $c_1(\mathcal{S})$.
The band at positive energy level does not contribute additional invariants, since it is linked to the negative energy band by particle-hole or chiral symmetry.
In class AIII the kernel condition then forces $c_1(\mathcal{S})=0$, so that a single-gap system carries no invariant in two dimensions, whereas in classes D (with $N\geq2$) and C, where the kernel condition is weaker, $c_1(\mathcal{S})$ is a nontrivial integer invariant.

In general, a multigap system $\mathcal{S}'$ with $K$ factors in the gauge group $H$ [see \eq{eq.HKfactors}] can be obtained by subdividing the bands of a single-gap system $\mathcal{S}$. We recall from Sec.~\ref{sec:band-statistics} that $K=2$ ($K=1$) for a single-gap system in Wigner-Dyson (energy-paired) classes. Hence, $K\,{-}\,2$ ($K\,{-}\,1$) subdivisions are needed to reach $\mathcal{S}'$ from $\mathcal{S}$ if one is concerned with a Wigner-Dyson (energy-paired) symmetry class.
Each subdivision produces an additional topological invariant: If the first band group with invariant $c_1(\mathcal{S})$ is subdivided into two groups, new invariants $c_1(\mathcal{S}')$ and $c_2(\mathcal{S}')$ arise. At the end of the subdivisions, $K$ distinct invariants $c_1(\mathcal{S'}),\dots,c_K(\mathcal{S'})$ will be present, but, when the charges simply add, only $K-1$ of them are independent as already discussed.
If a class-A band group of charge $c$ is subdivided into two groups of charges $c_1$ and $c_2$, forgetting their separating gap recovers $c=c_1+c_2$: the coarse invariant fixes the sum, while the extra gap resolves its distribution between the two groups.
Note, however, that not every charge can be distributed in this way. For example, a group of two real bands on $\bb{S}^2_{\text{BZ}}$ with a nonzero Euler number cannot be subdivided into two single bands, because a single real band on a sphere carries no charge (Sec.~\ref{sec.res_compute_AI}).

\subsubsection*{General aspects of \texorpdfstring{$d=3$}{d=3} dimensions}

In 3D, all band systems fall into the quotient (cokernel) type, for the same reason as 2D phases being kernel-type; $\pi_{2}[G]=0$ for every Lie group $G$. It follows from \eq{eq.quot_type} that
\begin{gather}
	\pi_3[\mathfrak{X}] \simeq \coker i_3.
\end{gather}
In this case, the topological index, labeled $\chi$, is defined as the winding number of the map $U: \bb{S}_{\text{BZ}}^3 \to G$, where $\bb{S}_{\text{BZ}}^3$ is the deformed Brillouin zone and $U(\bk)$ is the matrix of Bloch eigenstates at momentum $\bk$, i.e.,
\begin{gather}
	\chi \equiv \operatorname{Wind}(U: \bb{S}_{\text{BZ}}^3 \to G) \in \pi_3[G]
\end{gather}
Mixing of bands within each band group corresponds to a map $U_{\text{mix}}: \bb{S}_{\text{BZ}}^3 \to H\subset G$, which may shift the winding number $\chi$ by the winding number of $U_{\text{mix}}$.
\begin{subequations}
\begin{gather}
	\chi \to \chi + \Delta\chi,
\\
	\Delta\chi = \operatorname{Wind}(U_{\text{mix}}: \bb{S}_{\text{BZ}}^3 \to H)
\end{gather}
\end{subequations}
Crucially, the possible change $\Delta \chi$ of the winding number associated with the band mixing may be restricted to various subgroups (e.g., $0$, $\mathbb{Z}$, $2\mathbb{Z}$) depending on the size of the band group. Therefore, while the subdivision of band groups does not affect the total winding $\chi$, it modifies the ambiguous shift $\Delta\chi$.
Thus, the value of quotient-type charge $\chi$ remains unaltered while passing from a single-gap system $\mathcal{S}$ to its multigap descendant $\mathcal{S}'$.
Subdivisions only alter the degree to which the number $\chi$ is well defined.
Consequently, every single-gap phase has at least one multigap descendant in three dimensions: subdivision is never obstructed.
We remark that the ambiguity due to the shifts could be so large that the topological classification is fully trivialized. This happens precisely when $\img i_3 = i_3(\pi_3[H]) = \pi_3[G]$.

\subsubsection*{General aspects of \texorpdfstring{$d=4$}{d=4} dimensions}
In general, nothing obstructs 4D
systems from having both kernel- and quotient-type contributions to the topological invariant.
As a result, they fall into the mixed-type category.
The topological index is the direct product of two components,
\begin{gather}
	\pi_4[\mathfrak{X}] \simeq \coker i_4 \times \ker i_3,
\end{gather}
which we anticipated in \eq{eq.split}. The behavior of each component under the band subdivision is identical to our previous discussions about $d=2$ (for the kernel part $\ker i_3$) and $d=3$ (for the quotient part $\coker i_4$) systems.
The two components must nevertheless be followed separately. In class AI with $N=5$, for instance, the subdivision $(4,1)\rightsquigarrow(3,1,1)$ changes the classification from $\bb{Z}$, which is of kernel type, to $\bb{Z}_2$, which is of quotient type, and the gap-forgetting map $\bb{Z}_2\to\bb{Z}$ is necessarily zero: no nontrivial class of $(4,1)$ can be subdivided into $(3,1,1)$, and the $\bb{Z}_2$ distinction of $(3,1,1)$ exists only while the new gap is open.

\subsubsection*{General aspects of \texorpdfstring{$d=1$}{d=1} dimension}
One-dimensional band systems also have both kernel- and quotient-type phases, in general. Nevertheless, algebraically, the topological indices corresponding to either type of phases may not be related through a simple direct product. There are two possibilities. Either $\pi_1[\mathfrak{X}] \simeq \coker i_1 \times \ker i_0$ is a direct product in the group theory sense, or $\pi_1[\mathfrak{X}] \not\simeq \coker i_1 \times \ker i_0$, in which case there only exists a set bijection $|\pi_1[\mathfrak{X}]| = |\coker i_1 \times \ker i_0|$.

Therefore, subdivision of 1D band systems raises two issues that are absent in other dimensions: First, at which step of the series of subdivisions does the algebraic structure of $\pi_1[\mathfrak{X}]$ change? And second, what is the group structure of $\pi_1[\mathfrak{X}]$ if it is not a direct product ($\pi_{1}[\mathfrak{X}_{\operatorname{cl}}] \not\simeq \coker i_1 \times \ker i_0$)? The answer to the first question depends on the AZ+$\mathcal{I}$ symmetry type of the system, and it turns out that a non-abelian group arises only in symmetry classes $\operatorname{cl}=\mathrm{AI}$ and
$\mathrm{BDI}$ and only as long as every band group contains exactly one band ($r_1=K$), with $N\geq3$. In class CI the group is abelian for every partition, but it is not the direct product either (Sec.~\ref{sec:CI-1D}); the same holds for classes AI and BDI with two fully separated bands ($N=2$).
The latter question is relevant to the braiding charge of band nodes, and its answer requires the notion of the generalized quaternion group. We present the result in Sec.~\ref{sec.results} and provide a mathematical proof of the statements in Sec.~\ref{sec.nonabelian}.

\subsection{New distinctions and obstructions to subdivision}
\label{mgt:sec:refinement-exact}

We now make precise how the gap-forgetting map $f_d$ of Sec.~\ref{mgt:sec:forgetting} acts on the kernel-type and quotient-type charges. The outcome is simple: whether a given phase can be subdivided is decided by its kernel-type charge alone, whereas the quotient-type charges never obstruct subdivision and can only be resolved more finely by it.

For a partition $P$, we write $i_d(P):\pi_d[H_P]\to\pi_d[G]$ for the homomorphism induced by the inclusion $H_P\subset G$. Let $P\prec P'$, so that $H_{P'}\subset H_P$, and let $d\geq1$. The exact sequences in \eq{eq.mixed_SES} for the two partitions fit into the commutative diagram
\begin{gather}
\mbox{\begin{tikzcd}[ampersand replacement=\&, column sep=small]
 0 \rar \& \coker i_d(P') \rar \dar["q_d"'] \& \pi_d[\mathfrak{X}_{P'}] \rar["\delta'_d"] \dar["f_d"] \& \ker i_{d-1}(P') \rar \dar["\kappa_d"] \& 0\\
 0 \rar \& \coker i_d(P) \rar \& \pi_d[\mathfrak{X}_{P}] \rar["\delta_d"] \& \ker i_{d-1}(P) \rar \& 0
\end{tikzcd}}
\label{mgt:eq:refinement-ladder}
\end{gather}
Here $f_d=f_d^{P'P}$ is the gap-forgetting map, $\delta_d$ and $\delta'_d$ assign to a class its kernel-type charge, and the homomorphisms
\begin{equation}
\begin{aligned}
 q_d&:\coker i_d(P')\to\coker i_d(P),\\
 \kappa_d&:\ker i_{d-1}(P')\to\ker i_{d-1}(P)
\end{aligned}
 \label{mgt:eq:induced-KQ}
\end{equation}
are induced by the identity of $\pi_d[G]$ and by the inclusion $H_{P'}\subset H_P$, respectively. The diagram commutes by the naturality of the long exact sequence; see Appendix~\ref{sec.appendix_snake}.

Because $G$ is common to both partitions and $\img i_d(P')\subset\img i_d(P)$, the map $q_d$ is surjective, with
\begin{equation}
 \ker q_d\simeq\img i_d(P)/\img i_d(P').
 \label{mgt:eq:quotient-kernel}
\end{equation}
No analogous surjectivity is guaranteed for $\kappa_d$. For $d\geq2$ all groups in \eq{mgt:eq:refinement-ladder} are abelian, and the snake lemma (Appendix~\ref{sec.appendix_snake}) yields
\begin{equation}
 \coker f_d\simeq\coker \kappa_d
 \label{mgt:eq:refinement-coker}
\end{equation}
and
\begin{equation}
 0\longrightarrow\frac{\img i_d(P)}{\img i_d(P')}
 \longrightarrow\ker f_d
 \longrightarrow\ker\kappa_d\longrightarrow0.
 \label{mgt:eq:refinement-kernel}
\end{equation}

The isomorphism in \eq{mgt:eq:refinement-coker} is induced by $\delta_d$, which assigns to a class $c\in\pi_d[\mathfrak{X}_P]$ its kernel-type charge $\delta_d(c)\in\ker i_{d-1}(P)$. It therefore implies the concrete criterion
\begin{equation}
 c\text{ can be subdivided into }P'
 \quad\Longleftrightarrow\quad
 \delta_d(c)\in\img\kappa_d.
 \label{mgt:eq:lift-criterion}
\end{equation}
Indeed, if $c'\in\pi_d[\mathfrak{X}_{P'}]$ satisfies $\kappa_d(\delta'_d(c'))=\delta_d(c)$, then $f_d(c')$ differs from $c$ only by a quotient-type contribution in $\coker i_d(P)$; since $q_d$ is surjective, this contribution can be absorbed by changing $c'$ by an element of $\coker i_d(P')$.

For instance, a complex band group on the sphere $\bb{S}^4_{\text{BZ}}$ (the Brillouin zone with its lower-dimensional subtori collapsed, Sec.~\ref{sec.space_multi}) with nonzero second Chern number cannot be subdivided entirely into single bands, since a single complex band on $\bb{S}^4_{\text{BZ}}$ carries no charge. Likewise, an oriented group of four real bands with nonzero second Euler number cannot split off a single band. In either case the class lies outside the image of the gap-forgetting map. This obstruction concerns maps from $\bb{S}^d_{\text{BZ}}$, that is, subdivided systems whose restrictions to lower-dimensional subtori are also trivial (Sec.~\ref{sec.space_multi}). On the Brillouin-zone torus, a subdivision obstructed in this sense may become possible if the new band groups are allowed to carry lower-dimensional invariants.

If a class $c'_0$ of the subdivided system with $f_d(c'_0)=c$ exists, all such classes form the coset
\begin{equation}
 (f_d)^{-1}(c)=c'_0+\ker f_d.
 \label{mgt:eq:lift-coset}
\end{equation}
Thus $\img f_d$ specifies which classes can be subdivided, and $\ker f_d$ specifies which distinctions are lost when the additional gaps of $P'$ are forgotten. Equation~\eqref{mgt:eq:refinement-kernel} separates two sources of distinctions that are present only in the subdivided system: a reduced gauge ambiguity of the quotient-type charge and additional kernel-type charges of the subdivided band groups. For $d=1$, the group $\pi_1[\mathfrak{X}_P]$ can be non-abelian and the image of $f_1$ need not be a normal subgroup, so that \eq{mgt:eq:refinement-coker} has no direct counterpart. The criterion \eqref{mgt:eq:lift-criterion} and the coset structure \eqref{mgt:eq:lift-coset}, written multiplicatively, nevertheless hold; a proof for all $d$ is given in Appendix~\ref{sec.appendix_snake}.

\subsection{Band addition and stabilization}
\label{mgt:sec:stabilization}

Subdivision keeps the total number of bands fixed. Adding trivial bands is a different operation: one must specify the band groups to which the bands are added and the gaps that are retained. An inclusion of pairs $(G,H_P)\hookrightarrow(\widehat G,\widehat H_{\widehat P})$, where $\widehat P$ is the partition of the enlarged system, then induces a stabilization map
\begin{equation}
 \sigma_d:\pi_d[G/H_P]\longrightarrow
 \pi_d[\widehat G/\widehat H_{\widehat P}].
 \label{mgt:eq:stabilization-map}
\end{equation}
Adding bands to both the occupied and the unoccupied bands, to only one of them, or to neither gives the different notions of topological equivalence underlying the stable, fragile, and delicate classifications, respectively~\cite{PhysRevB.108.155137}. The kernel of $\sigma_d$ consists of the distinctions erased by the addition, and its image consists of the classes inherited by the larger system. For example, the stabilization of an Euler number, $e\mapsto e\bmod2$, preserves odd classes but identifies integer classes differing~by~two.

The homotopy groups of the classical groups become independent of the rank beyond the thresholds listed in Table~\ref{tab:threshold} of Appendix~\ref{sec.stable}. A sufficient condition for $\sigma_d$ to be an isomorphism is that the induced maps on the four groups $\pi_d[H_P]$, $\pi_d[G]$, $\pi_{d-1}[H_P]$, and $\pi_{d-1}[G]$ are isomorphisms onto their enlarged counterparts; this follows from the five lemma~\cite[p.~129]{hatcherAG} applied to the ladder of the two long exact sequences. The same diagram chase applies to non-abelian groups, so that the statement includes $d=1$. The results in Sec.~\ref{sec.results} do not rely on this condition; they are stated for every number~of~bands.

\section{Results for the ten symmetry classes}
\label{sec.results}
\label{mgt:sec:results}

\subsection{General strategy}
\label{sec.res_invariants}
The topological invariant that characterizes a multigap system with AZ+$\mathcal{I}$ symmetry is the homotopy group $\pi_d[\mathfrak{X}]$ of the relevant classifying space $\mathfrak{X}$. As we established in Eqs.~\eqref{eq.split} and~\eqref{eq.bij} [reproduced below as Eqs.~(\ref{eq.recall_formula})], the computation of $\pi_d[\mathfrak{X}]$ boils down to determining $\coker i_d$ and $\ker i_{d-1}$. Namely,
\begin{subequations}\label{eq.recall_formula}
\begin{align}
	\pi_d[\mathfrak{X}] &\simeq \coker i_d \times \ker i_{d-1},
\\
	\left| \pi_1[\mathfrak{X}] \right| &= \left| \coker i_{1} \times \ker i_{0} \right|.
\end{align}
\end{subequations}
Therefore, a table of homomorphisms $i_n: \pi_n[H] \to \pi_n[G]$ is a prerequisite for the computation of multigap topological indices.
Relevant results gathered from the literature (see Ref.~\cite{Bott1959} for the stable regime, Ref.~\cite{Lundell1992} and the references therein for the unstable regime, and Ref.~\cite{bestiary} for the inclusion homomorphisms)
are listed in Tables~\ref{table.invariants} and~\ref{tab:inclusion-maps}. Table~\ref{tab:inclusion-maps} is extracted from the complete network of inclusions displayed in Figs.~\ref{fig:D1} and~\ref{fig:D2} of Appendix~\ref{sec.appendix_inc}.
The data in the Appendix specify homomorphisms of the form
\begin{align}
    i_n: \pi_n[H_{N}] &\to \pi_n[H_{N+1}],
\n
    j_n: \pi_n[H_{N}] &\to \pi_n[G_{N}],
\n
    k_n: \pi_n[H_{N}] &\to \pi_n[G_{2N}],
\n
    H, G \in \{& \mathrm{U, O, Sp} \}.
\nonumber
\end{align}
From these special cases, all the necessary results can be inferred in the following way.

First, if one needs $i_n: \pi_n[H_{N}]\to \pi_n[G_{N+k}] \quad (k>1)$, one takes the composition of consecutive arrows in either of the two ways in the following diagram (both yield identical result):
\begin{subequations}\label{eq.hom_N_to_M}
\begin{gather}
\mbox{\begin{tikzcd}[ampersand replacement=\&, row sep=small, column sep=small]
	\pi_n[H_{N}] \ar[r,"i_n"] \&
	\pi_n[H_{N+1}] \ar[r,"i_n"] \&
	\cdots \ar[r,"i_n"] \&
	\pi_n[H_{N+k}] \ar[d,"j_n"]
\\
	\&\&\&
	\pi_n[G_{N+k}]
\end{tikzcd}}
\\
\mbox{\begin{tikzcd}[ampersand replacement=\&, row sep=small, column sep=small]
	\pi_n[H_{N}] \ar[d,"j_n"]
\\
	\pi_n[G_{N}] \ar[r,"i_n"] \&
	\pi_n[G_{N+1}] \ar[r,"i_n"] \&
	\cdots \ar[r,"i_n"] \&
	\pi_n[G_{N+k}]
\end{tikzcd}}
\end{gather}
\end{subequations}
Second, to deal with a multi-component group $H=H_{N_1}\times\cdots\times H_{N_K}$, take the component homomorphisms $i_n^{(a)}: \pi_n[H_{N_a}]\to \pi_n[G_{M}]$ as before and define
\begin{gather}
    i_n: \pi_n[H] = \pi_n[H_{N_1}]\times\cdots\times \pi_n[H_{N_K}] \to \pi_n[G_{M}]
\n
	i_n(x_1,\dots,x_K) = \sum_{a=1}^{K} i_n^{(a)}(x_a).
\label{mgt:eq:block-sum}
\end{gather}
Finally, there are the cases where the group $G=G_{N}\times G_{N}$ has two identical components. For all such cases, we form the homomorphism
\begin{align}
    i_n: \pi_n[H] &\to \pi_n[G_N]
\n
    &\xrightarrow{\Delta} \pi_n[G_N]\times \pi_n[G_N] = \pi_n[G]
\end{align}
where the diagonal homomorphism $\Delta$ is given by
\begin{align}
    \Delta: G_N &\to G_N\times G_N
\n
    x &\mapsto (x,x).
\end{align}
For the three classes with a doubled $G$, an independent check is provided by the homeomorphism
\begin{equation}
 \frac{G_N\times G_N}{H}\simeq G_N\times\frac{G_N}{H},
 \qquad [(A,B)]\mapsto(AB^{-1},BH),
 \label{mgt:eq:product-homeomorphism}
\end{equation}
where, on the left-hand side, $H$ acts from the right through the diagonal embedding, $(A,B)\cdot h=(Ah,Bh)$.
Here $A$ and $B$ are the matrices of \eq{eqn:AIII-class-state-decomp}, and we call the first factor $AB^{-1}\in G_N$ the relative frame; up to a sign it is the off-diagonal block of the flattened single-gap Hamiltonian, so that its homotopy class is the invariant of the single-gap system.
It commutes with the gap-forgetting maps, which act as the identity on the first factor. Consequently, for $K\geq2$, $\pi_d[\mathfrak{X}]\simeq\pi_d[G_N]\times\pi_d[G_N/H]$, where the second factor is the classifying space of class A, AI, or AII with the same partition, which reproduces the results for classes AIII, BDI, and CII derived below from those for A, AI, and AII, including all exceptions at small $N$. For $K=1$ the second factor is a point, and $\pi_d[\mathfrak{X}]\simeq\pi_d[G_N]$.

For fixed spatial dimension $d$, the homotopy groups $\pi_d[H_N]$ of a Lie group $H_N = \mathrm{U}(N), \mathrm{O}(N), \mathrm{Sp}(N)$ stabilize as $N\to\infty$ in the sense that the inclusion homomorphism
\begin{gather}
    i_d: \pi_d[H_N] \to \pi_d[H_{N+1}]
\end{gather}
is an identity as soon as $N$ reaches some threshold value $c(H,d)$ that depends on the Lie group type $H$ and dimension $d$; see Appendix~\ref{sec.stable}.
As a result, there are only finitely many types of topological invariants as long as we restrict the spatial dimensions to be in the range $1\leq d\leq 4$, as these invariants are built from the homotopy groups of the Lie groups $H_n$: a quotient-type invariant is an element of some $\pi_d[H_N]$ modulo the image of $\pi_d[H_{n_1}\times\cdots\times H_{n_K}]$, and a kernel-type invariant is an element of $\pi_{d-1}[H_{n_1}\times\cdots\times H_{n_K}]$ that is mapped to zero in $\pi_{d-1}[H_N]$, where $N = n_1 + \cdots + n_K$. We tabulate these invariants in Table~\ref{table.invariants}.

We now turn to the main results of this work.

\begin{table*}[t]
\begin{tabular}{l|w{c}{3.5cm}w{c}{3.5cm}w{c}{3.5cm}w{c}{3.5cm}}
\hline\hline
\backslashbox{$H_N$}{$d$}
& 0 & 1 & 3 & 4
\\ \hline
\multirow{3}{*}{$\mathrm{U}(1)$} &
\multirow{3}{*}{$0$} &
$\mathbb{Z}$ &
\multirow{3}{*}{$0$} &
\multirow{3}{*}{$0$}
\\
&
&
1D winding &
&
\\
&
&
(1st Chern) &
&
\\ \hline
\multirow{3}{*}{$\mathrm{U}(2)$} &
\multirow{3}{*}{$-/\;/-$} &
\multirow{3}{*}{$-/\;/-$} &
$\mathbb{Z}$ &
$\mathbb{Z}_2$
\\
&
&
&
3D winding &
Freudenthal \\
&
&
&
(2nd Chern) &
\\ \hline
\multirow{3}{*}{$\mathrm{U}(N \geq 3)$} &
\multirow{3}{*}{$-/\;/-$} &
\multirow{3}{*}{$-/\;/-$} &
\multirow{3}{*}{$-/\;/-$} &
\multirow{3}{*}{$0$}
\\
&
&
&
&
\\
&
&
&
&
\\ \hline \hline
\multirow{3}{*}{$\mathrm{O}(1)$} &
$\mathbb{Z}_2$ &
\multirow{3}{*}{$0$} &
\multirow{3}{*}{$0$} &
\multirow{3}{*}{$0$}
\\
&
Orientation &
&
&
\\
&
(Berry phase $\{0,\pi\}$)
&
&
\\ \hline
\multirow{3}{*}{$\mathrm{O}(2)$} &
\multirow{3}{*}{$-/\;/-$} &
$\mathbb{Z}$ &
\multirow{3}{*}{$-/\;/-$} &
\multirow{3}{*}{$-/\;/-$}
\\
&
&
1D winding &
&
\\
&
&
(Euler) &
&
\\ \hline
\multirow{3}{*}{$\mathrm{O}(3)$} &
\multirow{3}{*}{$-/\;/-$} &
$\mathbb{Z}_2$ &
$\mathbb{Z}$ &
$\mathbb{Z}_2$ \\
&
&
spin obstruction &
3D winding &
Freudenthal \\
&
&
(2nd Stiefel-Whitney) &
(Pontryagin) &
\\ \hline
\multirow{3}{*}{$\mathrm{O}(4)$} &
\multirow{3}{*}{$-/\;/-$} &
\multirow{3}{*}{$-/\;/-$} &
$\mathbb{Z}\times \mathbb{Z}$ &
$\mathbb{Z}_2 \times \mathbb{Z}_2$ \\
&
&
&
$2\times$ 3D winding &
$2\times$ Freudenthal \\
&
&
&
($2\times$ Pontryagin) &
\\ \hline
\multirow{3}{*}{$\mathrm{O}(5)$} &
\multirow{3}{*}{$-/\;/-$} &
\multirow{3}{*}{$-/\;/-$} &
$\mathbb{Z}$ &
$\mathbb{Z}_2$ \\
&
&
&
3D winding &
relative Freudenthal \\
&
&
&
(Pontryagin) &
\\ \hline
\multirow{3}{*}{$\mathrm{O}(N \geq 6)$} &
\multirow{3}{*}{$-/\;/-$} &
\multirow{3}{*}{$-/\;/-$} &
\multirow{3}{*}{$-/\;/-$} &
\multirow{3}{*}{$0$} \\
&
&
&
&
\\
&
&
&
&
\\ \hline \hline
\multirow{3}{*}{$\mathrm{Sp}(1)$} &
\multirow{3}{*}{$0$} &
\multirow{3}{*}{$0$} &
$\mathbb{Z}$ &
$\mathbb{Z}_2$ \\&
&
&
3D winding &
Freudenthal \\
&
&
&
(Pontryagin) &
(cf.\ Witten anomaly)
\\ \hline
\multirow{3}{*}{$\mathrm{Sp}(N\geq2)$} &
\multirow{3}{*}{$-/\;/-$} &
\multirow{3}{*}{$-/\;/-$} &
\multirow{3}{*}{$-/\;/-$} &
$\mathbb{Z}_2$ \\
&
&
&
&
Freudenthal lift \\
&
&
&
&
(cf.\ Witten anomaly)
\\ \hline \hline
\end{tabular}
\caption{
Homotopy groups $\pi_d[H_N]$ of the classical Lie groups and the band invariants to which they correspond. Certain homotopy groups have multiple interpretations, depending on whether they are realized as a kernel- or quotient-type invariant. For example, elements of $\pi_1[\mathrm{U}(1)]$ can be manifested either as the quotient-type winding number in 1D band systems, or as the kernel-type first Chern number in 2D band systems.
An entry `$-/\;/-$' means that the group and its interpretation coincide with those of the row above; such invariants are stable, in the sense that they persist even when the size $N$ of the group $H_N = \mathrm{U}(N), \mathrm{O}(N)$, or $\mathrm{Sp}(N)$ is enlarged by embedding the group $H_N$ in a larger group $H_{N+k}$ by the homomorphism described in \eq{eq.hom_N_to_M}. The other entries need not be stable; for instance, the $\bb{Z}_2$ of $\pi_4[\mathrm{U}(2)]$ and of $\pi_4[\mathrm{O}(5)]$ disappear for larger $N$.
The 3D winding number in the real case, $H_N=\mathrm{O}(N)$, has an alternative interpretation as the Pontryagin index~\cite{PhysRevB.109.165125}. Mathematically, it is related to the first fractional Pontryagin class $\frac{1}{2}p_1$, which equals the winding number for $N\geq5$ and twice the winding number for $N=3$; see the discussions below \eq{eq.AI_4D_series}.
By `Freudenthal' we mean the invariant~\cite{Freudenthal:1938} valued in $\pi_4[\bb{S}^{3}]\simeq\pi_4[\bb{S}^{2}]\simeq\bb{Z}_{2}$, where the first group is obtained by applying the Freudenthal suspension theorem to the Hopf invariant $\pi_3[\bb{S}^{2}]\simeq \bb{Z}$~\cite{Hopf:1931}.
By the `relative Freudenthal' invariant in $\pi_4[\mathrm{O}(5)]$, we mean the difference between two Freudenthal invariants in $\pi_4[\mathrm{O}(4)]$ induced to $\mathrm{O}(5)$.
Finally, by the `Freudenthal lift' we mean the image of the isomorphism $\iota_{*}: \pi_4[\mathrm{Sp}(1)] \to \pi_4[\mathrm{Sp}(N)]$ induced by the inclusion of $\iota : \mathrm{Sp}(1)\hookrightarrow \mathrm{Sp}(N)$. The group $\mathrm{Sp}(N)$ is not a sphere, but the Freudenthal invariant stably survives this construction.
}
\label{table.invariants}
\end{table*}

\begin{table*}[t]
{%
\small
\renewcommand{\arraystretch}{1.12}
\begin{minipage}[t]{0.485\textwidth}
\centering
\begin{tabular}[t]{@{}r@{\hspace{0.8em}}l@{\hspace{0.8em}}c@{\hspace{0.8em}}l@{}}
\hline\hline
 & Inclusion & $d$ & Induced homomorphism\\
\hline
\multicolumn{4}{@{}l@{}}{\emph{Orthogonal groups of consecutive size (classes AI and BDI)}}\\
1 & $\mathrm{O}(2)\to\mathrm{O}(3)$ & 1 & $\bb{Z}\to\bb{Z}_2$, $z\mapsto z \bmod 2$\\
2 & $\mathrm{O}(3)\to\mathrm{O}(4)$ & 3 & $\bb{Z}\to\bb{Z}^2$, $x\mapsto(x,x)$\\
3 & $\mathrm{O}(4)\to\mathrm{O}(5)$ & 3 & $\bb{Z}^2\to\bb{Z}$, $(a,b)\mapsto a+b$\\
4 & $\mathrm{O}(3)\to\mathrm{O}(4)$ & 4 & $\bb{Z}_2\to\bb{Z}_2^2$, $\eta\mapsto(\eta,\eta)$\\
5 & $\mathrm{O}(4)\to\mathrm{O}(5)$ & 4 & $\bb{Z}_2^2\to\bb{Z}_2$, $(\eta,\zeta)\mapsto\eta+\zeta$\\
\addlinespace[3pt]
\multicolumn{4}{@{}l@{}}{\emph{Complexification $\mathrm{O}(n)\to\mathrm{U}(N)$ (class CI)}}\\
6 & $\mathrm{O}(n)\to\mathrm{U}(N),\ n\geq2$ & 1 & zero map\\
7 & $\mathrm{O}(3)\to\mathrm{U}(N)$ & 3 & $\bb{Z}\to\bb{Z}$, $x\mapsto4x$\\
8 & $\mathrm{O}(4)\to\mathrm{U}(N)$ & 3 & $\bb{Z}^2\to\bb{Z}$, $(a,b)\mapsto2(a+b)$\\
9 & $\mathrm{O}(n)\to\mathrm{U}(N),\ n\geq5$ & 3 & $\bb{Z}\to\bb{Z}$, $x\mapsto2x$\\
10 & $\mathrm{O}(n)\to\mathrm{U}(N)$ & 4 & zero map\\
\hline\hline
\end{tabular}
\end{minipage}\hfill
\begin{minipage}[t]{0.485\textwidth}
\centering
\begin{tabular}[t]{@{}r@{\hspace{0.8em}}l@{\hspace{0.8em}}c@{\hspace{0.8em}}l@{}}
\hline\hline
 & Inclusion & $d$ & Induced homomorphism\\
\hline
\multicolumn{4}{@{}l@{}}{\emph{Realification $\mathrm{U}(n)\to\mathrm{O}(2N)$ (class D)}}\\
11 & $\mathrm{U}(1)\to\mathrm{O}(2)$ & 1 & $\bb{Z}\to\bb{Z}$, $z\mapsto z$\\
12 & $\mathrm{U}(n)\to\mathrm{O}(2N),\ N\geq2$ & 1 & $\bb{Z}\to\bb{Z}_2$, $z\mapsto z \bmod 2$\\
13 & $\mathrm{U}(2)\to\mathrm{O}(4)$ & 3 & $\bb{Z}\to\bb{Z}^2$, $x\mapsto(x,0)$\\
14 & $\mathrm{U}(n)\to\mathrm{O}(2N),\ n\geq2,\ N\geq3$ & 3 & $\bb{Z}\to\bb{Z}$, $x\mapsto x$\\
15 & $\mathrm{U}(2)\to\mathrm{O}(4)$ & 4 & $\bb{Z}_2\to\bb{Z}_2^2$, $\eta\mapsto(\eta,0)$\\
\addlinespace[3pt]
\multicolumn{4}{@{}l@{}}{\emph{$\mathrm{U}(n)\to\mathrm{Sp}(N)$, $U\mapsto\mathrm{diag}(U,U^{*})$ (class C)}}\\
16 & $\mathrm{U}(n)\to\mathrm{Sp}(N),\ n\geq2$ & 3 & $\bb{Z}\to\bb{Z}$, $x\mapsto2x$\\
17 & $\mathrm{U}(2)\to\mathrm{Sp}(N)$ & 4 & zero map\\
\addlinespace[3pt]
\multicolumn{4}{@{}l@{}}{\emph{$\mathrm{Sp}(n)\to\mathrm{U}(2N)$ (class DIII)}}\\
18 & $\mathrm{Sp}(n)\to\mathrm{U}(2N)$ & 3 & $\bb{Z}\to\bb{Z}$, $x\mapsto x$\\
19 & $\mathrm{Sp}(1)\to\mathrm{U}(2)$ & 4 & $\bb{Z}_2\to\bb{Z}_2$, $\eta\mapsto\eta$\\
\hline\hline
\end{tabular}
\end{minipage}
\caption{Homomorphisms induced by inclusions of Lie groups, as used in Sec.~\ref{sec.results}. Rows 1--5: orthogonal groups of consecutive size. All other inclusions $\mathrm{O}(n)\to\mathrm{O}(n+1)$, and all inclusions $\mathrm{U}(n)\to\mathrm{U}(n+1)$ and $\mathrm{Sp}(n)\to\mathrm{Sp}(n+1)$, induce the identity whenever both homotopy groups in Table~\ref{table.invariants} are nontrivial. Rows 6--19: inclusion of one factor of $H$ into $G$ for the classes in which $H$ and $G$ belong to different families; $N$ is large enough for the factor to fit into $G$. The generators are chosen such that no coefficient is negative, and the two generators of $\pi_3[\mathrm{O}(4)]$ and of $\pi_4[\mathrm{O}(4)]$ are fixed by rows 2--5. The complete network of inclusions is displayed in Figs.~\ref{fig:D1} and~\ref{fig:D2}.
}
\label{tab:inclusion-maps}
}%
\end{table*}

\subsection{One to four dimensions: Class A}
\label{sec.res_compute_A}

Stable single-gap invariants known in class A are the first Chern number in 2D and the second Chern number in 4D,
\begin{gather}
	c_i \in \pi_{2i}[\mathfrak{X}_{\mathrm{A}}] \quad (i=1, 2),
\label{eq.known_A}
\end{gather}
where the classifying space is $\mathfrak{X}_{\mathrm{A}} = \mathrm{U}(n_1 + n_2)/\mathrm{U}(n_1)\times \mathrm{U}(n_2)$. For the purpose of our present analysis, the classifying space is augmented to
\begin{gather}
    \mathfrak{X}_{\mathrm{A}} = \frac{G_{\mathrm{A}}}{H_{\mathrm{A}}} = \frac{\mathrm{U}(n_1+\cdots+n_{K})}{\mathrm{U}(n_1) \times \cdots \times \mathrm{U}(n_{K})}.
\end{gather}
We discuss below how the generalized setting of delicate and multigap band systems allows for a broader range of topological invariants.

\subsubsection*{Class A, dimension \texorpdfstring{$d=1$}{d=1} (trivial)
}

Plugging in the values of $\pi_d[H_{\mathrm{A}}]$ and $\pi_d[G_{\mathrm{A}}]$, the exact sequence in \eq{cd.LES_master3} becomes
\begin{gather}
\label{cd.LES_A}
\mbox{\begin{tikzcd}[ampersand replacement=\&]
    \bb{Z}_{2}^{b_4} \rar["i_4"] \&
    \bb{Z}_{2}^{d_4} \rar["p_4"]
    \dar[ phantom, ""{coordinate, name=Z4}] \&
    \pi_{4}[\mathfrak{X}_{\mathrm{A}}] \ar[dll,"\delta_4" near start, rounded corners, to path={ -- ([xshift=3ex]\tikztostart.east)
    |- (Z4) [near end]\tikztonodes
    -| ([xshift=-3ex]\tikztotarget.west)
    -- (\tikztotarget)}] \\
    \bb{Z}^{a_3} \rar["i_3"] \&
    \bb{Z} \rar["p_3"] \dar[ phantom, ""{coordinate, name=Z3}] \& \pi_{3}[\mathfrak{X}_{\mathrm{A}}] \ar[dll,"\delta_3" near start, rounded corners, to path={ -- ([xshift=3ex]\tikztostart.east)
    |- (Z3) [near end]\tikztonodes
    -| ([xshift=-3ex]\tikztotarget.west)
    -- (\tikztotarget)}] \\
    0 \rar["i_2"] \&
    0 \rar["p_2"] \dar[ phantom, ""{coordinate, name=Z2}]
    \& \pi_2[\mathfrak{X}_{\mathrm{A}}] \ar[dll,"\delta_2" near start, rounded corners, to path={ -- ([xshift=3ex]\tikztostart.east)
    |- (Z2) [near end]\tikztonodes
    -| ([xshift=-3ex]\tikztotarget.west)
    -- (\tikztotarget)}] \\
    \bb{Z}^{a_1} \rar["i_1"] \&
    \bb{Z} \rar["p_1"] \dar[ phantom, ""{coordinate, name=Z1}]
    \& \pi_1[\mathfrak{X}_{\mathrm{A}}] \ar[dll,"\delta_1" near start, rounded corners, to path={ -- ([xshift=3ex]\tikztostart.east)
    |- (Z1) [near end]\tikztonodes
    -| ([xshift=-3ex]\tikztotarget.west)
    -- (\tikztotarget)}] \\
    0 \rar \&
    0 \rar \& 0
\end{tikzcd}}
\end{gather}
where $a_1, a_3, b_4, d_4$ are integers that depend on the details of the band structure. According to the data in Table~\ref{table.invariants},
\begin{equation}
    \label{eq.abcd_A}
\begin{aligned}
    a_1 &= K, \quad a_3 = K-r_1, \quad b_4 = r_2,
\\
    d_4 &=
    \begin{cases}
        1 & (N=2) \\
        0 & (\ow).
    \end{cases}
\end{aligned}
\end{equation}

The part of \eq{cd.LES_A} near $\pi_1[\cl{A}]$ takes the form of the quotient-type diagram in \eq{cd.quot_type}. Furthermore,
$i_1$ is the summation function
\begin{gather}
    i_1: \bb{Z}^{K} \to \bb{Z} \n
    (z_1, \dots, z_K) \mapsto \sum_{i=1}^{K} z_i,
\end{gather}
see Appendix~\ref{sec.appendix_inc}. Since this map is surjective, we have
\begin{gather}
    \pi_1[\cl{A}] = 0.
\label{eq.res_A_1D}
\end{gather}

\subsubsection*{Class A, dimension \texorpdfstring{$d=2$}{d=2} (kernel)}
The second homotopy group $\pi_2[\cl{A}]$ lies inside a kernel-type diagram captured by \eq{cd.ker_type}; therefore,
\begin{gather}
    \pi_2[\cl{A}] = \ker i_1 \simeq \bb{Z}^{K-1}.
\label{eq.res_A2D}
\end{gather}
When there is only one gap ($K=2$), we have the first Chern number $c_1\in \pi_2[\cl{A}] = \bb{Z}$. More copies of the first Chern number appear as additional gaps are introduced: each new gap adds one, and a full subdivision series ends with $\bb{Z}^{N-1}$. A representative subdivision series is
\begin{equation}
\begin{aligned}
&\begin{array}{@{}c@{\;}c@{\;}c@{\;}c@{\;}c@{\;}c@{\;}c@{\;}@{}}
 (4,2)&\rightsquigarrow&(2,2,2)&\rightsquigarrow&(2,1,1,2)&\rightsquigarrow&(1^{6})\\
 \bb{Z}&&\bb{Z}^{2}&&\bb{Z}^{3}&&\bb{Z}^{5}
\end{array}
\end{aligned}
\label{eq.A_2D_s}
\end{equation}
where the band systems are specified by their partitions, a wavy arrow denotes a subdivision, and $(1^N)$ stands for $N$ single bands, $(1,1,\dots,1)$. This series is listed in Table~\ref{table.summary}. Since $\pi_1[\mathrm{U}(n)]=\bb{Z}$ for every $n\geq1$, the result does not depend on the numbers of bands in the band groups.

Each of the $K$ integers constrained in \eq{eq.res_A2D} is the first Chern number of a band group, and their sum vanishes because the total Bloch band is trivial. Forgetting a gap adds the Chern numbers of the two merged band groups. For example,
\begin{equation}
\begin{array}{ccc}
 (2,1)&\rightsquigarrow&(1,1,1)\\
 (c_1+c_2,c_3)&\longleftarrow&(c_1,c_2,c_3),
\end{array}
\label{mgt:eq:A2-map}
\end{equation}
with $c_1+c_2+c_3=0$.
The Chern number of the two-band group of $(2,1)$ can be distributed arbitrarily between the two new band groups, so this map is surjective; its kernel, i.e., the distinction that exists only while the new gap is open, consists of the charges $(t,-t,0)$ with $t\in\bb{Z}$.

\subsubsection*{Class A, dimension \texorpdfstring{$d=3$}{d=3} (quotient)}
By the general discussions in Sec.~\ref{sec.quotient}, 3D phases fall into the quotient type.
Unlike $i_1$, the map $i_3$ is not necessarily surjective; specifically, it is not surjective if every band group contains only one band: $r_1=K, \, r_{a\geq 2}=0$. It is easy to see that $\coker i_3 = \bb{Z}$ if and only if $a_3 = K-r_1 = 0$. Therefore,
\begin{gather}
    \pi_3 [\mathfrak{X}_{\mathrm{A}}] \simeq
    \begin{cases}
        \bb{Z} & (r_1=K) \\
        0 & (\text{otherwise}).
    \end{cases}
\label{eq.res_A_3D}
\end{gather}
The representative subdivision series are
\begin{equation}
\begin{aligned}
&\begin{array}{@{}c@{\;}@{}}
 (1,1)\\
 \bb{Z}
\end{array}\\[5pt]
&\begin{array}{@{}c@{\;}c@{\;}c@{\;}c@{\;}c@{\;}c@{\;}c@{\;}@{}}
 (4,2)&\rightsquigarrow&(2,2,2)&\rightsquigarrow&(2,1,1,2)&\rightsquigarrow&(1^{6})\\
 0&&0&&0&&\bb{Z}
\end{array}
\end{aligned}
\label{eq.A_3D_s}
\end{equation}
If one starts with a two-band system $(N=K=r_1=2)$, no subdivision is possible, hence the single-term subdivision series $``\bb{Z}"$, which corresponds to the Hopf insulator~\cite{moore2008hopf, hopf_surface}.
If one begins with an arbitrary number of bands, whose homotopy group is $0$, and inserts gaps between the bands repeatedly, every band will eventually be detached from the other $(r_1=K=N)$ and a $\bb{Z}$-valued invariant will arise. This scenario corresponds to the second series in \eq{eq.A_3D_s}, which is listed in Table~\ref{table.summary}.
The resulting $\bb{Z}$ phase, whose topological invariant is the 3D winding number in Table~\ref{table.invariants}, has been named the $N$-band Hopf insulator~\cite{N-band_hopf}.
For $N>2$, the integer invariant of the fully separated system is the 3D winding number of the full eigenvector matrix $U(\bk)\in\mathrm{U}(N)$; any band group with two or more bands can absorb this winding by a gauge transformation within the group, which is why the charge appears only at the last step.

\subsubsection*{Class A, dimension \texorpdfstring{$d=4$}{d=4} (mixed)}
Plugging \eq{eq.abcd_A} into the diagram in \eq{cd.LES_A}, we see that the cokernel part [see \eq{eq.mixed_SES}] of $\pi_4[\mathfrak{X}_{\mathrm{A}}]$ is
\begin{gather}
    \coker i_4 \simeq
    \begin{cases}
        \bb{Z}_{2} & (N=2)\\
        0 & (\ow).
    \end{cases}
\label{eq.A_quot_4D}
\end{gather}
On the other hand, the kernel part is
\begin{subequations}
	\label{eq.A_4D_ker}
\begin{align}
	\ker i_3 &\simeq
	\begin{cases}
		0 & (r_1=K) \\
		\bb{Z}^{m} & (\ow),
	\end{cases} \\
	m &= K-r_1-1 \geq 0 \quad(r_1<K).
\end{align}
\end{subequations}
Taking the direct sum of the two parts, we find
\begin{subequations}\label{eq.res_A_4D}
\begin{align}
	\pi_4[\mathfrak{X}_{\mathrm{A}}] &\simeq
	\begin{cases}
		\bb{Z}_{2} & (N=2) \\
		0 & (N \geq 3, r_1=K) \\
		\bb{Z}^{m} & (\text{otherwise}),
	\end{cases}
\label{eq.res_A_4D_a}
	\\
	m &= K-r_1-1 \geq 0 \quad(r_1<K).
\end{align}
\end{subequations}
Mathematically, each $\bb{Z}$ contribution to $\pi_4[\mathfrak{X}_{\mathrm{A}}]$ corresponds to a second Chern number carried by a group of two or more bands, while the $\bb{Z}_2 = \pi_4[\bb{S}^3]$ result for two-band models corresponds to the Freudenthal invariant.

To construct the subdivision series, we compute the topological charge of a single-gap system which is supposed to be the first term of a series:
\begin{gather}
    \underset{\text{single gap}}{\pi_4[\cl{A}]} =
    \begin{cases}
        \bb{Z}_{2} & (n_1=n_2=1) \\
        \bb{Z} & (n_1\geq2, n_2\geq2) \\
        0 & (\ow).
    \end{cases}
  \label{pi4_A_single}
\end{gather}
The cases are divided by whether the size of the occupied/unoccupied band group is 1 or larger, since $c(\mathrm{U},3)=2$.
Representative subdivision series are
\begin{equation}
\begin{aligned}
&\begin{array}{@{}c@{\;}@{}}
 (1,1)\\
 \bb{Z}_{2}
\end{array}\\[5pt]
&\begin{array}{@{}c@{\;}c@{\;}c@{\;}c@{\;}c@{\;}c@{\;}c@{\;}@{}}
 (4,2)&\rightsquigarrow&(2,2,2)&\rightsquigarrow&(2,1,1,2)&\rightsquigarrow&(1^{6})\\
 \bb{Z}&&\bb{Z}^{2}&&\bb{Z}&&0
\end{array}
\end{aligned}
\label{eq.A_4D_series}
\end{equation}
the second of which is listed in Table~\ref{table.summary}. The kernel-type charges eventually disappear, because a single band carries no second Chern number.
The existence of the delicate $\bb{Z}_{2}$ invariant is due to Freudenthal's identification $\pi_4[\mathrm{U}(2)] \simeq \pi_4[\bb{S}^3]\simeq\bb{Z}_{2}$.

The disappearance of a charge has to be read with care. In the second series of \eq{eq.A_4D_series}, the gap-forgetting maps are
\begin{equation}
\begin{array}{ccccc}
 (2,2,2)&\rightsquigarrow&(2,1,1,2)&\rightsquigarrow&(1^{6})\\
 \bb{Z}^{2}&\xleftarrow{\ c\,\mapsto\,(c,0,-c)\ }&\bb{Z}&\xleftarrow{\ 0\ }&0,
\end{array}
\label{mgt:eq:A4-map}
\end{equation}
where the charges of $(2,2,2)$ are the second Chern numbers $(c_1,c_2,c_3)$ of the three band groups, with $c_1+c_2+c_3=0$. Neither map is surjective: a two-band group with a nonzero second Chern number cannot be subdivided into two single bands (Sec.~\ref{mgt:sec:refinement-exact}).
The shrinking of the homotopy group along the series therefore does not mean that a charge decays; it means that phases with such a charge cannot be subdivided.

\subsection{One to four dimensions: Class AI}
\label{sec.res_compute_AI}
We begin again with reviewing the known single-gap stable invariants.
In class AI, these are the Stiefel-Whitney classes
\begin{gather}
    w_1\in \pi_1[\mathfrak{X}_{\mathrm{AI}}] = \bb{Z}_{2}
    \quad \textrm{and}\quad
	w_2\in \pi_2[\mathfrak{X}_{\mathrm{AI}}] = \bb{Z}_{2}
\end{gather}
where $\mathfrak{X}_{\mathrm{AI}} = \mathrm{O}(n_1 + n_2)/\mathrm{O}(n_1)\times \mathrm{O}(n_2)$.
In four dimensions there is in addition the integer $\frac{1}{2}p_1\in\pi_4[\mathfrak{X}_{\mathrm{AI}}]=\bb{Z}$, the first fractional Pontryagin number of the occupied bands, for $n_1,n_2\geq5$.
For the purpose of the present analysis, we augment the classifying space to
\begin{gather}
    \mathfrak{X}_{\mathrm{AI}} = \frac{G_{\mathrm{AI}}}{H_{\mathrm{AI}}} = \frac{\mathrm{O}(n_1+\cdots+n_{K})}{\mathrm{O}(n_1) \times \cdots \times \mathrm{O}(n_{K})}.
\end{gather}
We look up from Table~\ref{table.invariants} the sequence of homomorphisms
\begin{gather}
\label{cd.LES_AI}
\mbox{\begin{tikzcd}[ampersand replacement=\&]
    \bb{Z}_{2}^{b_4} \rar["i_4"] \&
    \bb{Z}_{2}^{d_4} \rar["p_4"]
    \dar[ phantom, ""{coordinate, name=Z4}] \&
    \pi_{4}[\mathfrak{X}_{\mathrm{AI}}] \ar[dll,"\delta_4" near start, rounded corners, to path={ -- ([xshift=3ex]\tikztostart.east)
    |- (Z4) [near end]\tikztonodes
    -| ([xshift=-3ex]\tikztotarget.west)
    -- (\tikztotarget)}] \\
    \bb{Z}^{a_3} \rar["i_3"] \&
    \bb{Z}^{c_3} \rar["p_3"] \dar[ phantom, ""{coordinate, name=Z3}] \& \pi_{3}[\mathfrak{X}_{\mathrm{AI}}] \ar[dll,"\delta_3" near start, rounded corners, to path={ -- ([xshift=3ex]\tikztostart.east)
    |- (Z3) [near end]\tikztonodes
    -| ([xshift=-3ex]\tikztotarget.west)
    -- (\tikztotarget)}] \\
    0 \rar["i_2"] \&
    0 \rar["p_2"] \dar[ phantom, ""{coordinate, name=Z2}]
    \& \pi_2[\mathfrak{X}_{\mathrm{AI}}] \ar[dll,"\delta_2" near start, rounded corners, to path={ -- ([xshift=3ex]\tikztostart.east)
    |- (Z2) [near end]\tikztonodes
    -| ([xshift=-2ex]\tikztotarget.west)
    -- (\tikztotarget)}] \\
    \bb{Z}^{a_1}\times \bb{Z}_{2}^{b_1} \rar["i_1"] \&
    \bb{Z}^{c_1}\times \bb{Z}_{2}^{d_1} \rar["p_1"] \dar[ phantom, ""{coordinate, name=Z1}]
    \& \pi_1[\mathfrak{X}_{\mathrm{AI}}] \ar[dll,"\delta_1" near start, rounded corners, to path={ -- ([xshift=3ex]\tikztostart.east)
    |- (Z1) [near end]\tikztonodes
    -| ([xshift=-3ex]\tikztotarget.west)
    -- (\tikztotarget)}] \\
    \bb{Z}_{2}^{K} \rar["i_0"] \&
    \bb{Z}_{2} \rar \& 0
\end{tikzcd}}
\end{gather}
with the unspecified coefficients given by
\begin{alignat}{2}
	a_1 &= r_2, &\quad b_1 &= K-r_1-r_2,
	\n
	c_1 &=
	\begin{cases}
		1 & (N=2) \\
		0 & (\ow),
	\end{cases} &\quad
	d_1 &=
	\begin{cases}
		0 & (N=2) \\
		1 & (\ow),
	\end{cases}
	\n
	a_3 &= K-r_1-r_2+r_4, &\quad
	b_4 &= r_3 + 2r_4 + r_5,
	\n
	c_3 &=
	\begin{cases}
		0 & (N=2) \\
		2 & (N=4) \\
		1 & (\text{otherwise}),
	\end{cases} &\quad
	d_4 &=
	\begin{cases}
		1 & (N=3, 5) \\
		2 & (N=4) \\
		0 & (\ow).
	\end{cases}
\label{eq.abcd_AI}
\end{alignat}
The relations listed in \eq{eq.abcd_AI} suggest that for 1D and 2D systems, it will
be useful to characterize $i_1$ by dividing the cases into $N=2$ and the rest. In the former case, $K=2$ and $n_1=n_2=1$ is enforced, so that
\begin{align}
    i_1: 0 &\to \bb{Z} \n
    0 &\mapsto 0.
\label{eq.i1_AI_1}
\end{align}
In contrast, for $N\geq 3$ we have
\begin{gather}
    i_1: \bb{Z}^{a_1} \times \bb{Z}_{2}^{b_1} \to \bb{Z}_{2} \n
    (\bm{z},\bm{\epsilon}) \mapsto \sum_{i=1}^{a_1} z_i + \sum_{i=1}^{b_1} \epsilon_i \mod 2,
\label{eq.i1_AI_2}
\end{gather}
where $\bm{z}\;(\bm{\epsilon})$ is a vector of integers $z_i$ (integers $\epsilon_i$ modulo 2).
The homomorphism $i_1$ in \eq{eq.i1_AI_2} is zero if $r_1 = K$; otherwise it is surjective.
\subsubsection*{Class AI, dimension \texorpdfstring{$d=1$}{d=1} (mixed)}
\label{sec:AI-1D}
By general discussions on mixed-type systems [see below \eq{cd.mixed_type}],
\begin{gather}
    |\pi_1[\cl{AI}]| =
    \left|\coker i_1 \times \ker i_{0} \right|
\end{gather}
If $r_1=K$, then $i_1=0$ implies $\coker i_1 \simeq \bb{Z}\;(N=2)$ or $\bb{Z}_{2}\;(N\geq 3)$; in contrast, $r_1<K$ implies $\coker i_1 \simeq 0$.
On the other hand, $\ker i_0 \simeq \bb{Z}_{2}^{K-1}$. Hence,
\begin{subequations}\label{eq.res_AI_1D}
\begin{align}
    |\pi_1[\cl{AI}]| &=
    \begin{cases}
        |\bb{Z}\times\bb{Z}_{2}| & (N=2) \\
        |\bb{Z}_{2}^{m_1}| & (N\geq3, r_1=K)\\
        |\bb{Z}_{2}^{m_2}| & (\text{otherwise}),
    \end{cases}
    \\
    m_1 &= K, \quad m_2 = K-1.
\end{align}
\end{subequations}
In \eq{eq.res_AI_1D}, the third case holds at the group level; namely, $\pi_1[\cl{AI}]\simeq \bb{Z}_{2}^{K-1}$ by \eq{eq.SSES_iso} since $\coker i_1\simeq 0$ for this case. However, the group structure of the other two cases remains undetermined.
We will analyze their group structure in Sec.~\ref{sec:lifting-AI}, finding
\begin{gather}
    \pi_1[\cl{AI}]
    \simeq
    \begin{cases}
    \bb{Z} & (N=2)\\
    \mathrm{Q}_{N} & (N\geq3, r_1=K) \\
    \bb{Z}_{2}^{K-1} & (\text{otherwise}),
    \end{cases}
\label{eq.res_AI_1D_nonab}
\end{gather}
Here, $\mathrm{Q}_N$ is the generalized quaternion group, specified in the text around Eq.~(\ref{eqn:generalized-quaternion}). Further, each $\bb{Z}_2$ contribution corresponds to a quantized Berry phase (equivalently, the first Stiefel-Whitney class) of a band group, while the $\bb{Z}=\pi_1[\bb{S}^1]$ result for two-band models corresponds to a delicate-topological winding number specific to two-band models.
Explicitly, for $N\geq3$,
\begin{equation}
 \mathrm{Q}_N=\rho^{-1}(D_N)\subset\mathrm{Spin}(N),
 \label{mgt:eq:frame-group}
\end{equation}
where $\rho:\mathrm{Spin}(N)\to\mathrm{SO}(N)$ is the double cover and $D_N\subset\mathrm{SO}(N)$ is the group of diagonal matrices with entries $\pm1$ and unit determinant. It has $2^N$ elements, and $\mathrm{Q}_3$ is the quaternion group. For $N=2$ the classifying space is a circle, and the short exact sequence is $0\to\bb{Z}\xrightarrow{\times2}\bb{Z}\to\bb{Z}_2\to0$.

Representative subdivision series are
\begin{equation}
\begin{aligned}
&\begin{array}{@{}c@{\;}c@{\;}c@{\;}@{}}
 (2,1)&\rightsquigarrow&(1,1,1)\\
 \bb{Z}_{2}&&\mathrm{Q}_{3}
\end{array}\\[5pt]
&\begin{array}{@{}c@{\;}c@{\;}c@{\;}c@{\;}c@{\;}c@{\;}c@{\;}@{}}
 (3,3)&\rightsquigarrow&(3,1,2)&\rightsquigarrow&(2,1,1,2)&\rightsquigarrow&(1^{6})\\
 \bb{Z}_{2}&&\bb{Z}_{2}^{2}&&\bb{Z}_{2}^{3}&&\mathrm{Q}_{6}
\end{array}
\end{aligned}
\label{eq.AI_1D_series}
\end{equation}
the second of which is listed in Table~\ref{table.summary}. Each new gap adds one $\bb{Z}_2$ as long as some band group contains two or more bands; the non-abelian group appears at the last step, when all bands are separated from each other.

For the subdivision $(2,1)\rightsquigarrow(1,1,1)$, the gap-forgetting map is a surjection $\mathrm{Q}_3\to\bb{Z}_2$, whose kernel is the cyclic subgroup of order four generated by the lift of a rotation in the plane of the two merged bands.
For three separated bands, the lifts of $\pi$ rotations in two different planes, e.g., those of bands 1,2 and of bands 2,3, anticommute, so the order of composition matters even though both orders give the same Berry phases of the individual bands.
This is the non-abelian composition underlying the braiding discussion in Sec.~\ref{sec:lifting-AI}~\cite{nonabelian_sc}.

\subsubsection*{Class AI, dimension \texorpdfstring{$d=2$}{d=2} (kernel)}
The kernel-type sequence leads to $\pi_2[\cl{AI}] \simeq \ker i_1$. Counting the number of generators of $\ker i_1$, we obtain
\begin{subequations}\label{eq.res_AI_2D}
\begin{gather}
    \pi_2[\cl{AI}] \simeq
    \begin{cases}
        0 & (N=2) \\
        0 & (N\geq3, r_1=K) \\
        \bb{Z}^{m_1} & (N\geq3, r_2\geq 1, r_{a\geq3}=0) \\
        \bb{Z}^{m_1}\times \bb{Z}_{2}^{m_2} & (\ow),
    \end{cases}
\label{eq.res_AI_2D_a}
    \\
    m_1 = r_2, \quad m_2 = K-(r_1+r_2)-1.
\end{gather}
\end{subequations}
Representative subdivision series are
\begin{equation}
\begin{aligned}
&\begin{array}{@{}c@{\;}c@{\;}c@{\;}c@{\;}c@{\;}@{}}
 (2,2)&\rightsquigarrow&(2,1,1)&\rightsquigarrow&(1^{4})\\
 \bb{Z}^{2}&&\bb{Z}&&0
\end{array}\\[5pt]
&\begin{array}{@{}c@{\;}c@{\;}c@{\;}c@{\;}c@{\;}c@{\;}c@{\;}@{}}
 (3,3)&\rightsquigarrow&(3,1,2)&\rightsquigarrow&(2,1,1,2)&\rightsquigarrow&(1^{6})\\
 \bb{Z}_{2}&&\bb{Z}&&\bb{Z}^{2}&&0
\end{array}
\end{aligned}
\label{eq.AI_2D_series}
\end{equation}
In the first series the charges are carried by two-band groups and disappear when the bands are fully separated. In the second series, which is listed in Table~\ref{table.summary}, the second Stiefel-Whitney class of the single-gap system $(3,3)$ is replaced by integer charges of two-band groups.

In terms of invariants, write an element of $\bb{Z}^{a_1}\times\bb{Z}_2^{b_1}$ as $(\bm{z},\bm{\epsilon})$ as in \eq{eq.i1_AI_2}: $z_i$ is the Euler number of a two-band group and $\epsilon_i$ is the second Stiefel-Whitney number of a group of three or more bands. The group in \eq{eq.res_AI_2D} is then
\begin{equation}
 \ker i_1=\Big\{(\bm{z},\bm{\epsilon}):\ \sum_{i=1}^{a_1}z_i+\sum_{i=1}^{b_1}\epsilon_i\equiv0 \ (\mathrm{mod}\ 2)\Big\},
 \label{mgt:eq:AI2-lattice}
\end{equation}
where the constraint expresses that the total real band is trivial. If no band group contains three or more bands, this is the lattice
\begin{equation}
 L_{r}=\Big\{(z_1,\ldots,z_{r})\in\bb{Z}^{r}:\ \sum_{i=1}^{r}z_i\in2\bb{Z}\Big\}, \qquad r=r_2,
 \label{mgt:eq:even-lattice}
\end{equation}
which is isomorphic to $\bb{Z}^{r}$ but is not all of $\bb{Z}^{r}$. With a single two-band group, as in $(2,1)$, the Euler number is even; with two two-band groups, $(z_1,z_2)=(1,1)$ is allowed, so the condition is not that each Euler number is even.

A second subdivision series of the single-gap system $(3,3)$ shows how these invariants are related by the gap-forgetting maps:
\begin{equation}
\begin{array}{ccccc}
 (3,3)&\rightsquigarrow&(2,1,3)&\rightsquigarrow&(1,1,1,3)\\
 \bb{Z}_2&\xleftarrow{\ z\,\mapsto\, z \bmod 2\ }&\bb{Z}&\xleftarrow{\ 0\ }&0.
\end{array}
\label{mgt:eq:AI2-series}
\end{equation}
In $(2,1,3)$ the three-band group has $w_2=z \bmod 2$, where $z$ is the Euler number of the two-band group, so a nontrivial $w_2$ of $(3,3)$ requires an odd Euler number after the first step. Subdividing the two-band group into two single bands requires the Euler number to vanish, not merely to be even: the Euler number obstructs the opening of a further gap (Sec.~\ref{mgt:sec:refinement-exact}).
By contrast, adding a trivial band to the two-band group, which changes $N$ (Sec.~\ref{mgt:sec:stabilization}), retains only the parity of its Euler number, as the second Stiefel-Whitney class of the resulting three-band group~\cite{PhysRevX.9.021013}.

\subsubsection*{Class AI, dimension \texorpdfstring{$d=3$}{d=3} (quotient)}
In 3D, the full system contributes a factor of $\bb{Z}$ to the homotopy group $\pi_3[G=\mathrm{O}(N)]$ if either $N=3$ or $N\geq 5$. Special care is needed for the four-band system, $N=4$, as $\pi_3[\mathrm{O}(4)] = \bb{Z}^2$. Finally, the third homotopy group vanishes in systems with $N=2$ bands.

Since the topology of a 3D band system is of the quotient type, the topological charges $\pi_3[\cl{AI}]=\coker i_3$ are what remains after we factor
out from $\pi_3[G=\mathrm{O}(N)]$ the gauge ambiguities arising from each band group.
We obtain
\begin{align}
    \pi_3 [\mathfrak{X}_{\mathrm{AI}}] & \simeq
\begin{cases}
    0 & (N = 2) \\
    \bb{Z} & (N=3) \\
    \bb{Z}^{2} & (N=4, r_3=0) \\
    \bb{Z} & (N=4, r_3=1) \\
    \bb{Z} & (N\geq 5, r_1+r_2=K) \\
    \bb{Z}_{2} & (N\geq 5, r_3\geq1, r_{a\geq4}=0) \\
    0 & (\text{otherwise}),
\end{cases}
    \label{eq.res_AI_3D}
\end{align}
Even for single-gap systems, the topological charge depends sensitively on the number of bands. Representative subdivision series are
\begin{equation}
\begin{aligned}
&\begin{array}{@{}c@{\;}c@{\;}c@{\;}c@{\;}c@{\;}@{}}
 (3,1)&\rightsquigarrow&(2,1,1)&\rightsquigarrow&(1^{4})\\
 \bb{Z}&&\bb{Z}^{2}&&\bb{Z}^{2}
\end{array}\\[5pt]
&\begin{array}{@{}c@{\;}c@{\;}c@{\;}c@{\;}c@{\;}c@{\;}c@{\;}@{}}
 (3,3)&\rightsquigarrow&(3,1,2)&\rightsquigarrow&(2,1,1,2)&\rightsquigarrow&(1^{6})\\
 \bb{Z}_{2}&&\bb{Z}_{2}&&\bb{Z}&&\bb{Z}
\end{array}
\end{aligned}
\label{eq.AI_3D_series}
\end{equation}
For $N=3$, the group $\bb{Z}$ is not changed by subdivision. For $N=4$, the two single-gap systems $(3,1)$ and $(2,2)$ are classified by $\bb{Z}$ and $\bb{Z}^2$, respectively, and both lead to $\bb{Z}^2$ upon subdivision.
For $N\geq5$, the charge is determined by the largest band group: it is $0$ if that group contains four or more bands, $\bb{Z}_2$ if it contains three bands, and $\bb{Z}$ otherwise. A subdivision series with $N\geq5$ thus proceeds from $0$ or $\bb{Z}_2$ to $\bb{Z}$, and a single-gap system with $N\geq7$ always starts from $0$. The second series in \eq{eq.AI_3D_series} is listed in Table~\ref{table.summary}.

For example, for $N=5$ the gap-forgetting maps are
\begin{equation}
\begin{array}{ccccc}
 (4,1)&\rightsquigarrow&(3,1,1)&\rightsquigarrow&(2,1,1,1)\\
 0&\longleftarrow&\bb{Z}_2&\xleftarrow{\ \bmod 2\ }&\bb{Z}.
\end{array}
\label{mgt:eq:AI3-series}
\end{equation}
In this dimension every charge of a system is the image of a charge of the subdivided system, but different charges of the subdivided system can become indistinguishable when a gap is forgotten.

The $\bb{Z}$ components in systems with $N=3$ bands are derived from the homotopy group $\pi_3[\mathrm{O}(3)]\simeq \pi_3[\bb{S}^{3}] \simeq \bb{Z}$. For three separated bands, the integer is known as the Pontryagin index~\cite{PhysRevB.109.165125}; for the partition $(2,1)$, whose classifying space is the real projective plane, it is also known as the Hopf invariant of three-band real Hopf insulators~\cite{jankowski2024hopfeuler}.
Systems with $N=4$ bands give rise to the four-band real Hopf invariants~\cite{RHI}, which are valued in $\pi_3[\mathrm{O}(4)]\simeq \pi_3[\bb{S}^{2} \times \bb{S}^{2}]\simeq \bb{Z}^{2}$. Finally, for systems with $N\geq 5$ bands, the invariant is again the Pontryagin index, which is valued in $\pi_3[\mathrm{O}(N)]$.

There is a delicate $\bb{Z}_{2}$ invariant that arises precisely when the system contains a band group of size $3$, no band group is larger, and the total band number is at least $5$.
This invariant measures the difference between the two Pontryagin indices in $\pi_3[\mathrm{O}(3)]$ and $\pi_3[\mathrm{O}(n)]$ with $n\geq 5$.
Geometrically, the homotopy group $\pi_3[\mathrm{O}(n)]$ classifies rank $n$ real vector bundles over the 4-sphere $\bb{S}^{4}$ via the clutching construction~\cite{atiyah2018k}. The inclusion map $\mathrm{O}(3)\hookrightarrow \mathrm{O}(n)$ induces a multiplication-by-two map on the third homotopy groups whenever $n\geq 5$:
\begin{equation}
\begin{aligned}
    i_3^{(3\rightarrow n)}: \quad
\begin{array}{rcl}
    \pi_3[\mathrm{O}(3)]=\bb{Z} &\to& \bb{Z}=\pi_3[\mathrm{O}(n)]
\\
    x &\mapsto& 2x,
\end{array}
\end{aligned}
    \label{eq.mult_by_2}
\end{equation}
which means that whenever a rank $n$ vector bundle $E_n$ over $\bb{S}^{4}$ can be decomposed into a rank 3 vector bundle $E_3$ and a trivial rank-$(n-3)$ bundle, its integer invariant in $\pi_3[\mathrm{O}(n)]$, the first fractional Pontryagin number $\frac{1}{2}p_1$ discussed below \eq{eq.AI_4D_series}, is two times the winding number of $E_3$ in $\pi_3[\mathrm{O}(3)]$, and hence even. Therefore, we expect that there is an invariant that distinguishes a decomposable (in the above sense) rank $n$ vector bundle $E_n$ from an indecomposable one. This is the delicate $\bb{Z}_{2}$ invariant listed in \eq{eq.res_AI_3D}. We caution that the vector bundles over $\bb{S}^{4}$ in the geometric picture are not the same as the Bloch vector bundle over the Brillouin zone.

Finally, we note that the Pontryagin index referred to here is equivalent to the first fractional Pontryagin class $\frac{1}{2}p_1$. We elaborate on the details below \eq{eq.AI_4D_series} in the context of class AI topology in $d=4$. (That we can use the same name to describe topological invariants in both $d\in\{3,4\}$ is because both trace back to non-trivial $\pi_3[\textrm{O}(3)]$. This homotopy group translates to quotient-type topology in $d=3$ and to kernel-type topology in $d=4$.)
\subsubsection*{Class AI, dimension \texorpdfstring{$d=4$}{d=4} (mixed)}
Since $\pi_4 [\mathfrak{X}_{\mathrm{AI}}]$ is a direct product of $\coker i_4$ and $\ker i_3$, we can compute the two contributions to the topological invariant separately. First, the cokernel part is
\begin{subequations}
\begin{align}
    \coker i_4 &\simeq
    \begin{cases}
        0 & (N = 2) \\
        \bb{Z}_{2}^{m} & (\ow),
    \end{cases}
    \\
    m &=
    \begin{cases}
        0 & (N=2) \\
        1 & (N=3) \\
        2 & (N=4, r_3=0) \\
        1 & (N=4, r_3=1) \\
        1 & (N=5, r_4=0) \\
        0 & (\text{otherwise}).
    \end{cases}
    \label{eq.quot_AI_4D}
\end{align}
\end{subequations}
Mathematically, the $\bb{Z}_2$ invariants for $N=3$ and $N=4$ can be traced to Freudenthal's result $\pi_4[\bb{S}^3]=\bb{Z}_2$ by virtue of the double coverings $\mathrm{SO}(3)=\mathrm{SU}(2)/\bb{Z}_2$ and $\mathrm{SO}(4)=\mathrm{SU}(2)\times \mathrm{SU}(2)/\bb{Z}_2$ in combination with the known result $\mathrm{SU}(2)\simeq \bb{S}^3$.
In contrast, an accidental isomorphism for $N=5$ ensures that $\mathrm{SO(5)} = \mathrm{Sp}(2)/\bb{Z}_2$, with $\pi_4[\mathrm{Sp}(2)]=\bb{Z}_2$ being the stable result for the compact symplectic group.

On the other hand, $i_3$ may take various forms depending on the band structure.
It is the zero map $i_3: 0\to 0$ for the two-band system $(N=2)$, while it is the summation map $(N=3 \text{ or } N\geq 5)$, possibly with multiplication of some arguments by 2, namely
\begin{equation}
\begin{aligned}
    i_3: \quad
\begin{array}{rcl}
    \bb{Z}^{a_3} &\to& \bb{Z}
\\
    \bm{z} &\mapsto& \displaystyle \sum_{i=1}^{a_3} \eta_i z_i,
\end{array}
\end{aligned}
\end{equation}
where $\eta_i=2$ if the $i$-th band group contains exactly three bands (for $n_i = 3$) and $\eta_i=1$ otherwise.
Finally, for the four-band system $(N=4)$, $i_3$ is the diagonal map composed with summation:
\begin{equation}
\begin{aligned}
    i_3: \quad
\begin{array}{rcl}
    \bb{Z}^{a_3} &\to& \bb{Z}^2
\\
    \bm{z} &\mapsto& \displaystyle \sum_{i=1}^{a_3}z_i \cdot \left(1, 1\right).
\end{array}
\end{aligned}
\end{equation}
Taking all these cases into account, we obtain
\begin{subequations}
\begin{align}
    \ker i_3 &\simeq
    \begin{cases}
        0 & (r_1+r_2=K) \\
        \bb{Z}^{m'} & (\text{otherwise}),
    \end{cases}
    \\
    m' &= a_3-1 = K-r_1-r_2+r_4-1.
    \label{eq.ker_AI_4D}
\end{align}
\end{subequations}
The final result is
\begin{subequations}
	\label{eq.res_AI_4D}
\begin{align}
    \pi_4[\cl{AI}] &\simeq
    \begin{cases}
        0 & (N = 2) \\
        \bb{Z}^{m_1} \times \bb{Z}_{2}^{m_2} & (\ow),
    \end{cases}
    \\
    m_1 &=
    \begin{cases}
        0 & (r_1+r_2=K) \\
        K-r_1-r_2+r_4-1 & (\ow),
    \end{cases}
    \n
    m_2 &=
    \begin{cases}
        0 & (N=2) \\
        1 & (N=3) \\
        2 & (N=4, r_3=0) \\
        1 & (N=4, r_3=1) \\
        1 & (N=5, r_4=0) \\
        0 & (\ow).
    \end{cases}
\end{align}
\end{subequations}
The quotient-type topology, represented by $\bb{Z}_{2}^{m_2}$, is present only for $N\leq5$. The kernel-type topology, represented by $\bb{Z}^{m_1}$, requires either a band group of exactly four bands or two or more band groups of at least three bands. Representative subdivision series are
\begin{equation}
\begin{aligned}
&\begin{array}{@{}c@{\;}c@{\;}c@{\;}c@{\;}c@{\;}c@{\;}c@{\;}@{}}
 (4,1)&\rightsquigarrow&(3,1,1)&\rightsquigarrow&(2,1,1,1)&\rightsquigarrow&(1^{5})\\
 \bb{Z}&&\bb{Z}_{2}&&\bb{Z}_{2}&&\bb{Z}_{2}
\end{array}\\[5pt]
&\begin{array}{@{}c@{\;}c@{\;}c@{\;}c@{\;}c@{\;}c@{\;}c@{\;}@{}}
 (3,3)&\rightsquigarrow&(3,1,2)&\rightsquigarrow&(2,1,1,2)&\rightsquigarrow&(1^{6})\\
 \bb{Z}&&0&&0&&0
\end{array}
\end{aligned}
\label{eq.AI_4D_series}
\end{equation}
The first series ($N=5$) contains quotient-type charges. The second series is listed in Table~\ref{table.summary}. For $N\geq6$ all charges are of the kernel type, and they disappear as soon as at most one band group contains three or more bands and that group does not contain exactly four bands.

The two types meet in the first series. For its first step,
\begin{equation}
\begin{array}{ccc}
 (4,1)&\rightsquigarrow&(3,1,1)\\
 \bb{Z}&\xleftarrow{\ 0\ }&\bb{Z}_2,
\end{array}
\label{mgt:eq:AI4-series}
\end{equation}
the gap-forgetting map is zero. A four-band group with a nonzero charge therefore cannot be subdivided into a three-band group and a single band, while the two charges of $(3,1,1)$ are both sent to the trivial charge of $(4,1)$. As explained below, the charge of $(4,1)$ is detected by the second Euler number of the four-band group.

Here we comment on the kernel-type $\bb{Z}$ index. It arises from the homotopy groups $\pi_3[\mathrm{O}(n)]$ with $n\geq 3$, which correspond to the rank $n$ vector bundles over $\bb{S}^{4}$ through the clutching construction in K-theory~\cite{atiyah2018k}.
Since such bundles over $\bb{S}^{4}$ always have a spin structure, their first Pontryagin class $p_1$ is always even, and we write $p_1 = 2\omega$ with an integer $\omega\in H^4(\bb{S}^{4},\bb{Z}) \simeq \bb{Z}$. The integer $\omega$ is often denoted as a fraction of the first Pontryagin class~\cite{sati2009fivebrane}:
\begin{gather}
    \omega = \frac{1}{2}p_1.
\end{gather}
For $n\geq5$, $\frac{1}{2}p_1$ is the invariant in $\pi_3[\mathrm{O}(n)]\simeq\bb{Z}$. For $n=3$, the Pontryagin index of Ref.~\cite{PhysRevB.109.165125} is instead the winding number $x\in\pi_3[\mathrm{O}(3)] \simeq \pi_3[\bb{S}^{3}]$. Since the inclusion into $\mathrm{O}(5)$ multiplies it by two [\eq{eq.mult_by_2}], a rank 3 bundle with winding number $x$ has $\frac{1}{2}p_1=2x$, so that its $p_1$ is a multiple of four.

For $n=4$, the homotopy group $\pi_3[\mathrm{O}(4)] \simeq \bb{Z}\times \bb{Z}$ indicates that there is an additional invariant besides $\frac{1}{2}p_1$, which turns out to be the second Euler number $\chi_2 \in H^4(\bb{S}^{4}, \bb{Z})$~\cite{PhysRevB.110.195144}. Since Euler number is an obstruction to the existence of a global section, a rank 4 vector bundle splits into a rank 3 part and a trivial part if and only if $\chi_2=0$.
This means that the image of the map
\begin{equation}
\begin{aligned}
    i_3^{(3\rightarrow 4)}: \quad
\begin{array}{rcl}
    \pi_3[\mathrm{O}(3)]=\bb{Z} &\to& \bb{Z}^2 =\pi_3[\mathrm{O}(4)]
\\
    x &\mapsto& (x,x)
\end{array}
\end{aligned}
    \label{eq.i_3_diag}
\end{equation}
is precisely the subset of $\bb{Z}^{2}$ for which the second Euler number vanishes.
It turns out that the vector bundle represented by $(a,b)\in \pi_3[\mathrm{O}(4)]$ has first fractional Pontryagin class $\frac{1}{2}p_1$ and the second Euler number $\chi_2$ given by~\cite{milnor1956}
\begin{gather}
    \frac{1}{2}p_1(a,b) = a+b, \qquad \chi_2(a,b) = a-b.
    \label{pontryagin-euler}
\end{gather}

For $n\geq 5$, the map
\begin{equation}
\begin{aligned}
    i_3^{(4\rightarrow 5)}: \quad
\begin{array}{rcl}
    \pi_3[\mathrm{O}(4)] = \bb{Z}^2 &\to& \bb{Z} = \pi_3[\mathrm{O}(5)]
\\
    (a,b) &\mapsto& a+b
\end{array}
\end{aligned}
    \label{eq.i_3_Pont}
\end{equation}
indicates that only the first fractional Pontryagin class survives upon the addition of bands, while the second Euler number ceases to exist. In other words, the second Euler number is a fragile invariant just as the first Euler number~\cite{PhysRevX.9.021013}.

We note that, in contrast to the situation described below \eq{eq.mult_by_2} for class AI topology in $d=3$, the Bloch vector bundle over the Brillouin zone torus (deformed into a 4-sphere) is precisely the physical object corresponding to the geometric picture in this case.
For example, a band group $\mathcal{B}_5$ of size $5$ is represented by a rank 5 vector bundle over $\bb{S}^{4}$, and this band group splits into a band group $\mathcal{B}_3$ of size 3 and a trivial band group $\mathcal{B}_2$ of size 2 if and only if its first fractional Pontryagin class $\frac{1}{2}p_1(\mathcal{B}_5)$ is in the image of the map
\begin{equation}
\begin{aligned}
    i_3^{(3\rightarrow 5)}: \quad
\begin{array}{rcl}
    \pi_3[\mathrm{O}(3)] = \bb{Z} &\to& \bb{Z} = \pi_3[\mathrm{O}(5)]
\\
    x &\mapsto& 2x
\end{array}
\end{aligned}
    \label{eq.i_3^2_Pont}
\end{equation}
which is the composition of two maps in \eq{eq.i_3_diag} and \eq{eq.i_3_Pont}. Equivalently, this happens if and only if
\begin{gather}
    \frac{1}{2}p_1(\mathcal{B}_5) \in 2\bb{Z},
    \quad\text{or}\quad
    p_1(\mathcal{B}_5) \in 4\bb{Z}.
        \label{eq.p1_4mult}
\end{gather}
The result \eqref{eq.p1_4mult} can be found in Ref.~\cite{milnor1956}.

\subsection{One to four dimensions: Class AII}
\label{sec.res_compute_AII}
This class has a known single-gap invariant in four dimensions, namely the second Chern number.
\begin{gather}
	c_2 \in \pi_4[\mathfrak{X}_{\mathrm{AII}}] = \bb{Z}.
\end{gather}
Subdivision series in class AII are particularly simple due to the simplicity of the homotopy groups $\pi_d[\mathrm{Sp}(n)]$. They have stable range $n\geq 1$ [see Appendix~\ref{sec.stable}] for the relevant range of dimensions $d$: even a single band belongs to the stable range.
As a result, all homomorphisms $i_d$ with $d=1,\ldots,4$ in the long exact sequence are surjective (all $p_d$'s are zero):
\begin{gather}
    \mathfrak{X}_{\mathrm{AII}} = \frac{G_{\mathrm{AII}}}{H_{\mathrm{AII}}} = \frac{\mathrm{Sp}(n_1+\cdots+n_{K})}{\mathrm{Sp}(n_1) \times \cdots \times \mathrm{Sp}(n_{K})},
\end{gather}

\begin{gather}
\label{cd.LES_AII}
\mbox{\begin{tikzcd}[ampersand replacement=\&]
    \bb{Z}_{2}^{K} \rar["i_4"] \&
    \bb{Z}_{2} \rar["p_4"]
    \dar[ phantom, ""{coordinate, name=Z4}] \&
    \pi_{4}[\mathfrak{X}_{\mathrm{AII}}] \ar[dll,"\delta_4" near start, rounded corners, to path={ -- ([xshift=3ex]\tikztostart.east)
    |- (Z4) [near end]\tikztonodes
    -| ([xshift=-3ex]\tikztotarget.west)
    -- (\tikztotarget)}] \\
    \bb{Z}^{K} \rar["i_3"] \&
    \bb{Z} \rar["p_3"] \dar[ phantom, ""{coordinate, name=Z3}] \& \pi_{3}[\mathfrak{X}_{\mathrm{AII}}] \ar[dll,"\delta_3" near start, rounded corners, to path={ -- ([xshift=3ex]\tikztostart.east)
    |- (Z3) [near end]\tikztonodes
    -| ([xshift=-3ex]\tikztotarget.west)
    -- (\tikztotarget)}] \\
    0 \rar["i_2"] \&
    0 \rar["p_2"] \dar[ phantom, ""{coordinate, name=Z2}]
    \& \pi_2[\mathfrak{X}_{\mathrm{AII}}] \ar[dll,"\delta_2" near start, rounded corners, to path={ -- ([xshift=3ex]\tikztostart.east)
    |- (Z2) [near end]\tikztonodes
    -| ([xshift=-3ex]\tikztotarget.west)
    -- (\tikztotarget)}] \\
    0 \rar["i_1"] \&
    0 \rar["p_1"] \dar[ phantom, ""{coordinate, name=Z1}]
    \& \pi_1[\mathfrak{X}_{\mathrm{AII}}] \ar[dll,"\delta_1" near start, rounded corners, to path={ -- ([xshift=3ex]\tikztostart.east)
    |- (Z1) [near end]\tikztonodes
    -| ([xshift=-3ex]\tikztotarget.west)
    -- (\tikztotarget)}] \\
    0 \rar \&
    0 \rar \& 0
\end{tikzcd}}
\end{gather}

Therefore, $\pi_d[\mathfrak{X}_{\mathrm{AII}}] \simeq \operatorname{im}\delta_d \simeq \operatorname{ker}i_{d-1}$ regardless of the dimension $d$, as long as $d$ stays within the considered range.
\subsubsection*{Class AII, dimension \texorpdfstring{$d=1, 2, 3$}{d=1,2,3} (trivial)}
It is straightforward that
\begin{gather}
    \pi_{1}[\mathfrak{X}_{\mathrm{AII}}]
    \simeq \pi_{2}[\mathfrak{X}_{\mathrm{AII}}]
    \simeq \pi_{3}[\mathfrak{X}_{\mathrm{AII}}]
    \simeq 0.
\end{gather}
\subsubsection*{Class AII, dimension \texorpdfstring{$d=4$}{d=4} (kernel)}
Unlike lower dimensions, kernel-type phases exist in 4D, %
\begin{gather}
    \pi_4[\mathfrak{X}_{\mathrm{AII}}]
    \simeq \bb{Z}^{K-1}.
\end{gather}
The single-gap case $K=2$ yields a single integer invariant, the second Chern number $c_2$. There arise additional copies of $c_2$ as bands are subdivided, following precisely the pattern of class A in dimension 2. A representative subdivision series is
\begin{equation}
\begin{aligned}
&\begin{array}{@{}c@{\;}c@{\;}c@{\;}c@{\;}c@{\;}c@{\;}c@{\;}@{}}
 (4,2)&\rightsquigarrow&(2,2,2)&\rightsquigarrow&(2,1,1,2)&\rightsquigarrow&(1^{6})\\
 \bb{Z}&&\bb{Z}^{2}&&\bb{Z}^{3}&&\bb{Z}^{5}
\end{array}
\end{aligned}
\label{eq.AII_4D_series}
\end{equation}
which is listed in Table~\ref{table.summary} and coincides with the series of class A in $d=2$ [\eq{eq.A_2D_s}].

Since the symplectic groups are in their stable range already for $n=1$, even a single band can carry a second Chern number $k_j$, and the sum of the $K$ integers vanishes because the total band is trivial. Forgetting a gap adds the second Chern numbers of the two merged band groups. For example,
\begin{equation}
\begin{array}{ccc}
 (2,1)&\rightsquigarrow&(1,1,1)\\
 (k_1+k_2,k_3)&\longleftarrow&(k_1,k_2,k_3),
\end{array}
\label{mgt:eq:AII4-map}
\end{equation}
with $k_1+k_2+k_3=0$. Every such map is surjective, and each new gap adds one integer to its kernel, namely opposite second Chern numbers $(t,-t)$ of the two new band groups.
The absence of invariants in $d=2$ and $d=3$ refers to the present classifying space, in which the symmetry acts locally in momentum; it is not in conflict with the conventional classification of class AII, in which time reversal reverses the momentum.

\subsection{One to four dimensions: Class AIII}
\label{sec.res_compute_AIII}
In classes AIII, BDI, CII, the relevant long exact sequence is identical to that of A, AI, AII, respectively, except that the group $G$ is doubled and $H$ acts on $G$ diagonally. It should be noted that due to the chiral symmetry, the minimum number of band groups is not $K=2$ but $K=1$.
In this subsection, we begin our analysis of chiral symmetry classes~\cite{ryu2010topological} by considering the topological classification in class AIII. In this case, the only stable topological invariants in dimensions one to four are the integer-valued winding number in 1D and~in~3D:
\begin{subequations}
\begin{align}
    W_{1D} &\in \pi_1[\cl{AIII}] = \bb{Z},
\\
    W_{3D} &\in \pi_3[\cl{AIII}] = \bb{Z}.
\end{align}
\end{subequations}

The relevant classifying space needed for the multigap analysis takes the form
\begin{gather}
\label{eqn:AIII-class-space}
    \mathfrak{X}_{\mathrm{AIII}} = \frac{G_{\mathrm{AIII}}}{H_{\mathrm{AIII}}} = \frac{\mathrm{U}(n_1+\cdots+n_{K})^2}{\mathrm{U}(n_1) \times \cdots \times \mathrm{U}(n_{K})}
\end{gather}
which leads to the exact sequence of homotopy groups
\begin{gather}
\label{cd.LES_AIII}
\mbox{\begin{tikzcd}[ampersand replacement=\&]
    \bb{Z}_{2}^{b_4} \rar["i_4"] \&
    \bb{Z}_{2}^{2d_4}
    \rar["p_4"]
    \dar[ phantom, ""{coordinate, name=Z4}] \&
    \pi_{4}[\mathfrak{X}_{\mathrm{AIII}}] \ar[dll, rounded corners, to path={ -- ([xshift=3ex]\tikztostart.east)
    |- (Z4) [near end]\tikztonodes
    -| ([xshift=-3ex]\tikztotarget.west)
    -- (\tikztotarget)}] \\
    \bb{Z}^{a_3} \rar["i_3"] \&
    \bb{Z}^{2c_3} \rar["p_3"] \dar[ phantom, ""{coordinate, name=Z3}] \& \pi_{3}[\mathfrak{X}_{\mathrm{AIII}}] \ar[dll, rounded corners, to path={ -- ([xshift=3ex]\tikztostart.east)
    |- (Z3) [near end]\tikztonodes
    -| ([xshift=-3ex]\tikztotarget.west)
    -- (\tikztotarget)}] \\
    0 \rar["i_2"] \&
    0 \rar["p_2"] \dar[ phantom, ""{coordinate, name=Z2}]
    \& \pi_2[\mathfrak{X}_{\mathrm{AIII}}] \ar[dll, rounded corners, to path={ -- ([xshift=3ex]\tikztostart.east)
    |- (Z2) [near end]\tikztonodes
    -| ([xshift=-3ex]\tikztotarget.west)
    -- (\tikztotarget)}] \\
    \bb{Z}^{a_1} \rar["i_1"] \&
    \bb{Z}^{2} \rar["p_1"] \dar[ phantom, ""{coordinate, name=Z1}]
    \& \pi_1[\mathfrak{X}_{\mathrm{AIII}}] \ar[dll, rounded corners, to path={ -- ([xshift=3ex]\tikztostart.east)
    |- (Z1) [near end]\tikztonodes
    -| ([xshift=-3ex]\tikztotarget.west)
    -- (\tikztotarget)}] \\
    0 \rar \&
    0 \rar \& 0.
\end{tikzcd}}
\end{gather}
The numbers $a_1, a_3, c_3, b_4, d_4$ are given by
\begin{equation}
    \label{eq.abcd_AIII}
\begin{aligned}
    a_1 &= K, \quad a_3 = K-r_1, \quad b_4 = r_2,
\\
    c_3 &=
    \begin{cases}
        0 & (N=1) \\
        1 & (\ow),
    \end{cases}\quad
    d_4 =
    \begin{cases}
        1 & (N=2) \\
        0 & (\ow).
    \end{cases}
\end{aligned}
\end{equation}
In particular, the expressions for $a_1, a_3, b_4, d_4$ match \eq{eq.abcd_A} for class A.
Note that when $N\geq 2$, the exponent of both $\bb{Z}$ and $\bb{Z}_{2}$ in $\pi_d[G_{\mathrm{AIII}}]$ is twice that of $\pi_d[G_{\mathrm{A}}]$, owing to the square in Eq.~(\ref{eqn:AIII-class-space}).
In particular, as long as $N\geq 2$, the kernel-type phases of class AIII remain the same as for class A, while the quotient part obtains an additional $\bb{Z}$ or $\bb{Z}_{2}$ factor.
On the other hand, the case $N=1$ does not have a counterpart in class A, where the band statistics with $N=1$ is forbidden.
\subsubsection*{Class AIII, dimension \texorpdfstring{$d=1, 3$}{d=1,3} (quotient)}

In 1D and 3D, class AIII band systems have quotient-type topologies. As a result, the charges can be obtained by adding a $\bb{Z}$ factor to their counterparts in class A, as long as $N\geq 2$. The case $N=1$ needs to be checked separately; it gives $\bb{Z}$ in $d=1$ and the trivial group in $d=3$.

\begin{subequations}
\begin{align}
    \pi_1[\cl{AIII}] &\simeq \bb{Z}
\\
    \pi_3[\cl{AIII}] &\simeq
    \begin{cases}
        0 & (N=1) \\
        \bb{Z}^{2} & (N>1, r_1=K) \\
        \bb{Z} & (\text{otherwise}).
    \end{cases}
\label{eq.res_AIII_1D3D}
\end{align}
\end{subequations}

Comparing \eq{eq.res_AIII_1D3D} to the results for class A in the same dimensions [Eqs.~\eqref{eq.res_A_1D} and~\eqref{eq.res_A_3D}], it is clear that an additional copy of $\bb{Z}$ has been appended to the homotopy groups.
In $d=1$ the charge is thus $\bb{Z}$ for every band system. In $d=3$, a representative subdivision series is
\begin{equation}
\begin{aligned}
&\begin{array}{@{}c@{\;}c@{\;}c@{\;}c@{\;}c@{\;}c@{\;}c@{\;}c@{\;}c@{\;}@{}}
 (6)&\rightsquigarrow&(4,2)&\rightsquigarrow&(2,2,2)&\rightsquigarrow&(2,1,1,2)&\rightsquigarrow&(1^{6})\\
 \bb{Z}&&\bb{Z}&&\bb{Z}&&\bb{Z}&&\bb{Z}^{2}
\end{array}
\end{aligned}
\label{eq.AIII_3D_series}
\end{equation}
which is listed in Table~\ref{table.summary}: the second integer appears when all bands are separated, as for the $N$-band Hopf insulator of class A [\eq{eq.A_3D_s}].
Each of the integer invariants in $d=1$ and $d=3$ corresponds to the $d$-dimensional winding number of a unitary matrix defined in terms of the Hamiltonian eigenstates. For $N>1$ with $r_1=K$, the two integer invariants correspond to the winding numbers of the matrices $A$ and $B$ in Eq.~(\ref{eqn:AIII-class-state-decomp}), which in the specified band group arrangement are independent of each other.
Under a change of basis within the band groups, the two matrices transform as $(A,B)\mapsto(AU,BU)$. In $d=1$, only the winding number of $AB^{-1}$ is therefore invariant. In $d=3$, a band group with two or more bands can shift both winding numbers by the same integer, which leaves only their difference.

\subsubsection*{Class AIII, dimension \texorpdfstring{$d=2$}{d=2} (kernel)}

It follows from the exactness of the sequence in Eq.~(\ref{cd.LES_AIII}) and from the form of the homomorphism $i_1$, which is induced by the diagonal inclusion $\mathrm{U}(n_1)\times \cdots \times \mathrm{U}(n_K) \to \mathrm{U}(N)\times \mathrm{U}(N)$, that
\begin{gather}
	\pi_2[\cl{AIII}] \simeq \bb{Z}^{K-1}
\label{eq.res_AIII_2D}
\end{gather}
This result coincides with the previous result for class A in 2D, \eq{eq.res_A2D}, except that the value of $K$ is 1 for single-gap system in class AIII.
In other words, non-trivial topology in class AIII in two dimensions is of an intrinsically multigap character.
Mathematically, the individual $\bb{Z}$ contributions correspond to the first Chern number of individual band groups, subject to the constraint that the sum of the Chern numbers over the entire valence subspace vanishes.

A representative subdivision series is
\begin{equation}
\begin{aligned}
&\begin{array}{@{}c@{\;}c@{\;}c@{\;}c@{\;}c@{\;}c@{\;}c@{\;}c@{\;}c@{\;}@{}}
 (6)&\rightsquigarrow&(4,2)&\rightsquigarrow&(2,2,2)&\rightsquigarrow&(2,1,1,2)&\rightsquigarrow&(1^{6})\\
 0&&\bb{Z}&&\bb{Z}^{2}&&\bb{Z}^{3}&&\bb{Z}^{5}
\end{array}
\end{aligned}
\label{eq.AIII_2D_s}
\end{equation}
which is listed in Table~\ref{table.summary}.
Comparing this to \eq{eq.A_2D_s} for class A, we notice that the series of class A is preceded by the trivial charge of the single-gap system $(6)$. More precise understanding of this change can be obtained using a correspondence between multigap systems in classes A and AIII, which further underpins the interpretation of the topological invariants as first Chern numbers.
Specifically, let us define a mapping that sends a Hamiltonian $H_{\mathrm{A}}$ in class A to its chiral double $H_{\mathrm{AIII}} \equiv \tau_{x}\otimes H_{\mathrm{A}}$ in class AIII, where $H_{\mathrm{A}}$ is first shifted by a constant so that all its energies are positive (otherwise bands with energies $E$ and $-E$ would become degenerate).
Under this mapping, the number of independent band groups $(K)$ is preserved. For instance, the single-gap system $(K=2)$ with $\bb{Z}$ charge in class A corresponds to the three-gap system $(K'=2)$ with the same charge in class AIII. However, no systems in class A are mapped to the single-gap $(K'=1)$ system in class AIII with charge $0$. Therefore, a subdivision series for class AIII is obtained by prepending a $0$ to a series for class A:
\begin{align}
	(\text{series in class AIII}) \;&=\; 0 \mathrel{\rightsquigarrow} (\text{series in class A}).
\label{eq.A_2D-AIII_2D}
\end{align}
Forgetting all gaps except the one at zero energy gives the single-gap system, whose classification in $d=2$ is trivial; the gap-forgetting maps add the Chern numbers of the merged band groups, as in class A [\eq{mgt:eq:A2-map}].

\subsubsection*{Class AIII, dimension \texorpdfstring{$d=4$}{d=4} (mixed)}
The analysis of both the kernel-type and the quotient-type topology in $d=4$ gives the result
\begin{subequations}
	\label{eq.res_AIII_4D}
\begin{align}
	\pi_4[\mathfrak{X}_{\mathrm{AIII}}] &\simeq
    \begin{cases}
        0 & (N=1) \\
        \bb{Z}_{2}^{2} & (N=2, r_2=0) \\
        \bb{Z}_{2} & (N=2, r_2=1) \\
        0 & (N \geq 3, r_1=K) \\
        \bb{Z}^{m} & (\text{otherwise}),
    \end{cases}
    \\
    m &= K-r_1-1 \geq 0 \quad (r_1<K).
\end{align}
\end{subequations}
In particular, the topological charge of the system is trivial if $N=1$, it is purely of quotient type if $N=2$, and it is purely of kernel type for all $N\geq 3$.

The $\bb{Z}_2^2$ charge for $N=2$, $r_2=0$ systems corresponds to a pair of Freudenthal invariants $\pi_4[\bb{S}^3]=\bb{Z}_2$, which arise by virtue of the identification $\mathrm{SU}(2)\simeq \bb{S}^3$ for the two copies of $\mathrm{SU}(2)$ in $G$. For $N=2$, $r_2=1$ systems, the gauge group $H$ annihilates one copy of $\mathrm{SU}(2)$ and of the corresponding Freudenthal invariant. For $N\geq 3$, there are no copies of $\mathrm{SU}(2)$ any longer and no Freudenthal topology remains.

Using the doubling map $H_{\mathrm{A}} \mapsto \tau_{x}\otimes H_{\mathrm{A}}$ as in the 2D case, the $\bb{Z}^{m}$ charges in $N\geq 3$ can be identified with second Chern numbers of class~A, in analogy with the discussion of first Chern numbers in $d=2$.

Representative subdivision series are
\begin{equation}
\begin{aligned}
&\begin{array}{@{}c@{\;}c@{\;}c@{\;}@{}}
 (2)&\rightsquigarrow&(1,1)\\
 \bb{Z}_{2}&&\bb{Z}_{2}^{2}
\end{array}\\[5pt]
&\begin{array}{@{}c@{\;}c@{\;}c@{\;}c@{\;}c@{\;}c@{\;}c@{\;}c@{\;}c@{\;}@{}}
 (6)&\rightsquigarrow&(4,2)&\rightsquigarrow&(2,2,2)&\rightsquigarrow&(2,1,1,2)&\rightsquigarrow&(1^{6})\\
 0&&\bb{Z}&&\bb{Z}^{2}&&\bb{Z}&&0
\end{array}
\end{aligned}
\label{eq.AIII_4D_series}
\end{equation}
the second of which is listed in Table~\ref{table.summary}. For $N\geq3$ the series of class A in $d=4$ [\eq{eq.A_4D_series}] is again preceded by the trivial charge of the single-gap system.

For $N=2$, the gap-forgetting maps from $(1,1)$ to $(2)$ are
\begin{equation}
\begin{array}{cccl}
 (2)&\rightsquigarrow&(1,1)&\\
 0&\longleftarrow&\bb{Z}&\quad(d=2),\\
 \bb{Z}&\xleftarrow{\ (w,h)\,\mapsto\, w\ }&\bb{Z}^2&\quad(d=3),\\
 \bb{Z}_2&\xleftarrow{\ (\eta,\zeta)\,\mapsto\,\eta\ }&\bb{Z}_2^2&\quad(d=4).
\end{array}
\label{mgt:eq:AIII-series}
\end{equation}
Here $w$ is the difference of the winding numbers of $A$ and $B$, which is the invariant of the single-gap system, and $h$ is the winding number of $B$, which is invariant only when the two bands are separated. In $d=4$ the two matrices give two Freudenthal invariants; for $(1,1)$ we parametrize them, in analogy with $(w,h)$, by the relative invariant $\eta$ and the invariant $\zeta$ of $B$, whereas for $(2)$ the gauge group identifies their simultaneous changes and only $\eta$ remains. For $N\geq3$, a band group with a nonzero second Chern number cannot be subdivided into single bands, exactly as in class A [\eq{mgt:eq:A4-map}].
\subsection{One to four dimensions: Class BDI}
\label{sec.res_compute_BDI}
Stable single-gap invariants are the 1D winding number (modulo 2) and the 3D winding number.
\begin{subequations}
\begin{align}
	W_{1D} &\in \pi_1[\mathfrak{X}_{\mathrm{BDI}}] = \bb{Z}_{2},
	\\
	W_{3D} &\in \pi_3[\mathfrak{X}_{\mathrm{BDI}}] = 2\bb{Z} \simeq \bb{Z}.
\end{align}
\end{subequations}
The class BDI shares structural similarities with the class AI. Specifically, the general form of the classifying space is
\begin{gather}
    \mathfrak{X}_{\mathrm{BDI}} = \frac{G_{\mathrm{BDI}}}{H_{\mathrm{BDI}}} = \frac{\mathrm{O}(n_1+\cdots+n_{K})^2}{\mathrm{O}(n_1) \times \cdots \times \mathrm{O}(n_{K})},
\end{gather}
which results in the long exact sequence
\begin{gather}
\mbox{\begin{tikzcd}[ampersand replacement=\&, column sep=small]
    \bb{Z}_{2}^{b_4} \rar["i_4"] \&
    \bb{Z}_{2}^{2d_4}
    \rar["p_4"]
    \dar[ phantom, ""{coordinate, name=Z4}] \&
    \pi_{4}[\mathfrak{X}_{\mathrm{BDI}}] \ar[dll,"\delta_4" near start, rounded corners, to path={ -- ([xshift=3ex]\tikztostart.east)
    |- (Z4) [near end]\tikztonodes
    -| ([xshift=-3ex]\tikztotarget.west)
    -- (\tikztotarget)}] \\
    \bb{Z}^{a_3} \rar["i_3"] \&
    \bb{Z}^{2c_3} \rar["p_3"] \dar[ phantom, ""{coordinate, name=Z3}] \& \pi_{3}[\mathfrak{X}_{\mathrm{BDI}}] \ar[dll,"\delta_3" near start, rounded corners, to path={ -- ([xshift=3ex]\tikztostart.east)
    |- (Z3) [near end]\tikztonodes
    -| ([xshift=-3ex]\tikztotarget.west)
    -- (\tikztotarget)}] \\
    0 \rar["i_2"] \&
    0 \rar["p_2"] \dar[ phantom, ""{coordinate, name=Z2}]
    \& \pi_2[\mathfrak{X}_{\mathrm{BDI}}] \ar[dll,"\delta_2" near start, rounded corners, to path={ -- ([xshift=3ex]\tikztostart.east)
    |- (Z2) [near end]\tikztonodes
    -| ([xshift=-2ex]\tikztotarget.west)
    -- (\tikztotarget)}] \\
    \bb{Z}^{a_1}\times \bb{Z}_{2}^{b_1} \rar["i_1"] \&
    \bb{Z}^{2c_1}\times \bb{Z}_{2}^{2d_1}
    \rar["p_1"] \dar[ phantom, ""{coordinate, name=Z1}]
    \& \pi_1[\mathfrak{X}_{\mathrm{BDI}}] \ar[dll,"\delta_1" near start, rounded corners, to path={ -- ([xshift=3ex]\tikztostart.east)
    |- (Z1) [near end]\tikztonodes
    -| ([xshift=-3ex]\tikztotarget.west)
    -- (\tikztotarget)}] \\
    \bb{Z}_{2}^{K} \rar["i_0"] \&
    \bb{Z}_{2}^{2} \rar \& \pi_0[\mathfrak{X}_{\mathrm{BDI}}] \rar \& 0.
\end{tikzcd}}
    \label{cd.LES_BDI}
\end{gather}
The unspecified numbers in the exponents are given by \eq{eq.abcd_AI}, formerly listed in the context of symmetry class~AI.
\subsubsection*{Class BDI, dimension \texorpdfstring{$d=1$}{d=1} (mixed)}
\label{eqn:BDI-1D}

Since the kernel part contributing to $\pi_1[\cl{BDI}]$ is the same as the kernel part of $\pi_1[\cl{AI}]$, it is enough to modify \eq{eq.res_AI_1D} by adding a $\bb{Z}$ or $\bb{Z}_{2}$ factor due to the quotient side contribution.
Specifically, the quotient part is given by
\begin{gather}
    \coker i_1 \simeq
    \begin{cases}
        0 & (N=1) \\
        \bb{Z}^{2} & (N=2, r_2=0)\\
        \bb{Z} & (N=2, r_2=1)\\
        \bb{Z}_{2}^{2} & (N\geq 3, r_1=K)\\
        \bb{Z}_{2} & (\ow)
    \end{cases}
\end{gather}
while the kernel part is
\begin{gather}
    \ker i_0 \simeq
    \bb{Z}_{2}^{K-1}.
\end{gather}
Mathematically, each $\bb{Z}_2$ ($\bb{Z}$) contribution to the quotient part arises as the winding number of an $\mathrm{O}(N)$ frame, $B$ or the relative frame $AB^{-1}$ [\eq{mgt:eq:product-homeomorphism}], in systems with $N\geq 3$ ($N=2$) occupied bands.
On the other hand, the kernel-type invariants are the quantized Berry phases (equivalently, the orientation class or the first Stiefel-Whitney class) arising from the $K$ band groups. The sum of the $K$ invariants is bound to be zero, which is why the number of independent Berry phases is $K-1$.
Combining the quotient and the kernel part together, and acknowledging that we cannot determine the group structure of $\pi_1[\cl{BDI}]$ at this stage (see Sec.~\ref{sec.mixed}), we find
\begin{gather}
    |\pi_1[\cl{BDI}]| =
    \begin{cases}
        |0|=1 & (N=1) \\
        |\bb{Z}^2 \times \bb{Z}_{2}| & (N=2, r_2=0) \\
        |\bb{Z}| & (N=2, r_2=1) \\
        |\bb{Z}_{2}^{K+1}| & (N\geq3, r_1=K) \\
        |\bb{Z}_{2}^{K}| & (\text{otherwise}).
    \end{cases}.
        \label{eq.res_BDI_1D}
\end{gather}

The information about the group structure is absent in \eq{eq.res_BDI_1D}, except for two cases: first, the group with one element must be the trivial abelian group $0$; second, the case $N=2, r_2=1$ implies $K=1$ so that $\ker i_0 \simeq 0$ and $\pi_1[\cl{BDI}]\simeq \operatorname{coker} i_1 \simeq \bb{Z}$.
Determining the group structure for the other cases is a nontrivial problem. For instance, we have an equality of two cardinals $|\bb{Z}^2\times\bb{Z}_2| = |\bb{Z}|$, so \eq{eq.res_BDI_1D} does not exclude the possibility that $\pi_1[\cl{BDI}] \simeq \bb{Z}$ for the $N=2,\, r_2=0$ system.

Since Eq.~(\ref{eq.res_BDI_1D}) only specifies the order of the first homotopy group, a more careful analysis of the result is necessary, which we postpone to Sec.~\ref{sec.nonabelian}. It is shown that the correct group structure is given by
\begin{gather}
    \pi_1[\cl{BDI}] \simeq
    \begin{cases}
        0 & (N=1) \\
        \bb{Z}^{2} & (N=2, r_2=0) \\
        \bb{Z} & (N=2, r_2=1) \\
        \bb{Z}_{2}\times \mathrm{Q}_{N} & (N\geq3, r_1=K) \\
        \bb{Z}_{2}^{K} & (\text{otherwise}),
    \end{cases}
\label{eq.res_BDI_1D_nonab}
\end{gather}
where $\mathrm{Q}_{N}$ is the generalized quaternion group. Note that the order of the generalized quaternion group $\mathrm{Q}_{N}$ is $2^{N}$, so
\begin{gather}
    |\bb{Z}_{2}\times \mathrm{Q}_{N}| = 2^{N+1} = 2^{K+1} = |\bb{Z}_{2}^{K+1}|
    \nonumber
\end{gather}
provided that $r_1=K$.
Representative subdivision series are
\begin{equation}
\begin{aligned}
&\begin{array}{@{}c@{\;}c@{\;}c@{\;}@{}}
 (2)&\rightsquigarrow&(1,1)\\
 \bb{Z}&&\bb{Z}^{2}
\end{array}\\[5pt]
&\begin{array}{@{}c@{\;}c@{\;}c@{\;}c@{\;}c@{\;}c@{\;}c@{\;}c@{\;}c@{\;}@{}}
 (6)&\rightsquigarrow&(3,3)&\rightsquigarrow&(3,1,2)&\rightsquigarrow&(2,1,1,2)&\rightsquigarrow&(1^{6})\\
 \bb{Z}_{2}&&\bb{Z}_{2}^{2}&&\bb{Z}_{2}^{3}&&\bb{Z}_{2}^{4}&&\bb{Z}_{2}\times \mathrm{Q}_{6}
\end{array}
\end{aligned}
\label{eq.BDI_1D_series}
\end{equation}
the second of which is listed in Table~\ref{table.summary}.

For $N\geq3$ the group is the product of the $\bb{Z}_2$ winding number of the relative frame [\eq{mgt:eq:product-homeomorphism}], which is the invariant of the single-gap system, and the group of class AI in \eq{eq.res_AI_1D_nonab} [see \eq{mgt:eq:product-homeomorphism}]. The gap-forgetting maps act on the second factor as in class AI. For $N=2$, the single-gap system $(2)$ has the classifying space $\mathrm{O}(2)$ and the charge $\bb{Z}$; separating the two bands adds a second integer.

\subsubsection*{Class BDI, dimension \texorpdfstring{$d=2$}{d=2} (kernel)}
Being a kernel-type phase, the second homotopy group $\pi_2[\mathfrak{X}_{\mathrm{BDI}}]$ is identical to $\pi_2[\mathfrak{X}_{\mathrm{AI}}]$ in \eq{eq.res_AI_2D}. Specifically,
\begin{subequations}
	\label{eq.res_BDI_2D}
\begin{gather}
    \pi_2 [\mathfrak{X}_{\mathrm{BDI}}]
    \simeq
    \begin{cases}
        0 & (N=2) \\
        0 & (r_1=K) \\
        \bb{Z}^{m_1} & (N\geq 3,\ r_2\geq 1, r_1 + r_2 = K) \\
        \bb{Z}^{m_1}\times \bb{Z}_{2}^{m_2} & (\ow),
    \end{cases}
    \\
    m_1 = r_2, \quad m_2 = K-(r_1+r_2)-1.
\end{gather}
\end{subequations}
The only difference is that $K=1$ is allowed for class BDI, which results in $\pi_2[\mathfrak{X}_{\mathrm{BDI}}]=0$.

Mimicking the analysis of class AIII, we deduce the subdivision series using the doubling map
\begin{gather}
	H_{\mathrm{AI}} \mapsto H_{\mathrm{BDI}} \equiv \tau_{x} \otimes H_{\mathrm{AI}},
\end{gather}
where, as for the chiral double of class AIII defined above \eq{eq.A_2D-AIII_2D}, $H_{\mathrm{AI}}$ is first shifted by a constant so that all its energies are positive.
Just as in \eq{eq.A_2D-AIII_2D}, we here have an embedding of class AI subdivision series into the class BDI series:
\begin{gather}
    (\text{series in BDI}) = 0 \mathrel{\rightsquigarrow} (\text{series in AI}),
\label{eq.AI_2D-BDI_2D}
\end{gather}
where the initial term is the trivial charge of the single-gap system. A representative subdivision series is
\begin{equation}
\begin{aligned}
&\begin{array}{@{}c@{\;}c@{\;}c@{\;}c@{\;}c@{\;}c@{\;}c@{\;}c@{\;}c@{\;}@{}}
 (6)&\rightsquigarrow&(3,3)&\rightsquigarrow&(3,1,2)&\rightsquigarrow&(2,1,1,2)&\rightsquigarrow&(1^{6})\\
 0&&\bb{Z}_{2}&&\bb{Z}&&\bb{Z}^{2}&&0
\end{array}
\end{aligned}
\label{eq.BDI_2D_series}
\end{equation}
which is listed in Table~\ref{table.summary}; its last four terms form the series of class AI in \eq{eq.AI_2D_series}.
In analogy with the immersion of class A in class AIII, the immersion of class AI in class BDI readily implies the mathematical interpretation of the topological invariants in Eq.~(\ref{eq.res_BDI_2D}).
Namely, each occupied band group with $n=2$ ($n\geq3$) bands contributes one copy of a $\bb{Z}$-valued Euler class (of $\bb{Z}_2$-valued second Stiefel-Whitney class). These invariants are subject to the constraint that the sum of all contributions vanishes for $N=2$ (is even for $N\geq 3$).
For $K\geq2$ the charges obey the constraint of class AI [\eq{mgt:eq:AI2-lattice}], and the gap-forgetting maps are those of class AI [\eq{mgt:eq:AI2-series}]. For $K=1$ the classifying space is $\mathrm{O}(N)$ with $\pi_2[\mathrm{O}(N)]=0$, so every single-gap system of class BDI is trivial in $d=2$; for $N=2$ this is stronger than the class-AI constraint, which would allow an even Euler number.

\subsubsection*{Class BDI, dimension \texorpdfstring{$d=3$}{d=3} (quotient)}

Being a pure quotient-type topology, $\pi_3[\cl{BDI}]$ has additional copies of $\bb{Z}$ compared to $\pi_3[\cl{AI}]$.
Specifically, by combining the exactness of the sequence \eqref{cd.LES_BDI} with the form of homomorphisms in rows~2 and~3 of Table~\ref{tab:inclusion-maps}, we obtain
\begin{align}
\pi_3[\mathfrak{X}_{\mathrm{BDI}}]
    &\simeq
    \begin{cases}
        0 & (N = 1, 2) \\
        \bb{Z}^{2} & (N=3, r_3=0) \\
        \bb{Z} & (N=3, r_3=1) \\
        \bb{Z}^{4} & (N=4, r_3=r_4=0)\\
        \bb{Z}^{3} & (N=4, r_3=1)\\
        \bb{Z}^{2} & (N=4, r_4=1)\\
        \bb{Z}^2 & (N\geq 5, r_1+r_2=K)\\
        \bb{Z}\times \bb{Z}_{2} & (N\geq 5, r_3 \geq 1, r_{a\geq 4}=0) \\
        \bb{Z} & (\text{otherwise}).
    \end{cases}
	\label{eq.res_BDI_3D}
\end{align}
Representative subdivision series are
\begin{equation}
\begin{aligned}
&\begin{array}{@{}c@{\;}c@{\;}c@{\;}c@{\;}c@{\;}c@{\;}c@{\;}@{}}
 (4)&\rightsquigarrow&(3,1)&\rightsquigarrow&(2,1,1)&\rightsquigarrow&(1^{4})\\
 \bb{Z}^{2}&&\bb{Z}^{3}&&\bb{Z}^{4}&&\bb{Z}^{4}
\end{array}\\[5pt]
&\begin{array}{@{}c@{\;}c@{\;}c@{\;}c@{\;}c@{\;}c@{\;}c@{\;}c@{\;}c@{\;}@{}}
 (6)&\rightsquigarrow&(3,3)&\rightsquigarrow&(3,1,2)&\rightsquigarrow&(2,1,1,2)&\rightsquigarrow&(1^{6})\\
 \bb{Z}&&\bb{Z}\times \bb{Z}_{2}&&\bb{Z}\times \bb{Z}_{2}&&\bb{Z}^{2}&&\bb{Z}^{2}
\end{array}
\end{aligned}
\label{eq.BDI_3D_series}
\end{equation}
The second series is listed in Table~\ref{table.summary}. In \eq{eq.BDI_3D_series}, every series has a counterpart in \eq{eq.AI_3D_series}; specifically, the BDI series are obtained from the AI series by incorporating the additional $\bb{Z}\,(\text{if } N\,{=}\,3 \text{ or } N\,{\geq}\,5)$ or $\bb{Z}^{2}\, (\text{if } N\,{=}\,4)$ factors in the homotopy groups.

The $\bb{Z}$ and $\bb{Z}_{2}$ invariants listed in \eq{eq.res_BDI_3D} are analogs of those listed in \eq{eq.res_AI_3D}; hence, the same identification with Pontryagin indices applies as explained therein.
Since the chiral symmetry doubles the number of bands, there are more integer Pontryagin indices to keep track of for class BDI.

For example, for $N=5$ the gap-forgetting maps are
\begin{equation}
\begin{array}{ccccc}
 (5)&\rightsquigarrow&(3,2)&\rightsquigarrow&(2,1,2)\\
 \bb{Z}&\longleftarrow&\bb{Z}\times\bb{Z}_2&\xleftarrow{\ \mathrm{id}\,\times\bmod 2\ }&\bb{Z}^2.
\end{array}
\label{mgt:eq:BDI3-series}
\end{equation}
The first map is the projection onto the winding number of the relative frame $AB^{-1}\in\mathrm{O}(5)$ [\eq{mgt:eq:product-homeomorphism}], which is the invariant of the single-gap system; the second acts on the remaining factor as in class AI [\eq{mgt:eq:AI3-series}].

\subsubsection*{Class BDI, dimension \texorpdfstring{$d=4$}{d=4} (mixed)}

In analogy with the former analysis in lower dimensions, the quotient part of $\pi_4[\cl{BDI}]$ attains additional factors when compared against $\pi_4[\cl{AI}]$, while the kernel part remains unchanged.
Specifically,
\begin{subequations}\label{eq.quot_ker_BDI_4D}
\begin{align}
    \ker i_3 &\simeq \bb{Z}^{m_1},
    \qquad
    \coker i_4 \simeq \bb{Z}_{2}^{m_2},
\\
    m_1 &=
    \begin{cases}
        0 & (r_1+r_2=K) \\
        0 & (N=4) \\
        K-r_1-r_2+r_4-1 & (\text{otherwise}),
    \end{cases}
    \label{eq.quot_ker_BDI_4D_m1}
\\
    m_2 &=
    \begin{cases}
        0 & (N=1,2)\\
        2 & (N=3, r_3=0) \\
        1 & (N=3, r_3=1) \\
        4 & (N=4, r_3=r_4=0) \\
        3 & (N=4, r_3=1) \\
        2 & (N=4, r_4=1) \\
        2 & (N=5, \sum_{i=1}^{3}r_i = K)\\
        1 & (N=5, \sum_{i=1}^{3}r_i < K)\\
        0 & (N\geq 6),
    \end{cases}
    \label{eq.quot_ker_BDI_4D_m2}
\end{align}
\end{subequations}
The accordance of the value of $m_2$ with the exponents in \eq{eq.res_BDI_3D} for low $N$ is due to the fact that the homotopy groups $\pi_3[\mathrm{O}(N)]$ and $\pi_4[\mathrm{O}(N)]$ have the following simple relation for $1\leq N\leq 5$:
\begin{gather}
    \pi_4[\mathrm{O}(N)] = \pi_3[\mathrm{O}(N)]\otimes \bb{Z}_{2}.
\end{gather}
That is, the abelian group $\pi_4[\mathrm{O}(N)]$ is obtained by replacing all copies of $\bb{Z}$ in $\pi_3[\mathrm{O}(N)]$ by $\bb{Z}_{2}$. However, it is clear from rows~2--5 of Table~\ref{tab:inclusion-maps} that the consecutive inclusion homomorphisms
\begin{gather}
    \pi_d[\mathrm{O}(3)] \xrightarrow{\Delta} \pi_d[\mathrm{O}(4)] \xrightarrow{\Sigma} \pi_d[\mathrm{O}(5)]
\end{gather}
produce a different result for $d=3$ and $d=4$: For $d=3$, the resulting homomorphism is multiplication by 2. However, since multiplication by 2 acts by the zero map on $\bb{Z}_{2}$, the homomorphism itself becomes zero for $d=4$. For $N=5$ and $r_3\geq1$, for instance, this turns one factor $\bb{Z}$ of $\pi_3$ into $\bb{Z}_2$ [the $\bb{Z}\times\bb{Z}_2$ of \eq{eq.res_BDI_3D}], whereas the corresponding factor $\bb{Z}_2$ of $\pi_4$ stays intact, so that $m_2=2$ still equals the number of factors in \eq{eq.res_BDI_3D}. The agreement ends only at $N\geq6$, where $\pi_4[\mathrm{O}(N)]=0$.

By collecting both the quotient and the kernel contribution to the topological invariant, we find
\begin{gather}
    \pi_4[\cl{BDI}] \simeq \bb{Z}^{m_1}\times \bb{Z}_{2}^{m_2}
        \label{eq.res_BDI_4D}
\end{gather}
with the exponents $m_1, m_2$ given by \eq{eq.quot_ker_BDI_4D}.
Representative subdivision series are
\begin{equation}
\begin{aligned}
&\begin{array}{@{}c@{\;}c@{\;}c@{\;}c@{\;}c@{\;}c@{\;}c@{\;}c@{\;}c@{\;}@{}}
 (5)&\rightsquigarrow&(4,1)&\rightsquigarrow&(3,1,1)&\rightsquigarrow&(2,1,1,1)&\rightsquigarrow&(1^{5})\\
 \bb{Z}_{2}&&\bb{Z}\times \bb{Z}_{2}&&\bb{Z}_{2}^{2}&&\bb{Z}_{2}^{2}&&\bb{Z}_{2}^{2}
\end{array}\\[5pt]
&\begin{array}{@{}c@{\;}c@{\;}c@{\;}c@{\;}c@{\;}c@{\;}c@{\;}c@{\;}c@{\;}@{}}
 (6)&\rightsquigarrow&(3,3)&\rightsquigarrow&(3,1,2)&\rightsquigarrow&(2,1,1,2)&\rightsquigarrow&(1^{6})\\
 0&&\bb{Z}&&0&&0&&0
\end{array}
\end{aligned}
\label{eq.BDI_4D_series}
\end{equation}
The first series ($N=5$) contains both types of charges. The second series, which is listed in Table~\ref{table.summary}, is the series of class AI in \eq{eq.AI_4D_series} preceded by the trivial charge of the single-gap system.

In the first series, the gap-forgetting map from $(3,1,1)$ to $(4,1)$ is
\begin{equation}
\begin{array}{ccc}
 (4,1)&\rightsquigarrow&(3,1,1)\\
 \bb{Z}\times\bb{Z}_2&\xleftarrow{\ (\eta,\zeta)\,\mapsto\,(0,\eta)\ }&\bb{Z}_2^2,
\end{array}
\label{mgt:eq:BDI4-map}
\end{equation}
where $\eta\in\pi_4[\mathrm{O}(5)]=\bb{Z}_2$ belongs to the relative frame [\eq{mgt:eq:product-homeomorphism}] and $\zeta$ to the class-AI factor; in $\bb{Z}\times\bb{Z}_2$ the relative frame gives the factor $\bb{Z}_2$.
The map is the identity on this factor and zero on the other, as in class AI [\eq{mgt:eq:AI4-series}]: a four-band group with a nonzero integer charge cannot be subdivided into a three-band group and a single band. Note that the single-gap system with $N=4$ has the classifying space $\mathrm{O}(4)$ and therefore the charge $\bb{Z}_2^2$ without an integer; its subdivisions $(4)\rightsquigarrow(3,1)\rightsquigarrow(1^4)$ have the charges $\bb{Z}_2^2$,~$\bb{Z}_2^3$,~and~$\bb{Z}_2^4$.

\subsection{One to four dimensions: Class CII}
\label{sec.res_compute_CII}
Symmetry class CII supports stable single-gap topological invariants in dimensions $d=3$ and $d=4$, namely
\begin{subequations}
\begin{align}
    W_{3D} &\in \pi_3[\cl{CII}] = \bb{Z},
\label{eqn:CII-stable-3D-Wind}
\\
    W_{4D} &\in \pi_4[\cl{CII}] = \bb{Z}_{2}.
\label{eqn:CII-stable-4D-Wind}
\end{align}
\end{subequations}
The $\bb{Z}$ invariant in 3D is the usual matrix winding number, while the $\bb{Z}_2$-valued invariant in 4D is the Freudenthal lift invariant $\pi_4[\mathrm{Sp}(N\,{\geq}\,2)]$; see Table~\ref{table.invariants}.
The same group $\pi_4[\mathrm{SU}(2)]=\bb{Z}_2$ underlies Witten's global anomaly of $\mathrm{SU}(2)$ gauge theory, which concerns gauge transformations on $\bb{S}^4$~\cite{Witten:1982}; whether the anomaly occurs depends on the fermion content, so the relation is a common homotopy group rather than an identification.
Since $\mathrm{SU}(2)=\mathrm{Sp}(1)$ and $\pi_4[\mathrm{Sp}(n)]=\bb{Z}_2$ stabilizes already at $n=1$, the invariant of class CII is the stable image of this group.

To analyze the delicate and multigap instances of class CII, we can apply a similar reasoning as used previously for the chiral classes AIII and BDI. Specifically,
$G_{\mathrm{CII}}$ has twice as many factors as $G_{\mathrm{AII}}$, and these additional factors appear in the quotient-type classes. The classifying space takes the form
\begin{gather}
    \mathfrak{X}_{\mathrm{CII}} = \frac{G_{\mathrm{CII}}}{H_{\mathrm{CII}}} = \frac{\mathrm{Sp}(n_1+\cdots+n_{K})^2}{\mathrm{Sp}(n_1) \times \cdots \times \mathrm{Sp}(n_{K})},
\end{gather}
and the long exact sequence of homotopy groups reads
\begin{gather}
\label{cd.LES_CII}
\mbox{\begin{tikzcd}[ampersand replacement=\&]
    \bb{Z}_{2}^{K} \rar["i_4"] \&
    \bb{Z}_{2}^{2} \rar["p_4"]
    \dar[ phantom, ""{coordinate, name=Z4}] \&
    \pi_{4}[\mathfrak{X}_{\mathrm{CII}}] \ar[dll,"\delta_4" near start, rounded corners, to path={ -- ([xshift=3ex]\tikztostart.east)
    |- (Z4) [near end]\tikztonodes
    -| ([xshift=-3ex]\tikztotarget.west)
    -- (\tikztotarget)}] \\
    \bb{Z}^{K} \rar["i_3"] \&
    \bb{Z}^{2} \rar["p_3"] \dar[ phantom, ""{coordinate, name=Z3}] \& \pi_{3}[\mathfrak{X}_{\mathrm{CII}}] \ar[dll,"\delta_3" near start, rounded corners, to path={ -- ([xshift=3ex]\tikztostart.east)
    |- (Z3) [near end]\tikztonodes
    -| ([xshift=-3ex]\tikztotarget.west)
    -- (\tikztotarget)}] \\
    0 \rar["i_2"] \&
    0 \rar["p_2"] \dar[ phantom, ""{coordinate, name=Z2}]
    \& \pi_2[\mathfrak{X}_{\mathrm{CII}}] \ar[dll,"\delta_2" near start, rounded corners, to path={ -- ([xshift=3ex]\tikztostart.east)
    |- (Z2) [near end]\tikztonodes
    -| ([xshift=-3ex]\tikztotarget.west)
    -- (\tikztotarget)}] \\
    0 \rar["i_1"] \&
    0 \rar["p_1"] \dar[ phantom, ""{coordinate, name=Z1}]
    \& \pi_1[\mathfrak{X}_{\mathrm{CII}}] \ar[dll,"\delta_1" near start, rounded corners, to path={ -- ([xshift=3ex]\tikztostart.east)
    |- (Z1) [near end]\tikztonodes
    -| ([xshift=-3ex]\tikztotarget.west)
    -- (\tikztotarget)}] \\
    0 \rar \&
    0 \rar \& 0.
\end{tikzcd}}
\end{gather}
\subsubsection*{Class CII, dimension \texorpdfstring{$d=1,2$}{d=1,2} (trivial)}
For any choice of band statistics, one trivially obtains
\begin{gather}
    \pi_{1}[\mathfrak{X}_{\mathrm{CII}}] \simeq \pi_{2}[\mathfrak{X}_{\mathrm{CII}}]
    \simeq 0.
\end{gather}
\subsubsection*{Class CII, dimension \texorpdfstring{$d=3$}{d=3} (quotient)}
The diagonal homomorphism $i_3$ in the sequence Eq.~(\ref{cd.LES_CII}) ensures that quotient-type topology in $d=3$ is given by
\begin{gather}
    \pi_{3}[\mathfrak{X}_{\mathrm{CII}}]
    \simeq \bb{Z}
\end{gather}
irrespective of the partitioning of bands.
This is the single-gap 3D winding number previously specified for the stable limit in Eq.~(\ref{eqn:CII-stable-3D-Wind}), which survives in the multigap case as well.
Hence the charge is not changed by subdivision.

\subsubsection*{Class CII, dimension \texorpdfstring{$d=4$}{d=4} (mixed)}
The topological invariant in $d=4$ has both a kernel-type contribution $\bb{Z}^{K-1}$ as well as a quotient-type contribution $\bb{Z}_2$; therefore,
\begin{gather}
    \pi_4[\mathfrak{X}_{\mathrm{CII}}]
    \simeq \bb{Z}^{K-1} \times \bb{Z}_{2}.
\end{gather}
The $\bb{Z}_{2}$ contribution corresponds to the single-gap invariant in Eq.~(\ref{eqn:CII-stable-4D-Wind}) which persists in the stable limit, and each $\bb{Z}$ factor corresponds to the second Chern number of an occupied band group (subject to the constraint that their sum over all occupied band groups vanishes).
A representative subdivision series is
\begin{equation}
\begin{aligned}
&\begin{array}{@{}c@{\;}c@{\;}c@{\;}c@{\;}c@{\;}c@{\;}c@{\;}c@{\;}c@{\;}@{}}
 (6)&\rightsquigarrow&(4,2)&\rightsquigarrow&(2,2,2)&\rightsquigarrow&(2,1,1,2)&\rightsquigarrow&(1^{6})\\
 \bb{Z}_{2}&&\bb{Z}\times \bb{Z}_{2}&&\bb{Z}^{2}\times \bb{Z}_{2}&&\bb{Z}^{3}\times \bb{Z}_{2}&&\bb{Z}^{5}\times \bb{Z}_{2}
\end{array}
\end{aligned}
\label{eq.CII_4D_series}
\end{equation}
which is listed in Table~\ref{table.summary}.

The gap-forgetting maps are the identity on the $\bb{Z}_2$ factor and add the second Chern numbers of the merged band groups, as in class AII [\eq{mgt:eq:AII4-map}]. For example, $(2)\rightsquigarrow(1,1)$ gives the projection $\bb{Z}\times\bb{Z}_2\to\bb{Z}_2$. Subdivision therefore cannot remove the $\bb{Z}_2$ invariant; it only adds relative second Chern numbers.
\subsection{One to four dimensions: Class D}
\label{sec.res_compute_D}
The only stable single-gap invariant in class D in the considered range of dimensions is the first Chern number
\begin{gather}
	c_1 \in \pi_2[\mathfrak{X}_{\mathrm{D}}] = 2\bb{Z} \simeq \bb{Z}
\end{gather}
in $d=2$ (which in this symmetry class is enforced to carry even values).
To study the extension to delicate and multigap systems, we consider the classifying space
\begin{gather}
    \mathfrak{X}_{\mathrm{D}} = \frac{G_{\mathrm{D}}}{H_{\mathrm{D}}} = \frac{\mathrm{O}(2n_1+\cdots+2n_{K})}{\mathrm{U}(n_1) \times \cdots \times \mathrm{U}(n_{K})},
\end{gather}
which leads to the long exact sequence
\begin{gather}
\label{cd.LES_D}
\mbox{\begin{tikzcd}[ampersand replacement=\&]
    \bb{Z}_{2}^{b_4} \rar["i_4"] \&
    \bb{Z}_{2}^{d_4} \rar["p_4"]
    \dar[ phantom, ""{coordinate, name=Z4}] \&
    \pi_{4}[\mathfrak{X}_{\mathrm{D}}] \ar[dll,"\delta_4" near start, rounded corners, to path={ -- ([xshift=3ex]\tikztostart.east)
    |- (Z4) [near end]\tikztonodes
    -| ([xshift=-3ex]\tikztotarget.west)
    -- (\tikztotarget)}] \\
    \bb{Z}^{a_3} \rar["i_3"] \&
    \bb{Z}^{c_3} \rar["p_3"] \dar[ phantom, ""{coordinate, name=Z3}] \& \pi_{3}[\mathfrak{X}_{\mathrm{D}}] \ar[dll,"\delta_3" near start, rounded corners, to path={ -- ([xshift=3ex]\tikztostart.east)
    |- (Z3) [near end]\tikztonodes
    -| ([xshift=-3ex]\tikztotarget.west)
    -- (\tikztotarget)}] \\
    0 \rar["i_2"] \&
    0 \rar["p_2"] \dar[ phantom, ""{coordinate, name=Z2}]
    \& \pi_2[\mathfrak{X}_{\mathrm{D}}] \ar[dll,"\delta_2" near start, rounded corners, to path={ -- ([xshift=3ex]\tikztostart.east)
    |- (Z2) [near end]\tikztonodes
    -| ([xshift=-3ex]\tikztotarget.west)
    -- (\tikztotarget)}] \\
    \bb{Z}^{a_1} \rar["i_1"] \&
    \bb{Z}^{c_1}\times \bb{Z}_{2}^{d_1} \rar["p_1"] \dar[ phantom, ""{coordinate, name=Z1}]
    \& \pi_1[\mathfrak{X}_{\mathrm{D}}] \ar[dll,"\delta_1" near start, rounded corners, to path={ -- ([xshift=3ex]\tikztostart.east)
    |- (Z1) [near end]\tikztonodes
    -| ([xshift=-3ex]\tikztotarget.west)
    -- (\tikztotarget)}] \\
    0 \rar \&
    \bb{Z}_{2} \rar \& \pi_0[\mathfrak{X}_{\mathrm{D}}] \rar \& 0.
\end{tikzcd}}
\end{gather}
Since $2N=2n_1+2n_2+\dots+2n_K \geq 2$ is always even, we have
\begin{alignat}{2}
    c_1 &=
    \begin{cases}
        1 & (N=1) \\
        0 & (\ow),
    \end{cases} \quad
    &d_1 &=
    \begin{cases}
    0 & (N=1) \\
    1 & (\ow),
    \end{cases}
    \n
    c_3 &=
    \begin{cases}
        0 & (N=1) \\
        2 & (N=2) \\
        1 & (\ow),
    \end{cases} \quad
    &d_4 &=
    \begin{cases}
        2 & (N=2) \\
        0 & (\ow).
    \end{cases}
\label{eq.abcd_D_1}
\end{alignat}
The numbers $a_1$, $a_3$, and $b_4$ are the same as in class A [see~\eq{eq.abcd_A}], namely
\begin{gather}
    a_1 = K, \quad a_3 = K-r_1, \quad b_4 = r_2.
\label{eq.abcd_D_2}
\end{gather}
\subsubsection*{Class D, dimension \texorpdfstring{$d=1$}{d=1} (trivial)}

Following the homomorphism data in rows~11 and~12 of Table~\ref{tab:inclusion-maps}, we find that the map $i_1$ is either one of the two functions
\begin{subequations}
    \label{eqn:D-i1-homomorph}
\begin{align}
    i_1: \bb{Z}^{a_1} &\to \bb{Z}
\n
    \bm{z} &\mapsto \sum_{i=1}^{a_1} z_i
\\
    i_1: \bb{Z}^{a_1} &\to \bb{Z}_{2}
\n
    \bm{z} &\mapsto \sum_{i=1}^{a_1} z_i \mod 2
    \label{eqn:D-i1-homo2}
\end{align}
\end{subequations}
depending on whether $N=1$ or $N>1$. As $i_1$ is surjective in both cases, the $d=1$ quotient-type topology is trivial for any partitioning of the bands; therefore,
\begin{gather}
    \pi_1[\cl{D}] \simeq 0.
\end{gather}
\subsubsection*{Class D, dimension \texorpdfstring{$d=2$}{d=2} (kernel)}

We further read from Eq.~(\ref{eqn:D-i1-homomorph}) that the kernel-type topology in $d=2$ is specified by
\begin{gather}
    \pi_2 [\mathfrak{X}_{\mathrm{D}}]
    \simeq
    \begin{cases}
        0 & (N=1) \\
        \bb{Z}^{K} & (\ow).
    \end{cases}
    \label{D2d}
\end{gather}
Each $\bb{Z}$ contribution corresponds to the first Chern number carried by an occupied band group.

We discuss the generators of $\bb{Z}^K$ in \eq{D2d}. In the single-gap limit ($K=1$) the Chern number is constrained to be even. In the multigap case, the Chern numbers of the band groups can be arbitrary, with only their \emph{sum} constrained to be even, as can be seen from \eq{eqn:D-i1-homo2}.
In terms of the $K$ Chern numbers of the individual occupied band groups, one of the $K$ generators of $\mathbb{Z}^K$ in Eq.~(\ref{D2d}) corresponds to the Chern number arrangement of the form $(2,0,0,\ldots)$, while the remaining $K-1$ terms correspond to Chern number arrangements of the form $(1,-1,0,0,\ldots)$, $(0,1,-1,0,\ldots)$, and so on.

A representative subdivision series is
\begin{equation}
\begin{aligned}
&\begin{array}{@{}c@{\;}c@{\;}c@{\;}c@{\;}c@{\;}c@{\;}c@{\;}c@{\;}c@{\;}@{}}
 (6)&\rightsquigarrow&(4,2)&\rightsquigarrow&(2,2,2)&\rightsquigarrow&(2,1,1,2)&\rightsquigarrow&(1^{6})\\
 \bb{Z}&&\bb{Z}^{2}&&\bb{Z}^{3}&&\bb{Z}^{4}&&\bb{Z}^{6}
\end{array}
\end{aligned}
\label{eq.D_2D_series}
\end{equation}
which is listed in Table~\ref{table.summary}.

Forgetting a gap adds the Chern numbers of the two merged band groups. For example,
\begin{equation}
\begin{array}{ccc}
 (2)&\rightsquigarrow&(1,1)\\
 c_1+c_2&\longleftarrow&(c_1,c_2),
\end{array}
\label{mgt:eq:D2-refinement}
\end{equation}
which maps the lattice $\{(c_1,c_2):c_1+c_2\in2\bb{Z}\}$ onto $2\bb{Z}$. Its kernel, the charges $(t,-t)$ with $t\in\bb{Z}$, consists of the distinctions that exist only while the gap is open.

\subsubsection*{Class D, dimension \texorpdfstring{$d=3$}{d=3} (quotient)}

Equations~\eqref{eq.abcd_D_1}--\eqref{eq.abcd_D_2} together with the homomorphism data in rows~13 and~14 of Table~\ref{tab:inclusion-maps} imply that the map $i_3$ is given by
\begin{subequations}
\begin{alignat}{2}
    &i_3: 0\to \bb{Z}^{c_3}
    && (r_1=K),
\\ \mbox{}
\n
    &i_3: \bb{Z} \to \bb{Z}\times\bb{Z}
\n
    &\quad\;\;\; 1 \mapsto (1,0)
    \qquad && (N=2, K=1),
\\ \mbox{}
\n
    &i_3: \bb{Z}^{a_3>0} \to \bb{Z}
\n
    &\qquad \bm{z} \mapsto \sum_{i=1}^{a_3} z_{i}
    \qquad && (\ow).
\end{alignat}
\end{subequations}
As a result,
\begin{subequations}
\begin{align}
    \pi_3 [\mathfrak{X}_{\mathrm{D}}]
    & \simeq
    \begin{cases}
        0 & (N=1) \\
        \bb{Z}^{2} & (N=2, r_1=K=2) \\
        \bb{Z} & (N=2, r_2=K=1) \\
        \bb{Z} & (N\geq 3, r_1=K)\\
        0 & (\ow),
    \end{cases}
        \label{eq.res_D3D}
\end{align}
\end{subequations}
Representative subdivision series are
\begin{equation}
\begin{aligned}
&\begin{array}{@{}c@{\;}c@{\;}c@{\;}@{}}
 (2)&\rightsquigarrow&(1,1)\\
 \bb{Z}&&\bb{Z}^{2}
\end{array}\\[5pt]
&\begin{array}{@{}c@{\;}c@{\;}c@{\;}c@{\;}c@{\;}c@{\;}c@{\;}c@{\;}c@{\;}@{}}
 (6)&\rightsquigarrow&(4,2)&\rightsquigarrow&(2,2,2)&\rightsquigarrow&(2,1,1,2)&\rightsquigarrow&(1^{6})\\
 0&&0&&0&&0&&\bb{Z}
\end{array}
\end{aligned}
\label{eq.D_3D_series}
\end{equation}
the second of which is listed in Table~\ref{table.summary}: for $N\geq3$, a nontrivial charge exists only when all bands are separated.
To identify these invariants with known ones, we first notice that we can replace the group $\mathrm{O}(4)$ by its connected component $\mathrm{SO}(4)$ and $\mathrm{U}(2)$ by $\mathrm{SU}(2)$. This is because the corresponding inclusion maps
\begin{gather}
    i: \mathrm{SO}(4) \hookrightarrow \mathrm{O}(4),
    \qquad
    i: \mathrm{SU}(2) \hookrightarrow \mathrm{U}(2)
\end{gather}
induce the identity map of homotopy groups $\pi_3[\mathrm{SO}(4)] = \pi_3[\mathrm{O}(4)] = \bb{Z}\times \bb{Z}$ and $\pi_3[\mathrm{SU}(2)] = \pi_3[\mathrm{U}(2)] = \bb{Z}$. Therefore, the topological charge for the $N=2, r_2=1$ system can be derived from the third homotopy group of the space $\mathrm{SO}(4)/\mathrm{SU}(2) \simeq \bb{S}^{3}/\bb{Z}_{2}$. The interpretation of the invariant is again the Pontryagin index $\pi_3[\bb{S}^{3}/\bb{Z}_{2}]\simeq \pi_3[\bb{S}^{3}]\simeq \bb{Z}$.

For systems with $N=2$ and $r_1=2$, the charges are the real Hopf invariants in $\pi_3[\mathrm{SO(4)}/\mathrm{U}(1)^2]\simeq \pi_3[\bb{S}^{2}\times \bb{S}^{2}]\simeq \bb{Z}^{2}$.
Finally, for $N>2$, the $\bb{Z}$ invariant is the three-dimensional winding number of the $\textrm{O}(2N)$ matrix.
For $N\geq3$, a unitary change of basis within a band group of two or more bands can shift the winding number by any integer, which is why the charge appears only for separated bands. For $N=2$, forgetting the gap of $(1,1)$ corresponds to the projection of $\bb{S}^2\times\bb{S}^2$ onto one of the two spheres, which induces the projections $\bb{Z}^2\to\bb{Z}$ in $d=3$ and $\bb{Z}_2^2\to\bb{Z}_2$ in $d=4$.

\subsubsection*{Class D, dimension \texorpdfstring{$d=4$}{d=4} (mixed)}

Splitting $\pi_4[\cl{D}]$ into the kernel and cokernel part, we find
\begin{subequations}
\begin{align}
    \ker i_3 &=
    \begin{cases}
        0 & (r_1=K) \\
        0 & (N=2, r_2=K=1) \\
        \bb{Z}^{m} & (\ow),
    \end{cases}
    \\
    m &= K-r_1-1,
\\
    \coker i_4 &=
    \begin{cases}
    \bb{Z}_{2}^{2} & (N=2, r_2=0) \\
    \bb{Z}_{2} & (N=2, r_2=K=1) \\
    0 & (\ow).
    \end{cases}
\end{align}
\end{subequations}
The resulting classification is
\begin{subequations}
\begin{align}
    \pi_4[\cl{D}] &\simeq
    \begin{cases}
        0 & (N=1) \\
        \bb{Z}_{2}^{2} & (N=2, r_1=K=2)\\
        \bb{Z}_{2} & (N=2, r_2=K=1) \\
        0 & (N\geq 3, r_1=K) \\
        \bb{Z}^{m} & (\ow),
    \end{cases}
\\
    m &= K-r_1-1.
\end{align}
\end{subequations}
Representative subdivision series are
\begin{equation}
\begin{aligned}
&\begin{array}{@{}c@{\;}c@{\;}c@{\;}@{}}
 (2)&\rightsquigarrow&(1,1)\\
 \bb{Z}_{2}&&\bb{Z}_{2}^{2}
\end{array}\\[5pt]
&\begin{array}{@{}c@{\;}c@{\;}c@{\;}c@{\;}c@{\;}c@{\;}c@{\;}c@{\;}c@{\;}@{}}
 (6)&\rightsquigarrow&(4,2)&\rightsquigarrow&(2,2,2)&\rightsquigarrow&(2,1,1,2)&\rightsquigarrow&(1^{6})\\
 0&&\bb{Z}&&\bb{Z}^{2}&&\bb{Z}&&0
\end{array}
\end{aligned}
\label{eq.D_4D_series}
\end{equation}
the second of which is listed in Table~\ref{table.summary} and coincides with the series of class AIII in \eq{eq.AIII_4D_series}.
Each copy of $\bb{Z}$ corresponds to the second Chern number of an occupied band group containing two or more bands, subject to the constraint that the sum over all occupied band groups vanishes. For $N=2$, each $\bb{Z}_2$ is a Freudenthal invariant, coming either from the single sphere in $\mathrm{SO(4)/U(2)} \simeq \bb{S}^2$ or from the two spheres in $\mathrm{SO(4)/U(1)\times U(1)} \simeq \bb{S}^2 \times \bb{S}^2$.
As in class A [\eq{mgt:eq:A4-map}], the gap-forgetting maps in the last two steps of the second series are not surjective: a two-band group with a nonzero second Chern number cannot be subdivided into two single bands.
\subsection{One to four dimensions: Class C}
\label{sec.res_compute_C}
The stable single-gap invariants include the first Chern number,
\begin{gather}
    c_1 \in {\pi_2}[\mathfrak{X}_{\mathrm{C}}] = \bb{Z},
\end{gather}
together with the 3D and the 4D winding numbers
\begin{subequations}
\begin{align}
    W_{3D} \in \pi_3[\cl{C}] &= \bb{Z}_2,
    \label{eq.c_3D_winding}
\\
    W_{4D} \in \pi_4[\cl{C}] &= \bb{Z}_{2}.
    \label{eq.c_4D_Freu}
\end{align}
\end{subequations}
More precisely, \eq{eq.c_3D_winding} is the integer 3D winding number $\pi_3[\mathrm{Sp}(N)]$ modulo $2$, since rotation of band groups can shift the winding number by a multiple of $2$: $i_3(\pi_3[\mathrm{U}(n)]) = 2\bb{Z}$. This is analogous to how the delicate $\bb{Z}_{2}$ invariant arises in \eq{eq.res_AI_3D} through the multiplication-by-2 map \eqref{eq.mult_by_2}.
On the other hand, the 4D winding number \eqref{eq.c_4D_Freu} is the usual Freudenthal invariant. For the single-gap system, these $\bb{Z}_2$ invariants in three (for $N\geq2$) and four dimensions were obtained in Ref.~\cite{liu2017symmetry}, where a generalized particle-hole symmetry protects the Hopf insulator.

To investigate the extension to delicate and multigap systems, we consider the classifying space
\begin{gather}
    \mathfrak{X}_{\mathrm{C}} = \frac{G_{\mathrm{C}}}{H_{\mathrm{C}}} = \frac{\mathrm{Sp}(n_1+\cdots+n_{K})}{\mathrm{U}(n_1) \times \cdots \times \mathrm{U}(n_{K})},
\end{gather}
which results in the long exact sequence
\begin{gather}
        \label{cd.LES_C}
\mbox{\begin{tikzcd}[ampersand replacement=\&]
    \bb{Z}_{2}^{b_4} \rar["i_4"] \&
    \bb{Z}_{2} \rar["p_4"]
    \dar[ phantom, ""{coordinate, name=Z4}] \&
    \pi_{4}[\mathfrak{X}_{\mathrm{C}}] \ar[dll,"\delta_4" near start, rounded corners, to path={ -- ([xshift=3ex]\tikztostart.east)
    |- (Z4) [near end]\tikztonodes
    -| ([xshift=-3ex]\tikztotarget.west)
    -- (\tikztotarget)}] \\
    \bb{Z}^{a_3} \rar["i_3"] \&
    \bb{Z} \rar["p_3"] \dar[ phantom, ""{coordinate, name=Z3}] \& \pi_{3}[\mathfrak{X}_{\mathrm{C}}] \ar[dll,"\delta_3" near start, rounded corners, to path={ -- ([xshift=3ex]\tikztostart.east)
    |- (Z3) [near end]\tikztonodes
    -| ([xshift=-3ex]\tikztotarget.west)
    -- (\tikztotarget)}] \\
    0 \rar["i_2"] \&
    0 \rar["p_2"] \dar[ phantom, ""{coordinate, name=Z2}]
    \& \pi_2[\mathfrak{X}_{\mathrm{C}}] \ar[dll,"\delta_2" near start, rounded corners, to path={ -- ([xshift=3ex]\tikztostart.east)
    |- (Z2) [near end]\tikztonodes
    -| ([xshift=-3ex]\tikztotarget.west)
    -- (\tikztotarget)}] \\
    \bb{Z}^{a_1} \rar["i_1"] \&
    0 \rar["p_1"] \dar[ phantom, ""{coordinate, name=Z1}]
    \& \pi_1[\mathfrak{X}_{\mathrm{C}}] \ar[dll,"\delta_1" near start, rounded corners, to path={ -- ([xshift=3ex]\tikztostart.east)
    |- (Z1) [near end]\tikztonodes
    -| ([xshift=-3ex]\tikztotarget.west)
    -- (\tikztotarget)}] \\
    0 \rar \&
    0 \rar \& 0
\end{tikzcd}}
\end{gather}
where \eq{eq.abcd_D_2} continues to hold due to the identity of groups $H_{\mathrm{A}}=H_{\mathrm{D}}=H_{\mathrm{C}}$ (see the `multigap' row of Table~\ref{table:space}), i.e., the coefficients in the exponents are
\begin{gather}
    a_1 = K, \quad a_3 = K-r_1, \quad b_4 = r_2.
\label{eq.abcd_C}
\end{gather}
\subsubsection*{Class C, dimension \texorpdfstring{$d=1$}{d=1} (trivial)}
The sequence~(\ref{cd.LES_C}) implies that 1D systems are trivial:
\begin{gather}
    \pi_1 [\mathfrak{X}_{\mathrm{C}}]
    \simeq 0.
\end{gather}
\subsubsection*{Class C, dimension \texorpdfstring{$d=2$}{d=2} (kernel)}

The following part of the sequence in \eq{cd.LES_C}
\begin{gather}
\mbox{\begin{tikzcd}[ampersand replacement=\&]
    0 \ar[r] \&
    \pi_2[\cl{C}] \ar[r] \&
    \bb{Z}^{a_1} \ar[r] \&
    0
\end{tikzcd}}
\end{gather}
indicates that $\pi_2[\cl{C}] \simeq \bb{Z}^{a_1}$ with $a_1$ given by \eq{eq.abcd_C}. Thus,
\begin{gather}
    \pi_2 [\mathfrak{X}_{\mathrm{C}}]
    \simeq \bb{Z}^{K}
\end{gather}
with the integers interpretable as first Chern numbers of the individual band groups.
A representative subdivision series is
\begin{equation}
\begin{aligned}
&\begin{array}{@{}c@{\;}c@{\;}c@{\;}c@{\;}c@{\;}c@{\;}c@{\;}c@{\;}c@{\;}@{}}
 (6)&\rightsquigarrow&(4,2)&\rightsquigarrow&(2,2,2)&\rightsquigarrow&(2,1,1,2)&\rightsquigarrow&(1^{6})\\
 \bb{Z}&&\bb{Z}^{2}&&\bb{Z}^{3}&&\bb{Z}^{4}&&\bb{Z}^{6}
\end{array}
\end{aligned}
\label{eq.C_2D_series}
\end{equation}
which is listed in Table~\ref{table.summary}.

Unlike in class D, there is no parity condition on the sum of the Chern numbers, and unlike in class AIII, the sum need not vanish. Forgetting a gap adds the Chern numbers of the two merged band groups.

\subsubsection*{Class C, dimension \texorpdfstring{$d=3$}{d=3} (quotient)}

The homotopy group $\pi_3[\cl{C}] \simeq \coker i_3$ is of the quotient type.
The inclusion homomorphism $i_3$ is zero if $a_3=K-r_1=0$. Otherwise,
\begin{align}
    i_3 : \bb{Z}^{a_3} &\to \bb{Z}
    \n
    \bm{z} &\mapsto 2\sum_{i=1}^{a_3} z_i,
\end{align}
so that $\img i_3 = 2\bb{Z} \subset \bb{Z}$. Hence,
\begin{gather}
    \pi_3[\mathfrak{X}_ {\mathrm{C}}]
    \simeq
    \begin{cases}
        \bb{Z} & (r_1=K) \\
        \bb{Z}_{2} & \text{otherwise}
    \end{cases}
\end{gather}
When $r_1 = K$, there are only $\mathrm{U}(1)$ quotients which cannot reduce the integer winding number of $\mathrm{Sp}(n)$. As soon as any band group contains two or more bands, reduction modulo $2$ occurs. The $\bb{Z}_{2}$-value of the stable invariant in \eq{eq.c_3D_winding} is a special case of this phenomenon. A representative subdivision series is
\begin{equation}
\begin{aligned}
&\begin{array}{@{}c@{\;}c@{\;}c@{\;}c@{\;}c@{\;}c@{\;}c@{\;}c@{\;}c@{\;}@{}}
 (6)&\rightsquigarrow&(4,2)&\rightsquigarrow&(2,2,2)&\rightsquigarrow&(2,1,1,2)&\rightsquigarrow&(1^{6})\\
 \bb{Z}_{2}&&\bb{Z}_{2}&&\bb{Z}_{2}&&\bb{Z}_{2}&&\bb{Z}
\end{array}
\end{aligned}
\label{eq.C_3D_series}
\end{equation}
which is listed in Table~\ref{table.summary}. In its last step, the gap-forgetting map is the reduction modulo two, $\bb{Z}\to\bb{Z}_2$.

\subsubsection*{Class C, dimension \texorpdfstring{$d=4$}{d=4} (mixed)}

The inclusion homomorphism $i_4$ is always zero, as we see from row~17 of Table~\ref{tab:inclusion-maps}, which implies $\coker i_4 \simeq \bb{Z}_{2}$.
On the other hand, $\ker i_3 \simeq 0$ or $\bb{Z}^{a_3-1}$ depending on whether $a_3=0$ or $a_3\geq 1$, respectively. Hence,
\begin{gather}
    \pi_4[\cl{C}] \simeq
    \begin{cases}
        \bb{Z}_{2} & (r_1=K) \\
        \bb{Z}^{m}\times \bb{Z}_{2} & (\ow),
    \end{cases} \n
    m = K-r_1-1.
    \label{eqn:class-C-pi4result}
\end{gather}
The $\bb{Z}$ factors are second Chern numbers of the individual band groups. Only band groups with two or more bands can contribute this topology, and we have a constraint that the sum of all is zero, explaining the exponent $m=K-r_1 -1$. On the other hand, the $\bb{Z}_2$ invariant corresponds to the Freudenthal (or the stable Freudenthal lift) invariant in Eq.~(\ref{eq.c_4D_Freu}).
A representative subdivision series is
\begin{equation}
\begin{aligned}
&\begin{array}{@{}c@{\;}c@{\;}c@{\;}c@{\;}c@{\;}c@{\;}c@{\;}c@{\;}c@{\;}@{}}
 (6)&\rightsquigarrow&(4,2)&\rightsquigarrow&(2,2,2)&\rightsquigarrow&(2,1,1,2)&\rightsquigarrow&(1^{6})\\
 \bb{Z}_{2}&&\bb{Z}\times \bb{Z}_{2}&&\bb{Z}^{2}\times \bb{Z}_{2}&&\bb{Z}\times \bb{Z}_{2}&&\bb{Z}_{2}
\end{array}
\end{aligned}
\label{eq.C_4D_series}
\end{equation}
which is listed in Table~\ref{table.summary}.

For example, for $N=4$,
\begin{equation}
\begin{array}{ccccc}
 (4)&\rightsquigarrow&(2,2)&\rightsquigarrow&(2,1,1)\\
 \bb{Z}_2&\longleftarrow&\bb{Z}\times\bb{Z}_2&\longleftarrow&\bb{Z}_2.
\end{array}
 \label{mgt:eq:C4-series}
\end{equation}
Both maps are the identity on the $\bb{Z}_2$ factor. The second map is not surjective, so a nonzero second Chern number obstructs the subdivision of a two-band group, as in class A. The last system is nevertheless nontrivial: the disappearance of the kernel-type charge does not remove the $\bb{Z}_2$ invariant.
\subsection{One to four dimensions: Class DIII}
\label{sec.res_compute_DIII}
Within the considered range of dimensions, class DIII exhibits only one stable single-gap invariant; namely, the
1D winding number
\begin{gather}
	W_{1D} \in \pi_1[\mathfrak{X}_{\mathrm{DIII}}] = 2\bb{Z} \simeq \bb{Z}
\end{gather}
which is enforced to exhibit even values.

To study delicate and multigap topology in this symmetry class, we start with the classifying space
\begin{gather}
    \mathfrak{X}_{\mathrm{DIII}} = \frac{G_{\mathrm{DIII}}}{H_{\mathrm{DIII}}} = \frac{\mathrm{U}(2n_1+\cdots+2n_{K})}{\mathrm{Sp}(n_1)\times\cdots\times \mathrm{Sp}(n_{K})},
\end{gather}
that leads to the long exact sequence
\begin{gather}
\label{cd.LES_DIII}
\mbox{\begin{tikzcd}[ampersand replacement=\&]
    \bb{Z}_{2}^{K} \rar["i_4"] \&
    \bb{Z}_{2}^{d_4} \rar["p_4"]
    \dar[ phantom, ""{coordinate, name=Z4}] \&
    \pi_{4}[\mathfrak{X}_{\mathrm{DIII}}] \ar[dll,"\delta_4" near start, rounded corners, to path={ -- ([xshift=3ex]\tikztostart.east)
    |- (Z4) [near end]\tikztonodes
    -| ([xshift=-3ex]\tikztotarget.west)
    -- (\tikztotarget)}] \\
    \bb{Z}^{K} \rar["i_3"] \&
    \bb{Z} \rar["p_3"] \dar[ phantom, ""{coordinate, name=Z3}] \& \pi_{3}[\mathfrak{X}_{\mathrm{DIII}}] \ar[dll,"\delta_3" near start, rounded corners, to path={ -- ([xshift=3ex]\tikztostart.east)
    |- (Z3) [near end]\tikztonodes
    -| ([xshift=-3ex]\tikztotarget.west)
    -- (\tikztotarget)}] \\
    0 \rar["i_2"] \&
    0 \rar["p_2"] \dar[ phantom, ""{coordinate, name=Z2}]
    \& \pi_2[\mathfrak{X}_{\mathrm{DIII}}] \ar[dll,"\delta_2" near start, rounded corners, to path={ -- ([xshift=3ex]\tikztostart.east)
    |- (Z2) [near end]\tikztonodes
    -| ([xshift=-3ex]\tikztotarget.west)
    -- (\tikztotarget)}] \\
    0 \rar["i_1"] \&
    \bb{Z} \rar["p_1"] \dar[ phantom, ""{coordinate, name=Z1}]
    \& \pi_1[\mathfrak{X}_{\mathrm{DIII}}] \ar[dll,"\delta_1" near start, rounded corners, to path={ -- ([xshift=3ex]\tikztostart.east)
    |- (Z1) [near end]\tikztonodes
    -| ([xshift=-3ex]\tikztotarget.west)
    -- (\tikztotarget)}] \\
    0 \rar \&
    0 \rar \& 0
\end{tikzcd}}
\end{gather}
The only unspecified exponent in the sequence~\eqref{cd.LES_DIII} is %
\begin{gather}
    d_4 =
    \begin{cases}
        1 & (N=1) \\
        0 & (\ow).
    \end{cases}
\end{gather}
\subsubsection*{Class DIII, dimension \texorpdfstring{$d=1$}{d=1} (quotient)}
From the part
\begin{gather}
\mbox{\begin{tikzcd}[ampersand replacement=\&]
    0 \ar[r] \&
    \bb{Z} \ar[r] \&
    \pi_1[\cl{DIII}] \ar[r] \&
    0
\end{tikzcd}}
\end{gather}
embedded in the full sequence~\eqref{cd.LES_DIII}, we deduce the isomorphism
\begin{gather}
    \pi_1 [\mathfrak{X}_{\mathrm{DIII}}] \simeq \bb{Z}.
\end{gather}
This integer invariant is the single-gap 1D winding number.
It is not changed by subdivision.

\subsubsection*{Class DIII, dimension \texorpdfstring{$d=2,3$}{d=2,3} (trivial)}
The second homotopy group $\pi_2 [\mathfrak{X}_{\mathrm{DIII}}]$ lies between trivial groups, and the kernel contribution to $\pi_3 [\mathfrak{X}_{\mathrm{DIII}}]$ vanishes.
Furthermore, we find in row~18 of Table~\ref{tab:inclusion-maps} that $i_3$ is always surjective. As a result,
\begin{gather}
    \pi_2 [\mathfrak{X}_{\mathrm{DIII}}]
    \simeq \pi_3 [\mathfrak{X}_{\mathrm{DIII}}] \simeq 0.
\end{gather}
\subsubsection*{Class DIII, dimension \texorpdfstring{$d=4$}{d=4} (kernel)}
The map $i_4$ is always surjective, hence $\coker{i_4} \simeq 0$ contributes nothing to the homotopy group $\pi_4[\mathfrak{X}_{\mathrm{DIII}}]$. Since $i_3$ is the summation map
\begin{align}
    i_3: \bb{Z}^{K} &\to \bb{Z}
\n
    \bm{z} &\mapsto \sum_{i=1}^{K} z_i
\end{align}
the kernel-type topology in 4D is given by
\begin{gather}
    \pi_4 [\mathfrak{X}_{\mathrm{DIII}}] \simeq \bb{Z}^{K-1}.
\end{gather}
This result corresponds to second Chern numbers of the $K$ band groups, subject to the constraint that their sum vanishes. Note that, in contrast to the result for class $\textrm{C}$ in Eq.~(\ref{eqn:class-C-pi4result}), \emph{every} band group in class $\textrm{DIII}$ can carry a non-zero second Chern number when $K\geq2$.
The difference arises because the spinful time-reversal symmetry in class $\textrm{DIII}$ ensures that every band group consists of at least two (or a larger even number) of energy bands.
A representative subdivision series is
\begin{equation}
\begin{aligned}
&\begin{array}{@{}c@{\;}c@{\;}c@{\;}c@{\;}c@{\;}c@{\;}c@{\;}c@{\;}c@{\;}@{}}
 (6)&\rightsquigarrow&(4,2)&\rightsquigarrow&(2,2,2)&\rightsquigarrow&(2,1,1,2)&\rightsquigarrow&(1^{6})\\
 0&&\bb{Z}&&\bb{Z}^{2}&&\bb{Z}^{3}&&\bb{Z}^{5}
\end{array}
\end{aligned}
\label{eq.DIII_4D_series}
\end{equation}
which is listed in Table~\ref{table.summary} and coincides with the series of class AIII in $d=2$ [\eq{eq.AIII_2D_s}].

Forgetting a gap adds the second Chern numbers of the two merged band groups, as in class AII [\eq{mgt:eq:AII4-map}], and the corresponding map is surjective. For example, $(2)\rightsquigarrow(1,1)$ gives $0\leftarrow\bb{Z}$: the relative second Chern number of the two Kramers pairs is not visible in the single-gap system.
\subsection{One to four dimensions: Class CI}
\label{sec.res_compute_CI}
The stable single-gap invariants in the considered range of dimensions are
\begin{subequations}
\begin{alignat}{2}
    W_{1D} &\in \pi_1[\mathfrak{X}_{\mathrm{CI}}] = \bb{Z} &\quad& \text{(1D winding)},
\\
    w_2 &\in \pi_2[\mathfrak{X}_{\mathrm{CI}}] = \bb{Z}_{2} &\quad& \text{(2nd Stiefel-Whitney)},
\\
	W_{3D} &\in \pi_3[\mathfrak{X}_{\mathrm{CI}}] = \bb{Z}_{2} &\quad& \text{(3D winding)}.
\end{alignat}
\end{subequations}
In particular, the 3D winding number is preserved only modulo 2 upon gauge transformations.
To identify delicate and multigap topology in this symmetry class, we consider the classifying space
\begin{gather}
    \mathfrak{X}_{\mathrm{CI}} = \frac{G_{\mathrm{CI}}}{H_{\mathrm{CI}}} = \frac{\mathrm{U}(n_1+\cdots+n_{K})}{\mathrm{O}(n_1) \times \cdots \times \mathrm{O}(n_{K})},
\end{gather}
which leads to the long exact sequence
\begin{gather}
\label{cd.LES_CI}
\mbox{\begin{tikzcd}[ampersand replacement=\&]
    \bb{Z}_{2}^{b_4} \rar["i_4"] \&
    \bb{Z}_{2}^{d_4} \rar["p_4"]
    \dar[ phantom, ""{coordinate, name=Z4}] \&
    \pi_{4}[\mathfrak{X}_{\mathrm{CI}}] \ar[dll,"\delta_4" near start, rounded corners, to path={ -- ([xshift=3ex]\tikztostart.east)
    |- (Z4) [near end]\tikztonodes
    -| ([xshift=-3ex]\tikztotarget.west)
    -- (\tikztotarget)}] \\
    \bb{Z}^{a_3} \rar["i_3"] \&
    \bb{Z}^{c_3} \rar["p_3"] \dar[ phantom, ""{coordinate, name=Z3}] \& \pi_{3}[\mathfrak{X}_{\mathrm{CI}}] \ar[dll,"\delta_3" near start, rounded corners, to path={ -- ([xshift=3ex]\tikztostart.east)
    |- (Z3) [near end]\tikztonodes
    -| ([xshift=-3ex]\tikztotarget.west)
    -- (\tikztotarget)}] \\
    0 \rar["i_2"] \&
    0 \rar["p_2"] \dar[ phantom, ""{coordinate, name=Z2}]
    \& \pi_2[\mathfrak{X}_{\mathrm{CI}}] \ar[dll,"\delta_2" near start, rounded corners, to path={ -- ([xshift=3ex]\tikztostart.east)
    |- (Z2) [near end]\tikztonodes
    -| ([xshift=-3ex]\tikztotarget.west)
    -- (\tikztotarget)}] \\
    \bb{Z}^{a_1}\times \bb{Z}_{2}^{b_1} \rar["i_1"] \&
    \bb{Z} \rar["p_1"] \dar[ phantom, ""{coordinate, name=Z1}]
    \& \pi_1[\mathfrak{X}_{\mathrm{CI}}] \ar[dll,"\delta_1" near start, rounded corners, to path={ -- ([xshift=3ex]\tikztostart.east)
    |- (Z1) [near end]\tikztonodes
    -| ([xshift=-3ex]\tikztotarget.west)
    -- (\tikztotarget)}] \\
    \bb{Z}_{2}^{K} \rar \&
    0 \rar \& 0.
\end{tikzcd}}
\end{gather}
The coefficients in the exponents are specified through the band statistics as
\begin{alignat}{2}
    a_1 &= r_2, &\quad
    b_1 &= K-r_1-r_2,
\n
    a_3 &= K-r_1-r_2+r_4,
    &\quad
    b_4 &= r_3 + 2r_4 + r_5,
\n
    c_3 &=
    \begin{cases}
        0 & (N=1) \\
        1 & (\ow),
    \end{cases}
    &\quad
    d_4 &=
    \begin{cases}
        1 & (N=2) \\
        0 & (\text{otherwise}).
    \end{cases}
\end{alignat}
\subsubsection*{Class CI, dimension \texorpdfstring{$d=1$}{d=1} (mixed)}
\label{sec:CI-1D}
We notice from row~6 of Table~\ref{tab:inclusion-maps} that the map $i_1$ is zero, even if $a_1\neq 0$.
Therefore, the first homotopy group lies inside a short exact sequence between $\mathbb{Z}$ and $\mathbb{Z}_2^K$. Correspondingly,
the discussions about 1D mixed-type topology in Sec.~\ref{sec.mixed} imply the equation of cardinality
\begin{gather}
    |\pi_1 [\mathfrak{X}_{\mathrm{CI}}]|
    = |\bb{Z} \times \bb{Z}_{2}^{K}|.
    \label{eq.result_CI_1D_set}
\end{gather}
The group structure can be determined by further analysis, and we prove in Sec.~\ref{sec.nonabelian} that the group is abelian, but that it is not the direct product $\bb{Z}\times\bb{Z}_2^{K}$ as suggested by \eq{eq.result_CI_1D_set}.
Instead,
\begin{gather}
    \pi_1 [\mathfrak{X}_{\mathrm{CI}}]
    \simeq \bb{Z} \times \bb{Z}_{2}^{K-1}.
    \label{eq.res_CI_1D}
\end{gather}
The single $\bb{Z}$ factor is the single-gap 1D winding number, while the $\bb{Z}_{2}$ factors are copies of first Stiefel-Whitney classes (equivalently, $\pi$-Berry phases).
The winding number and the Berry phases are not independent. With $W\in\bb{Z}$ the winding number, normalized such that the generator of $\pi_1[\mathrm{U}(N)]$ has $W=2$, and $\epsilon_j\in\bb{Z}_2$ the Berry phase of the $j$-th band group in units of $\pi$,
\begin{equation}
 W\equiv\sum_{j=1}^{K}\epsilon_j \quad (\mathrm{mod}\ 2).
 \label{mgt:eq:CI1-parity-relation}
\end{equation}
This relation removes one factor of $\bb{Z}_2$ from the direct product; for $K=1$, \eq{eq.res_CI_1D} reduces to the single-gap result $\bb{Z}$.

Since \eq{eq.res_CI_1D} depends only on the number of gaps, each new gap adds one factor of $\bb{Z}_2$. A representative subdivision series is
\begin{equation}
\begin{aligned}
&\begin{array}{@{}c@{\;}c@{\;}c@{\;}c@{\;}c@{\;}c@{\;}c@{\;}c@{\;}c@{\;}@{}}
 (6)&\rightsquigarrow&(3,3)&\rightsquigarrow&(3,1,2)&\rightsquigarrow&(2,1,1,2)&\rightsquigarrow&(1^{6})\\
 \bb{Z}&&\bb{Z}\times \bb{Z}_{2}&&\bb{Z}\times \bb{Z}_{2}^{2}&&\bb{Z}\times \bb{Z}_{2}^{3}&&\bb{Z}\times \bb{Z}_{2}^{5}
\end{array}
\end{aligned}
\label{eq.CI_1D_series}
\end{equation}
which is listed in Table~\ref{table.summary}. Forgetting a gap preserves $W$ and adds the Berry phases of the two merged band groups, so the corresponding map is surjective.

\subsubsection*{Class CI, dimension \texorpdfstring{$d=2$}{d=2} (kernel)}
The vanishing of the map
$i_1$ leads to
\begin{equation}
\begin{aligned}
    \pi_2 [\mathfrak{X}_{\mathrm{CI}}]
    &\simeq \bb{Z}^{m_1} \times \bb{Z}_{2}^{m_2},
\\
    m_1 &= r_2,
\\
    m_2 &= K-r_1-r_2,
    \label{eq.res_CI_2D}
\end{aligned}
\end{equation}
where each copy of $\bb{Z}$ (of $\bb{Z}_{2}$) stands for the Euler (second Stiefel-Whitney) class of a band group comprising two (three or more) energy bands.
A representative subdivision series is
\begin{equation}
\begin{aligned}
&\begin{array}{@{}c@{\;}c@{\;}c@{\;}c@{\;}c@{\;}c@{\;}c@{\;}c@{\;}c@{\;}@{}}
 (6)&\rightsquigarrow&(3,3)&\rightsquigarrow&(3,1,2)&\rightsquigarrow&(2,1,1,2)&\rightsquigarrow&(1^{6})\\
 \bb{Z}_{2}&&\bb{Z}_{2}^{2}&&\bb{Z}\times \bb{Z}_{2}&&\bb{Z}^{2}&&0
\end{array}
\end{aligned}
\label{eq.CI_2D_series}
\end{equation}
which is listed in Table~\ref{table.summary}. In contrast to class AI, there is no constraint among the charges of different band groups [cf.\ \eq{mgt:eq:AI2-lattice}], because $i_1$ vanishes.

As in class AI, a three-band group can be subdivided into a two-band group and a single band, and the corresponding map is the reduction of the Euler number modulo two. For example,
\begin{equation}
\begin{array}{ccccc}
 (3)&\rightsquigarrow&(2,1)&\rightsquigarrow&(1,1,1)\\
 \bb{Z}_2&\xleftarrow{\ \bmod 2\ }&\bb{Z}&\xleftarrow{\ 0\ }&0.
\end{array}
 \label{mgt:eq:CI2-series}
\end{equation}
The last step is possible only if the Euler number vanishes: the change from $\bb{Z}$ to $0$ is an obstruction to subdividing the two-band group, not a loss of its Euler number.

\begin{table*}[t]
\centering
\renewcommand{\arraystretch}{1.05}
\begin{tabular}{@{}l@{\qquad}c@{\qquad}c@{\qquad}c@{\qquad}c@{\qquad}c@{}}
\hline\hline
Class & $\pi_0$ & $\pi_1$ & $\pi_2$ & $\pi_3$ & $\pi_4$\\
\hline
A & $0$ & $0$ & $\bb{Z}^{K-1}$ & $\begin{array}{@{}l@{\ \,}l@{}}\bb{Z} & (M=1)\\0 & (M\geq2)\end{array}$ & $\bb{Z}^{m_{\mathrm{U}}}$\\
\addlinespace[4pt]
AI & $0$ & $\begin{array}{@{}l@{\ \,}l@{}}\mathrm{Q}_N & (M=1)\\\bb{Z}_2^{K-1} & (M\geq2)\end{array}$ & $\begin{array}{@{}l@{\ \,}l@{}}0 & (M=1)\\\bb{Z}^{r_2} & (M=2)\\\bb{Z}^{r_2}\times\bb{Z}_2^{K-r_1-r_2-1} & (M\geq3)\end{array}$ & $\begin{array}{@{}l@{\ \,}l@{}}\bb{Z} & (M\leq2)\\\bb{Z}_2 & (M=3)\\0 & (M\geq4)\end{array}$ & $\bb{Z}^{m_{\mathrm{O}}}$\\
\addlinespace[4pt]
AII & $0$ & $0$ & $0$ & $0$ & $\bb{Z}^{K-1}$\\
\hline
AIII & $0$ & $\bb{Z}$ & $\bb{Z}^{K-1}$ & $\begin{array}{@{}l@{\ \,}l@{}}\bb{Z}^2 & (M=1)\\\bb{Z} & (M\geq2)\end{array}$ & $\bb{Z}^{m_{\mathrm{U}}}$\\
\addlinespace[4pt]
BDI & $\bb{Z}_2$ & $\begin{array}{@{}l@{\ \,}l@{}}\bb{Z}_2\times\mathrm{Q}_N & (M=1)\\\bb{Z}_2^{K} & (M\geq2)\end{array}$ & $\begin{array}{@{}l@{\ \,}l@{}}0 & (M=1)\\\bb{Z}^{r_2} & (M=2)\\\bb{Z}^{r_2}\times\bb{Z}_2^{K-r_1-r_2-1} & (M\geq3)\end{array}$ & $\begin{array}{@{}l@{\ \,}l@{}}\bb{Z}^2 & (M\leq2)\\\bb{Z}\times\bb{Z}_2 & (M=3)\\\bb{Z} & (M\geq4)\end{array}$ & $\bb{Z}^{m_{\mathrm{O}}}$\\
\addlinespace[4pt]
CII & $0$ & $0$ & $0$ & $\bb{Z}$ & $\bb{Z}^{K-1}\times\bb{Z}_2$\\
\hline
D & $\bb{Z}_2$ & $0$ & $\bb{Z}^{K}$ & $\begin{array}{@{}l@{\ \,}l@{}}\bb{Z} & (M=1)\\0 & (M\geq2)\end{array}$ & $\bb{Z}^{m_{\mathrm{U}}}$\\
\addlinespace[4pt]
C & $0$ & $0$ & $\bb{Z}^{K}$ & $\begin{array}{@{}l@{\ \,}l@{}}\bb{Z} & (M=1)\\\bb{Z}_2 & (M\geq2)\end{array}$ & $\bb{Z}^{m_{\mathrm{U}}}\times\bb{Z}_2$\\
\addlinespace[4pt]
DIII & $0$ & $\bb{Z}$ & $0$ & $0$ & $\bb{Z}^{K-1}$\\
\addlinespace[4pt]
CI & $0$ & $\bb{Z}\times\bb{Z}_2^{K-1}$ & $\bb{Z}^{r_2}\times\bb{Z}_2^{K-r_1-r_2}$ & $\begin{array}{@{}l@{\ \,}l@{}}\bb{Z} & (M\leq2)\\\bb{Z}_4 & (M=3)\\\bb{Z}_2 & (M\geq4)\end{array}$ & $\bb{Z}^{m_{\mathrm{O}}}$\\
\hline\hline
\end{tabular}
\caption{
Topological charges $\pi_d[\mathfrak{X}]$ of the ten classes for $N\geq6$ and arbitrary numbers of bands in the band groups. Here $M=\max_j n_j$ is the number of bands in the largest band group, so that $M=1$ and $M\leq2$ correspond to $r_1=K$ and $r_1+r_2=K$, respectively.
Furthermore, to achieve brevity, we have introduced $m_{\mathrm{U}}=\max(0,K-r_1-1)$ and $m_{\mathrm{O}}=\max(0,K-r_1-r_2+r_4-1)$.
The exceptions for $N<6$ are given in Secs.~\ref{sec.res_compute_A}--\ref{sec.res_compute_CI}.
The number of band groups is $K\geq2$ in classes A, AI, and AII, and $K\geq1$ otherwise. In classes BDI and D the classifying space has two components, and the groups for $d\geq1$ refer to either of them. }
\label{mgt:tab:summary}
\end{table*}

\subsubsection*{Class CI, dimension \texorpdfstring{$d=3$}{d=3} (quotient)}
Using the information in rows~7--9 of Table~\ref{tab:inclusion-maps}, we find that
\begin{gather}
    \pi_3 [\mathfrak{X}_{\mathrm{CI}}]
    \simeq
    \begin{cases}
        0 & (N=1)\\
        \bb{Z} & (N=2) \\
        \bb{Z} & (N\geq 3, r_1+r_2=K) \\
        \bb{Z}_{4} & (N\geq 3, r_3\geq 1, r_{a\geq4}=0) \\
        \bb{Z}_{2} & \text{otherwise}.
    \end{cases}
\label{eq.res_CI_3D}
\end{gather}
Here, $\mathbb{Z}$ is the usual 3D winding number, which reduces by gauge transformations to a $\mathbb{Z}_4$ ($\mathbb{Z}_2$) if the largest band group comprises three (four or more) energy bands. The $\bb{Z}_{4}$ invariant is the only instance of $\mathbb{Z}_{n}$ with $n \neq 0, 2$ found by our survey (of delicate and multigap topology of AZ+$\mathcal{I}$ classes in dimensions up to four).
For $N\geq3$ the charge is determined by the largest band group. A representative subdivision series is
\begin{equation}
\begin{aligned}
&\begin{array}{@{}c@{\;}c@{\;}c@{\;}c@{\;}c@{\;}c@{\;}c@{\;}c@{\;}c@{\;}@{}}
 (6)&\rightsquigarrow&(3,3)&\rightsquigarrow&(3,1,2)&\rightsquigarrow&(2,1,1,2)&\rightsquigarrow&(1^{6})\\
 \bb{Z}_{2}&&\bb{Z}_{4}&&\bb{Z}_{4}&&\bb{Z}&&\bb{Z}
\end{array}
\end{aligned}
\label{eq.CI_3D_series}
\end{equation}
which is listed in Table~\ref{table.summary}.

To see the origin of $\bb{Z}_4$, note that the orthogonal inclusions $\mathrm{O}(3)\hookrightarrow\mathrm{O}(4)\hookrightarrow\mathrm{O}(5)$ of \eq{eq.i_3_diag} and \eq{eq.i_3_Pont} multiply the generator of $\pi_3[\mathrm{O}(3)]$ by two, and that the complexification $\mathrm{O}(n)\hookrightarrow\mathrm{U}(n)$ doubles it once more. A gauge transformation within a three-band group therefore shifts the winding number by multiples of four, and one within a band group of four or more bands by multiples of two.

Figure~\ref{fig:main}(D) illustrates the subdivisions of the single-gap system $(4)$, for which the gap-forgetting maps are
\begin{equation}
\begin{array}{ccccc}
 (4)&\rightsquigarrow&(3,1)&\rightsquigarrow&(2,1,1)\\
 \bb{Z}_2&\xleftarrow{\ \bmod 2\ }&\bb{Z}_4&\xleftarrow{\ \bmod 4\ }&\bb{Z}.
\end{array}
 \label{mgt:eq:CI3-series}
\end{equation}
The additional gap of $(3,1)$ distinguishes the charges $0$ and $2$ of $\bb{Z}_4$, both of which are trivial in the single-gap system. The alternative first step $(4)\rightsquigarrow(2,2)$ bypasses $\bb{Z}_4$ and leads directly to $\bb{Z}$. Note that for $N=3$ the single-gap system already has $\bb{Z}_4$; what is specific to multigap systems is that, at a fixed number of bands $N\geq4$ for which the single-gap charge is $\bb{Z}_2$, additional gaps change it to $\bb{Z}_4$ or $\bb{Z}$.

\subsubsection*{Class CI, dimension \texorpdfstring{$d=4$}{d=4} (mixed)}
Since $i_4$ is always zero,
\begin{gather}
    \coker i_4 \simeq
    \begin{cases}
        \bb{Z}_{2} & (N=2)\\
        0 & (\text{otherwise}).
    \end{cases}
\end{gather}
On the other hand,
\begin{gather}
    \ker i_3 \simeq
    \begin{cases}
        0 & (N=1) \\
        0 & (N=2) \\
        0 & (N\geq 3, r_1+r_2=K) \\
        \bb{Z}^{a_3-1} & (\ow).
    \end{cases}
\end{gather}
Hence,
\begin{align}
    \pi_4 [\mathfrak{X}_{\mathrm{CI}}] &\simeq
    \begin{cases}
        0 & (N=1) \\
        \bb{Z}_{2} & (N=2) \\
        0 & (N\geq 3, r_1+r_2=K)\\
        \bb{Z}^{m} & (\ow),
    \end{cases} \n
    m &= K-r_1-r_2+r_4-1
\end{align}
The $\pi_4[\bb{S}^2] = \mathbb{Z}_2$ invariant for $N=2$ (4-band model) is Freudenthal. The $\mathbb{Z}$ invariants are inherited from the Pontryagin invariants $\pi_3[\mathrm{O}(n)]$.
Representative subdivision series are
\begin{equation}
\begin{aligned}
&\begin{array}{@{}c@{\;}c@{\;}c@{\;}@{}}
 (2)&\rightsquigarrow&(1,1)\\
 \bb{Z}_{2}&&\bb{Z}_{2}
\end{array}\\[5pt]
&\begin{array}{@{}c@{\;}c@{\;}c@{\;}c@{\;}c@{\;}c@{\;}c@{\;}c@{\;}c@{\;}@{}}
 (6)&\rightsquigarrow&(3,3)&\rightsquigarrow&(3,1,2)&\rightsquigarrow&(2,1,1,2)&\rightsquigarrow&(1^{6})\\
 0&&\bb{Z}&&0&&0&&0
\end{array}
\end{aligned}
\label{eq.CI_4D_series}
\end{equation}
the second of which is listed in Table~\ref{table.summary}. As in class AI, the kernel-type charges require either a band group of exactly four bands or two or more band groups of at least three bands, and they disappear once every band group contains at most two bands.

For $N=4$, the single-gap system $(4)$ has the charge $\bb{Z}$ whereas $(3,1)$ has none, so the gap-forgetting map from $(3,1)$ to $(4)$ is the zero map $0\to\bb{Z}$. The charge of $(4)$ is detected by the second Euler number of the four-band group [see \eq{pontryagin-euler}], and a nonzero value obstructs splitting off a single band. In the second series of \eq{eq.CI_4D_series}, by contrast, a new charge appears at the first step: the two three-band groups of $(3,3)$ carry opposite Pontryagin indices, which are not visible in the single-gap system $(6)$.

\subsection{Overview of the results}
\label{mgt:sec:synthesis}

The formulas of the preceding subsections give the topological charges of every band system in $1\leq d\leq4$, and \eq{mgt:eq:pi0} gives them in $d=0$.
Table~\ref{mgt:tab:summary} collects the results for $N\geq6$ and arbitrary numbers of bands in the individual band groups.
For $N\geq6$ the homotopy groups of $G$ are in their stable range for $d\leq4$, but the images of the homomorphisms $i_d$ still depend on the band statistics, which is why delicate and multigap features persist even in this stable range.

For smaller numbers of bands, the general formulas of Table~\ref{mgt:tab:summary} have exceptions, which are stated in Secs.~\ref{sec.res_compute_A}--\ref{sec.res_compute_CI}.
These exceptions occur only for $N\leq2$ in classes A, AIII, D, and CI (Secs.~\ref{sec.res_compute_A}, \ref{sec.res_compute_AIII}, \ref{sec.res_compute_D}, and \ref{sec.res_compute_CI}) and for $N\leq5$ in classes AI and BDI (Secs.~\ref{sec.res_compute_AI} and \ref{sec.res_compute_BDI}), where some homotopy groups of $G$ lie outside their stable range; for instance, $\pi_4[\mathrm{U}(2)]\simeq\bb{Z}_2$, $\pi_3[\mathrm{O}(4)]\simeq\bb{Z}^2$, and $\pi_4[\mathrm{O}(5)]\simeq\bb{Z}_2$.
Classes AII, C, CII, and DIII have no exceptions.
The listed exceptions should be distinguished from the dependence on the numbers of bands in the individual band groups, through $M$, $r_1$, $r_2$, and $r_4$, which the general formulas already contain.

Table~\ref{mgt:tab:summary} also shows how the classes are related. The band groups contribute the blocks $\mathrm{U}(n)$, $\mathrm{O}(n)$, or $\mathrm{Sp}(n)$ of $H$, and accordingly the ten classes fall into three families: classes A, AIII, D, and C with unitary blocks, classes AI, BDI, and CI with orthogonal blocks, and classes AII, CII, and DIII with symplectic blocks. Within a family, the kernel-type charges in $d=4$ coincide for $N\geq6$; they are $\bb{Z}^{m_\mathrm{U}}$, $\bb{Z}^{m_\mathrm{O}}$, and $\bb{Z}^{K-1}$, respectively. Within a family the classes differ in $G$, and hence in two ways: in their quotient-type charges, such as the $\bb{Z}_2$ of classes C and CII in $d=4$, which persists under every subdivision [\eq{mgt:eq:C4-series}], and in which combinations of band-group charges lie in $\ker i_{d-1}$, as in $d=2$, where classes D and C have one more charge than classes A and AIII.

The dependence of the charges on the numbers of bands in the individual band groups at fixed $K$, a hallmark of delicate topology, is likewise organized by the families.
It is absent in the symplectic family, because $\pi_d[\mathrm{Sp}(n)]$ does not depend on $n$ for $d\leq4$; there, the charges depend only on the number $K$ of band groups.
In the unitary family, it enters in $d=3$ and $d=4$ through the number $r_1$ of single bands. In the orthogonal family, it enters in $2\leq d\leq4$, and in classes AI and BDI also in $d=1$.

The behavior under subdivision follows the general results of Secs.~\ref{sec.res_general} and \ref{mgt:sec:refinement-exact}.
  In particular, (i)~a subdivision can be obstructed only by kernel-type charges [\eq{mgt:eq:A4-map} and \eq{mgt:eq:AI4-series}]; (ii)~in $d=3$ the gap-forgetting maps are surjective, and a subdivision can only remove gauge ambiguities, which reveals $\bb{Z}$, $\bb{Z}_2$, or $\bb{Z}_4$ distinctions [\eq{mgt:eq:AI3-series} and \eq{mgt:eq:CI3-series}]; and (iii)~in $d=1$ the group structure cannot be recovered from the kernel and quotient parts alone, as shown by the generalized quaternion groups in classes AI and BDI and by the nonsplit abelian extension in class CI (Sec.~\ref{sec.nonabelian}).

The representative subdivision series displayed above do not exhaust all series. The charges of any band system follow from the formulas of the class subsections, and the gap-forgetting maps between the charges of two systems related by subdivision are computed from the projection in \eq{mgt:eq:projection} (Sec.~\ref{mgt:sec:forgetting}) together with the rules of Sec.~\ref{sec.res_invariants} [\eq{mgt:eq:block-sum}].
\section{
Group structure of \texorpdfstring{$\pi_1[\mathfrak{X}]$}{pi1(X)}
\label{sec.nonabelian}}

This section derives the group structure of $\pi_1[\mathfrak{X}]$ stated in Sec.~\ref{sec.results}, using lifted classifying maps. In particular, it explains the non-abelian groups $\mathrm{Q}_N$ in AI and BDI and the nonsplit abelian extension in CI.

While all homotopy groups $\pi_n[\mathfrak{X}]$ (with $n\ge 1$) may characterize topological features of band structures—such as point nodes in three dimensions via $\pi_2$~\cite{doubly}—the case of $\pi_1[\mathfrak{X}]$ is distinguished by the fact that it can be \textit{non-abelian}.
This non-abelian nature has direct physical consequences: when the topological charges associated with band nodes take values in a non-abelian group, the nodes may exhibit non-trivial braiding phenomena that are absent in the higher (necessarily abelian) homotopy groups~\cite{nonabelian_sc, nonabelian_np}.

To set the stage, let us focus concretely on \textit{point nodes} in momentum space. A point node corresponds to a momentum $\mathbf{p}\in \bb{T}^d$ at which a band gap closes between a pair of bands. Such a node is assigned a ``topological charge'' obtained by enclosing $\mathbf{p}$ with a small sphere $\bb{S}^{d-1}$ and evaluating the homotopy class of the corresponding map
\begin{gather}
    [\bb{S}^{d-1} \xhookrightarrow{\gamma} \bb{T}^{d}_{\mathrm{BZ}} \xrightarrow{} \mathfrak{X}] \in \pi_{d-1}[\mathfrak{X}].
    \label{eq.nodal_sphere}
\end{gather}
where we map the sphere into the classifying space $\mathfrak{X}$ by composing the inclusion map $\gamma$ with the classifying map $f$ that represents the band Hamiltonian.
We emphasize that the notation in \eq{eq.nodal_sphere} assumes that the ambient Brillouin zone is the $d$-dimensional torus $\bb{T}^d$, whose dimension exceeds that of the enclosing sphere by one.
This restriction to point nodes is made for concreteness; more general types of nodes may be characterized analogously by lower-dimensional linking spheres, see e.g.~Ref.~\cite{doubly}.

As a result, the composition $f\circ\gamma$ constitutes a sphere in the classifying space $\mathfrak{X}$, determining the charge $Q(\mathbf{p}) \in \pi_{d-1}[\mathfrak{X}]$.
A nonzero $Q(\mathbf p)$ obstructs removing the enclosed node while keeping the prescribed gaps open on the enclosing sphere and keeping the number of bands and the symmetry class fixed. This local obstruction is distinct from stability under adding bands.

In the context of nodal charges, the group structure of $\pi_{d-1}[\mathfrak{X}]$ represents the composition of topological charges.
That is, when two nodal points $\mathbf{p}_1, \mathbf{p}_2$ [encased by spheres $\gamma_{1},\gamma_{2}$ and carrying charges $Q(\mathbf{p}_1),Q(\mathbf{p}_2)$] are close to each other, one can enclose both of them by a single sphere $\gamma_{1 * 2}$, and define the total charge of the nodes as
\begin{gather}
	Q(\mathbf{p}_1, \mathbf{p}_2) \equiv [f\circ\gamma_{1 * 2}] \in \pi_{d-1}[\mathfrak{X}].
  \label{enclosing}
\end{gather}
To compose the two charges, we fix a base point $\mathbf{k}_0$ in the Brillouin zone away from the nodes and connect it to each enclosing sphere $\gamma_i$ by a path. The sphere $\gamma_i$, joined to $\mathbf{k}_0$ along this path, defines an element of $\pi_{d-1}[\mathfrak{X}]$ with base point $f(\mathbf{k}_0)$. If the connecting paths are chosen such that $\gamma_{1*2}$ is homotopic, in the complement of the nodes, to the composition of the two based spheres, then
\begin{gather}
	Q(\mathbf{p}_1, \mathbf{p}_2) = Q(\mathbf{p}_1) \ast Q(\mathbf{p}_2)
    \label{charge_composition}
\end{gather}
where $\ast$ denotes the group operation in $\pi_{d-1}[\mathfrak{X}]$. For $d=2$ this is the concatenation of loops, and the result depends on the homotopy classes of the connecting paths in the complement of the nodes: changing the path to one node conjugates its charge. This dependence underlies the braiding of nodes studied in Refs.~\cite{nonabelian_np,nonabelian_sc,tiwari2020non}; below we determine the group structures that govern it.

With these applications in mind, we recognize that the explicit group structure of $\pi_1[\mathfrak{X}]$ is essential when considering point nodes in two dimensions, as this group governs not only the classification of such nodes but also their possible \emph{braiding properties}.
In particular, according to the discussions in Sec.~\ref{sec.mixed} on possibly non-abelian group structure of $\pi_1[\mathfrak{X}]$, \eq{charge_composition} suggests that their topological charges
may fail to respect commutativity, i.e., it can be that
\begin{gather}
	Q(\mathbf{p}_1) \ast Q(\mathbf{p}_2) \neq Q(\mathbf{p}_2) \ast Q(\mathbf{p}_1) \quad\text{in } \pi_1[\mathfrak{X}].
\end{gather}
Such a phenomenon has been realized with concrete models in class AI and investigated in terms of nodal braiding~\cite{nonabelian_np, nonabelian_sc,tiwari2020non}.

In the following discussion, we will demonstrate that the non-abelian composition law of the $\pi_1[\mathfrak{X}]$ nodal charges arises exclusively in the symmetry classes AI and BDI. Our task is to determine the precise group structures of the corresponding fundamental groups $\pi_1[\cl{AI}]$ and $\pi_1[\cl{BDI}]$. To guide the reader through the analysis, Sec.~\ref{sec.nonabelian} is organized as follows. In Sec.~\ref{sec.lifted}, we introduce the notion of the lifted classifying map (LCM), which provides a convenient framework for decomposing a $\pi_1$ element into its bulk and boundary components and for expressing the group law directly in terms of matrix representatives. Section~\ref{sec:lifting-AI} applies this formalism to class AI, where we compute all commutation relations among generators and show that $\pi_1[\cl{AI}]$
is the generalized quaternion group for fully separated real bands with $N\geq3$.
Section~\ref{sec:lifting-BDI} extends the analysis to class BDI, where an additional abelian factor appears but the non-abelian quaternionic structure persists under the same gap conditions.
Finally, Sec.~\ref{sec:lifting-CI} completes the picture by showing that, in class CI, the fundamental group is always abelian, thereby ruling out any non-abelian nodal charge in that class.

\subsection{Lifted classifying map and non-abelian fundamental group
\label{sec.lifted}
}
Let us first describe the composition of nodal charges in $d=2$ dimensions more carefully.
The starting point is that the loop $f\circ\gamma$ that represents the charge
\begin{gather}
	Q \equiv [f\circ\gamma] \in \pi_1[\mathfrak{X}]
\end{gather}
can be regarded as a 1D band Hamiltonian in the relevant symmetry class,
\begin{gather}
	f_{\gamma} \equiv f\circ\gamma: \mathbb{T}^{1}_{\gamma} \to \mathfrak{X},
\label{def.f_gamma}
\end{gather}
Here, an alternative notation $\bb{T}^1_{\gamma}$ for the circle $\mathbb{S}^{1}$ in \eq{eq.nodal_sphere} is used to emphasize the similarity to the 1D classifying map $f: \bb{T}^{1}_{\text{BZ}}\to \mathfrak{X}=G/H$ of band Hamiltonians.
We assume that the base point of the loop, $x_0 = f_{\gamma}(0)=f_{\gamma}(2\pi)$, is always the coset of the identity $eH\in G/H$. We do not lose any generality by this assumption, as the isomorphism class of the fundamental group $\pi_1[\mathfrak{X}]$ does not depend on the choice of base point~\cite{hatcherAG}.

When two charges corresponding to two loops $f_{\gamma_1}$ and $f_{\gamma_2}$ are present, application of \eq{enclosing} to $d=2$ implies that the total charge is represented by a single loop $f_{\gamma_{1*2}}$. Geometrically, the loop $f_{\gamma_{1*2}}$ is the concatenation of $f_{\gamma_1}$ and $f_{\gamma_2}$. Specifically, if the two loops are the functions
\begin{gather}
f_{\gamma_1},f_{\gamma_2}: [0,2\pi] \to \mathfrak{X}
\end{gather}
where the endpoints of the interval $[0,2\pi]$ are mapped to the same base point $x_0$,
\begin{gather}
    f_{\gamma_1}(0)=f_{\gamma_1}(2\pi)= f_{\gamma_2}(0)=f_{\gamma_2}(2\pi)=x_0,
\end{gather}
the concatenation $f_{\gamma_{1*2}} \equiv f_{\gamma_1}*f_{\gamma_2}$ is given by
\begin{gather}
    (f_{\gamma_1}*f_{\gamma_2})(t) =
    \begin{cases}
        f_{\gamma_1}(2t) & (0\leq t\leq \pi)
        \\
        f_{\gamma_2}(2t-2\pi) & (\pi\leq t\leq 2\pi)
    \end{cases}.
\end{gather}

As explained in Sec.~\ref{sec.mixed}, a choice of representatives gives a set bijection
\begin{gather}
 \pi_1[\mathfrak X]\longleftrightarrow\coker i_1\times\ker i_0,
 \label{eq.pi1_factorization}
\end{gather}
whose multiplication need not be componentwise.
It would be desirable to incorporate the information about the factorization in \eq{eq.pi1_factorization} into the classifying map $f_\gamma$.
This is achieved by replacing $f_\gamma$ with a matrix-valued map
\begin{gather}
	\widetilde{f}_\gamma: \bb{I} \to G,
\end{gather}
where the matrix group $G$ is the ``numerator'' of the classifying space $\mathfrak{X} = G/H$ and $\bb{I}=[0,2\pi]$ is an interval of length $2\pi$ that corresponds to ``opening up'' the torus $\mathbb{T}_\gamma^1$.
While $f_\gamma(k)\in G/H$ is the ``flag map" at momentum $k$, which corresponds to partitioning of the Hilbert space into distinct band groups while accounting for their gauge freedom, we define $\widetilde{f}_{\gamma}(k)$ to be the matrix of Bloch eigenstates at
momentum $k$.
As we do not identify the two endpoints (0 and $2\pi$) of the domain $\bb{I}$, we can assume that $\widetilde{f}_{\gamma}(k)$ is a smooth function. Furthermore, since $\widetilde{f}_{\gamma}(k)$ needs to be periodic up to a gauge transformation, we have
\begin{gather}
	\widetilde{f}_{\gamma}(2\pi) = \widetilde{f}_{\gamma}(0)\cdot h \text{ for some } h\in H.
\label{eq.lift_bdry}
\end{gather}
The endpoint $h$ must lie in $H\cap G_0$, where $G_0$ is the identity component of $G$. Its component $[h]\in\pi_0[H]$, rather than the point $h$ itself, belongs to $\ker i_0$.

Fix $\widetilde f_\gamma(0)=e$. A lift is not unique: two lifts of the same loop differ by a continuous right $H$ gauge transformation that is the identity at the starting point. Lifting therefore identifies $\pi_1[G/H]$ with the relative homotopy set $\pi_1(G,H;e)$ of paths in $G$ that start at $e$ and end in $H$, where homotopies keep the starting point fixed and the endpoint in $H$~\cite{hatcherAG}:
\begin{gather}
 [f_\gamma]\longleftrightarrow[\widetilde f_\gamma]\in\pi_1(G,H;e).
 \label{lift_correspondence}
\end{gather}
Two lifts of the same loop define the same element, since a gauge transformation $h(t)$ with $h(0)=e$ is removed by the homotopy $(s,t)\mapsto\widetilde f_\gamma(t)\,h(st)$, $0\leq s\leq1$.

Because $p(g)=gH$, a lift of the concatenated loop is obtained by right-translating the lift of the second loop by the endpoint $h=\widetilde f_{\gamma_1}(2\pi)$ of the first:
\begin{gather}
 (\widetilde f_{\gamma_1}*\widetilde f_{\gamma_2})(t)=
 \begin{cases}
 \widetilde f_{\gamma_1}(2t),&0\leq t\leq\pi,\\
 \widetilde f_{\gamma_2}(2t-2\pi)h,&\pi\leq t\leq2\pi.
 \end{cases}
 \label{def.concat}
\end{gather}
This projects to $f_{\gamma_1}*f_{\gamma_2}$ and defines the group product on the path classes in \eq{lift_correspondence}.
Factoring out the gauge degree of freedom by composing with the projection map $p: G\to G/H$, we recover the classifying map that is periodic:
\begin{subequations}
\begin{gather}
	f_\gamma = p\circ \widetilde{f}_{\gamma}: \bb{I} \to G/H,
\\
	f_\gamma(2\pi) = f_\gamma(0),
\end{gather}
\end{subequations}
This is equivalent to saying that $f_\gamma$ is a map defined on the circle as expected (cf. \eq{def.f_gamma}). Moreover, the concatenation of paths projects onto the concatenation of corresponding loops:
\begin{gather}
    p\circ(\widetilde{f}_{\gamma_1}* \widetilde{f}_{\gamma_2}) = f_{\gamma_1}*f_{\gamma_2}.
\end{gather}

\begin{figure}[!tbp]

\begin{tabular}{@{}l@{}}
    (a) \\ \includegraphics[width=\linewidth]{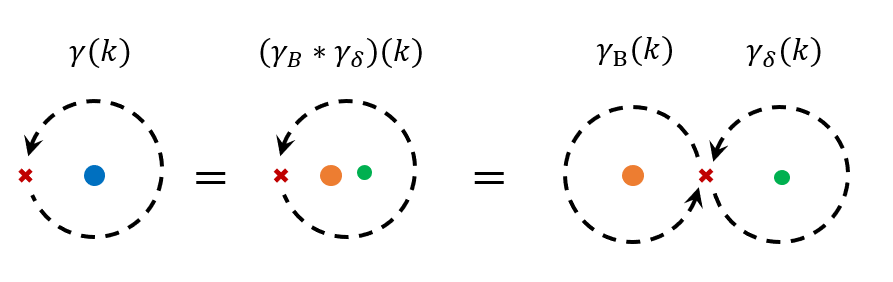}
\\
    (b) \\ \includegraphics[width=\linewidth]{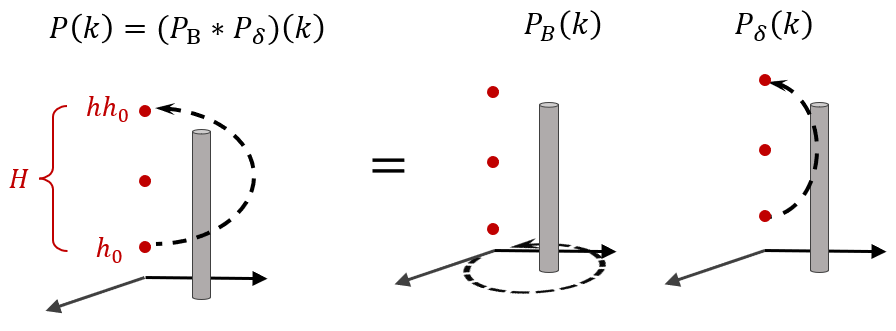}
\end{tabular}

\caption{
Decomposition of nodal charge associated to a point node in 2D Brillouin zone.
(a)~Nodal charge is represented by the homotopy class of a one-dimensional Hamiltonian defined on a loop (dotted line $\gamma$) winding around the node (blue dot).
When the homotopy group is in the middle of a short exact sequence (SES), such as \eq{eqs.SES_AB}, the charge may be factored into a bulk piece on the left-hand side of SES $(\gamma_{B})$ and a boundary piece on the right-hand side of SES $(\gamma_{\delta})$.
Accordingly, the charge can be written as the product of two component charges (orange and green dots); this algebraic decomposition does not by itself imply that the node splits into two nodes.
(b)~The Hamiltonian on the loop around the node is a loop in the classifying space $\mathfrak{X} = G/H$, the quotient of the Lie group $G$ by a subgroup $H$; it may be visualized through its lift, a path in $G$.
The charge of the blue node (path $P$ in $G$) may start and end at distinct points on an $H$-orbit (red dots), since the points on a single $H$-orbit define the same projector (or flattened Hamiltonian).
After factoring into the bulk and boundary charges, the bulk component may have a nontrivial winding (depicted by winding around a gray rod) and corresponds to the $\gamma_{B}$ (orange) component.
On the other hand, the effect of the boundary component is connecting disjoint parts (red dots) of $H$ and corresponds to the $\gamma_{\delta}$ (green) component.
}
    \label{fig:nonabelian}
\end{figure}

In the following discussion, we call $\widetilde{f}_\gamma$ a \emph{lifted classifying map} (LCM). It represents the same band system as the original classifying map $f_\gamma = p\circ \widetilde{f}_\gamma$, but contains additional information carried by the endpoint relation, \eq{eq.lift_bdry}.
This extra structure makes the LCM more practical than $f_\gamma$: %
By examining whether its endpoint lies in the identity component $H_0$ of $H$ or in another component of $H\cap G_0$, one can distinguish the two types of contributions that appear in the short exact sequence
\begin{gather}
    0 \to
    \operatorname{coker}i_1 \to
    \pi_1[G/H] \to
    \ker i_0 \to
    0.
\end{gather}
In particular, a lift whose endpoint lies in $H_0$ can be closed into a loop in $G$ by appending a path in $H_0$, giving an element descending from $\pi_1[G]$ (the “bulk’’ part $\operatorname{coker}i_1$), while lifts with nontrivial endpoint components encode the $\pi_0[H]$-valued obstruction (the “boundary’’ part $\ker i_0$). Here ``bulk'' and ``boundary'' refer to a lifted path and its endpoints, not to a physical sample boundary. We develop this bulk-boundary decomposition (see Fig.~\ref{fig:nonabelian}) systematically in the equations that follow and use it to derive the non-abelian group structure~of~$\pi_1[G/H]$.

On one hand, the elements of $\coker i_1$ in \eq{eq.pi1_factorization} are represented by those functions $\widetilde{f}_{\gamma_B}$ with a periodic boundary condition, i.e., $h=e$ is the identity element of $H$ in \eq{eq.lift_bdry}. Thus,
\begin{subequations}\label{eqs.bulkloop}
\begin{alignat}{2}
	(\text{Bulk component}) & \quad & \widetilde{f}_{\gamma_B}(0) &= \widetilde{f}_{\gamma_B}(2\pi)=e.
\end{alignat}
\end{subequations}
The reason these elements represent $\coker i_1$ is that the elements of $\coker i_1$ are precisely those descending from $\pi_1[G]$, i.e. periodic maps from the interval into $G$. To represent the elements of $\coker i_1$, we choose one representative $\widetilde{f}_{\gamma_B}$ from each equivalence class.

On the other hand, elements of $\ker i_0$ are represented by those maps $\widetilde{f}_{\gamma_{\delta}}$ that have a non-periodic boundary condition.
\begin{equation}
\begin{alignedat}{2}
	(\text{Boundary component}) &\quad&
    \widetilde{f}_{\gamma_{\delta}}(0) &= e,
\\
    && \widetilde{f}_{\gamma_{\delta}}(2\pi) &= h\neq e.
\end{alignedat}
	\label{eqs.bdryloop}
\end{equation}
A caveat is that given a fixed boundary condition $h\in\ker i_0$, there are many topologically distinct LCMs $\widetilde{f}_{\gamma}$ having the same boundary condition.
 To make this ambiguity precise, let $\iota$ denote the injection $\coker i_1\to\pi_1[\mathfrak{X}]$ in the short exact sequence above.
Two such LCMs whose endpoints lie in the same component of $H$ represent elements of $\pi_1[\mathfrak{X}]$ that differ by multiplication with an element of $\iota(\coker i_1)$, that is, by a bulk component of the form in \eq{eqs.bulkloop}: the product of one class with the inverse of the other has its endpoint in $H_0$ and can be closed by a path in $H_0$.
We choose one lift for each $y\in\ker i_0$ and denote its class by $s(y)$.
This choice is a set-theoretic section of the projection $\pi_1[\mathfrak{X}]\to\ker i_0$.
Such choices will be explicitly made in the case studies in the following subsections. Here, we assume such a choice has~been~made.

Having chosen the representative LCMs for both bulk and boundary components, every element $g\in\pi_1[\mathfrak{X}]$ can be written uniquely as $g=\iota(x)\,s(y)$, where $y$ is the image of $g$ in $\ker i_0$ and $x\in\coker i_1$.
By exactness, $g\,s(y)^{-1}$ lies in $\iota(\coker i_1)$, on which $\iota$ is injective.
Hence elements of $\pi_1[\mathfrak{X}]$ may be represented as an ordered pair consisting of a bulk component and a boundary component, which is the bijection in \eq{eq.pi1_factorization}.
This is realized concretely through the path concatenation introduced in \eq{def.concat}: Given an LCM $\widetilde{f}_{\gamma}$ representing the element $X=[p\circ \widetilde{f}_{\gamma}]\in\pi_1[\mathfrak{X}]$, there is a unique decomposition
\begin{gather}
    [\widetilde{f}_{\gamma}] = [\widetilde{f}^{B}_{\gamma}]*[\widetilde{f}^{\delta}_{\gamma}]
  \label{Bd_decom}
\end{gather}
where the superscript $B\,(\delta)$ specifies that the LCM $\widetilde{f}^{B}\, (\widetilde{f}^{\delta})$ represents the bulk (boundary) component.
The decomposition \eq{Bd_decom} is unique only because we have chosen a set of representatives for the bulk/boundary components. Indeed, suppose there are two ways of decomposition
\begin{gather}
    [\widetilde{f}_{\gamma}] = [\widetilde{f}^{B(1)}_{\gamma}]*[\widetilde{f}^{\delta(1)}_{\gamma}] = [\widetilde{f}^{B(2)}_{\gamma}]*[\widetilde{f}^{\delta(2)}_{\gamma}].
  \label{two_decom}
\end{gather}
Since the boundary condition of the element $[\widetilde{f}_{\gamma}]$ is the same as both $[\widetilde{f}^{\delta(1)}_{\gamma}]$ and $[\widetilde{f}^{\delta(2)}_{\gamma}]$, and we chose exactly one representative for each boundary condition, we have
\begin{gather}
    \widetilde{f}^{\delta(1)}_{\gamma} = \widetilde{f}^{\delta(2)}_{\gamma}.
\end{gather}
It follows from \eq{two_decom} that
\begin{gather}
    [\widetilde{f}^{B(1)}_{\gamma}] = [\widetilde{f}^{B(2)}_{\gamma}]
\end{gather}
as well.

For clarity, we denote the elements $Y \in \pi_1[\mathfrak{X}]$ as vertical vectors,
\begin{gather}
	Y = [\widetilde{f}^{B}_Y]*[\widetilde{f}^{\delta}_Y] =
	\begin{pmatrix}
		[\widetilde{f}^{B}_Y] \\ [\widetilde{f}^{\delta}_Y]
	\end{pmatrix}
	\in \pi_1[\mathfrak{X}],
\label{eq.vec_notation}
\end{gather}
where $Y=[\widetilde{f}^{B}_Y]*[\widetilde{f}^{\delta}_Y]$ is the bulk-boundary decomposition of $Y$.
Note that we are dropping (now unnecessary) specification for the loop $\gamma$.
We will always place the bulk (boundary) component that belongs to $\coker i_1\,(\ker i_0)$ in the upper (lower) entry.
Accordingly, we call a vector purely bulk (boundary) when its lower (upper) entry is trivial:
\begin{gather}
	\begin{pmatrix}
		[\widetilde{f}^{B}] \\ [\widetilde{f}^{\delta}]
	\end{pmatrix}
	\text{ is }
	\begin{cases}
		\text{purely bulk} & \text{if } [\widetilde{f}^{\delta}]=e, \\
		\text{purely boundary} & \text{if } [\widetilde{f}^{B}]=e.
	\end{cases}
\label{def.purely}
\end{gather}
where the symbol `$e$' again stands for the identity element of the corresponding group.

Using the notations developed so far, let us rephrase the goal of this section. Namely, we are given a short exact sequence of groups
\begin{subequations}
	\label{eqs.SES_AB}
\begin{gather}
	0 \to \coker i_1 \xrightarrow[]{\iota} \pi_1[\mathfrak{X}] \xrightarrow[]{\pi} \ker i_0 \to 0,
\label{eqs.SES_AB-part1}
\\
	\iota: x \mapsto
	\begin{pmatrix}
		x \\ e
	\end{pmatrix},
\\
	\pi:
	\begin{pmatrix}
		x \\ y
	\end{pmatrix}
	\mapsto y.
\end{gather}
\end{subequations}
where $\iota$ is an inclusion, $\pi$ is a projection, and $e$ is the identity element of a group. Accordingly, $0=\{e\}$ is the trivial group.

 That $\iota$ is an inclusion homomorphism is equivalent to saying that the abelian group law of $\coker i_1$ persists in $\pi_1[\mathfrak{X}]$. As a result, purely bulk elements defined in \eq{def.purely} commute with each other:
\begin{gather}
	\iota(xy) = \iota(yx) \;\Rightarrow\;
	\begin{pmatrix}
		x \\ e
	\end{pmatrix}
	\begin{pmatrix}
		y \\ e
	\end{pmatrix}
	=
	\begin{pmatrix}
		y \\ e
	\end{pmatrix}
	\begin{pmatrix}
		x \\ e
	\end{pmatrix}.
\end{gather}
In contrast, purely boundary elements commute only up to a bulk correction:
\begin{gather}
	\begin{pmatrix}
		e \\ y
	\end{pmatrix}
	\begin{pmatrix}
		e \\ y'
	\end{pmatrix}
	=
	\begin{pmatrix}
		B_{y,y'} \\ e
	\end{pmatrix}
	\begin{pmatrix}
		e \\ y'
	\end{pmatrix}
	\begin{pmatrix}
		e \\ y
	\end{pmatrix},
	\n
	B_{y,y'} \neq e \text{ in general.}
\label{eq.nonab_correction_1}
\end{gather}
The bulk correction term $B_{y,y'}$ is present because the relation between $\pi_1[\mathfrak{X}]$ and $\ker i_0$ is not an inclusion but a quotient: $\ker i_0 \simeq \pi_1[\mathfrak{X}]/\iota(\coker i_1)$, which follows from the exactness of Eq.~(\ref{eqs.SES_AB-part1}) in combination with the first isomorphism theorem.
After applying the projection $\pi$ to \eq{eq.nonab_correction_1}, which obliterates $B_{y,y'}$, we recover the abelian group law $yy'=y'y$ of $\ker i_0$.

Multiplication by a purely boundary representative could, for a general group extension, act nontrivially on the bulk component:
\begin{gather}
	\begin{pmatrix}
		e \\ y
	\end{pmatrix}
	\begin{pmatrix}
		x \\ e
	\end{pmatrix}
	=
	\begin{pmatrix}
		\tilde{B}_{x,y} \\ y
	\end{pmatrix}
	=
	\begin{pmatrix}
		\tilde{B}_{x,y} \\ e
	\end{pmatrix}
	\begin{pmatrix}
		e \\ y
	\end{pmatrix}.
\label{eq.nonab_correction_2}
\end{gather}
For the classifying spaces $\mathfrak{X}=G/H$, however, $\tilde B_{x,y}=x$, because the subgroup $\iota(\coker i_1)$ is central in $\pi_1[\mathfrak{X}]$, i.e., each of its elements commutes with every element of $\pi_1[\mathfrak{X}]$:
\begin{gather}
 \iota(x)\,Y=Y\,\iota(x)\!\!\!\qquad\text{for all }x\in\coker i_1,\ Y\in\pi_1[\mathfrak{X}].
 \label{eq.central}
\end{gather}
Indeed, for a loop $\alpha$ in $G$ based at $e$ and a loop $\beta$ in $G/H$ based at $eH$, the map $(s,t)\mapsto\alpha(s)\cdot\beta(t)$ is defined on a torus and restricts to $p\circ\alpha$ and $\beta$ on its two circles, so that the two loops commute.

The extension is therefore determined by the products, including powers, of the chosen boundary representatives. With the section $s$ chosen above, define
\begin{gather}
 s(y)s(y')=\iota\!\left(\omega(y,y')\right)s(yy').
 \label{eq.group_data}
\end{gather}
The factor set $\omega$ determines the group law; in particular, the commutators in \eq{eq.nonab_correction_1} are $B_{y,y'}=\omega(y,y')\,\omega(y',y)^{-1}$. In the examples below, explicit generator squares and commutation relations supply this information. These computations give the AI, BDI, and CI extensions already reported in Sec.~\ref{sec.results}.

For the convention in \eq{def.concat}, path concatenation is homotopic, relative to its two endpoints, to the \emph{reversed} pointwise product:
\begin{gather}
 [\widetilde f]*[\widetilde g]=[\widetilde g\cdot\widetilde f].
 \label{H-space}
\end{gather}
To see this, set $T=2\pi$ and consider the continuous map $(u,v)\mapsto\widetilde g(v)\widetilde f(u)$ on the square $[0,T]^2$. The path that runs along the bottom edge of the square ($v=0$) and then along its right edge ($u=T$) maps to the concatenation in \eq{def.concat}, while the diagonal ($u=v=t$) maps to $\widetilde g(t)\widetilde f(t)$. These two paths are homotopic with fixed endpoints. Squares are therefore computed by pointwise squaring, and the commuting diagonal representatives used below can be multiplied in either order. For noncommuting representatives the order in \eq{H-space} must be retained.

\subsection{Non-abelian charge in class AI, dimension 1
\label{sec:lifting-AI}
}

For the derivation, we restate the result of \eq{eq.res_AI_1D_nonab}, denoting the groups of the fully separated systems ($r_1=K$) by $\Gamma_1$ and $\Gamma_2$:
\begin{gather}
 \pi_1[\cl{AI}]\simeq
 \begin{cases}
 \Gamma_1=\bb Z,&N=2,\\
 \Gamma_2=\mathrm Q_N,&N\geq3,\ r_1=K,\\
 \bb Z_2^{K-1},&\text{otherwise}.
 \end{cases}
 \label{eq.res_AI_1D_ref}
\end{gather}
The first two cases have $K=N$; we now recover the structures stated in Sec.~\ref{sec:AI-1D} from their lifted generators.
Note that the group structure of $\Gamma_1$ can be directly computed since in that case,
\begin{align}
    \pi_1[\cl{AI}] &\simeq \pi_1[%
\mathrm{O}(2)/(\mathrm{O}(1)\times\mathrm{O}(1))
]
\n
    &\simeq \pi_1[\bb{S}^{1}]
\n
    &\simeq \bb{Z}.
    \label{AI_2band_direct}
\end{align}
In \eq{AI_2band_direct}, we used the fact that $%
\mathrm{O}(2)/(\mathrm{O}(1)\times\mathrm{O}(1))
$, being a compact connected manifold of dimension 1, must be homeomorphic to $\bb{S}^{1}$.

In contrast, a careful analysis is necessary to determine the group structure of $\Gamma_2$.
To gain familiarity with the methodology outlined in Sec.~\ref{sec.lifted}, we first show how it is used to rederive the result \eq{AI_2band_direct} for $\Gamma_1$ before moving forward with the more subtle derivation of $\Gamma_2$. We start with noting that, for both $\Gamma_1$ and $\Gamma_2$, the consequence of the gap condition $r_1=K=N$ is that $\pi_1[H_{\mathrm{AI}}] \simeq 0$. It follows that $\coker i_1 \simeq \pi_1[G_{\mathrm{AI}}] = \pi_1[\mathrm{O}(N)].$
As a result, we have a short exact sequence as in \eq{eqs.SES_AB} with
\begin{gather}
    \coker i_1 =
    \begin{cases}
        \bb{Z} & (N=2) \\
        \bb{Z}_{2} & (\ow)
    \end{cases},
    \quad \ker i_0 = \bb{Z}_{2}^{N-1}.
\end{gather}
Recall from Eq.~\eqref{cd.LES_master3} that under the specified gap condition the maps $i_0, i_1$ are part of the long exact sequence
\begin{gather}
\label{cd.i0_AI}
\mbox{\begin{tikzcd}[ampersand replacement=\&]
	0 \rar["i_1"] \&
	\pi_{1}[\mathrm{O}(N)] \rar["p_1"] \dar[ phantom, ""{coordinate, name=Z2}]
	\& \pi_1[\frak{X}_{\mathrm{AI}}] \ar[dll,"\delta_1" near start, rounded corners, to path={ -- ([xshift=3ex]\tikztostart.east)
		|- (Z2) [near end]\tikztonodes
		-| ([xshift=-3ex]\tikztotarget.west)
		-- (\tikztotarget)}] \\
	\pi_{0}[\mathrm{O}(1)^{N}] \rar["i_{0}"] \&
	\pi_{0}[\mathrm{O}(N)] \rar \& 0.
\end{tikzcd}}
\end{gather}

According to the general discussion in Sec.~\ref{sec.lifted}, each element $X\in \pi_1[\frak{X}_{\mathrm{AI}}]$ is represented by an LCM $\widetilde{f}$ such that $X = [p\circ \widetilde{f}]$.
If $\widetilde{f}(2\pi) = \widetilde{f}(0)\cdot h$ for some $h\in \ker i_0 \subset \pi_0[\mathrm{O}(1)^{2}]$, then the boundary component obeys $\delta_{1}(x) = h$ by definition.
Here, $\pi_0[\mathrm{O}(1)^{2}]\simeq \bb{Z}_{2}^{2}$ contains four distinct elements, namely
\begin{gather}
	\begin{pmatrix}
		1&0\\0&1
	\end{pmatrix},\;
	\begin{pmatrix}
		1&0\\0&-1
	\end{pmatrix},\;
	\begin{pmatrix}
		-1&0\\0&1
	\end{pmatrix},\;
	\begin{pmatrix}
		-1&0\\0&-1
	\end{pmatrix},
        \label{els_O1}
\end{gather}
and $\ker i_0 = \{\pm\mybb{1}_{2}\}$ is the subset containing only matrices with a positive determinant,
\begin{gather}
	\mybb{1}_{2} =
	\begin{pmatrix}
		1&0\\0&1
	\end{pmatrix},
	\;
	-\mybb{1}_{2} =
	\begin{pmatrix}
		-1&0\\0&-1
	\end{pmatrix}.
\end{gather}
For example, the LCM
\begin{gather}
	\widetilde{f}^{\delta}_Y(k) =
	\begin{pmatrix}
		\cos\frac{k}{2} & -\sin\frac{k}{2} \\
		\sin\frac{k}{2} & \cos\frac{k}{2}
	\end{pmatrix}
\label{def.n=2_half_turn}
\end{gather}
satisfies $	\widetilde{f}^{\delta}_Y(2\pi) = \widetilde{f}^{\delta}_Y(0)\,(-\mybb{1}_{2})$. Since $-\mybb{1}_{2}$ is the only nontrivial element of $\ker i_0$, we have a unique purely boundary element in $\pi_1[\frak{X}_{\mathrm{AI}}]$,
\begin{subequations}
\begin{gather}
	Y
	= \begin{pmatrix}
		e \\ y
	\end{pmatrix}
	= \begin{pmatrix}
		e \\ [\widetilde{f}^{\delta}_Y]
	\end{pmatrix} = [\widetilde{f}^{\delta}_Y].
\end{gather}
\end{subequations}
In particular, since every element commutes with itself, we have $B_{y,y}=e$ in \eq{eq.nonab_correction_1}. This completes the determination of $B_{y,y'}$.

Next, we compute the square $Y^2$.
Due to \eq{H-space}, this is computed at the level of the LCM by squaring the matrix function $\widetilde{f}^{\delta}_Y$ pointwise:
\begin{subequations}
\begin{align}
	Y^2 &=
    \begin{pmatrix}
        [\widetilde{f}^{B}_{Y^2}] \\
        [\widetilde{f}^{\delta}_{Y^2}]
    \end{pmatrix} = [\widetilde{f}^{B}_{Y^2}][\widetilde{f}^{\delta}_{Y^2}] = [(\widetilde{f}^{\delta}_{Y})^2],
  \label{path_Y^2_a}
\\
	(\widetilde{f}^{\delta}_{Y})^2 &=
	\begin{pmatrix}
		\cos k & -\sin k \\
		\sin k & \cos k
	\end{pmatrix}.
  \label{path_Y^2_b}
\end{align}
\end{subequations}
The first two equalities in \eq{path_Y^2_a} are general expressions for $Y^2$, while the other equality is an application of the computational rule in \eq{H-space}. Equation~\eqref{path_Y^2_b} follows from \eq{def.n=2_half_turn}.

However, the LCM in \eq{path_Y^2_b} is periodic and hence represents a purely bulk element, which turns out to be a generator of $\coker i_1\simeq\bb{Z}$. Thus, the boundary component $[\widetilde{f}^{\delta}_{Y^2}]=e$ is trivial while the bulk part $[\widetilde{f}^{B}_{Y^2}]$ is related to the generator $X$ of $\iota(\coker i_1)$ by
\begin{subequations}
\begin{gather}
	X := Y^2
	=
	\begin{pmatrix}
		[\widetilde{f}^B_{X}] \\ [\widetilde{f}^\delta_{X}]
	\end{pmatrix}
	=
	\begin{pmatrix}
		[\widetilde{f}^{B}_{Y^2}] \\ e
	\end{pmatrix},
\\
	\iota(\coker i_1) = \{X^n: n\in\bb{Z}\}.
\end{gather}
\end{subequations}
By \eq{eq.central}, $X^n$ and $Y$ commute for all $n$.
Therefore, $\tilde B_{x,y}=x$ in \eq{eq.nonab_correction_2}, and the group law of $\pi_1[\mathfrak{X}_{\mathrm{AI}}]$ is abelian for two bands $(N=2)$. Since $X=Y^2$, every element is a power of $Y$, which has infinite order.
We conclude that $\Gamma_1\simeq \bb{Z}$.

Now we turn to the many-band case $N>2$, i.e., the group structure of $\Gamma_2$. The kernel $\ker i_0$ of the map
\begin{gather}
    i_0: \pi_0[\mathrm{O}(1)^N] \to \pi_0[\mathrm{O}(N)]
\end{gather}
consists of diagonal matrices of positive and negative units, $\pm1$, with unit determinant:
\begin{gather}
    h = \operatorname{diag}(\epsilon_1,\epsilon_2, \dots, \epsilon_N), \quad \epsilon_i = \pm 1, \quad \prod_{i=1}^{N}\epsilon_i = 1.
\label{eq.el_B}
\end{gather}
Such $h$ plays the role of the boundary condition of purely boundary elements,
\begin{gather}
	\widetilde{f}^{\delta}(2\pi) = \widetilde{f}^{\delta}(0) \cdot h.
\end{gather}
Observe that $\ker i_0$ is generated by the elements
\begin{gather}
    h_{i} \equiv \operatorname{diag}(\epsilon_1,\epsilon_2, \dots, \epsilon_N),
    \n
    \epsilon_j =
    \begin{cases}
        -1 & (j=i, i+1) \\
        1 & (\ow)
    \end{cases} \quad
    (1 \leq i \leq N-1).
\end{gather}
Accordingly, there are $N-1$ independent purely boundary elements $Y_i = [f^{\delta}_{Y_i}]$ with a block-diagonal LCM
\begin{subequations}
	\label{eq.f_tilde_Yi}
\begin{alignat}{2}
	\widetilde{f}^{\delta}_{Y_i}(k) &=
	\begin{pmatrix}
		\mybb{1}_{i-1} & \mybb{0} & \mybb{0} \\
		\mybb{0} & V(k) & \mybb{0} \\
		\mybb{0} & \mybb{0} & \mybb{1}_{N-i-1}
	\end{pmatrix} &&\in \mathrm{O}(N),
\label{def.n>2_half_turn}
	\\
	V(k) &=
	\begin{pmatrix}
		\cos\frac{k}{2} & -\sin\frac{k}{2} \\
		\sin\frac{k}{2} & \cos\frac{k}{2}
	\end{pmatrix} &&\in \mathrm{O}(2).
\end{alignat}
\end{subequations}
It is easy to check that the LCM in \eq{def.n>2_half_turn} is subject to the boundary condition
\begin{gather}
	\widetilde{f}^{\delta}_{Y_i}(2\pi) = \widetilde{f}^{\delta}_{Y_i}(0) \cdot h_{i}.
\end{gather}
Now, we proceed to compute the commutation relation of $Y_i$ and $Y_j\,(i\leq j)$ and their relations to the purely bulk elements.
We break up this analysis into three cases.

\textit{Case 1: $i=j$.}
The squared element $Y_i^2$ satisfies the trivial boundary condition
\begin{gather}
	\widetilde{f}_{Y_i^2}(2\pi) = \widetilde{f}_{Y_i^2}(0) \cdot h_{i}h_{i} = \widetilde{f}_{Y_i^2}(0),
\end{gather}
which implies that $Y_i^2$ is purely bulk.
It turns out that $Y_i^2$ is a generator of purely bulk elements, just as $Y^2$ was for the two-band case.
This is because $[\widetilde{f}_{Y_i^2}]=Y_i^2\in \pi_1[\mathrm{O}(N)]$ is the image of $[\widetilde{f}_{Y^2}]=Y^2\in \pi_1[\mathrm{O}(2)]$ under an inclusion map
\begin{align}
	\widetilde{f}_{Y_i^2}(k) &= \left(\operatorname{inc}_{i}\circ \widetilde{f}_{Y^2} \right)(k),
\end{align}
where
\begin{gather}
	\operatorname{inc}_{i}: \mathrm{O}(2) \hookrightarrow \mathrm{O}(N)
	\n
	W \mapsto
	\begin{pmatrix}
		\mybb{1}_{i-1} & & \\
		 & W & \\
		 & & \mybb{1}_{N-i-1}
	\end{pmatrix}
\end{gather}
embeds the $\mathrm{O}(2)$ matrix as the $(i, i+1)$-block of the $\mathrm{O}(N)$ matrix.

Since the induced map on the first homotopy group
\begin{gather}
	\left(\operatorname{inc}_{i}\right)_1: \pi_1[\mathrm{O}(2)] \simeq \bb{Z} \to \bb{Z}_{2} \simeq \pi_1[\mathrm{O}(N)]
\end{gather}
maps a generator of $\bb{Z}$ to the generator of $\bb{Z}_{2}$, we conclude that $Y_i^2 = \left(\operatorname{inc}_{i}\right)_1(Y^2)$ is a generator of the $\bb{Z}_{2}$ as well.
We denote this unique generator of $\bb{Z}_{2}$ by $X$.
It follows that
\begin{subequations}\label{eq.n>2_YtoX}
\begin{gather}
	Y_1^2 = Y_2^2 = \cdots = Y_{N-1}^2 = X,
\\
	X^2 = e,
\\
	\iota(\coker i_1) = \{e, X\}.
\end{gather}
\end{subequations}
We note that by evaluating $Y_i^3$ through multiplying $Y_i^2 = X$ either from the left or from the right, we easily show that $XY_i = Y_i X$ commute with each other, in agreement with \eq{eq.central}.

\textit{Case 2: $j = i+1$.}
Here, $Y_iY_{i+1}$ has the boundary condition
\begin{gather}
	\widetilde{f}_{Y_iY_{i+1}}(2\pi) = \widetilde{f}_{Y_iY_{i+1}}(0) \cdot h_{i}h_{i+1}.
\end{gather}
However, the matrix $h_i h_{i+1}$ is equivalent to $h_i$ up to a basis change. Namely,
\begin{gather}
	h_i h_{i+1} = \operatorname{diag}(\epsilon_1,\epsilon_2,\dots,\epsilon_N),
	\n
	\epsilon_j =
	\begin{cases}
		-1 & (j=i, i+2) \\
		1 & (\ow)
	\end{cases} \quad
	(1 \leq i \leq N-2),
\end{gather}
and one easily verifies the identity
\begin{gather}
	h_i h_{i+1} = \Sigma h_i \Sigma^{-1},
	\n
	\Sigma =
	\begin{pmatrix}
		\mybb{1}_{i} &&& \\
		& 0 & 1 & \\
		& 1 & 0 & \\
		&&& \mybb{1}_{N-i-2}
	\end{pmatrix}
\end{gather}
where $\Sigma$ is the permutation matrix that interchanges $(i+1)$-th and $(i+2)$-th basis vectors.

The previous result implies that
the boundary part of the classifying-map representation of $Y_i Y_{i+1}$ may be chosen as
\begin{subequations}
\begin{align}
	Y_i Y_{i+1} &=
    \begin{pmatrix}
	    [\widetilde{f}_{Y_i Y_{i+1}}^{B}] \\
        [\widetilde{f}_{Y_i Y_{i+1}}^{\delta}]
	\end{pmatrix}
    ,
    \label{eq.YY_decomp}
\\
	\widetilde{f}_{Y_i Y_{i+1}}^{\delta}(k) &= \Sigma \widetilde{f}_{Y_i}(k) \Sigma^{-1}.
    \label{eq.YY_decomp.part2}
\end{align}
\end{subequations}
The bulk part $[\widetilde{f}_{Y_i Y_{i+1}}^{B}]$ is not yet determined; however, the group structure of $\pi_1[\mathfrak{X}_{\mathrm{AI}}]$ can be determined without this knowledge.

On the other hand, the boundary part $[\widetilde{f}_{Y_i Y_{i+1}}^{\delta}]$ is the $\Sigma$-conjugate of the path representing $Y_i$ [\eq{eq.YY_decomp.part2}].
The adjoint map
\begin{gather}
	\operatorname{Ad}_{\Sigma}: \mathrm{O}(N) \to \mathrm{O}(N)
	\n
	M \mapsto \Sigma M\Sigma^{-1}
\end{gather}
is an automorphism and hence induces an automorphism on homotopy groups:
\begin{gather}
	(\operatorname{Ad}_{\Sigma})_{1}: \pi_1[\mathrm{O}(N)] \xrightarrow{\sim} \pi_1[\mathrm{O}(N)].
\end{gather}
The conjugated open path need not represent $Y_i$, because its endpoint signs are different. Its \emph{square}, however, is a closed loop obtained by conjugating the loop representing $X$. Since $\pi_1[\mathrm O(N)]\simeq\bb Z_2$ has only the identity automorphism, this square again represents $X$:
\begin{gather}
 [\widetilde f_{Y_iY_{i+1}}^\delta]^2=X.
\end{gather}
The subgroup $\iota(\coker i_1)=\{e,X\}$ is central [\eq{eq.central}].
Multiplying the chosen boundary representative by either possible bulk factor therefore leaves its square unchanged.
We conclude, using \eq{eq.central} and $[\widetilde{f}_{Y_i Y_{i+1}}^{B}]^2=e$, that
\begin{gather}
	(Y_i Y_{i+1})^2 =
    [\widetilde{f}_{Y_i Y_{i+1}}^{B}]^2\,
    [\widetilde{f}_{Y_i Y_{i+1}}^{\delta}]^2
    = e\cdot X
    = X.
    \label{eq.Y^4_1}
\end{gather}
Furthermore, it follows from
\eq{eq.n>2_YtoX} that
\begin{align}
	Y_i Y_{i+1} Y_{i+1} Y_i &= Y_i X Y_i = X Y_i Y_i = XX = e.
\label{eq.Y^4_2}
\end{align}
Comparing Eqs.~\eqref{eq.Y^4_1} and \eqref{eq.Y^4_2}, we obtain the non-abelian relation
\begin{gather}
	Y_iY_{i+1} = X Y_{i+1} Y_i \quad (1\leq i \leq N-2).
\end{gather}

\textit{Case 3: $j>i+1$.}
For this last case, the boundary condition of $Y_i Y_j$ is
\begin{gather}
	\widetilde{f}^{\delta}_{Y_i Y_j}(2\pi) = \widetilde{f}^{\delta}_{Y_i Y_j}(0) \cdot h_{i}h_{j}
\end{gather}
where
\begin{gather}
	h_i h_j = \operatorname{diag}(\epsilon_1,\epsilon_2,\dots,\epsilon_N),
	\n
	\epsilon_k =
	\begin{cases}
		-1 & (k=i, i+1, j, j+1) \\
		1 & (\ow)
	\end{cases}.
\end{gather}
Accordingly, the LCM can be chosen as
\begin{subequations}
\begin{align}
    Y_i Y_j &=
    \begin{pmatrix}
        [\widetilde{f}^{B}_{Y_i Y_j}] \\
        [\widetilde{f}^{\delta}_{Y_i Y_j}]
    \end{pmatrix}
    ,
\\
    \widetilde{f}^{\delta}_{Y_i Y_j}(k) &= \widetilde{f}^{\delta}_{Y_i}(k) \widetilde{f}^{\delta}_{Y_j}(k).
\end{align}
\end{subequations}
It is obvious from \eq{eq.f_tilde_Yi} that the matrices $\widetilde{f}^{\delta}_{Y_i}$ and $\widetilde{f}^{\delta}_{Y_j}$, (and correspondingly also the homotopy classes $[\widetilde{f}^{\delta}_{Y_i}]$ and $[\widetilde{f}^{\delta}_{Y_j}]$) commute.

Furthermore, since the bulk factor $[\widetilde{f}^{B}_{Y_i Y_j}]\in\{e,X\}$ commutes with any element [\eq{eq.central}], we find
\begin{gather}
	(Y_i Y_j)^2
	= \underbrace{[\widetilde{f}^{B}_{Y_i Y_j}]^2}_{=e} \;
	\underbrace{[\widetilde{f}^{\delta}_{Y_i}]^2}_{=X} \;
	\underbrace{[\widetilde{f}^{\delta}_{Y_j}]^2}_{=X}
	= e.
    \label{eq.ai_ijij}
\end{gather}
Comparing \eq{eq.ai_ijij} with $Y_i Y_j Y_j Y_i = e$ yields the relation
\begin{gather}
	Y_i Y_j = Y_j Y_i.
\end{gather}
Collecting the relations from all three cases corresponds to uniquely determining all the coefficients $B_{y,y'}$ in Eq.~(\ref{eq.nonab_correction_1}) and $\tilde{B}_{x,y}$ in Eq.~(\ref{eq.nonab_correction_2}).

We conclude that the group $\Gamma_2$ in \eq{eq.res_AI_1D_ref} is characterized precisely as in Ref.~\cite{tiwari2020non} by the following rules:
\begin{itemize}
    \item[\textit{(i)}] There is a distinguished central element $X\neq e$ with $X^2=e$, inherited from $\pi_1[\mathrm{SO}(N)]$.

    \item[\textit{(ii)}] For each band gap, there is an associated generator $Y_i$ such that $Y_i^2 = X\; (i=1,2,\cdots, N-1)$.

    \item[\textit{(iii)}] $Y_i Y_j = \epsilon_{ij}\cdot Y_j Y_i$ where
    \begin{gather}
    \label{eqn:generalized-quaternion}
        \epsilon_{ij} =
        \begin{cases}
            X & (|i-j|=1) \\
            e & (\ow)
        \end{cases}.
    \end{gather}

    \item[\textit{(iv)}] %
The group $\Gamma_2$ is generated by $\{Y_i:1\leq i\leq N-1\}$.
\end{itemize}
The group $\Gamma_2$ is symbolized by $\mathrm{Q}_{N}$ in Ref.~\cite{nonabelian_np} and called ``Salingaros group". The special case $N=3$ gives the quaternion group
\begin{gather}
    \mathrm{Q}_{3} \simeq \{\pm1, \pm i, \pm j, \pm k\},
\end{gather}
which is studied in detail in Refs.~\cite{nonabelian_np,nonabelian_sc,tiwari2020non}. Thus, we refer to $\mathrm{Q}_N$ as the ``generalized quaternion group". In terms of the definition in \eq{mgt:eq:frame-group}, $Y_i$ corresponds to a lift of the diagonal matrix $h_i$ to $\mathrm{Spin}(N)$ and $X$ to the nontrivial element of the kernel of $\rho$; the relations \textit{(i)}--\textit{(iii)} are the relations among these lifts.

\subsection{Non-abelian charge in class BDI, dimension 1
\label{sec:lifting-BDI}
}

We now turn to class BDI and proceed in the same spirit as for class AI in Sec.~\ref{sec:lifting-AI}. Equation~\eqref{eq.res_BDI_1D_nonab} gives
\begin{gather}
 \pi_1[\cl{BDI}]\simeq
 \begin{cases}
 0,&N=1,\\
 \Gamma_1=\bb Z^2,&N=2,\ r_2=0,\\
 \bb Z,&N=2,\ r_2=1,\\
 \Gamma_2=\bb Z_2\times\mathrm Q_N,&N\geq3,\ r_1=K,\\
 \Gamma_3=\bb Z_2^K,&N\geq3,\ r_1<K.
 \end{cases}
 \label{eq.res_BDI_1D_ref}
\end{gather}
The homeomorphism in \eq{mgt:eq:product-homeomorphism} gives every case directly, $\pi_1[\mathfrak{X}_{\mathrm{BDI}}]\simeq\pi_1[\mathrm{O}(N)]\times\pi_1[\mathfrak{X}_{\mathrm{AI}}]$; as an independent check, the following generators recover the cases with $r_1=K$.
Regarding the group structure of $\Gamma_1$ and $\Gamma_2$, all arguments presented for class AI translate into class BDI, provided the following distinction is made: The inclusion homomorphism
\begin{gather}
	i_1: \pi_1[\mathrm{O}(1)^{N}] \to \pi_1[\mathrm{O}(N) \times \mathrm{O}(N)]
\end{gather}
now maps into \textit{two} factors of $\pi_1[\mathrm{O}(N)]$ diagonally. On each factor, the map is identical to the $i_1$ of class AI.
Accordingly, for the bulk group we have
\begin{equation}
    \coker i_1 =
    \begin{cases}
        \{\sigma^a \tau^b: a,b\in\bb{Z}\} & (N=2) \\
        \{1,\sigma,\tau,\sigma\tau\} & (N\geq 3)
    \end{cases}
\end{equation}
with two commuting generators $\sigma$ and $\tau$, and the square of each boundary generator $Y_i$ is
\begin{gather}
	Y_i^2 = \sigma \tau.
\end{gather}
Equivalently, we may choose $\{Z \equiv \sigma, X\equiv\sigma\tau\}$ as a new set of generators so that $Y_i^2 = X$.

For $N=2$ with $r_2 = 0$, let $Y$ be the chosen boundary generator, so that $Y^2 = X$. Then we have abelian charge
\begin{gather}
    \Gamma_1 = \{Z^a Y^b: a,b\in\bb{Z}\} \simeq \bb{Z}^2,
\end{gather}
where the factor generated by $Z$ belongs to the relative frame [\eq{mgt:eq:product-homeomorphism}] and survives when the internal gaps are forgotten, whereas the factor generated by $Y$ does not. In the elementary band crossings of a generic model, the former charge is carried by nodes at $E=0$ and the latter by nodes at $E\neq 0$.

For $N\geq 3$ with $r_1=K$, all discussions for class AI hold verbatim for the generator $X$, while $Z$ remains algebraically independent from the other generators.
While the purely boundary elements $Y_i$ together with $X$ form the generalized quaternion group $\mathrm{Q}_{N}$, the independent generator $Z$ contributes an additional $\bb{Z}_{2} = \{e,Z\}$ factor. We thereby obtain
\begin{gather}
    \Gamma_2 \simeq \bb{Z}_{2} \times \mathrm{Q}_{N}.
\end{gather}
The $\mathbb{Z}_2$ factor is the stable single-gap invariant capturing band nodes at $E=0$ while the $\mathrm{Q}_{N}$ factor describes all band nodes at non-zero energies.

For $N\geq3$ with $r_1<K$, at least one band group contains two or more bands. The identification in \eq{mgt:eq:product-homeomorphism} gives
\begin{gather}
 \mathfrak X_{\mathrm{BDI},P}\simeq
 \mathrm O(N)\times\frac{\mathrm O(N)}{\prod_j\mathrm O(n_j)}.
\end{gather}
The second factor has $\pi_1=\bb Z_2^{K-1}$, while $\pi_1[\mathrm O(N)]=\bb Z_2$. Thus
\begin{gather}
 \Gamma_3\simeq\bb Z_2\times\bb Z_2^{K-1}=\bb Z_2^K.
\end{gather}
This proves both the abelian multiplication and the splitting in this case. The component group
\begin{gather}
 \pi_0[H_P]=\prod_{j=1}^K\pi_0[\mathrm O(n_j)]=\bb Z_2^K
 \label{eqn:BDI-Z2K}
\end{gather}
enters the analysis of class CI below. Since left translation by an element of the other component of $G$ maps one connected component of $\mathfrak{X}_{\mathrm{BDI}}$ homeomorphically onto the other, the result holds in either component.

\subsection{Abelian charge in class CI, dimension 1}\label{sec:lifting-CI}

For CI, the sequence underlying the result of Sec.~\ref{sec:CI-1D} is
\begin{gather}
 0\longrightarrow\bb Z\longrightarrow\pi_1[\mathfrak X_{\mathrm{CI}}]
 \longrightarrow\bb Z_2^K\longrightarrow0.
 \label{eq.res_CI_1D_ref}
\end{gather}
We derive its nonsplit abelian structure below.
Similar to \eq{eqn:BDI-Z2K}, the purely boundary elements $Y = [\widetilde{f}^{\delta}_Y]$ satisfy the boundary condition $\widetilde{f}^{\delta}_Y(2\pi) = \widetilde{f}^{\delta}_Y(0)\cdot h$
where
\begin{align}
	h\in \pi_0[H_{\mathrm{CI}}] &= \pi_0[\mathrm{O}(n_1)\times \cdots\times \mathrm{O}(n_K)]
\n
	&= \prod_{j=1}^{K} \pi_0[\mathrm{O}(n_j)]
\n
	&= \bb{Z}_{2}^{K}.\label{eqn:CI-Z2K}
\end{align}
The two elements of each factor $\pi_0[\mathrm{O}(n_j)] = \bb{Z}_{2}$ in Eq.~(\ref{eqn:CI-Z2K}) may be represented as
\begin{gather}
	E_{j}^{(\pm)} =
	\left[
	\begin{pmatrix}
		\pm 1 & \mybb{0} \\
		\mybb{0} & \mybb{1}_{n_j-1}
	\end{pmatrix}
	\right].
\end{gather}
Therefore, the independent generators of $\pi_0[H_{\mathrm{CI}}]$ are
\begin{gather}
h_i\equiv[\operatorname{diag}(E_1,\ldots,E_K)]\in\pi_0[H_{\mathrm{CI}}]
, \n
    E_j =
    \begin{cases}
    	E_j^{(-)} & (j=i) \\
    	E_j^{(+)} & (\ow)
    \end{cases}.
\end{gather}
This is the point where a difference arises between the class CI vs.~the classes AI and BDI: Since $\pi_0[\mathrm{U}(N)]\simeq 0$ %
while $\pi_0[\mathrm O(N)]\simeq\bb Z_2$
, $\ker i_0$ for class CI is the whole $\pi_0[H_{\mathrm{CI}}]$; we do not restrict to the subgroup of unit determinant.

Let $Y_i\in\pi_1[\mathfrak X_{\mathrm{CI}}]$ be a chosen lift of $h_i\in\ker i_0$, represented by a boundary path whose boundary condition is given by $h_i$,
\begin{gather}
	\widetilde{f}_{Y_i}(2\pi) = \widetilde{f}_{Y_i}(0) \cdot h_i.
\end{gather}
A simple choice of LCM is
\begin{gather}
    \widetilde{f}_{Y_i}(k) =
    \begin{pmatrix}
        \mybb{1}_{N_1} && \\
        & e^{ik/2} & \\
        && \mybb{1}_{N_2}
    \end{pmatrix} \in \mathrm{U}(N),
    \\
    N_1 = \sum_{j=1}^{i-1} n_j, \quad N_2 = \sum_{j=i}^{K} n_j \;- 1.
\end{gather}
Therefore, the product $Y_i Y_j$ is represented by
\begin{gather}
    \widetilde{f}_{Y_i Y_j}(k) =
    \begin{pmatrix}
        \mybb{1}_{N_1} &&&&\\
        & e^{ik/2} &&& \\
        && \mybb{1}_{N_2}&& \\
        &&& e^{ik/2} & \\
        &&&& \mybb{1}_{N_3}
    \end{pmatrix}.
    \label{ci_prod}
\end{gather}
The diagonal representatives commute pointwise, so $Y_iY_j=Y_jY_i$. For $i=j$, the squared lift is a closed loop whose determinant is $e^{ik}$. The determinant induces an isomorphism $\pi_1[\mathrm U(N)]\to\pi_1[\mathrm U(1)]$, so this loop is the same generator $X$ of the injected $\coker i_1\simeq\bb Z$ for every $i$.

For $i\neq j$, the endpoint has two sign reversals in distinct blocks and is not in the identity component of $H_P$, so $Y_iY_j$ is not a purely bulk loop.
The invariant statements needed for the group presentation are precisely commutativity and $Y_i^2=X$.
We summarize these results as
\begin{subequations}
\begin{gather}
    Y_i Y_j = Y_j Y_i \quad (1\leq i,j\leq K),
    \label{CI_comm}
\\
	Y_i^2 = X \quad (1\leq i\leq K),
    \label{CI_sq}
\\
	\coker i_1 = \{X^n: n\in \bb{Z}\}.
\end{gather}
\end{subequations}
It follows that all elements in $\pi_1[\cl{CI}]$ commute.
However, the extension in \eq{eq.res_CI_1D_ref} does not
split into $\bb{Z}\times\bb{Z}_2^K$.
Indeed, since $Y_j^2=X$ for all $j$, the group is generated by $Y_1$,
which has infinite order, and by
$T_j=Y_jY_1^{-1}$ for $j=2,\ldots,K$.
These $K-1$ independent generators satisfy $T_j^2=1$,
while $X=Y_1^2$.
Consequently,
\begin{gather}
    \pi_1 [\mathfrak{X}_{\mathrm{CI}}]
    \simeq
    \langle Y_1\rangle
    \times\prod_{j=2}^{K}\langle T_j\rangle
    \simeq \bb{Z}\times\bb{Z}_2^{K-1}.
\end{gather}
This group has $2^{K-1}-1$ elements of order two, whereas $\bb{Z}\times\bb{Z}_2^K$ has $2^K-1$, so the two are not isomorphic.
The integer factor reduces to the usual one-dimensional winding invariant upon forgetting the internal gaps, whereas the $K-1$ torsion factors encode independent relative Berry-phase parities between band groups.

\section{Discussions
	\label{sec.discussion}}

In this section, we highlight the peculiar features of delicate and multigap systems that are not explicitly discussed in previous sections. Such features are largely unanticipated in the study of single-gap band systems, and shed light on the new avenues uncovered by delicate or multigap band topology.

After discussing the results, we point out a limitation of our approach. The limitation is related to the interplay of topological invariants on the Brillouin zone torus which goes beyond homotopy groups of spheres. We leave a detailed study of this aspect for future work.

\subsection{Exotic features of delicate and multigap topology}

\begin{table*}[!tp]
\centering
\begin{tabular*}{\textwidth}{@{\extracolsep{\fill}}ccc@{}}
\hline\hline
\textbf{A.} Multigap Chern (2D) & \textbf{B.} Multigap Euler-Stiefel-Whitney (2D) & \textbf{C.} Multigap real Hopf $\longrightarrow$ Degenerate real Hopf (3D)\\
\hline
\includegraphics[height=2.8cm]{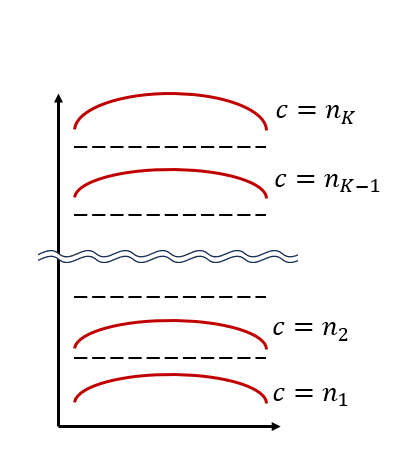}&
\includegraphics[height=2.8cm]{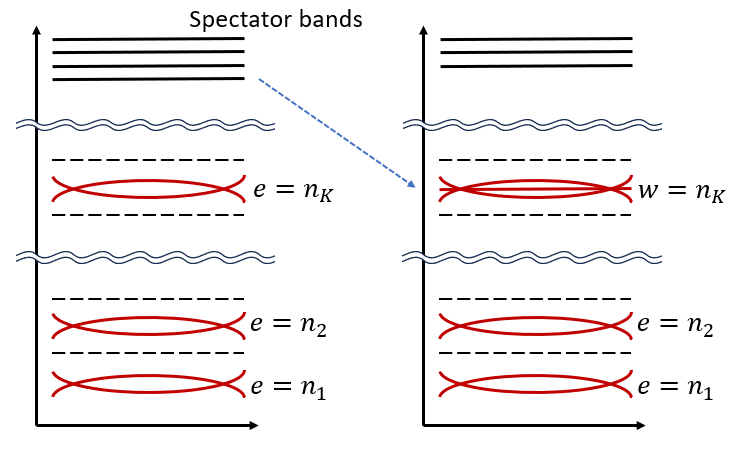}&
\includegraphics[height=2.8cm]{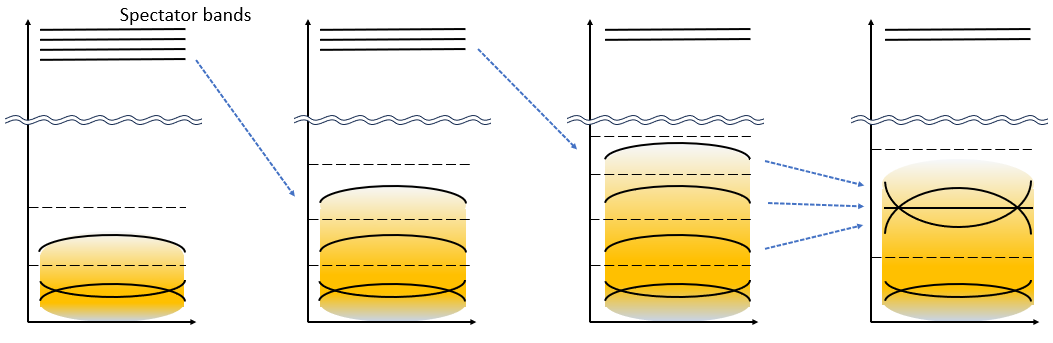}\\
$\{c\} \in \bb{Z}^{K-1}$ & $\{e\} \in \bb{Z}^{K}\ \longrightarrow\ \{e\} \in \bb{Z}^{K-1}$ & $\chi \in \bb{Z}\ \longrightarrow\ \chi \in \bb{Z}\times\bb{Z}\ \longrightarrow\ \chi \in \bb{Z}\ \longrightarrow\ \chi \in \bb{Z}_{2}$\\
\hline\hline
\end{tabular*}
\caption{
	Unique mechanisms that shape topological classification of delicate/multigap band systems. (A) For comparison, the first column displays the multigap Chern insulator which is a straightforward generalization of the single-gap Chern insulator. The Chern numbers of $K$ band groups should sum up to zero, hence the topological index is $\bb{Z}^{K-1}$.
	(B) However, more exotic phenomena may appear in general multigap systems. In 2D multigap Euler insulator, where every band group contains exactly two bands, the sum of the integer Euler classes is only constrained to vanish modulo 2. As a result, the topological index is given by $\bb{Z}^{K}$. If a spectator band, once independent from the system in question, comes close and participates in the topological classification, one of the integer Euler classes reduces to the $\bb{Z}_{2}$ Stiefel-Whitney class. As a result, the `vanishing modulo 2' constraint obliterates the Stiefel-Whitney class and the total index becomes $\bb{Z}^{K-1}$.
	(C) For the case of quotient-type topology, a completely different mechanism determines the topological index of the system. It is given by the winding number $\chi$ of the total band structure, and the individual band groups determine the gauge ambiguity of the value of $\chi$.
    As an example, we illustrate the multigap generalization of the real Hopf insulator in class AI and its evolution to the degenerate real Hopf insulator with three touching bands.
    Panel (C) combines the addition of bands with gap-forgetting maps; it is not a subdivision series at a fixed number of bands.
}
\label{fig:discussion}
\end{table*}

There are two distinct mechanisms that account for the variation of topological band invariants upon subdivision of the band structure, namely, the kernel-type and quotient-type phases.
The differentiation between these two mechanisms has not been spotlighted in previous studies, presumably because the single-gap viewpoint toward band topology obscures such a distinction.
Generalizing the band topology into multigap systems clearly reveals the nature of kernel- and quotient-type phases, which are determined by the band structure in a thoroughly different way.
Both types already occur in single-gap systems, for example, the Chern number ($d=2$, kernel type) and the Hopf invariant ($d=3$, quotient type) of two-band systems. Only in multigap systems, however, do they combine within one system and respond differently to the opening and the forgetting of gaps.
The gap-forgetting maps (Sec.~\ref{mgt:sec:refinement-exact}) make the two mechanisms explicit: a subdivision can be obstructed only by kernel-type charges, whereas quotient-type charges never obstruct it; adding bands is a different operation (Sec.~\ref{mgt:sec:stabilization}).

Below, based on the computations presented in Sec.~\ref{sec.results}, we highlight features of delicate and multigap systems that are not apparent and are thus overlooked in single-gap stable or fragile topology.

\subsubsection{Integer invariants constrained by $\bb{Z}_{2}$ zero-sum condition
}

It is pointed out in Sec.~\ref{sec.ker} that an individual band group in a multigap system may possess a topological index. They are constrained in such a way that the sum of all indices is zero, which can be verified by using a kernel-type exact sequence. However, to determine an independent set of indices that fully characterize a multigap system, one has to pay attention to the precise meaning of `zero' in this constraint. To illustrate the point, we consider two examples belonging to different symmetry classes.

First, we take the multigap generalization of Chern insulator in class A in dimension $d=2$. If it has $K$ distinct band groups, they can be assigned integer Chern numbers $c_1, c_2, \dots c_K$ with the constraint
\begin{gather}
	c_1 + c_2 + \cdots + c_K = 0.
\end{gather}
As a result, the total system is classified by $K-1$ independent integer indices: $\pi_2[\mathfrak{X}_{\mathrm{A}}] \simeq \bb{Z}^{K-1}$ [see \eq{eq.res_A2D}]. However, it is important to note that the inference of $\bb{Z}^{K-1}$ charges from the zero-sum constraint may not apply to other systems, as can be seen from the following example.

As a second example system, we consider the multigap generalization of the single-gap Euler insulator in class AI, dimension $d=2$. Again, we assume that there are $K$ distinct band groups, and each of them consists of two (possibly touching) bands. The groups are assigned integer Euler numbers $e_1, e_2, \dots e_K$.
In analogy with the Chern numbers analyzed previously, one anticipates that
\begin{gather}
	e_1 + e_2 + \cdots + e_K \sim 0,
	\label{eq.zerosum_euler}
\end{gather}
i.e., that the Euler numbers should sum to zero (in a sense to be specified).
However, unlike the multigap Chern insulator, the resulting topological charge turns out to be $\bb{Z}^{K}$ instead of $\bb{Z}^{K-1}$; see Table~\ref{fig:discussion}.
To understand this contradistinction, recall that the multigap Euler insulator has a kernel-type phase
\begin{subequations}
\begin{gather}
	\pi_2[\mathfrak{X}_{\mathrm{AI}}] \simeq \ker i_{1},
\\
	i_1: \pi_1[\underbrace{\mathrm{O}(2)\times\cdots\times \mathrm{O}(2)}_{K\text{-fold}}] \to {\pi_1}[\mathrm{O}(2K)]\qquad (K\geq 2)
\end{gather}
\end{subequations}
However, Fig.~\ref{fig:D1} implies that
$i_1: \bb{Z}^{K} \to \bb{Z}_{2}$ is a map into the $\bb{Z}_{2}$ group, while the corresponding $(i_1)_{\text{Chern}}$ for the Chern insulator maps into $\bb{Z}$. Therefore, \eq{eq.zerosum_euler} should be interpreted as `being zero modulo 2'.

In such a case, there are $K$ independent vectors in $\bb{Z}^{K}$ that generate $\ker i_1$. One possible choice, in terms of the standard basis vectors $\boldsymbol{u}_j$ of $\bb{Z}^{K}$, is
\begin{align}
	\boldsymbol{u}_1 + \boldsymbol{u}_K &= (1,0,0,\dots,0,1),
	\n
	{\boldsymbol{u}_2 + \boldsymbol{u}_K} &= (0,1,0,\dots,0,1),
	\n
	{\boldsymbol{u}_3 + \boldsymbol{u}_K} &= (0,0,1,\dots,0,1),
	\n
	&\cdots
	\n
	{\boldsymbol{u}_{K-1} + \boldsymbol{u}_K} &= (0,0,0,\dots,1,1),
	\n
	{2\boldsymbol{u}_K} &= (0,0,0,\dots,0,2).
\end{align}
In such basis, the topological index of multigap Euler insulator is represented by the group $\bb{Z}^{K-1} \times 2\bb{Z} \simeq \bb{Z}^{K}$.
Discussion of this feature already appeared in the context of single-gap topology~\cite{bouhon2020geometric}. However, our analysis of the same problem in multigap context clarifies how $K$ independent indices arise and when they cease to exist.
For instance, \eq{eq.zerosum_euler} no longer produces $K$ independent solutions as soon as at least one of the $K$ band groups contains 3 or more Bloch bands.

\subsubsection{Change of quotient-type phases induced by additional bands
}

We next consider the effect of changing the total number of bands in a band system. Mathematically, this corresponds to the variation of the group $G$ (and of its topology $\pi_d[G]$), i.e., a question that contrasts with the variation of $H$ upon the subdivision of a fixed number of bands.
The variation of $G$ may arise if one assumes the existence of energetically distant `spectator bands' that are effectively decoupled from band groups of interest, thus not influencing their topological invariants in any way.
Similar considerations were recently placed on a solid mathematical footing in the context of (single-gap) Chern insulators; specifically, Ref.~\cite{PhysRevX.14.011052} derived a bound on the energy gap of the system hosting a nontrivial Chern band.
It is reasonable to anticipate that analogous spectral bounds apply to other topological invariants and to multigap band systems as well -- a topic of relevance for future investigations.
These considerations suggest that there may be a threshold energy $E_g$ such that an isolated group of bands, which are energetically detached from the rest of the band structure by an energy $\Delta E > E_g$ must be topologically trivial. Such a threshold can exist only under additional assumptions on the Hamiltonian; an energy separation alone does not make a band topologically trivial.
If such a threshold is used to decide which bands are included in the effective model, tuning the energy separation $\Delta E$ can change the group $G$, and hence $\pi_d[G]$; rescaling the Hamiltonian alone, which changes all energy separations, does not change any topological invariant.
We show that such considerations have non-trivial implications for quotient-type topology.

To be specific, let us consider a system in the AZ+$\mathcal{I}$ symmetry class AI in $d=3$ dimensions.
Suppose that a group $\mathcal{B}_1$ of three bands $(n_1=3)$, mutually separated by gaps, are energetically detached from the other bands, hence forming a well-defined subsystem.
This three-band system has winding number $\chi\in\pi_3[\mathrm{O}(3)]\simeq \bb{Z}$. However, tuning a parameter of the Hamiltonian may alter the band structure in such a way that a `spectator' band, which initially belonged to another band group $\mathcal{B}_2$, descends close to $\mathcal{B}_1$ without closing any gap and forms a new four-band subsystem $\mathcal{B}'_1$. In such a scenario, the winding number assigned to $\mathcal{B}'_1$ takes a value in $\pi_3[\mathrm{O}(4)] \simeq \bb{Z}\times \bb{Z}$.
Repeating the process, merging with another spectator band forms a five-band group $\mathcal{B}''_1$, which reduces the value of $\chi$ back to
$\pi_3[\mathrm{O}(5)] \simeq \bb{Z}$.

Since all bands are kept separated by gaps, the winding numbers of the three systems are related by the homomorphisms that the inclusions $\mathrm{O}(3)\subset\mathrm{O}(4)\subset\mathrm{O}(5)$ induce (rows~2 and~3 of Table~\ref{tab:inclusion-maps}),
\begin{gather}
 \pi_3[\mathrm O(3)]\longrightarrow\pi_3[\mathrm O(4)]
 \longrightarrow\pi_3[\mathrm O(5)],\\
 \bb Z\xrightarrow{x\mapsto(x,x)}\bb Z^2
 \xrightarrow{(u,v)\mapsto u+v}\bb Z,
\end{gather}
so that the composed map is the multiplication by two (see Sec.~\ref{mgt:sec:stabilization}). Letting three of the bands form a single band group afterwards is a different operation, namely forgetting gaps, which reduces the final integer modulo two; see Table~\ref{fig:discussion}(C).
The physical implications of such effects open up a new area for explorations.
\subsubsection{Change in gauge ambiguity of quotient-type phases
}

Since the strong invariants of two-dimensional band structures, classified by $\pi_2$, are always of kernel type,
the quotient-type phases have gained comparatively little attention.
A few instances of quotient-type phases appeared in the study of single-gap 3D Hopf insulator and its variants, but a complete understanding of quotient-type topology remained obscure due to the simplicity of those special cases.

In arbitrary dimensions other than $d=2$, consider a multigap band system defined by a classifying space $\mathfrak{X}=G/H$ and a topological class of quotient type. The system contains $K$ distinct band groups; $H = H_1\times \cdots \times H_{K}$. As discussed in Sec.~\ref{sec.pre}, the quotient-type index is given by the winding number of the matrix of Bloch eigenstates.
\begin{subequations}
	\begin{gather}
		\chi \equiv \operatorname{Wind}(U: \bb{S}_{\text{BZ}}^d \to G) \in \pi_d[G],
		\\
		U(\bk) =
		\begin{pmatrix}
			\psi_1(\bk) & \cdots & \psi_N(\bk)
		\end{pmatrix}
	\end{gather}
\end{subequations}
where $\psi_1(\bk),\dots,\psi_N(\bk) \in \bb{C}^{N}$ are the Bloch eigenstates at momentum $\bk\in \bb{S}_{\mathrm{BZ}}^{d}$, represented as column vectors.
This expression applies as written to classes A and AI. In the other classes, $U(\bk)$ is the element of $G$ built from the Bloch eigenstates in Sec.~\ref{sec.classifying}; for instance, it is the pair $(A,B)$ of \eq{eqn:AIII-class-state-decomp} in classes AIII, BDI, and CII.
As before, $N=n_1+n_2+\cdots+n_K$ is the total number of bands.

As pointed out in Ref.~\cite{N-band_hopf}, the winding number $\chi$ can only be assigned to the whole system and fails to be quantized when limited to a subset of bands.
In particular, recall from Sec.~\ref{sec.res_general} that gauge transformations within the individual band groups alter the computed value of a quotient-type invariant (such as the Hopf invariant) as
\begin{subequations}
	\label{eq.winding_shift}
	\begin{gather}
		\chi \to \chi + \Delta\chi,
		\\
		\Delta\chi = \Delta^{(1)}\chi + \cdots + \Delta^{(K)}\chi,
		\\
		\Delta^{(i)} \chi = \operatorname{Wind}(U_{\text{mix}}^{(i)}: \bb{S}_{\text{BZ}}^d \to H_i)
	\end{gather}
\end{subequations}
In \eq{eq.winding_shift}, $\Delta^{(i)}\chi$ is the shift of winding number due to the redefinition of Bloch eigenstates belonging to the $i$-th band group. Formally, the new eigenstates are given by
\begin{subequations}
	\label{eq.winding_mixing}
	\begin{align}
		\psi'_{m}(\bk) &= \sum_{l=a}^{b} (U_{\text{mix}}^{(i)})_{lm} \psi_{l}(\bk) \quad (a\leq m \leq b),
		\\
		a &= n_1 + n_2 + \cdots + n_{i-1} + 1,
		\\
		b &= n_1 + n_2 + \cdots + n_{i-1} + n_{i}.
	\end{align}
\end{subequations}
Since $H_i\leq H \leq G$, each shift $\Delta^{(i)}\chi$ may be interpreted as an element of $\pi_d[G]$ through the inclusion map $i_d$, justifying the addition of $\chi$ and $\Delta^{(i)}\chi$ in \eq{eq.winding_shift}.
The set of all possible shifts that can be realized by a set of band mixing as in \eq{eq.winding_mixing} is given by the subgroup $\img i_d\leq \pi_d[G]$, the image of $\pi_d[H]$ under $i_d$.
This subgroup represents the gauge ambiguity of the charge $\chi\in\pi_d[G]$.

For instance, if $\pi_d[G] = \img i_d=\bb{Z}$, the winding number $\chi$ may take integer values.
However, state redefinition may shift $\chi$ by arbitrary integers, making all systems equivalent to the trivial one $\chi=0$.
As a result, no nontrivial topological index survives.
Another and more interesting case arises when $\img i_d$ is strictly smaller than $\pi_d[G]$.
For example, if $\img i_d=2\bb{Z} \lneq \bb{Z} = \pi_d[G]$, state redefinition can shift $\chi$ only by an even integer; there remains a well-defined topological $\bb{Z}_{2}$ index.
In both examples the group $\pi_d[H]$ itself may be isomorphic to $\bb{Z}$; it is the map $i_d$ that distinguishes them.

In most previous works on Hopf insulators and their variants, the group $\pi_d[H]$, and hence the set of shifts $\img i_d$, happens to be the trivial group $0$; an exception is the $\bb{Z}_2$ invariant of Ref.~\cite{liu2017symmetry} in class C (Sec.~\ref{sec.res_compute_C}).
As a result, the role of band mixing as a gauge ambiguity has not been emphasized.
However, it becomes important in the full understanding of multigap or delicate topological bands.

For instance, the three-dimensional, four-band real Hopf insulator (characterized by two independent integer invariants in
$\bb{Z}^2$) can exhibit a change in its quotient-type topology once a spectator band is added with all gaps kept open, yielding an effective five-band problem with only a single $\bb{Z}$ invariant. Moreover, if three bands are permitted to mix, the integer invariant can shift by even amounts ($2\bb{Z}$), so that only its $\bb{Z}_{2}$ reduction remains well defined; see Table~\ref{fig:discussion}.

\subsection{Limitations of the presented classification scheme}
\label{sec.limitations}

In Sec.~\ref{sec.results}, we observed that the diversity of phases (i.e., the multiplicity of the factor $\bb{Z}$ or $\bb{Z}_{2}$ in $\pi_d[\mathfrak{X}]$) greatly varies depending on the details of the band partitioning.
The dependence of homotopy groups of the classifying spaces on the gap condition is too complicated to enable a simple pattern, but it can be broken into two distinguished parts, dubbed the kernel and the quotient (or cokernel) part in this manuscript, whose behaviors show stark contrast upon the variation of the gap condition.
In the general decomposition formula,
\begin{align}
    |& \pi_1[\mathfrak{X}]| \simeq |\coker i_1 \times \ker i_{0}|, \n
    & \pi_d[\mathfrak{X}] \simeq \coker i_d \times \ker i_{d-1} \quad (d = 2,3,4),
\end{align}
there are a number of caveats that must be considered when applying our mathematical results to concrete systems. As pointed out in Sec.~\ref{sec.mixed}, the group structure of the first homotopy (fundamental) groups $\pi_1[G/H]$ is not guaranteed to be abelian, except when $\pi_0[H]=0$ or $\pi_1[G]=0$ (in the latter case because $\pi_0[H]$ is abelian for all the groups $H$ considered here).
Determining the precise group structure may be significant if one views the path in momentum space enclosing the nodal point as a 1D gapped Hamiltonian.
Then the group operation of two elements determines the braiding rule of the corresponding nodal points. In particular, multigap systems in classes AI and BDI feature non-abelian braiding effects~\cite{nonabelian_np, nonabelian_sc} as we clarified in Sec.~\ref{sec.nonabelian}.

In the previous sections, we determined the classifying spaces of multigap band systems and their homotopy groups $\pi_{d}[\mathfrak{X}]$, whose elements correspond to the topological classes of $d$-dimensional band Hamiltonians with prescribed gap condition. This correspondence is \textit{full}, that is, to every band Hamiltonian there is at least one element of the associated homotopy group that represents the system. However, this correspondence is not necessarily \textit{faithful}: Occasionally, more than one element of the homotopy group represents a topologically equivalent system. Such a phenomenon can arise from several distinct mechanisms.

First, lower dimensional topology may break our assumption that the momentum space can be deformed into a sphere of the same dimension, altering the nature of topological invariants. For instance, Ref.~\cite{Kennedy2016} uncovered that the $\bb{Z}$-valued Hopf invariant reduces to $\bb{Z}_{2\textrm{gcd}(C_x,C_y,C_z)}$ in 3D Hopf-Chern insulator (where $\textrm{gcd}(C_x,C_y,C_z)$ is the greatest common divisor of the Chern numbers of the 2D sections). The considered system has nontrivial topological structures both in 3D bulk and 2D sections (as represented by the Chern numbers $C_x,C_y,C_z$), obstructing the deformation of the Brillouin zone torus into a sphere.

Second, faithfulness may fail whenever $\pi_1[\mathfrak{X}]$ acts nontrivially on $\pi_d[\mathfrak{X}]$; for instance, when spinless time reversal symmetry $\mathfrak{T}=\mathcal{K}$ is present, as in classes AI, BDI, and~CI.
To understand why this happens, we recall that the homotopy group of a space $X$ is defined by the quotient
\begin{gather}
    \pi_d[X, x_0] \equiv \langle \bb{S}^{d}, X \rangle^{(p,x_0)} /\sim^{(p,x_0)},
\end{gather}
where $\langle \bb{S}^{d}, X \rangle^{(p,x_0)}$ is the set of continuous maps from the $d$-dimensional sphere to $X$ that map $p$ to $x_0$, while $\slash\sim^{(p,x_0)}$ means identifying two such maps $f_0, f_1: \bb{S}^{d} \to X$ whenever there is a continuous ``pointed homotopy" map
\begin{gather}
    H: \bb{S}^{d} \times [0,1] \to X
\end{gather}
that interpolates between $f_0, f_1$ in the following sense:
\begin{gather}
    H(x, 0) = f_0(x), \quad H(x,1) = f_1(x) \quad \forall x\in\bb{S}^{d}, \n
    H(p, t) = x_0 \quad \forall t\in[0,1].
\label{eq.pt_htpy}
\end{gather}
Different choices of the pair $(p,x_0)$, with $x_0$ in a given path component of $X$, lead to a different but isomorphic $\pi_d[X,x_0]$, so the choice does not matter as long as only the isomorphism class of the homotopy group is in question, which is the case in this manuscript. In fact, $\pi_d[X]$ is really a shorthand notation for $\pi_d[X,x_0]$.

In the context of topological insulators, the $d$-dimensional sphere $\bb{S}^{d}$ is a proxy for the $d$-dimensional Brillouin zone, which is mathematically a $d$-dimensional torus $\bb{T}^{d}$. This approximation applies to the cases where the band topology is trivial on the lower-dimensional ``reduced Brillouin zones.'' In such cases, the subdimensional tori $\bb{T}^{n} \; (n=1,2,\dots,d-1)$ embedded in $\bb{T}^{d}$ may be deformed into a single point, resulting in the deformed Brillouin zone $\mathrm{dBZ} \simeq \bb{S}^{d}$.
Under such circumstances, the set of band Hamiltonians in dimension $d$ is most naturally represented by $\langle \bb{S}^{d}, \mathfrak{X} \rangle$, which is the set of all continuous maps from the $d$-dimensional sphere to the classifying space $\mathfrak{X}$, without any restriction that the maps send $p$ to some prescribed point $x_0\in\mathfrak{X}$. Furthermore, topological classification means any two such maps $f_0, f_1$ should be identified $(f_0\sim f_1)$ whenever there is a continuous homotopy
\begin{gather}
    H: \bb{S}^{d} \times [0,1] \to \mathfrak{X}
\end{gather}
that interpolates $f_0, f_1$ in the sense that
\begin{gather}
    H(x,0) = f_0(x), \quad H(x,1) = f_1(x) \quad \forall x\in\bb{S}^{d}.
\label{eq.htpy}
\end{gather}
Note that unlike in \eq{eq.pt_htpy}, the fixed point condition $H(p,t)=x_0$ is not present in \eq{eq.htpy}. This distinction poses the possibility that the homotopy group of the classifying space, $\pi_d[\mathfrak{X}] = \langle\bb{S}^{d}, \mathfrak{X}\rangle^{(p,x_0)}/\sim^{(p,x_0)}$, might not represent the topological classes of bands by one-to-one correspondence.

The restriction of the mapping space $\langle\bb{S}^{d}, \mathfrak{X}\rangle$ to the subset $\langle\bb{S}^{d}, \mathfrak{X}\rangle^{(p,x_0)}$ raises the question of \textit{fullness}, while restricting the interpolating homotopy in \eq{eq.htpy} to the pointed ones in \eq{eq.pt_htpy} raises an issue of \textit{faithfulness}. It is easy to see that the former is actually harmless, since %
every such map whose image lies in the path component of $x_0$ can be deformed to satisfy $f(p)=x_0$. Hence, restricting the mapping space $\langle\bb{S}^{d}, \mathfrak{X}\rangle$ to the subset $\langle\bb{S}^{d}, \mathfrak{X}\rangle^{(p,x_0)}$ does not affect the homotopy classification.

The issue of faithfulness, however, is not trivial: there may be two maps $f_0, f_1$ that can be interpolated by a general homotopy as in \eq{eq.htpy}, but not by a pointed homotopy as in \eq{eq.pt_htpy}. Since the set of pointed homotopies is strictly smaller than that of general homotopies, we naturally expect that $\pi_d[\mathfrak{X}]$ may be strictly larger than the set of topological classes of the actual band system.
The precise relation between them was explained in several works, including Refs.~\cite{tiwari2020non,bouhon2020geometric, RHI}. In short, there is a group action
\begin{gather}
    \pi_1[\mathfrak{X}] \times \pi_d[\mathfrak{X}] \to \pi_d[\mathfrak{X}] \n
    (\gamma, f) \mapsto \phi_{\gamma}(f)
\end{gather}
such that
\begin{gather}
    f \sim g \Leftrightarrow g = \phi_{\gamma}(f) \text{ for some } \gamma \in \pi_1[\mathfrak{X}].
\end{gather}
Hence, if $\pi_1[\mathfrak{X}] \neq 0$ in some symmetry class, corresponding $\pi_d[\mathfrak{X}]$ should not be accepted as the set of topological classes without corrections, but should be regarded as an ``over-complete'' set of representatives which allows duplication.
The topological classes are the orbits of this action, which for $d=1$ are the conjugacy classes.
An element $a\in\pi_d[\mathfrak{X}]$ that is fixed by the action is the only representative of its class; in general, for finite $\pi_1[\mathfrak{X}]$, the class of $a$ has $|\pi_1[\mathfrak{X}]|/|\operatorname{Stab}(a)|$ representatives, where $\operatorname{Stab}(a)$ is the subgroup of $\pi_1[\mathfrak{X}]$ that fixes $a$.
The tables of this work list the elements of $\pi_d[\mathfrak{X}]$; which of them represent the same class must be established by computing this action.
In the context of single-gap topological insulators, exactly identifying what elements in $\pi_d[\mathfrak{X}]$ are redundant has been achieved in several works~\cite{Kennedy2016,bouhon2020geometric, RHI}. We defer analogous developments for multigap bands to future work.

\section{Conclusion
\label{sec.conclusion}
}

 Homotopy theory is a crucial tool that can topologically classify non-interacting electrons under periodic potential, which is particularly effective if the band Hamiltonian may be regarded as a continuous function from the (deformed) Brillouin zone to another topological space. By constructing the relevant target space (i.e., the classifying space) of multigap band systems and computing their homotopy groups, we classified the multigap band topology across various spatial dimensions and symmetry constraints.
A modified version of the Altland-Zirnbauer classification scheme, where the time-reversal and particle-hole symmetries $\mathcal{T,\,P}$ are replaced by $\mathcal{TI,\,PI}$ with $\mathcal{I}$ the space inversion, was used so that the classification reduces to computing homotopy groups of classifying spaces, subject to the limitations discussed in Sec.~\ref{sec.limitations}.

Our homotopic classification of delicate and multigap topology in these AZ+$\mathcal{I}$ symmetry classes reveals that kernel-type and quotient-type charges respond differently to the opening of additional gaps, fully captures the available non-abelian invariants that arise in classes AI and BDI in 1D, and arranges the dependence of the results on band partitioning in terms of subdivision series as illustrated in Table~\ref{table.summary}.
The gap-forgetting maps further determine which phases can be subdivided and which distinctions exist only because the additional gaps are kept open. In one dimension, the fundamental group of class CI, $\pi_1[\mathfrak{X}_{\mathrm{CI}}]\simeq\bb{Z}\times\bb{Z}_2^{K-1}$, is abelian although the corresponding exact sequence does not split; in three dimensions, class CI carries a $\bb{Z}_4$ charge whenever the largest band group contains exactly three bands.

At the same time, it is important to emphasize the scope as well as the limitations of the presented framework.
In particular, we pointed out that the homotopy groups alone do not capture the reduction of topology due to the existence of lower-dimensional invariants inside the Brillouin zone torus, which are known to arise in certain systems with subdimensional topological invariants.
One may further wonder about the case of the conventional Altland-Zirnbauer classes, specified directly by the presence/absence of $\mathcal{T}, \mathcal{P}$, and $\mathcal{C}$. Their band structures are naturally described by equivariant/real bundle data over the Brillouin torus with involution rather than by ordinary maps into the classifying space.
As a consequence, the classification of delicate and multigap topological phases cannot be extended to the conventional AZ classes (except classes A and AIII where such involution does not exist) with the methodology considered in our present work. Correspondingly, the classification of delicate and multigap topological phases in conventional AZ symmetry classes remains at present an open problem.

A promising direction is to relate
the homotopy-group labels introduced here to more ``geometric'' and potentially more faithful formulations of multigap invariants.
In this vein, it was recently shown that certain delicate and multigap invariants admit a reformulation in terms of bundle gerbes and higher-form topological structures~\cite{Jankowski:2025}. Establishing a systematic dictionary between our classification and these higher-bundle descriptions is an appealing open problem: It may provide (i)~a cohomological refinement that helps address the question of faithfulness, and (ii)~computationally efficient diagnostics for identifying multigap and delicate phases in concrete models and materials.

Another steadily growing research question is the extension of delicate topology to crystalline settings, where space group symmetries together with the AZ symmetries can protect more diverse topological phases~\cite{park2021topological,delicate_rotation,Chen2024,chan2025cherndartboardsuperconductors,guba2025delicatewannier,PhysRevB.108.155137}.

We expect that the framework developed here—explicit classifying spaces, computable homotopy invariants, and the kernel/quotient decomposition—will serve as a foundation for further explorations of multigap physics, including systematic extensions to momentum-reversing symmetries, studies of bulk-boundary correspondence, cohomological/gerbe-based formulations, and applications to experimentally relevant multiband systems exhibiting unconventional responses and non-abelian nodal dynamics.

\begin{acknowledgments}
H.L. and B.-J.Y. were supported by Samsung Science and Technology Foundation under Project No.~SSTF-BA2601-02, National Research Foundation of Korea (NRF) funded by the Korean government (MSIT), Grants No.~RS-2021-NR060087 and No.~RS-2025-00562579, Global Research Development Center (GRDC) Cooperative Hub Program through the NRF funded by the MSIT, Grant No.~RS-2023-00258359, and Global-LAMP program of the NRF funded by the Ministry of Education, Grant No.~RS-2023-00301976.
T.B.~was supported by the Starting Grant No.~211310 by the Swiss National Science Foundation.
\end{acknowledgments}

\section*{Data availability}
The results of this article are obtained analytically. The computer code that was used to cross-check the classification formulas and tables is available from the authors upon reasonable request.

\section*{Use of AI tools}
 In the final stages of the manuscript preparation, the authors used the large-language-model (LLM) assistant Claude (Anthropic; models Claude Fable~5.2 and Claude Opus~5.5). The tool was used (i)~to reorganize and edit parts of the presentation, mainly in Secs.~\ref{sec.convention}--\ref{sec.conclusion} and Appendices~\ref{sec.appendix_split} and~\ref{sec.appendix_snake}, including the drafting of Tables~\ref{table.summary}, \ref{tab:inclusion-maps}, and~\ref{mgt:tab:summary}; (ii)~to write computer code that recomputes the formerly analytically derived homotopy groups of all classifying spaces with up to twelve bands and compares them with every classification formula and table of this article; and (iii)~for copy-editing and for checking the consistency of notation and references.
The authors directed the LLM-assisted part of the work, checked the LLM-assisted text, tables, and computations, and take full responsibility for the content of the article.

\appendix
\setcounter{figure}{0}\renewcommand{\thefigure}{A\arabic{figure}}%
\setcounter{table}{0}\renewcommand{\thetable}{A\arabic{table}}%
\makeatletter
\@ifundefined{theHfigure}{}{\renewcommand{\theHfigure}{A\arabic{figure}}}%
\@ifundefined{theHtable}{}{\renewcommand{\theHtable}{A\arabic{table}}}%
\makeatother

\section{Inclusion maps of Lie groups and their homotopy
\label{sec.appendix_inc}
}
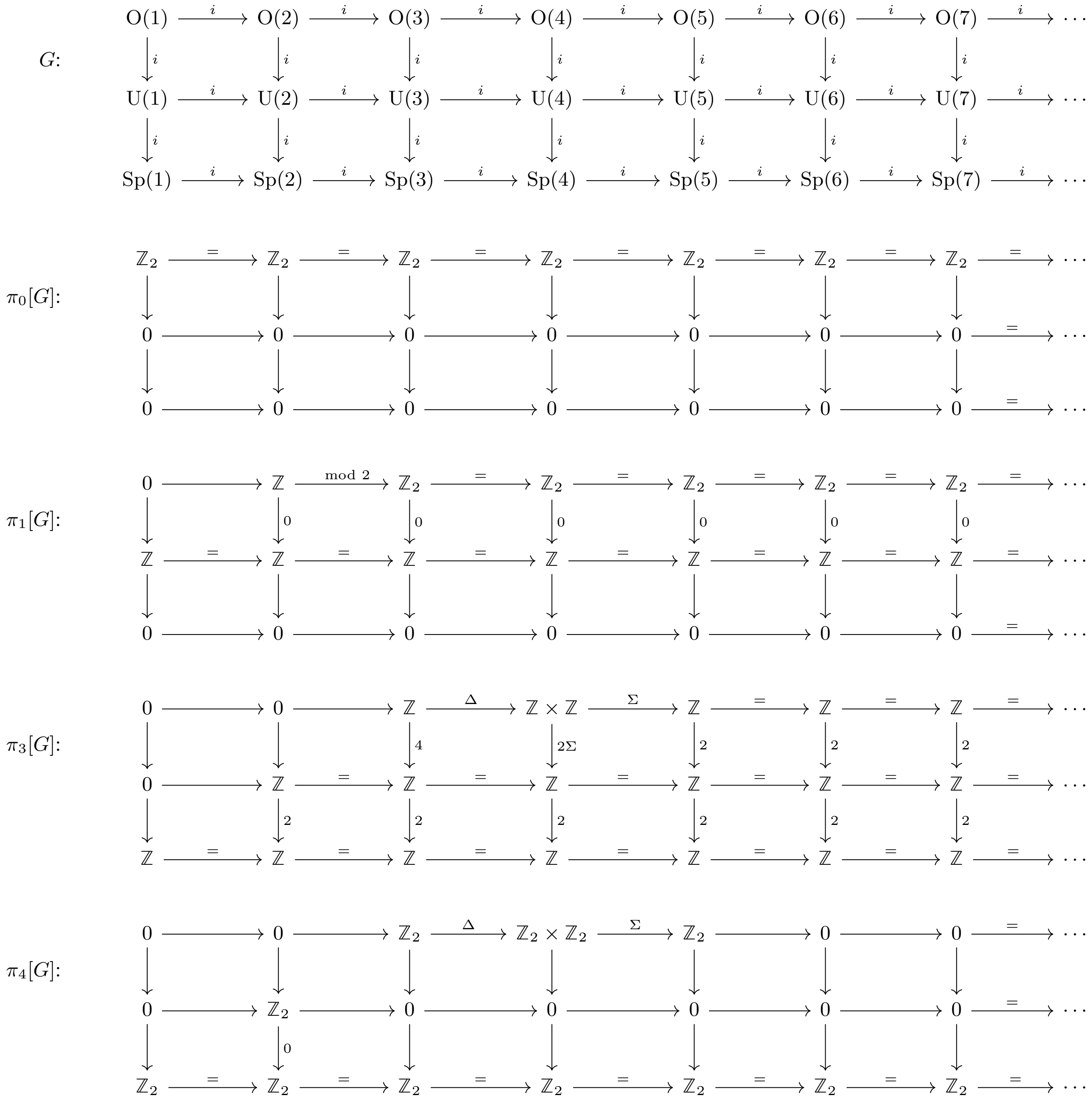
\begin{figure*}[!tp]
	\hspace*{1cm}
	\mbox{\begin{tikzcd}[column sep=28, row sep=20, ampersand replacement=\&]
		\mathrm{O}(1) \rar["i"] \dar["i", "{\makebox[0pt][r]{$\textstyle G$:\qquad\qquad}}"'] \&
		\mathrm{O}(2) \rar["i"] \dar["i"] \&
		\mathrm{O}(3) \rar["i"] \dar["i"] \&
		\mathrm{O}(4) \rar["i"] \dar["i"] \&
		\mathrm{O}(5) \rar["i"] \dar["i"] \&
		\mathrm{O}(6) \rar["i"] \dar["i"] \&
		\mathrm{O}(7) \rar["i"] \dar["i"] \&
		\cdots \\
		\mathrm{U}(1) \rar["i"] \dar["i"] \&
		\mathrm{U}(2) \rar["i"] \dar["i"] \&
		\mathrm{U}(3) \rar["i"] \dar["i"] \&
		\mathrm{U}(4) \rar["i"] \dar["i"] \&
		\mathrm{U}(5) \rar["i"] \dar["i"] \&
		\mathrm{U}(6) \rar["i"] \dar["i"] \&
		\mathrm{U}(7) \rar["i"] \dar["i"] \&
		\cdots \\
		\mathrm{Sp}(1) \rar["i"] \&
		\mathrm{Sp}(2) \rar["i"] \&
		\mathrm{Sp}(3) \rar["i"] \&
		\mathrm{Sp}(4) \rar["i"] \&
		\mathrm{Sp}(5) \rar["i"] \&
		\mathrm{Sp}(6) \rar["i"] \&
		\mathrm{Sp}(7) \rar["i"] \&
		\cdots
		\\
		\bb{Z}_{2} \rar["="] \dar["{\makebox[0pt][r]{$\textstyle \pi_0[G]$:\qquad\qquad}}"'] \&
		\bb{Z}_{2} \rar["="] \dar \&
		\bb{Z}_{2} \rar["="] \dar \&
		\bb{Z}_{2} \rar["="] \dar \&
		\bb{Z}_{2} \rar["="] \dar \&
		\bb{Z}_{2} \rar["="] \dar \&
		\bb{Z}_{2} \rar["="] \dar \&
		\cdots \\
		0 \rar \dar \&
		0 \rar \dar \&
		0 \rar \dar \&
		0 \rar \dar \&
		0 \rar \dar \&
		0 \rar \dar \&
		0 \rar["="] \dar \&
		\cdots \\
		0 \rar \&
		0 \rar \&
		0 \rar \&
		0 \rar \&
		0 \rar \&
		0 \rar \&
		0 \rar["="] \&
		\cdots
		\\
		0 \rar \dar["{\makebox[0pt][r]{$\textstyle \pi_1[G]$:\qquad\qquad}}"'] \&
		\bb{Z} \rar["\mod 2"] \dar["0"] \&
		\bb{Z}_{2} \rar["="] \dar["0"] \&
		\bb{Z}_{2} \rar["="] \dar["0"] \&
		\bb{Z}_{2} \rar["="] \dar["0"] \&
		\bb{Z}_{2} \rar["="] \dar["0"] \&
		\bb{Z}_{2} \rar["="] \dar["0"] \&
		\cdots \\
		\bb{Z} \rar["="] \dar \&
		\bb{Z} \rar["="] \dar \&
		\bb{Z} \rar["="] \dar \&
		\bb{Z} \rar["="] \dar \&
		\bb{Z} \rar["="] \dar \&
		\bb{Z} \rar["="] \dar \&
		\bb{Z} \rar["="] \dar \&
		\cdots \\
		0 \rar \&
		0 \rar \&
		0 \rar \&
		0 \rar \&
		0 \rar \&
		0 \rar \&
		0 \rar["="] \&
		\cdots
		\\
		0 \rar \dar["{\makebox[0pt][r]{$\textstyle \pi_3[G]$:\qquad\qquad}}"'] \&
		0 \rar \dar \&
		\bb{Z} \rar["\Delta"] \dar["4"] \&
		\bb{Z}\times\bb{Z} \rar["\Sigma"] \dar["2\Sigma"] \&
		\bb{Z} \rar["="] \dar["2"] \&
		\bb{Z} \rar["="] \dar["2"] \&
		\bb{Z} \rar["="] \dar["2"] \&
		\cdots \\
		0 \rar \dar \&
		\bb{Z} \rar["="] \dar["2"] \&
		\bb{Z} \rar["="] \dar["2"] \&
		\bb{Z} \rar["="] \dar["2"] \&
		\bb{Z} \rar["="] \dar["2"] \&
		\bb{Z} \rar["="] \dar["2"] \&
		\bb{Z} \rar["="] \dar["2"] \&
		\cdots \\
		\bb{Z} \rar["="] \&
		\bb{Z} \rar["="] \&
		\bb{Z} \rar["="] \&
		\bb{Z} \rar["="] \&
		\bb{Z} \rar["="] \&
		\bb{Z} \rar["="] \&
		\bb{Z} \rar["="] \&
		\cdots
		\\
		0 \rar \dar["{\makebox[0pt][r]{$\textstyle \pi_4[G]$:\qquad\qquad}}"'] \&
		0 \rar \dar \&
		\bb{Z}_{2} \rar["\Delta"] \dar \&
		\bb{Z}_{2}\times\bb{Z}_{2} \rar["\Sigma"] \dar \&
		\bb{Z}_{2} \rar \dar \&
		0 \rar \dar \&
		0 \dar \rar["="] \&
		\cdots \\
		0 \rar \dar \&
		\bb{Z}_{2} \rar \dar["0"] \&
		0 \rar \dar \&
		0 \rar \dar \&
		0 \rar \dar \&
		0 \rar \dar \&
		0 \dar \rar["="] \&
		\cdots \\
		\bb{Z}_{2} \rar["="] \&
		\bb{Z}_{2} \rar["="] \&
		\bb{Z}_{2} \rar["="] \&
		\bb{Z}_{2} \rar["="] \&
		\bb{Z}_{2} \rar["="] \&
		\bb{Z}_{2} \rar["="] \&
		\bb{Z}_{2} \rar["="] \&
		\cdots
	\end{tikzcd}}
	\caption{
		Inclusion maps between Lie groups and the induced homomorphisms of homotopy groups.
		In the first block, the orthogonal, unitary, and compact symplectic groups of various sizes are aligned and connected by canonical Lie group inclusions. All Lie-group inclusions shown in this diagram are denoted by $i$; their definitions are given in this appendix.
		In the second and subsequent blocks,
        the corresponding homotopy groups of dimensions up to four are listed, together with the group homomorphisms induced by the inclusion maps in the first block. The second homotopy groups $\pi_2[G]$ are omitted, since a theorem by Cartan~\cite{mermin1979topological} ensures that all of them (hence, all the homomorphisms between them) are trivial: $\pi_2[G]=0$. If one of the source and target of an arrow is the zero group, the arrow represents a trivial homomorphism (often denoted by ``0"). Names of such arrows are omitted as well in this figure. If an arrow represents a nontrivial homomorphism from the integer group $\bb{Z}$ to itself, it is always a multiplication by a fixed nonzero integer. We specify this integer next to the arrow whenever such a nontrivial homomorphism arises;
        in contrast, when the homomorphism is the identity (i.e., multiplication by 1), the arrow is labeled with
        the equality sign $(=)$.
		The summation map from $\bb{Z}\times\bb{Z}$ to $\bb{Z}$, which sends $(a,b)$ to $a+b$, is denoted
        by $\Sigma$.
        The composition of multiplication (say, by 2) with the summation is symbolized as $2\Sigma$. Finally, when the source is $\bb{Z}\; (\bb{Z}_{2})$ while the target is $\bb{Z}\times\bb{Z}\; (\bb{Z}_{2}\times \bb{Z}_{2})$, the corresponding arrow represents the diagonal map $\Delta: a \mapsto (a,a)$.
        The groups and horizontal homomorphisms stabilize (i.e., become an array of identical groups connected by identity maps) as one moves to the right within the blocks,
        which we symbolize as an arrow pointing into triple dots ``$\cdots$'' labeled by the equality sign.
	}
	\label{fig:D1}
\end{figure*}

\begin{figure*}[!t]
	\hspace*{1cm}
	\mbox{\begin{tikzcd}[column sep=28,row sep=18, ampersand replacement=\&]
		\mathrm{U}(1) \rar["i"] \dar["i","{\makebox[0pt][r]{$\textstyle G$:\qquad\qquad}}"'] \&
		\mathrm{U}(2) \rar["i"] \dar["i"] \&
		\mathrm{U}(3) \rar["i"] \dar["i"] \&
		\cdots \&
		\mathrm{Sp}(1) \dar["i"] \rar["i"] \&
		\mathrm{Sp}(2) \dar["i"] \rar["i"] \&
		\mathrm{Sp}(3) \rar["i"] \dar \&
		\cdots
		\\
		\mathrm{O}(2) \rar["i"] \&
		\mathrm{O}(4) \rar["i"] \&
		\mathrm{O}(6) \rar["i"] \&
		\cdots \&
		\mathrm{U}(2) \rar["i"] \&
		\mathrm{U}(4) \rar["i"] \&
		\mathrm{U}(6) \rar["i"] \&
		\cdots
		\\
		0 \rar \dar["{\makebox[0pt][r]{$\textstyle \pi_0[G]$:\qquad\qquad}}"'] \&
		0 \rar \dar \&
		0 \dar \rar["="] \&
		\cdots \&
		0 \dar \rar \&
		0 \dar \rar \&
		0 \dar \rar["="] \&
		\cdots
		\\
		\bb{Z}_{2} \rar["="] \&
		\bb{Z}_{2} \rar["="] \&
		\bb{Z}_{2} \rar["="] \&
		\cdots \&
		0 \rar \&
		0 \rar \&
		0 \rar["="] \&
		\cdots
		\\
		\bb{Z} \rar["="] \dar["=","{\makebox[0pt][r]{$\textstyle \pi_1[G]$:\qquad\qquad}}"'] \&
		\bb{Z} \rar["="] \dar["\mod 2"] \&
		\bb{Z} \dar["\mod 2"] \rar["="] \&
		\cdots \&
		0 \dar \rar \&
		0 \dar \rar \&
		0 \dar \rar["="] \&
		\cdots
		\\
		\bb{Z} \rar["\mod 2"] \&
		\bb{Z}_{2} \rar["="] \&
		\bb{Z}_{2} \rar["="] \&
		\cdots \&
		\bb{Z} \rar["="] \&
		\bb{Z} \rar["="] \&
		\bb{Z} \rar["="] \&
		\cdots
		\\
		0 \rar \dar["{\makebox[0pt][r]{$\textstyle \pi_3[G]$:\qquad\qquad}}"'] \&
		\bb{Z} \rar["="] \dar["{(1,\,0)}"] \&
		\bb{Z} \dar["="] \rar["="] \&
		\cdots \&
		\bb{Z} \dar["="] \rar["="] \&
		\bb{Z} \dar["="] \rar["="] \&
		\bb{Z} \dar["="] \rar["="] \&
		\cdots
		\\
		0 \rar \&
		\bb{Z}\times\bb{Z} \rar["\Sigma"] \&
		\bb{Z} \rar["="] \&
		\cdots \&
		\bb{Z} \rar["="] \&
		\bb{Z} \rar["="] \&
		\bb{Z} \rar["="] \&
		\cdots
		\\
		0 \rar[] \dar["{\makebox[0pt][r]{$\textstyle \pi_4[G]$:\qquad\qquad}}"'] \&
		\bb{Z}_{2} \rar \dar["{(1,\,0)}"] \&
		0 \dar \rar["="] \&
		\cdots \&
		\bb{Z}_{2} \dar["="] \rar["="] \&
		\bb{Z}_{2} \dar \rar["="] \&
		\bb{Z}_{2} \dar \rar["="] \&
		\cdots
		\\
		0 \rar \&
		\bb{Z}_{2}\times\bb{Z}_{2} \rar \&
		0 \rar["="] \&
		\cdots \&
		\bb{Z}_{2} \rar \&
		0 \rar \&
		0 \rar["="] \&
		\cdots
	\end{tikzcd}}
	\caption{Inclusion maps between familiar Lie groups and the induced homomorphisms of their homotopy groups. The same conventions for the labeling are adopted here as in Fig.~\ref{fig:D1},
    except that the arrows from $\bb{Z}\;(\bb{Z}_{2})$ to $\bb{Z}\times \bb{Z}\;(\bb{Z}_{2}\times \bb{Z}_{2})$ are no longer the diagonal homomorphism $\Delta$. Instead, these homomorphisms are specified by the image of the generator $1\in \bb{Z}$ ($1 \in \bb{Z}_2)$.
    Within this notation, the diagonal map $\Delta$ in Fig.~\ref{fig:D1} is represented as the map $(1,1)$.
    In addition to the homomorphisms appearing in Fig.~\ref{fig:D1}, we here also utilize the congruence homomorphism modulo $2$, labeled as $\textrm{mod}\,2$.
    }
	\label{fig:D2}
\end{figure*}
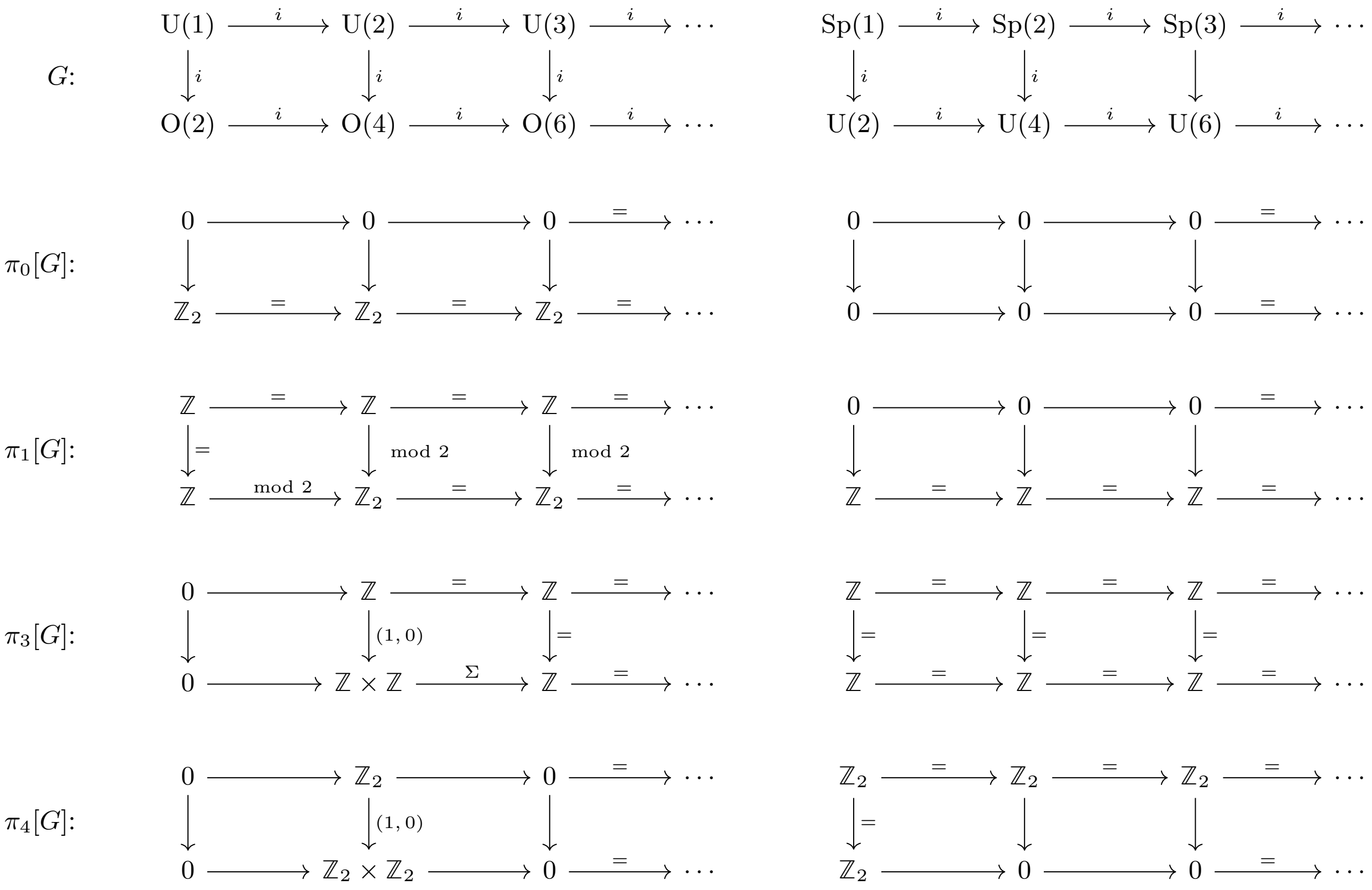

In this appendix, we describe the canonical inclusion maps between familiar Lie groups such as $\mathrm{O}(n), \mathrm{U}(n), \mathrm{Sp}(n),$ and the group homomorphisms induced by them on the homotopy groups.
These inclusion maps are precisely those considered in Sec.~\ref{sec.classifying}. Namely,
\begin{subequations}
\begin{gather}
	i_{n,\mathrm{O}}: \mathrm{O}(n) \to \mathrm{O}(n+1) \n
	i_{n,\mathrm{U}}: \mathrm{U}(n) \to \mathrm{U}(n+1) \n
	\mybb{A}_{n} \mapsto
	\begin{pmatrix}
		\mybb{A}_{n} & 0 \\ 0 & 1
	\end{pmatrix},
	\label{eq.inc1}
\end{gather}
\begin{gather}
	i_{n,\mathrm{Sp}}: \mathrm{Sp}(n) \to \mathrm{Sp}(n+1) \n
	\begin{pmatrix}
		\mybb{A}_{n} & -\mybb{B}_{n}^{*} \\
		\mybb{B}_{n} & \mybb{A}_{n}^{*}
	\end{pmatrix} \mapsto
	\begin{pmatrix}
		\mybb{A}_{n} & 0 & -\mybb{B}_{n}^{*} & 0 \\
		0 & 1 & 0 & 0 \\
		\mybb{B}_{n} & 0 & \mybb{A}_{n}^{*} & 0 \\
		0 & 0 & 0 & 1
	\end{pmatrix},
	\label{eq.inc2}
\end{gather}
\end{subequations}
\begin{subequations}
\begin{gather}
    i_{n,\mathrm{OU}}: \mathrm{O}(n) \to \mathrm{U}(n) \n
    \mybb{A}_{n} \mapsto \mybb{A}_{n},
\label{eq.inc3}
\end{gather}
\begin{gather}
    i_{n,\mathrm{USp}}: \mathrm{U}(n) \to \mathrm{Sp}(n) \n
    \mybb{A}_{n} \mapsto
    \begin{pmatrix}
        \mybb{A}_{n} & \mybb{0}_{n} \\
        \mybb{0}_{n} & \mybb{A}_{n}^{*}
    \end{pmatrix},
\label{eq.inc4}
\end{gather}
\end{subequations}
The maps in Eqs.~\eqref{eq.inc1}--\eqref{eq.inc4} satisfy the commutativity relation
\begin{gather}
i_{n+1,\mathrm{OU}}\circ i_{n,\mathrm O}=i_{n,\mathrm U}\circ i_{n,\mathrm{OU}},
\end{gather}
which means that the order does not matter when one embeds the group $\mathrm{O}(n)$ into $\mathrm{U}(n+1)$ [i.e., either embedding first into $\mathrm{O}(n+1)$ and then to $\mathrm{U}(n+1)$, or embedding first into $\mathrm{U}(n)$ and then to $\mathrm{U}(n+1)$].
An analogous statement also applies to the inclusion of $\textrm{U}(n)$ in $\textrm{Sp}(n+1)$.
Equivalently, the following diagrams commute:
\begin{gather}
\mbox{\begin{tikzcd}[ampersand replacement=\&]
        \mathrm{O}(n) \rar["i_{n,\mathrm{O}}"] \dar["i_{n,\mathrm{OU}}"] \& \mathrm{O}(n+1) \dar["i_{n+1,\mathrm{OU}}"] \\
        \mathrm{U}(n) \rar["i_{n,\mathrm{U}}"] \& \mathrm{U}(n+1)
\end{tikzcd}}
    \label{cd.sq1}
\\
\mbox{\begin{tikzcd}[ampersand replacement=\&]
        \mathrm{U}(n) \rar["i_{n,\mathrm{U}}"] \dar["i_{n,\mathrm{USp}}"] \& \mathrm{U}(n+1) \dar["i_{n+1,\mathrm{USp}}"] \\
        \mathrm{Sp}(n) \rar["i_{n,\mathrm{Sp}}"] \& \mathrm{Sp}(n+1)
\end{tikzcd}}
    \label{cd.sq2}
\end{gather}
Furthermore, there are opposite-direction counterparts to Eqs.~\eqref{eq.inc3}--\eqref{eq.inc4}:
\begin{subequations}
\begin{gather}
    j_{n,\mathrm{UO}}: \mathrm{U}(n) \to \mathrm{O}(2n) \n
    \mybb{A}_{n} \mapsto
    \begin{pmatrix}
        \Re\mybb{A}_{n} & -\Im \mybb{A}_{n} \\
        \Im \mybb{A}_{n} & \Re\mybb{A}_{n}
    \end{pmatrix},
\label{eq.inc5}
\end{gather}
\begin{gather}
    j_{n,\mathrm{SpU}}: \mathrm{Sp}(n) \to \mathrm{U}(2n) \n
    \mybb{A}_{2n} \mapsto \mybb{A}_{2n}.
\label{eq.inc6}
\end{gather}
\end{subequations}
Note that the matrix size of the target space is double the size of the source for the case of $U\to O$ inclusion.
To formulate the commutativity property of the maps in Eqs.~\eqref{eq.inc5}--\eqref{eq.inc6}, we consider a modified version of Eq.~\eqref{eq.inc1}.
\begin{gather}
    j_{n,\mathrm{O}}: \mathrm{O}(2n) \to \mathrm{O}(2n+2) \n
    j_{n,\mathrm{U}}: \mathrm{U}(2n) \to \mathrm{U}(2n+2) \n
    \begin{pmatrix}
        \mybb{A}_{n} & \mybb{B}_{n} \\
        \mybb{C}_{n} & \mybb{D}_{n}
    \end{pmatrix} \mapsto
    \begin{pmatrix}
        \mybb{A}_{n} & 0 & \mybb{B}_{n} & 0 \\
        0 & 1 & 0 & 0 \\
        \mybb{C}_{n} & 0 & \mybb{D}_{n} & 0 \\
        0 & 0 & 0 & 1 \\
    \end{pmatrix}.
\label{eq.inc7}
\end{gather}
Equation~\eqref{eq.inc7} is related to the twofold iteration of \eq{eq.inc1} by a permutation of basis vectors:
\begin{gather}
    S^{-1} \cdot j_{n,\mathrm{O}}(X)\cdot S = %
(i_{2n+1,\mathrm O}\circ i_{2n,\mathrm O})(X)
, \n
    S^{-1} \cdot j_{n,\mathrm{U}}(X) \cdot S = %
(i_{2n+1,\mathrm U}\circ i_{2n,\mathrm U})(X)
, \n
    S =
    \begin{pmatrix}
        \mybb{1}_{n} & \mybb{0}_{n} & 0 & 0 \\
        0 &0 & 1 & 0 \\
        \mybb{0}_{n} & \mybb{1}_{n} & 0 & 0 \\
        0 & 0 & 0 & 1
    \end{pmatrix}
    \in \mathrm{O}(2n+2).
\end{gather}
Now we have the following commutative squares.
\begin{gather}
\mbox{\begin{tikzcd}[ampersand replacement=\&]
    \mathrm{U}(n) \rar["i_{n,\mathrm{U}}"] \dar["j_{n,\mathrm{UO}}"] \& \mathrm{U}(n+1) \dar["j_{n+1,\mathrm{UO}}"]
    \\
    \mathrm{O}(2n) \rar["j_{n,\mathrm{O}}"] \& \mathrm{O}(2n+2)
\end{tikzcd}}
\label{cd.sq3} \\
\mbox{\begin{tikzcd}[ampersand replacement=\&]
    \mathrm{Sp}(n) \rar["i_{n,\mathrm{Sp}}"] \dar["j_{n,\mathrm{SpU}}"] \&
    \mathrm{Sp}(n+1) \dar["j_{n+1,\mathrm{SpU}}"]
    \\
    \mathrm{U}(2n) \rar["j_{n,\mathrm{U}}"] \& \mathrm{U}(2n+2)
\end{tikzcd}}
\label{cd.sq4}
\end{gather}
From the diagrams in Eqs.~\eqref{cd.sq1}--\eqref{cd.sq2} and Eqs.~\eqref{cd.sq3}--\eqref{cd.sq4}, we have a series of commutative squares formed by the homotopy groups of $\mathrm{O}(n),\mathrm{U}(n),\mathrm{Sp}(n)$ and group homomorphisms induced by the inclusion maps. These are displayed in Figs.~\ref{fig:D1} and
\ref{fig:D2} in this appendix.
For the sake of applications in Sec.~\ref{sec.results} of the main text, we include some useful clarifications concerning the inclusion homomorphisms in Figs.~\ref{fig:D1} and~\ref{fig:D2}.

\subsection{Stable limit of Lie group homotopy
\label{sec.stable}}
When the number of bands $n$ becomes large, the homotopy groups of the corresponding Lie groups $H_n = \mathrm{O}(n), \mathrm{U}(n), \mathrm{Sp}(n)$ stabilize in the sense that for all sufficiently large $n$, the inclusion map
\begin{gather}
	i_{n, H}: H_n \to H_{n+1}
\end{gather}
induces an isomorphism
\begin{gather}
    \left( i_{n, H} \right)_{d}:
    \pi_d[H_n] \xrightarrow[]{\;\sim\;} \pi_d[H_{n+1}].
\label{app.stable_iso}
\end{gather}
To be precise, the map in \eq{app.stable_iso} is an isomorphism for all $n \geq c(H, d)$ for some threshold value $c(H, d)$.
Obviously $c(H,0)=1$, since the zeroth homotopy readily stabilizes at $n=1$. For $d>0$, there is a uniform upper bound for $c(H, d)$ as a function of $d$ given by~\cite{Bott1959}
\begin{equation}
\begin{aligned}
    c(H, d) &\leq c_{\mathrm{bound}}(H, d)
\\
    &\equiv
    \begin{cases}
        \lceil (d+1)/2\rceil & (H = \mathrm{U}) \\
        d+2 & (H = \mathrm{O}) \\
        \max\{1,\lceil (d-1)/4\rceil\} & (H = \mathrm{Sp}),
    \end{cases}
\end{aligned}
  \label{eq.threshold}
\end{equation}
where $\lceil x \rceil$ is the ceiling function which returns the smallest integer greater than or equal to $x$. The inequality in \eq{eq.threshold} becomes equality for infinitely many values of $d$. However, it is a proper inequality for some exceptional cases. In the range $1\leq d\leq 4$, %
the strict exceptions to this bound are
\begin{equation}
\begin{aligned}
    c(\mathrm{U},2)=1,
\\
    c(\mathrm{O},2)=1.
\end{aligned}
\end{equation}

The values in the range $0\leq d\leq4$, which is relevant for this work, are collected in Table~\ref{tab:threshold}.

\begin{table}[!tbp]
{%
\centering
\begin{tabular}{@{}c ccc@{}}
\hline\hline
$d$ & $c(\mathrm{U},d)$ & $c(\mathrm{O},d)$ & $c(\mathrm{Sp},d)$\\
\hline
0&1&1&1\\
1&1&3&1\\
2&1&1&1\\
3&2&5&1\\
4&3&6&1\\
\hline\hline
\end{tabular}
\caption{The stable homotopy threshold $c(H,d)$ for the Lie group families $H_n\in\{\mathrm{U}(n),\mathrm{O}(n),\mathrm{Sp}(n)\}$ and dimensions $d$. In the range $n\geq c(H,d)$, the homotopy group $\pi_{d}[H_n]$ stabilizes in the sense that the natural inclusion map $H_n\to H_{n+1}$ induces an isomorphism on $d$-th homotopy groups.}
\label{tab:threshold}
}%
\end{table}

The stabilization phenomenon significantly simplifies the homotopy computations made in Sec.~\ref{sec.results} in the large $n$ limit. In fact, whenever the condition $n\geq c(H, d)$ is met, the homotopy groups of $H_n$ follow the periodic pattern
\begin{subequations}
    \label{stable_limit}
\begin{align}
	\pi_d[\mathrm{U}(n)] &=
	\begin{cases}
		0 & d=0 \text{ mod } 2 \\
		\bb{Z} & d=1 \ditto
	\end{cases}
	\\
	\pi_d[\mathrm{O}(n)] &=
	\begin{cases}
		\bb{Z}_2 & d=0 \text{ mod } 8 \\
		\bb{Z}_2 & d=1 \ditto \\
		0 & d=2 \ditto \\
		\bb{Z} & d=3 \ditto \\
		0 & d=4 \ditto \\
		0 & d=5 \ditto \\
		0 & d=6 \ditto \\
		\bb{Z} & d=7 \ditto
	\end{cases}
	\\
	\pi_d[\mathrm{Sp}(n)] &=
	\begin{cases}
		0 & d=0 \text{ mod } 8 \\
		0 & d=1 \ditto \\
		0 & d=2 \ditto \\
		\bb{Z} & d=3 \ditto \\
		\bb{Z}_2 & d=4 \ditto \\
		\bb{Z}_2 & d=5 \ditto \\
		0 & d=6 \ditto \\
		\bb{Z} & d=7 \ditto
	\end{cases}.
\end{align}
\end{subequations}
This is the content of the Bott periodicity theorem.
When $n$ is below the stable limit, the homotopy groups and inclusion maps between them do not follow a simple pattern. Figures~\ref{fig:D1} and~\ref{fig:D2} contain all homotopy groups in this unstable regime up to dimension four $(\pi_0[G] \text{ to } \pi_4[G])$.

\subsection{Block-diagonal inclusions
\label{sec.block-diagonal}}
To compute the homotopy groups $\pi_d[\mathfrak{X}]$ of the multigap classifying spaces $\mathfrak{X}=G/H$, the inclusion maps
\begin{gather}
	i: H\to G,
	\n
	i_{d}: \pi_d[H] \to \pi_d[G]
\label{eq.app_inclusion}
\end{gather}
need to be understood. In particular, the gauge group $H$ takes the form
\begin{gather}
	H = \mathrm{U}(n_1) \times \cdots\times \mathrm{U}(n_K) \subset \mathrm{U}(N),
	\n
	H = \mathrm{O}(n_1) \times \cdots\times \mathrm{O}(n_K) \subset \mathrm{O}(N),
	\n
	H = \mathrm{Sp}(n_1) \times \cdots\times \mathrm{Sp}(n_K) \subset \mathrm{Sp}(N),
	\n
	\text{where } N = n_1 + \cdots + n_K.
\label{eq.diag_subgrp}
\end{gather}
In \eq{eq.diag_subgrp}, $H$ is embedded in the larger group as a subgroup of block-diagonal matrices. In such cases, the inclusion homomorphisms $i$ in \eq{eq.app_inclusion} are understood to be the composition of two inclusion maps. For instance, the map $i$ relevant to the multigap class D is
\begin{gather}
	i_{\text{tot}}: \prod_{t=1}^{K} \mathrm{U}(n_t) \xrightarrow{i_{\mathrm{U}}^{\text{block}}} \mathrm{U}(N) \xrightarrow{j_{N, \mathrm{UO}}} \mathrm{O}(2N).
\label{eq.app.i}
\end{gather}
There is a succinct way of computing the induced map $(i_{\text{tot}})_d$, namely, chasing the relevant arrows in Figs.~\ref{fig:D1} and~\ref{fig:D2}.
For logical completeness, we spell out the computation in the example of class~D.

In \eq{eq.app.i}, the first arrow is the block-diagonal embedding; its restriction to the $t$-th factor agrees, up to conjugation by a permutation matrix, with the iterated inclusion $i_{\mathrm{U}}^{(t)}$,
\begin{subequations}
\begin{align}
	i_{\mathrm{U}}^{\text{block}} &{}: (u_1,\dots,u_K)\mapsto\operatorname{diag}(u_1,\dots,u_K),
	\\
	i_{\mathrm{U}}^{(t)} &= i_{N-1, \mathrm{U}} \circ \cdots \circ i_{n_t+1, \mathrm{U}} \circ i_{n_t, \mathrm{U}},
\end{align}
\end{subequations}
where the building blocks $i_{n, \mathrm{U}}$ are defined in \eq{eq.inc1}.
Since $\mathrm{U}(N)$ is connected, the conjugation does not affect the induced maps on homotopy groups.
The second arrow $j_{N, \mathrm{UO}}$ is defined in \eq{eq.inc5}. Thus, all inclusion homomorphisms $i$ between Lie groups $\mathrm{U}(n),\, \mathrm{O}(n),\, \mathrm{Sp}(n)$ and their diagonal subgroups can be expressed in terms of simple inclusions $i_{n,\mathrm{U}},\, j_{n,\mathrm{UO}}$, etc.
It is easy to see how $i_{\text{tot}}$ behaves on homotopy groups, since the block-diagonal inclusion $i_{\mathrm{U}}^{\text{block}}$ follows the additive rule:
\begin{gather}
	\left(i_{\mathrm{U}}^{\text{block}} \right)_{d}: \prod_{t=1}^{K} \pi_d[\mathrm{U}(n_t)] \to \pi_d[\mathrm{U}(N)] \n
	(z_1,z_2,\dots,z_K) \mapsto \sum_{t=1}^{K} \left(i_{\mathrm{U}}^{(t)} \right)_{d}(z_t).
\end{gather}
Again, the induced map $(i_{\text{tot}})_{d}: \pi_d[H] \to \pi_d[G]$ can be built up step-by-step from the building blocks. A single map $(i_{n,\mathrm{U}})_d$ is represented as an arrow in Figs.~\ref{fig:D1} and~\ref{fig:D2}.
Hence, $\big(i_{\mathrm{U}}^{(t)} \big)_{d}$ is the composition of $N-n_t$ adjacent arrows in the row displaying $\pi_d[\mathrm{U}(n)]\; (n_t \leq n \leq N)$. Next, $\left(i_{\mathrm{U}}^{\text{block}} \right)_{d}$ is the sum of $K$ such composed arrows, and finally, $\left(j_{N, \mathrm{UO}} \right)_{d}$ is the vertical arrow in the column displaying $\pi_d[\mathrm{U}(N)]$ and $\pi_d[\mathrm{O}(2N)]$.

\section{Splitness of the mixed-type topologies
\label{sec.appendix_split}
}

This appendix justifies the abstract splitting used in dimensions $2\leq d\leq4$ for the ten classifying spaces of this work. Dimension one requires a separate group-extension analysis: nonsplitting and noncommutativity are different properties, as the AI, BDI, and CI examples in Sec.~\ref{sec.nonabelian} show.

\subsection{Ext functor and extensions}

Given a short exact sequence of abelian groups,
\begin{gather}
\mbox{\begin{tikzcd}[ampersand replacement=\&, column sep=1.35em]
    0 \ar[r] \&
    A \ar[r] \&
    M \ar[r] \&
    B \ar[r] \&
    0
\end{tikzcd}}
\end{gather}
one says that $M$ is an \textit{extension} of $B$ by $A$. Two extensions $M_1, M_2$ are said to be equivalent when there is an isomorphism $\phi: M_1 \to M_2$ compatible with the short exact sequences:
\begin{gather}
\mbox{\begin{tikzcd}[ampersand replacement=\&, row sep=1.35em]
    \&\& M_1 \ar[dd,"\phi"',"\sim" {rotate=90, anchor=north}] \ar[rd]
\\
    0 \ar[r] \&
    A \ar[ru] \ar[rd] \&\&
    B \ar[r] \&
    0
\\
    \&\& M_2 \ar[ru]
\end{tikzcd}}
\end{gather}

Now, the \textit{first extension group} $\operatorname{Ext}_{\bb{Z}}^{1}(B, A)$ is an abelian group that classifies extensions of $B$ by $A$, up to equivalence. This means that
\begin{itemize}
    \item[1.] Elements of $\operatorname{Ext}_{\bb{Z}}^{1}(B, A)$ are the equivalence classes of extensions of $B$ by $A$.
    \item[2.] Given two extensions $M_1, M_2$, there is a canonical way to produce a third $\Sigma(M_1, M_2)$,
\begin{gather}
\mbox{\begin{tikzcd}[ampersand replacement=\&, column sep=1.5em]
    0 \ar[r] \&
    A \ar[r,"f"] \&
    \Sigma(M_1, M_2) \ar[r,"g"] \&
    B \ar[r] \&
    0
\end{tikzcd}}
\end{gather}
    in a commutative manner: There is an equivalence
\begin{gather}
\mbox{\begin{tikzcd}[ampersand replacement=\&, row sep=1.35em, column sep=1.35em]
    \&\& \Sigma(M_1,M_2) \ar[dd,"\sim" {rotate=90, anchor=north}] \ar[rd]
\\
    0 \ar[r] \&
    A \ar[ru] \ar[rd] \&\&
    B \ar[r] \&
    0
\\
    \&\& \Sigma(M_2,M_1) \ar[ru]
\end{tikzcd}}
\end{gather}
\end{itemize}
The operation $(M_1, M_2) \mapsto \Sigma(M_1, M_2)$ defines the summation in $\operatorname{Ext}_{\bb{Z}}^{1}(B,A)$, whose identity (trivial) element is the split extension
\begin{gather}
\mbox{\begin{tikzcd}[ampersand replacement=\&, column sep=1.5em]
    0 \ar[r] \&
    A \ar[r] \&
    A\oplus B \ar[r] \&
    B \ar[r] \&
    0
\end{tikzcd}}
\end{gather}
That is, the split extension plays the role of $0$ in the abelian group $\operatorname{Ext}_{\bb{Z}}^{1}(B, A)$.

\subsection{Splitness of \texorpdfstring{\eq{eq.mixed_SES}}{the mixed short exact sequence} in dimensions \texorpdfstring{$2\leq d\leq4$}{two to four}
}

We show that the sequence in Eq.~\eqref{eq.mixed_SES} splits for the present classifying spaces in the range $2\leq d\leq4$, which is equivalent to the following diagram.
\begin{gather}
\mbox{\begin{tikzcd}[ampersand replacement=\&, column sep=tiny]
    0 \ar[r] \&
    \coker i_d \ar[dr] \ar[r] \&
    \pi_{d}[G/H] \ar[d,"\sim"] \ar[r] \&
    \ker i_{d-1} \ar[r] \&
    0
\\
    \&\&
    \coker i_d \oplus \ker i_{d-1} \ar[ur]
\end{tikzcd}}
\n
(2\leq d\leq4)
    \label{eq.re_split}
\end{gather}
The task can be rephrased as showing that the extension in \eq{eq.re_split} corresponds to the trivial element of $\operatorname{Ext}_{\bb{Z} }^{1}(\ker i_{d-1}, \coker i_d)$. Here, we prove a stronger statement that
\begin{gather}
    \operatorname{Ext}_{\bb{Z} }^{1}(\ker i_{d-1}, \coker i_d) \simeq 0 \qquad
(2\leq d\leq4).
\end{gather}
To this end, we need the following rules to compute the first extension group~\cite{hatcherAG}. For all abelian groups $A, B$, we have
\begin{subequations}
\begin{align}
    \operatorname{Ext}_{ \bb{Z}}^{1}(0, A) &\simeq \operatorname{Ext}_{ \bb{Z}}^{1}(B,0)\simeq 0,
\label{ext_zero}
\\
    \operatorname{Ext}_{ \bb{Z}}^{1}(\bb{Z}, A) &\simeq 0,
\label{ext_free}
\\
    \operatorname{Ext}_{ \bb{Z}}^{1}(\bb{Z}_{n}, A) &\simeq A/nA,
\label{ext_torsion}
\\
    \operatorname{Ext}_{ \bb{Z}}^{1}(B\oplus B', A) &\simeq \operatorname{Ext}_{ \bb{Z}}^{1}(B, A) \oplus \operatorname{Ext}_{ \bb{Z}}^{1}(B', A),
\label{ext_additive}
\end{align}
\end{subequations}
For example, \eqref{ext_zero} follows from the observation that an extension containing a zero component is uniquely determined to be a split extension.

\subsubsection{Dimensions \texorpdfstring{$d=2,3$}{d=2,3}
}

Recall that in dimensions $d=2$ and $d=3$, at least one of the groups $\ker i_{d-1}, \coker i_d$ is zero as the corresponding topology is of kernel or quotient type. Hence, \eq{ext_zero} implies that the relevant short exact sequences split as in \eq{eq.re_split}.

\subsubsection{Dimension \texorpdfstring{$d=4$}{d=4}
}
To check the splitness for 4D systems, Eqs.~\eqref{ext_free} and \eqref{ext_additive} indicate that it suffices to show $\ker i_{d-1} = \ker i_{3} \simeq \bb{Z}^{s}$ for some $s$.
This in turn follows from the fact that $\pi_3[H]$ is a \textit{free} abelian group for every compact Lie group $H$, i.e., $\pi_3[H]\simeq \bb{Z}^{r}$ for some $r$~\cite{Bott1956}. This is because $\ker i_3$ is a subgroup of the group $\pi_3[H]$, and every subgroup of a free abelian group is itself free.

\subsubsection{Dimension \texorpdfstring{$d=1$}{d=1}
}
In dimension one, Sec.~\ref{sec.nonabelian} determines the groups without assuming a split extension.
For a fully separated AI system, the extension is nonsplit both for $N=2$, where the middle group is $\bb Z$, and for $N\geq3$, where it is non-abelian.
Fully separated BDI systems ($r_1=K$, where $r_1$ is the number of single-band groups, Sec.~\ref{sec:band-statistics}) similarly give nonsplit extensions for $N\geq2$, whereas BDI systems with $r_1<K$ split, as follows from the product decomposition in \eq{mgt:eq:product-homeomorphism}.

Class CI is a further nonsplit case even though its fundamental group is abelian. For $K=1$ the exact sequence is
\begin{gather}
 0\longrightarrow\bb Z\xrightarrow{\times2}\bb Z
 \xrightarrow{\bmod2}\bb Z_2\longrightarrow0,
\end{gather}
whose extension class is the nonzero element of $\operatorname{Ext}^1_{\bb Z}(\bb Z_2,\bb Z)\simeq\bb Z_2$.
For general $K$, the group is $\bb Z\times\bb Z_2^{K-1}$ (Sec.~\ref{sec:lifting-CI}); its torsion subgroup $\bb Z_2^{K-1}$ is too small to contain a copy of the quotient $\bb Z_2^K$, so no section exists and the extension does not split.
In the remaining classes $\ker i_0$ is trivial, and the sequence therefore splits trivially. These facts do not alter the $2\leq d\leq4$ result.

\section{Exact sequences and the gap-forgetting maps}
\label{sec.appendix_snake}
In this appendix we prove the statements of Sec.~\ref{mgt:sec:refinement-exact}.

\subsection{The commutative diagram}
Let $P\prec P'$, so that $H_{P'}\subset H_P\subset G$. The identity of $G$ maps the fiber sequence $H_{P'}\to G\to G/H_{P'}$ to the fiber sequence $H_P\to G\to G/H_P$. On the fibers it restricts to the inclusion $j:H_{P'}\to H_P$, and on the base spaces it induces the gap-forgetting map $gH_{P'}\mapsto gH_P$. By the naturality of the long exact sequence of a fibration~\cite{hatcherAG}, the diagram
\begin{gather}
\mbox{\begin{tikzcd}[ampersand replacement=\&, column sep=1.1em]
 \pi_d[H_{P'}] \rar \dar["j_d"] \& \pi_d[G] \rar \dar[equal] \& \pi_d[\mathfrak{X}_{P'}] \rar["\delta'_d"] \dar["f_d"] \& \pi_{d-1}[H_{P'}] \dar["j_{d-1}"]\\
 \pi_d[H_P] \rar \& \pi_d[G] \rar \& \pi_d[\mathfrak{X}_P] \rar["\delta_d"] \& \pi_{d-1}[H_P]
\end{tikzcd}}
\label{snake:eq:LES-ladder}
\end{gather}
commutes, where $j_d$ is induced by $j$ and the unlabeled horizontal arrows are $i_d$ and $p_d$ for the respective partitions. Since $i_d(P)\circ j_d=i_d(P')$, we have $\img i_d(P')\subset\img i_d(P)$, and $j_{d-1}$ maps $\ker i_{d-1}(P')$ into $\ker i_{d-1}(P)$. Hence the identity of $\pi_d[G]$ induces a surjective homomorphism $q_d:\coker i_d(P')\to\coker i_d(P)$, the restriction of $j_{d-1}$ defines $\kappa_d:\ker i_{d-1}(P')\to\ker i_{d-1}(P)$, and the diagram in \eq{mgt:eq:refinement-ladder} commutes. The kernel of $q_d$ is $\img i_d(P)/\img i_d(P')$, which is \eq{mgt:eq:quotient-kernel}.

\subsection{Dimensions \texorpdfstring{$d\geq2$}{d>=2}}
All groups in \eq{mgt:eq:refinement-ladder} are abelian, and the snake lemma~\cite[Lemma~1.3.2]{Weibel1994} gives the exact sequence
\begin{gather}
 \begin{aligned}
 0&\to\ker q_d\to\ker f_d\to\ker\kappa_d\\
 &\to\coker q_d\to\coker f_d\to\coker\kappa_d\to0.
 \end{aligned}
 \label{snake:eq:snake}
\end{gather}
Since $q_d$ is surjective, $\coker q_d=0$, and \eq{snake:eq:snake} breaks up into \eq{mgt:eq:refinement-coker} and \eq{mgt:eq:refinement-kernel}. The isomorphism $\coker f_d\to\coker\kappa_d$ is induced by $\delta_d$. Hence a class $c$ lies in $\img f_d$ if and only if $\delta_d(c)\in\img\kappa_d$, which is \eq{mgt:eq:lift-criterion}. Since $f_d$ is a homomorphism, the preimage of a class in $\img f_d$ is a coset of $\ker f_d$, which is \eq{mgt:eq:lift-coset}.

\subsection{Dimension \texorpdfstring{$d=1$}{d=1}}
The rows of \eq{mgt:eq:refinement-ladder} are still exact sequences of groups, but $\pi_1[\mathfrak{X}_P]$ can be non-abelian and $\img f_1$ need not be a normal subgroup, so that the snake lemma is not available. The criterion \eq{mgt:eq:lift-criterion} follows from a direct chase of the diagram. If $c=f_1(c')$, then $\delta_1(c)=\kappa_1(\delta'_1(c'))\in\img\kappa_1$. Conversely, suppose that $\delta_1(c)=\kappa_1(y')$, and choose $c'$ with $\delta'_1(c')=y'$, which is possible because $\delta'_1$ maps onto $\ker i_0(P')$. Then $\delta_1\bigl(c\,f_1(c')^{-1}\bigr)=e$, so that $c\,f_1(c')^{-1}=\iota(x)$ for some $x\in\coker i_1(P)$, where $\iota$ denotes the first map of the lower row. Since $q_1$ is surjective, $x=q_1(x')$ for some $x'\in\coker i_1(P')$, and $\iota(x)=f_1(\iota'(x'))$ by the commutativity of the left square, $\iota'$ being the first map of the upper row. Hence $c=f_1\bigl(\iota'(x')\,c'\bigr)$. Finally, $f_1$ is a homomorphism, so that $f_1(c')=f_1(c'_0)$ holds if and only if $c'\in c'_0\ker f_1$; this is \eq{mgt:eq:lift-coset} in multiplicative notation.
\clearpage

\bibliography{refs}

\end{document}